\documentclass[11pt,letterpaper]{article}

\usepackage[utf8]{inputenc}

\usepackage{fullpage}
\usepackage[margin=0.85in]{geometry}

\usepackage{braket}

\usepackage{amsmath, amsthm, amsfonts}
\usepackage{xcolor}
\usepackage{tikz}
\usepackage{float}
\usepackage[pdfpagelabels=true]{hyperref}
\usepackage{cleveref}
\usepackage{stmaryrd}
\SetSymbolFont{stmry}{bold}{U}{stmry}{m}{n} %
\usepackage{amssymb}
\usepackage{physics}

 \usepackage{longfbox}

\usepackage{silence}
\usepackage[
n,
advantage,
operators,
sets,
adversary,
landau,
probability,
notions,
logic,
ff,
mm,
primitives,
events,
complexity,
oracles,
asymptotics,
keys
]{cryptocode}

\usepackage{aliascnt}
\theoremstyle{plain}
\newtheorem{theorem}{Theorem}[section]
\newtheorem*{theorem*}{Theorem}
\newaliascnt{lemma}{theorem}\newtheorem{lemma}[lemma]{Lemma}\aliascntresetthe{lemma}
\newaliascnt{proposition}{theorem}\aliascntresetthe{proposition}
\newaliascnt{claim}{theorem}\aliascntresetthe{claim}
\newaliascnt{corollary}{theorem}\newtheorem{corollary}[corollary]{Corollary}\aliascntresetthe{corollary}
\newaliascnt{conjecture}{theorem}\aliascntresetthe{conjecture}
\theoremstyle{definition}
\newaliascnt{definition}{theorem}\newtheorem{definition}[definition]{Definition}\aliascntresetthe{definition}
\newaliascnt{notation}{theorem}\aliascntresetthe{notation}
\theoremstyle{remark}
\newaliascnt{remark}{theorem}\aliascntresetthe{remark}
\newaliascnt{observation}{theorem}\aliascntresetthe{observation}

\usepackage{algorithm, algorithmicx, algpseudocode}
\floatname{algorithm}{Protocol}
\numberwithin{algorithm}{section}
\crefname{algorithm}{Protocol}{Protocols}
\Crefname{algorithm}{Protocol}{Protocols}

\makeatletter
\newenvironment{breakablealgorithm}
  {
    \refstepcounter{algorithm}
     \hrule height.8pt depth0pt \kern2pt
     \renewcommand{\caption}[2][\relax]{
       {\raggedright\textbf{Protocol~\thealgorithm} ##2\par}
       \ifx\relax##1\relax
         \addcontentsline{loa}{algorithm}{\protect\numberline{\thealgorithm}##2}
       \else
         \addcontentsline{loa}{algorithm}{\protect\numberline{\thealgorithm}##1}
       \fi
       \kern2pt\hrule\kern2pt
       \small
     }
  }{
     \kern2pt\hrule\relax
  }
\makeatother

\newcommand{\parens}[1]{\left(#1\right)}

\newcommand{\bool}{\{0,1\}}

\newcommand{\cA}{\mathcal{A}}

\newcommand{\cC}{\mathcal{C}}

\newcommand{\cE}{\mathcal{E}}

\newcommand{\cG}{\mathcal{G}}

\newcommand{\cI}{\mathcal{I}}

\newcommand{\cN}{\mathcal{N}}

\newcommand{\cP}{\mathcal{P}}
\newcommand{\cQ}{\mathcal{Q}}
\newcommand{\cR}{\mathcal{R}}
\newcommand{\cS}{\mathcal{S}}
\newcommand{\cT}{\mathcal{T}}

\newcommand{\bbC}{\mathbb{C}}

\newcommand{\bbN}{\mathbb{N}}
\newcommand{\bbP}{\mathbb{P}}

\newcommand{\qpt}{${\mathsf{QPT}}$}%

\DeclareMathOperator*{\E}{\mathbb{E}}
\DeclareMathOperator{\Codespace}{Codespace}

\newcommand{\qecc}{\mathsf{QECC}}
\newcommand{\qecenc}{\mathsf{QEC.Enc}}

\newcommand{\qa}{\mathsf{QAS}}

\newcommand{\ptenc}{\mathsf{pTEnc}}
\newcommand{\tcgens}{\Gamma_{\mathsf{TC}}}
\newcommand{\distbasis}[2]{\mathbf p_{#1,#2}}
\newcommand{\brestrict}[2]{#1\big|_{#2}}
\newcommand{\unpad}{\mathsf{unpad}}

\newcommand{\oenc}{\mathsf{OEnc}}

\newcommand{\qpip}{\mathsf{QPIP}}
\DeclareMathOperator{\Sym}{Sym}

\usepackage{qcircuit}
\usepackage{etoolbox}
\patchcmd{\meterB}{\tiny}{}{}{} %

\newcommand{\ccz}{\mathsf{CCZ}}

\newcommand{\CNOT}{\mathsf{CNOT}}

\DeclareMathOperator{\SWAP}{\mathsf{SWAP}}

\newcommand{\qotp}{\mathsf{QOTP}}

\newcommand{\out}{\mathsf{out}}

\newcommand{\identity}{{I}}

\newcommand{\use}{\mathsf{use}}

\newcommand{\czupdate}{{\mathsf{update}_{CZ}}}

\newcommand{\roundforedge}{\mathsf{Round}}

\newcommand{\Good}{\ensuremath{\mathsf{Good}}} %

\newcommand{\rej}{\ensuremath{\mathsf{rej}}} %

\newcommand{\acc}{\ensuremath{\mathsf{acc}}} %

\newcommand{\nc}{\newcommand}

\newcommand{\flag}{\mathsf{flag}}

\nc{\Ra}{\Rightarrow}
\nc{\Adv}{\text{Adv}}

\renewcommand{\set}[1]{\left\{#1\right\}}
\newcommand{\mssize}{s}

\newcommand{\ctteleport}{$\mathsf{ct-teleport}$} %

\newcommand{\homcz}{$\mathsf{homomorphic-CZ}$ }

\newcommand{\mbqcreps}{n}

\newcommand{\sqparen}[1]{\left[#1\right]}
\newcommand{\mbqchighweight}{\beta}

\newcommand{\controlZ}{{\mathsf{CZ}}} %

\DeclareMathOperator{\TEnc}{TEnc}

\newcommand{\cgate}[1]{*+<.6em>{#1} \POS ="i","i"+UR;"i"+UL **\dir{-};"i"+DL **\dir{-};"i"+DR **\dir{-};"i"+UR **\dir{-},"i" \cw}

\usepackage{titlesec}
\titleclass{\subsubsubsection}{straight}[\subsubsection]
\newcounter{subsubsubsection}[subsubsection]
\renewcommand{\thesubsubsubsection}{\thesubsubsection.\arabic{subsubsubsection}}
\titleformat{\subsubsubsection}
  {\normalfont\normalsize\bfseries}{\thesubsubsubsection}{1em}{}
\titlespacing*{\subsubsubsection}
  {0pt}{3.25ex plus 1ex minus .2ex}{1.5ex plus .2ex}
\makeatletter
\newcommand{\l@subsubsubsection}{\@dottedtocline{4}{10em}{5em}}
\def\toclevel@subsubsubsection{4}
\renewcommand{\l@paragraph}{\@dottedtocline{5}{15em}{6em}}
\renewcommand{\l@subparagraph}{\@dottedtocline{6}{21em}{7em}}
\def\toclevel@paragraph{5}
\def\toclevel@subparagraph{6}
\makeatother

\crefname{subsubsubsection}{section}{sections}
\Crefname{subsubsubsection}{Section}{Sections}

\newcommand{\commute}{\mathsf{commute}}

\newcommand{\EPR}{\Phi}

\newcommand{\gadgetsz}{k}
\newcommand{\gadgetdown}{\mathsf{down}}
\newcommand{\gadgetup}{\mathsf{up}}
\newcommand{\gadgetin}{\mathsf{in}}
\newcommand{\gadgetout}{\mathsf{out}}
\newcommand{\gadget}{\gamma}
\newcommand{\gadgetpair}{\Gamma}
\newcommand{\gadgetperm}{d}

\newcommand{\sfX}{\mathsf{X}}
\newcommand{\sfZ}{\mathsf{Z}}

\providecommand{\Id}{\operatorname{Id}}

\providecommand{\rej}{\mathrm{rej}}

\newaliascnt{assumption}{theorem}\aliascntresetthe{assumption}
\newaliascnt{protocol}{theorem}\aliascntresetthe{protocol}
\newcommand{\secp}{\lambda_{\mathrm{sec}}}

\hypersetup{hidelinks,
 pdftitle={Classical Verification of Quantum Sampling with Negligible Error}}

\crefname{claim}{claim}{claims}
\Crefname{claim}{Claim}{Claims}

\crefname{assumption}{assumption}{assumptions}
\Crefname{assumption}{Assumption}{Assumptions}

\crefname{protocol}{protocol}{protocols}
\Crefname{protocol}{Protocol}{Protocols}

\crefname{conjecture}{conjecture}{conjectures}
\Crefname{conjecture}{Conjecture}{Conjectures}

\crefname{notation}{notation}{notations}
\Crefname{notation}{Notation}{Notations}

\crefname{remark}{remark}{remarks}
\Crefname{remark}{Remark}{Remarks}

\crefname{observation}{observation}{observations}
\Crefname{observation}{Observation}{Observations}

\newcommand{\updateOTP}{\mathsf{updateOTP}}
\title{Classical Verification of Quantum Sampling with Negligible Error}

\author{
Kai-Min Chung\thanks{Academia Sinica, Taipei, Taiwan. Email: \url{kmchung@iis.sinica.edu.tw}} 
\and
Alexandru Cojocaru\thanks{School of Informatics, The University of Edinburgh, United Kingdom. Email: \url{a.cojocaru@ed.ac.uk}}
\and
Yi Lee\thanks{Joint Center for Quantum Information and Computer Science, University of Maryland, USA. Email: \url{ylee1228@umd.edu}} 
\and
Han-Hsuan Lin\thanks{National Tsing Hua University. National Center for Excellence in Quantum Information Science and Engineering, Taiwan. Email: \url{linhh@cs.nthu.edu.tw}}
 \and
 Giulio Malavolta\thanks{Bocconi University, Italy. Email: \url{giulio.malavolta@hotmail.it}}
}

\date{}

\begin{document}
\pagenumbering{roman}
\begin{titlepage}
\maketitle
\begin{abstract}
We propose an interactive protocol for verifying any quantum computation with a fully classical verifier and a single quantum prover. Most existing protocols only verify decision problems, where the correct output is a single deterministic bit. In contrast, our protocol verifies quantum sampling problems, where the task is to sample from the output distribution of a quantum computation, and achieves \emph{negligible soundness error}, improving on the inverse-polynomial error of earlier work. The security guarantee, which assumes only the existence of quantum-secure trapdoor claw-free functions, is that the verifier's output is \emph{computationally indistinguishable} from an ideal experiment that either rejects or runs the quantum computation honestly.

At a technical level, we first present an information-theoretically secure construction in a model where the verifier only prepares and sends \emph{single qubits} from a fixed finite set. The challenge here is to design a \emph{coherent error reduction} procedure, which we achieve by combining measurement-based quantum computation with authenticated magic state distillation. We then show how to make the verifier fully classical by combining the above protocol with remote state preparation and computational self-testing. The main difficulty is that self-testing only guarantees each prepared qubit up to an inverse-polynomial error, so all preparations may fail at once with inverse-polynomial probability. To handle such correlated failures, we write each preparation as an ideal preparation plus a deviation, use the self-test to bound the terms with many deviations, and show that our distillation procedure removes the errors in the terms with few deviations.
\end{abstract}
\end{titlepage}
\setcounter{page}{2}

\tableofcontents

\clearpage
\pagenumbering{arabic}

\section{Introduction}
\label{sec:introduction}

How can a classical user verify the outcome of a quantum computation?
A quantum device may perform computations that are beyond the reach of its classical user, but this computational advantage also makes it difficult to check that the computation was performed correctly.
Verification protocols offer a way around this difficulty: rather than reproducing the computation, the classical user interacts with the device to convince itself of the validity of the computation. Mahadev's celebrated protocol~\cite{Mah18} shows how a polynomial-time classical verifier can interact with an untrusted quantum computer to decide membership of an arbitrary ($\mathsf{BQP}$) quantum language. This breakthrough result led to a wealth of cryptographic protocols to verify the validity of quantum languages \cite{Zhang22,GMP23}. Quantum computation, however, naturally produces more than decision bits. Many natural quantum operations, including proposals for practical quantum advantage \cite{AA13,AC17}, involve \emph{sampling} elements from a distribution specified by a quantum circuit. This motivated Aaronson \cite{Aar11} to introduce the complexity classes $\mathsf{SampBQP}$ and $\mathsf{SampQMA}$, generalizing the well-known classes of membership problems to sampling problems. A natural question is whether classical verification protocols exist also for $\mathsf{SampBQP}$ and $\mathsf{SampQMA}$.

To illustrate the difficulty in these settings, consider the task of \emph{error reduction}: For a decision problem, several executions can be combined by taking a majority vote. There is no analogous generic operation that combines several samples into a sample from the same target distribution, with smaller verification error. Moreover, choosing a particular accepting execution could introduce some bias in the output distribution. Even if the computation in an execution is otherwise correct, an adversary that can correlate acceptance with its output may change the distribution of samples.
Despite these obstacles, Chung, Lee, Lin, and Wu~\cite{CLLW22} showed that sampling problems also admit a (constant-round) classical verification protocol. At a very high level, their approach combines several executions of Mahadev's verification with a \emph{cut-and-choose} protocol: All but one of the instances are used by the verifier to test whether the quantum computation was performed correctly, whereas a single randomly-chosen execution is treated as ``trusted'' and the verifier returns the corresponding sample. The intuition here is that the quantum server does not know ahead of time which of the executions will not be tested, so if he misbehaves he will be caught with some probability.

It is clear however that, in this approach, the soundness error (i.e., the statistical distance between the sample returned by the verifier versus a sample from the ideal distribution) can never be smaller than inverse-polynomial: a malicious server can guess which one of the executions will not be tested, and misbehave only in that one. Since there are at most polynomially many instances, this attacker will succeed with at least inverse-polynomial probability. At present, the following question remains open:
\begin{quote}
\itshape
Is classical verification of quantum sampling with negligible soundness error possible?
\end{quote}
As discussed above, answering this question requires a conceptual departure from the cut-and-choose approach of~\cite{CLLW22}. The purpose of this work is to make progress on this problem.

\subsection{Main Results}
\label{sec:main-results}

In this work, we propose a protocol to verify arbitrary efficient quantum sampling computations with an entirely classical verifier, a single quantum prover, and \emph{negligible} soundness error. Our approach proceeds in two stages: we first construct an information-theoretically secure protocol with a verifier that can prepare and send single qubits. Then we lift this protocol to a fully classical verifier using remote state preparation and computational self-testing.

\paragraph{Result I: Information-Theoretic Verification from Single-Qubit Preparation.} First we consider the model where the verifier only needs to prepare and send single qubits from a fixed finite set and all subsequent communication is classical. In the literature, this is sometimes referred to as the $\qpip_1$ setting \cite{Mah18, CLLW22}. We prove the following theorem.

\begin{theorem}[Informal]
\label{thm:intro-qpip1}
For any polynomial-size quantum circuit, there is a $\qpip_1$ protocol such that
\[
\mathcal{D}_{\mathsf{real}} \approx_s \mathcal{D}_{\mathsf{ideal}}
\]
where $\mathcal{D}_{\mathsf{real}}$ is the distribution of the verifier's output, which is either a sample or a rejection, and $\mathcal{D}_{\mathsf{ideal}}$ is the same distribution, except that the sample comes from an honest run of the circuit.
\end{theorem}

At a technical level, the protocol of \Cref{thm:intro-qpip1} uses \emph{measurement-based quantum computation} (MBQC) to prepare several copies of the required resource states, with the (informal) promise from testing that \emph{most of them} will be prepared honestly.
The heart of the challenge is to \emph{distill} a good copy of each resource state out of several imperfect copies. Moreover, the verifier needs to do so while sending only single-qubit states. We achieve this with techniques from quantum authentication, and our key technical contribution is a \emph{distillation} protocol that handles arbitrary
malicious behavior.

We believe that this procedure may be useful in other settings, where an untrusted party must both prepare authenticated states and compute on them.

\paragraph{Result II: Classical Verification with Negligible Soundness Error.} To make the verifier fully classical, we must also delegate the preparation of the single-qubit states to the prover.
We show that the recent computational self-test from Holler and Natarajan~\cite{HN26} can be combined with our information-theoretic protocol to obtain the following main result. The self-test of~\cite{HN26} hides its questions with classical-client quantum homomorphic encryption, and we instead hide them with a blind delegation from trapdoor claw-free functions, following~\cite{BKM+25}.

\begin{theorem}[Informal]
\label{thm:intro-qpip0}
Assume the existence of quantum-secure trapdoor claw-free functions.
For any polynomial-size quantum circuit, there is a protocol with a classical verifier such that
\[
\mathcal{D}_{\mathsf{real}} \approx_c \mathcal{D}_{\mathsf{ideal}}
\]
where $\mathcal{D}_{\mathsf{real}}$ is the distribution of the verifier's output, which is either a sample or a rejection, and $\mathcal{D}_{\mathsf{ideal}}$ is the same distribution, except that the sample comes from an honest run of the circuit.
\end{theorem}
Trapdoor claw-free functions can in turn be constructed from various assumptions, such as the quantum hardness of learning with errors~\cite{BCM+18}, cryptographic group actions~\cite{AMR22}, or indistinguishability obfuscation, one-way functions and worst-case assumptions~\cite{BCNY26}.

\subsection{Related Work}

In a breakthrough result, Mahadev~\cite{Mah18} gave the first protocol for classical verification of quantum decision problems. For quantum sampling, Chung et al.~\cite{CLLW22} obtained constant-round blind verification, and Bartusek et al.~\cite{BLM26} gave a succinct protocol, both with inverse-polynomial soundness error. Our focus is achieving \emph{negligible soundness error}.

Our construction first considers a verifier that can prepare and send single qubits. It draws on the blind measurement-based computation~\cite{ubqc} and the trap-based verification of~\cite{FK17}.
Gheorghiu and Vidick~\cite{GV19} developed composable remote state preparation as a way to replace such quantum communication by classical interaction, while~\cite{GMP23} developed parallel remote preparation of BB84 states, with applications to verification.

We use the computational self-test of Holler and Natarajan~\cite{HN26}, based on compiling nonlocal games into single-prover protocols~\cite{KLVY23,NZ23}. We hide its questions with a blind delegation from trapdoor claw-free functions, as in the compiler of Bacho et al.~\cite{BKM+25}.
Our authenticated computations build on the trap code of Broadbent et al.~\cite{BGS13} and the homomorphic evaluation techniques of Alagic et al.~\cite{ADSS17}.
The strategy of establishing authenticated Clifford operations and then using them to distill magic states also appears in quantum multiparty computation~\cite{DGJ+20}. For $\mathsf{CCZ}$ distillation, we use the triorthogonal codes of Bravyi and Haah~\cite{BH12} and the transversal-$\mathsf{CCZ}$ construction of Paetznick and Reichardt~\cite{PR13}.

\subsection{Concurrent and Independent Work}

In concurrent and independent work, Kalai, Khurana, and Raizes~\cite{kalai2026entirequantumcomputerclassical} also obtain a protocol for the classical verification of quantum sampling with negligible computational soundness error, assuming the quantum hardness of LWE.\footnote{An earlier version of our paper was submitted to STOC~2027 as submission~\#1690.}

The two works take substantially different approaches. Kalai et al.\ construct a more general two-party computation protocol between a classical client and a quantum server, supporting quantum inputs and outputs on the server's side. Under the quantum hardness of LWE, their protocol achieves simulation-based security with abort and inverse-polynomial simulation error, which suffices for negligible soundness error in the application to quantum sampling.

Our approach first obtains the information-theoretic protocol of \Cref{thm:intro-qpip1}, in which the verifier only prepares single qubits, by combining MBQC with authenticated magic state distillation. As described above, we then make the verifier fully classical using computational self-testing, assuming only quantum-secure trapdoor claw-free functions. In particular, our construction avoids the use of quantum fully homomorphic encryption (QFHE), which seems to be inherent in their protocol.

\section{Technical Overview}
\label{sec:technical_overview}

We begin with the $\qpip_1$ protocol. In this setting, the verifier can prepare and send individual qubits from a fixed finite set, but all subsequent communication is classical. We first explain how the verifier delegates quantum computation using measurement-based quantum computation. We then describe how to use this interaction to prepare the states needed for our protocol, test these preparations, and remove the remaining errors before evaluating the target sampling circuit. Finally, we explain how remote state preparation replaces the verifier's single-qubit messages, giving a fully classical protocol.

\subsection{Measurement-Based Quantum Computation}
\label{sec:intro-mbqc}

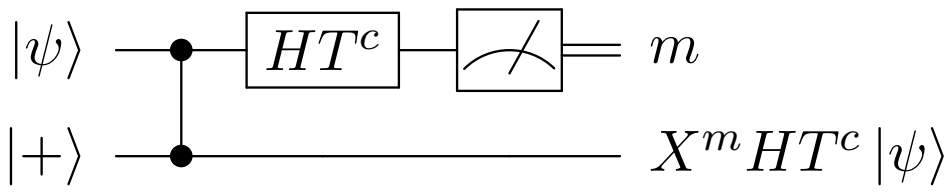
\begin{figure}[ht]
\centering
\[
\Qcircuit @C=1em @R=1em {
    \lstick{\ket{\psi}} & \ctrl{1} & \gate{HT^c} & \meter & \rstick{m}\cw \\
    \lstick{\ket{+}}    & \control \qw & \qw & \qw & \rstick{X^mHT^c\ket{\psi}}\qw
}
\]
\caption{Gate teleportation: measuring the first qubit implements $HT^c$ on the second, up to an $X$ correction.}
\label{fig:plaintext-mbqc}
\end{figure}

Measurement-based quantum computation (MBQC) is an alternative to the quantum circuit model, with the same computational power~\cite{Briegel_2009}. It implements quantum computations through measurements on entangled qubits, with the measurement outcomes determining the subsequent measurement bases for the remaining qubits. Since our protocol relies on MBQC throughout, we recall how it works. As an example, suppose that we want to apply $HT^c$ to a state $\ket{\psi}$, for a command $c\in\set{0,1,\ldots,7}$, where $H$ is the Hadamard gate and $T=\dyad{0}+e^{i\pi/4}\dyad{1}$.
We introduce a second qubit in state $\ket{+}$, apply $\mathsf{CZ}$, and measure the first qubit as shown in \Cref{fig:plaintext-mbqc}.

Here, applying $HT^c$ followed by a computational-basis measurement is simply a measurement in a basis determined by $c$. Conditioned on the measurement outcome $m$, the resulting state is
\begin{align}
    \ket{0}\otimes HT^c\ket{\psi},
    &\qquad m=0,
    \label{eq:mbqc-branch-0}\\
    \ket{1}\otimes XHT^c\ket{\psi},
    &\qquad m=1.
    \label{eq:mbqc-branch-1}
\end{align}
Thus, choosing the measurement basis on the first qubit implements the desired gate on the surviving second qubit, up to the known correction $X^m$. This is a simple example of \emph{gate teleportation}. In MBQC, these steps are repeated, with the measurement outcomes used to adjust the following measurement instructions.

In this model, both the input state $\ket{\psi}$ and the instructions $c$ are known to the circuit evaluator. However, in MBQC one can also achieve \emph{blindness}~\cite{ubqc}, i.e., hide both the input and the instructions from the prover, by letting the verifier encrypt the qubits with a one-time pad and mask the measurement instructions. Concretely, the input is $X^xT^t\ket{\psi}$ and the second qubit is $T^{t_2}\ket{+}$, where $x\in\set{0,1}$ and $t,t_2\in\set{0,\ldots,7}$ are uniform keys of the verifier, and the verifier asks the prover to measure the first qubit in the basis of $HT^\delta$ with $\delta=(-1)^x(c-t)+4r$ for a fresh uniform bit $r$. This implements
\[
    X^xT^t\ket{\psi} \longmapsto X^{x'}T^{t'}HT^c\ket{\psi},
\]
where the verifier computes the updated keys $(x',t')$ classically from its keys and the reported outcome. Since $t$ is uniform, the instruction $\delta$ is uniform and independent of $c$, and the pad hides $\ket{\psi}$ from the prover.

This yields a procedure to evaluate $HT^c$ homomorphically, under the $X^xT^t$ one-time pad. The prover applies the gate $\mathsf{CZ}$ directly to the padded qubits, and the verifier updates the pad keys.
As the operations $\mathsf{CZ}$ and $HT^c$ form a universal gate set, these two procedures suffice for universal computation on encrypted data.

The one-time pads hide the state from the prover, but so far nothing prevents the prover from evaluating a wrong circuit. Before we explain how the verifier detects this, we describe the possible attacks of the prover, which motivates several choices in our construction.

\subsubsection{Factorizable Attacks and Iterative Twirling}
\label{sec:tech_overview_factorizable}

MBQC alone does not detect a cheating prover, but it lets us describe every attack in a simple form. We start with a single wrong measurement, and then describe general attacks with a technique that we call \emph{iterative Pauli twirling}.

We begin with the gate-teleportation circuit in \Cref{fig:plaintext-mbqc}. Suppose the prover applies an extra $X$ or $Z$ gate to the first qubit, after $HT^c$ and just before measuring it in the computational basis. These two deviations change the measurement as follows:
\[
    \begin{aligned}
        \bra{m}Z &=(-1)^m\bra{m},\\
        \bra{m}X &=\bra{m\oplus1}
    \end{aligned}\quad m\in\{0,1\}.
\]
Thus, $Z$ only multiplies each branch by a sign and does not change the outcome, whereas $X$ flips the outcome. To see how this affects the computation, recall that without the extra error, outcome $m$ leaves the remaining qubit in state $X^mHT^c\ket{\psi}$. Applying $X$ to the measured qubit flips the outcome to $m\oplus1$, while leaving this remaining state unchanged. The verifier tracks the correction $X^{m\oplus1}$ instead of $X^m$, giving
\[
    X^{m\oplus1}X^mHT^c\ket{\psi}
    =
    XHT^c\ket{\psi}.
\]
The computation therefore picks up an extra $X$ error.

So Pauli errors change the computation in a simple way, and the idea of \emph{Pauli twirling} is to reduce general attacks to such errors. When an attack is applied between one-time pad encryption and decryption, the interference between distinct components of the attack is removed. This, in turn, reduces the analysis to a \emph{classical} mixture of \emph{Pauli errors}.

More concretely, let $\ket{\phi}$ be an $n$-qubit state, and let $U$ be an $n$-qubit unitary. Write $\rho=\dyad{\phi}$. We decompose $U$ in the Pauli basis as
\[
    U=\sum_{x,z}\alpha_{x,z}X^xZ^z.
\]
Define the Pauli pad $P_k=X^aZ^b$, where $k=(a,b)$ is uniform. Then the attack unitary after encryption and decryption equals $U_k=P_k^\dagger UP_k$, and
\begin{equation}
    \mathbb{E}_k\bigl[U_k\rho U_k^\dagger\bigr]
    =
    \sum_{x,z}|\alpha_{x,z}|^2
    X^xZ^z\rho Z^zX^x.
\end{equation}
Thus, on the decrypted state, the attack is equivalent to applying $X^xZ^z$ with probability $|\alpha_{x,z}|^2$.

Now, we consider Pauli twirling \emph{iteratively} over many qubits. As a toy example, take an arbitrary two-qubit state $\ket{\psi}$, and its encryption $\ket*{\tilde{\psi}}=P_k\ket{\psi}$. Suppose we allow an adversary to apply a two-qubit unitary $U^*$ over both. We then decrypt and measure the first qubit of $\ket*{\tilde{\psi}}$, and keep the other qubit unmeasured.
As we try to apply Pauli twirling to this setting, a challenge arises immediately. Suppose the prover applies $U^*=\CNOT_{2\to1}$. Expanding on the first qubit gives
\[
    \CNOT_{2\to1}
    =I\otimes\dyad{0}+X\otimes\dyad{1}.
\]
Twirling the first qubit leaves the operators $\dyad{0}$ and $\dyad{1}$ on the second qubit, which are not unitary and can shrink the norm of the state. Instead, we twirl them only when the second qubit is measured, where $\dyad{0}=\frac12(I+Z)$ is again a combination of Paulis. Until then, we keep subnormalized terms and track one normalization condition for all of them together, instead of normalizing each branch.

In the MBQC protocol of \Cref{sec:intro-mbqc}, the one-time pads allow us to apply this partial twirling one measurement round at a time. The resulting Pauli errors on the measured qubits behave as in the example above: $Z$ contributes only a phase to each measurement branch, whereas $X$ flips the outcome and introduces an extra $X$ into the computation.

We repeat this step round by round, keeping track of the attack on the remaining qubits and on the prover's memory. This is iterative Pauli twirling, one of our technical contributions, which we believe may also be useful in other quantum cryptographic protocols.

Consider an input $\ket{\phi}$ and target computation $C=G_T\ldots G_2G_1$, where each gate $G_j$ is either $\mathsf{CZ}$ or $HT^{c_j}$ on the appropriate qubits. An honest prover would then hold the state $\mathrm{OTP}_k C\ket{\phi}$, with the output key $k$ known to the verifier. Here, by $\mathrm{OTP}_k=X^xT^t$ we denote the one-time pad encryption with secret key $k=(x,t)$. For a cheating prover, iterative Pauli twirling writes the state as a sum of terms, one for each sequence of Pauli errors that remain on the measured qubits. Each term has the form
\[
    A_{ct}\bigl(\mathrm{OTP}_k C^*\ket{\phi}
    \otimes\ket{aux}\bigr).
\]
Here, $\ket{aux}$ is the prover's private memory. The operators $C^*$ and $A_{ct}$, and the state $\ket{aux}$, do not depend on the pad key $k$. The wrong computation $C^*$ differs from $C$ by extra $X$ gates, which arise when a twirled attack flips a measurement outcome, as in the example above.

This is the \emph{plaintext-level} part of the attack: it changes what is being encrypted, from $C\ket{\phi}$ to $C^*\ket{\phi}$. We write $A_{pt}=C^*C^\dagger$. The operator $A_{ct}$ describes the \emph{ciphertext-level} part: it acts on the encrypted result itself, and may also involve the prover's memory. We use this same separation throughout the protocol.

We say an attack is \emph{factorizable} if the resulting state can be written as
\begin{equation}
    \ket{\psi^*}
    =
    A_{ct}\bigl(\mathrm{OTP}_k A_{pt}\ket{\phi}
    \otimes\ket{aux}\bigr),
\end{equation}
where $\ket{\phi}$ is the intended plaintext and $k$ is the pad key. Here, $A_{pt}$ acts on the plaintext, while $A_{ct}$ acts on the encrypted state and may also involve the prover's memory. Both operators and $\ket{aux}$ are independent of $k$.

A general attack on MBQC is a \emph{sum} of factorizable terms, and usually not a single one. For example, if the prover flips an early measurement outcome with probability $1/2$ and remembers whether it did, then both $C^*$ and the memory depend on this choice, and we need one term for each case.
Iterative Pauli twirling gives such a sum for every attack, also if the prover attacks all its qubits and its memory together, at any stage of the protocol. So we can analyze one factorizable term at a time and add up the results.

This form describes cheating, but does not detect it. We next add hidden trap copies whose outcomes the verifier can check. The same analysis works for real and trap copies together, even when the prover attacks them all jointly.

\subsection{Trap Copy and Cut-and-Choose}

We now introduce hidden tests into the MBQC stage. We call the MBQC instances used for testing \emph{trap copies}, and those preparing the desired resources \emph{real copies}. Our construction relies on the trap idea from~\cite{FK17}, but instead places the tests in separate copies.

\begin{figure}[ht]
\centering
\[
\Qcircuit @C=1em @R=1em {
    \lstick{T^{-c}\ket{+}} & \ctrl{1} & \gate{HT^c} & \meter & \cw \\
    \lstick{\ket{0}}    & \control \qw & \qw & \qw & \qw
}
\]
\caption{A plaintext trap: the first-qubit measurement always returns $0$.}
\label{fig:plaintext-mbqc-trap}
\end{figure}
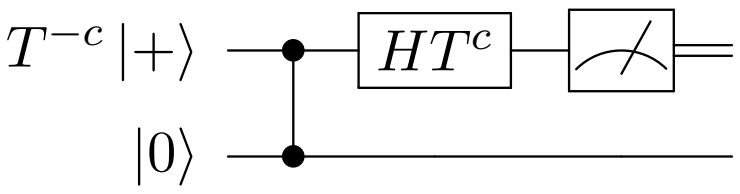

While measurements in a real copy generally have random outcomes, a trap copy contains measurements whose honest outcomes are \emph{deterministic} and known to the verifier. If any checked outcome differs from its expected value, the verifier detects a deviation and rejects. For example, consider the gate-teleportation circuit in \Cref{fig:plaintext-mbqc}, with inputs $T^{-c}\ket{+}$ and $\ket{0}$ (\Cref{fig:plaintext-mbqc-trap}). The $\mathsf{CZ}$ gate leaves these inputs unchanged, and applying $HT^c$ to the first qubit gives $\ket{0}$. Its measurement outcome is therefore always $0$: a reported outcome of $1$ reveals a deviation.

This idea extends to the full MBQC setting, giving the trap-copy construction. Crucially, the prover must not know which copies are being tested, since it could otherwise behave honestly on the traps and attack only the real copies. As before, we one-time pad the inputs and mask the measurement instructions, making real and trap copies indistinguishable to the prover during preparation.

With these tests, we use the \emph{cut-and-choose} paradigm. The verifier secretly chooses $n$ of the $2n$ copies at random as trap copies, and the other $n$ copies are the real copies. The parties run all $2n$ copies, and the verifier checks the corresponding measurement outcomes from each trap copy. The verifier then rejects if any check fails and otherwise keeps the real-copy outputs.

Cut-and-choose gives us an \emph{upper bound} on the number of attacked copies. After applying iterative Pauli twirling, it can be shown that an attack affecting many real copies is likely to affect many trap copies and be detected. However, cut-and-choose alone does not ensure that \emph{every} remaining copy is correct. For example, a malicious prover can attack a single copy and behave honestly on all others. With probability $1/2$, the attacked copy is real, and then all trap checks pass and the verifier accepts.

The challenge is to handle a few wrong copies. Our main idea is to remove such errors via \emph{distillation}: we combine several imperfect copies of a state into fewer, more reliable ones. In the context of error-correcting codes, distillation is usually thought of as an operation run by the honest decoder, whereas in our setting the challenge is to let the untrusted prover carry it out. To this end, we let the MBQC copies prepare states encoded in a quantum authentication code, so that the verifier can detect tampering, and run the distillation on the encoded states. Unlike in earlier uses of authenticated distillation~\cite{DGJ+20}, some of these encoded states may themselves be wrong, so we also need to worry about the prover deviating during the distillation process. We first describe the authentication code, and then explain how the two ingredients work together.

\subsection{Trap Authentication Codes and Authenticated Computations}

Quantum authentication is a standard tool for verification and for multiparty quantum computation~\cite{ADSS17,DGJ+20}. We use the \emph{trap authentication code}~\cite{BGS13,BW16}, which combines a quantum error-correcting encoding with hidden trap qubits and a Pauli one-time pad.

Let $\qecenc$ denote the encoding of one qubit into $\lambda$ physical qubits with an error-correcting code $\qecc$. A trap-code encryption of a one-qubit state $\ket{\phi}$ is
\begin{equation}
    \TEnc_{\pi,x,z}(\ket{\phi}) =
    X^xZ^z\pi\bigl(\qecenc(\ket{\phi})\otimes\ket{0}^{\otimes\lambda}\otimes\ket{+}^{\otimes\lambda}\bigr).
\end{equation}
Here, $\pi$ is a uniformly random permutation of the $3\lambda$ qubits, and $x,z\in\{0,1\}^{3\lambda}$ are independent uniform Pauli-pad keys. The verifier keeps $k=(\pi,x,z)$ secret. The permutation hides which qubits contain data and which are traps, while the pad hides the quantum state. Larger states are authenticated one qubit at a time, using the same permutation and independent pads. For an $n$-qubit input $\ket{\psi}$, we have
\begin{equation}
    \TEnc_{\pi,x,z}(\ket{\psi})=
    \left[\bigotimes_i \TEnc_{\pi,x_i,z_i}\right]\ket{\psi},
\end{equation}
where $x=(x_1,\ldots,x_n)$ and $z=(z_1,\ldots,z_n)$.

Decoding undoes the pad and the permutation, checks the traps and the error-correcting code, and either returns the decoded state or rejects. The $\ket{0}$ traps are checked in the computational basis and the $\ket{+}$ traps in the Hadamard basis.

For our choice of code, the \emph{authentication guarantee} is as follows. After any attack, the decoded output is negligibly close to
\begin{equation}
    \label{eq:trap-code-secure-sketch}
    p\,\dyad{\phi}+(1-p)\,\dyad{\rej},
\end{equation}
for some acceptance probability $p$, where $\ket{\rej}$ denotes rejection. Thus, changes to the plaintext pass undetected only with negligible probability~\cite{BW16}.

Importantly, the trap code also supports computation on authenticated data: an honest evaluation of $G$ transforms an encoding of $\ket{\phi}$ into an encoding of $G\ket{\phi}$, while the verifier updates its secret key classically. Pauli gates, $\CNOT$, computational-basis and Hadamard-basis measurements are supported directly~\cite{ADSS17}. The prover reports measurement outcomes, which the verifier decodes and checks classically. Hadamard gates are implemented by teleportation using additional authenticated magic states.

For universality, we choose the \emph{controlled-controlled-$Z$} gate
\[
    \mathsf{CCZ}=I-2\dyad{111}.
\]
This gate changes the sign of $\ket{111}$ and fixes the other computational-basis states. Together with $H$, it supports universal quantum computation~\cite{Aharonov03}. Both gates have real matrices and are therefore unchanged by \emph{complex conjugation}, a useful property for the later classical-verifier construction.
Altogether, these operations let us perform distillation on authenticated data, as we explain next.

\subsection{Distillation}

\begin{figure}
   \centering
\[
\begin{array}{c}
    \Qcircuit @C=1.4em @R=1.2em {
    & \qw & \ctrl{1} & \targ  & \qw & \qw \\
    & \qw & \targ & \qw & \meter & \cw \\
    & \qw & \ctrl{1} & \ctrl{-2}&\meterB{X} & \cw \\
    & \qw & \targ & \qw &\meter & \cw \\
    }
\end{array}
\]
    \caption{Basic 4-to-1 distillation circuit}
    \label{fig:distill-overview-bare-intro}
\end{figure}
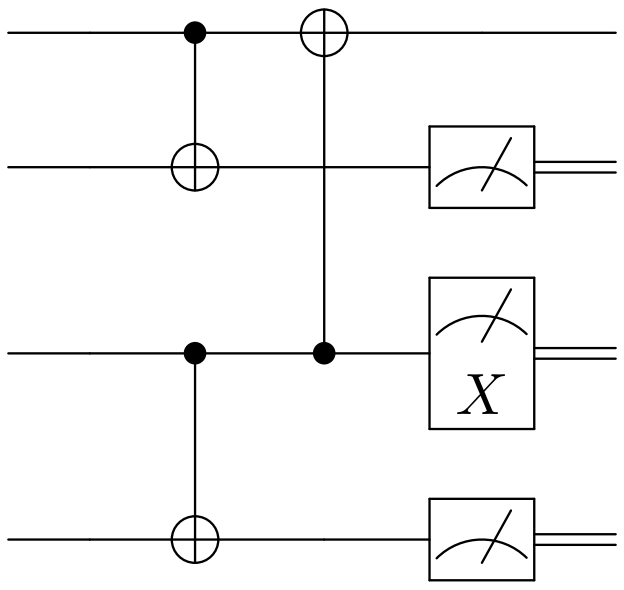

We begin with a simple example, which already shows how distillation removes an error. Suppose four qubits should be in state $\ket{0^4}$, but at most one of them contains an error. Our goal is to produce $\ket{0}$ or reject.

One solution is to run the distillation circuit $C_{dist}$ given by \Cref{fig:distill-overview-bare-intro} and check its deterministic measurement outcomes. On input $\ket{0^4}$, the circuit accepts and outputs $\ket{0}$ with certainty. Moreover, if any one of the four input qubits is in the $\ket{1}$ state, then the circuit rejects with certainty. This circuit can be extended to distill other magic states such as $\ket{\mathsf{EPR}} = \frac{\ket{00}+\ket{11}}{\sqrt{2}}$ and $\ket{H} = (I\otimes H)\ket{\mathsf{EPR}}$: for four copies of $\ket{\mathsf{EPR}}$, we apply $C_{dist}$ once to the four first halves and once to the four second halves, and check that the two outcomes of every measured pair agree. In this overview, we focus on distilling the $\ket0$ state.

However, in our setting, the inputs are trap-code authenticated. Fortunately, the circuit $C_{dist}$ uses only $\CNOT$ gates and Pauli measurements, which are transversal for the trap code: the prover applies $C_{dist}^{\otimes3\lambda}$ to the physical qubits and reports the measurement outcomes, which the verifier decodes and checks classically.
We call such a run of $C_{dist}$ on four ciphertexts, with its checks, a \emph{4-to-1 block}. It takes four copies and outputs one, the \emph{surviving} copy.

To distill many copies, it then suffices to run 4-to-1 blocks recursively in a tree, whose leaves are the real copies from the MBQC stage and whose root is the distilled state. Each group of four produces one input to the next level. A tree of depth $\ell$ therefore combines $4^\ell$ input copies into one output.

Finally, to distill the $\ket{\mathsf{CCZ}}$ magic state, we run the plaintext distillation routine of~\cite{PR13} on trap-code ciphertexts. This routine uses only Clifford gates and Pauli measurements on the input magic states. 
Following the approach of authenticated distillation in quantum multiparty computation~\cite{DGJ+20}, we first obtain authenticated Hadamard, $\CNOT$, and Pauli operations, which we then use to distill the $\ket{\mathsf{CCZ}}$ state. This distillation also needs operations controlled by measurement outcomes that only the verifier knows, which we implement with teleportation gadgets inspired by verifiable quantum homomorphic encryption~\cite{ADSS17}.

\subsubsection{Security of Distillation}

We start with the main challenge: the prover may attack while it runs the distillation. In the usual setting of authenticated distillation, the input states may be noisy, but they are assumed to be correctly authenticated. So authentication protects the distillation itself: the adversary \emph{cannot} attack during distillation without getting caught. This yields a modular and clean analysis, in which the distillation circuit runs as intended and only the noise of the inputs matters.
In our setting, however, the MBQC protocol may introduce errors into the authentication codewords themselves. Such a copy loses this protection, so an adversary \emph{can} attack during distillation, and we will need to treat such adversaries more carefully.

We call a copy \emph{plaintext-bad} if it carries a plaintext-level attack, and \emph{plaintext-good} otherwise. Here, the one-time pad is the Pauli pad $X^xZ^z$ of the trap code, so a plaintext-level attack acts on the trap-code encoding under this pad, and may even depend on the secret permutation $\pi$.
For one 4-to-1 block, 
we show the following.
\begin{itemize}
    \item If at most one input is plaintext-bad, the output has only a ciphertext-level attack.
    \item If two or more inputs are plaintext-bad, the output may be plaintext-bad.
\end{itemize}
Conceptually, we distill away plaintext-level attacks, as opposed to the standard setting of distillation that handles all types of errors. We note that this is actually the best we can hope for, as the adversary can always attack the final result, resulting in an undetectable and un-removable ciphertext-level attack. In the distillation tree, a node can only be plaintext-bad if at least two of its four children are, so a plaintext-bad root needs at least $2^\ell$ plaintext-bad leaves. In a deep enough tree, cut-and-choose leaves fewer than that, and the distilled state carries only a ciphertext-level attack, except with negligible probability.

This argument depends on the state that the prover holds after the MBQC stage. It is tempting to assume that the copies outside a small set $S$ are correct trap-code ciphertexts, and that the copies in $S$ are in an arbitrary state $\ket{\psi^*}$: 
\begin{equation}
    \label{eq:naive-good-subspace}
    \parens{\bigotimes_{i\notin S}\TEnc_{\pi,x_i,z_i}(\ket{0})}\otimes\ket{\psi^*}^S.
\end{equation}
Distillation is not secure for all such states: $\ket{\psi^*}$ could, for example, contain the secret permutation $\pi$ in the clear, which would let the prover attack every copy. Instead, we use that the output of MBQC is a sum of factorizable terms, each of the form
\[
    A_{ct}\bigl(X^xZ^z\,A_{pt,S}(\pi)\,\ket*{\widetilde{0}_\pi}^{\otimes n}\otimes\ket{aux}\bigr),
\]
where $\ket*{\widetilde{0}_\pi}=\pi(\qecenc(\ket{0})\otimes\ket{0}^{\otimes\lambda}\otimes\ket{+}^{\otimes\lambda})$ is the trap-code encoding of $\ket{0}$ without the pad. 
In each term, all copies are encrypted, a single ciphertext-level attack $A_{ct}$ may act on all copies and on the memory of the prover, and only the copies in $S$ have plaintext-level attacks, which we collect in $A_{pt,S}(\pi)$. In particular, $\pi$ only appears under the pad. This form also lets the analysis twirl the ciphertext-level attack.

\begin{figure}
   \centering
\[
\begin{array}{c}
    \Qcircuit @C=1.15em @R=1.2em {
    \lstick{\ket{\widetilde{0}_\pi}} & \qw & \ctrl{1} & \targ  & \qw & \qw &\rstick{\text{survive}}\qw \\
    \lstick{\ket{\widetilde{0}_\pi}} & \qw & \targ & \qw & \gate{Q_2} & \meter &\rstick{\text{check}}\cw \\
    \lstick{\ket{\widetilde{0}_\pi}} & \gate{A_{pt}} & \ctrl{1} & \ctrl{-2}& \gate{Q_3} &\meterB{X} &\rstick{\text{check}}\cw \\
    \lstick{\ket{\widetilde{0}_\pi}} & \qw & \targ & \qw & \gate{Q_4} &\meter &\rstick{\text{check}}\cw \\
    }
\end{array}
\]
    \caption{Rewriting of the 4-to-1 distillation algorithm run by the prover. The plaintext-level attack is shown on the third wire for illustration, but it can be on any of the four wires.}
    \label{fig:distill-attack-flow-intro}
\end{figure}
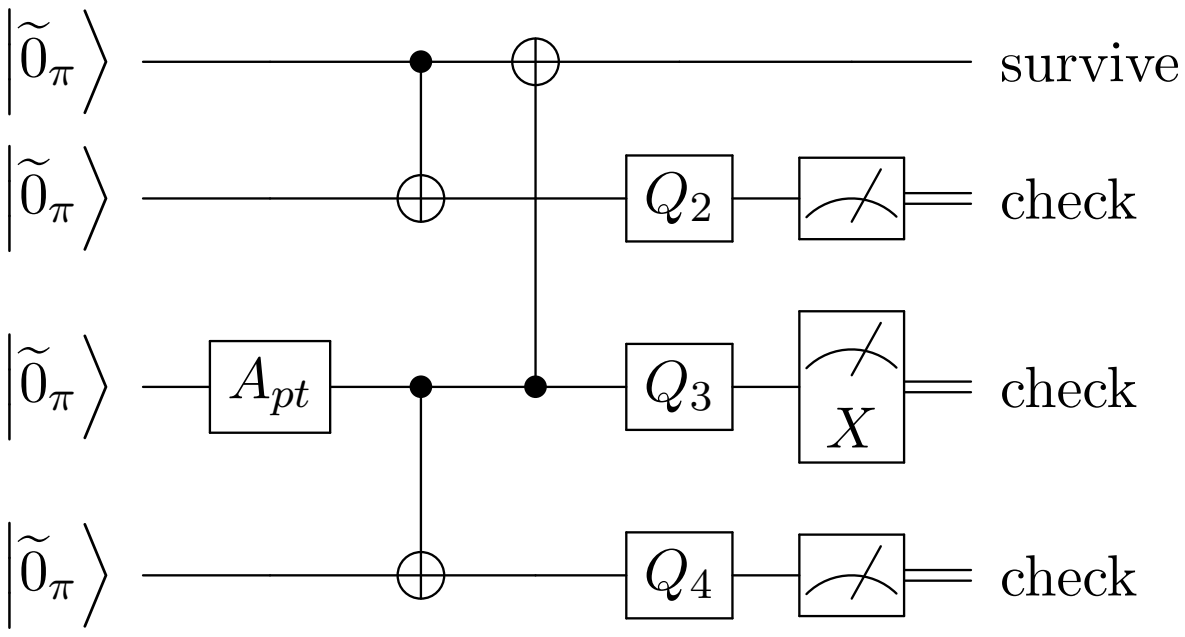

To see how a 4-to-1 block removes one plaintext-level attack, suppose that a plaintext-level attack $A_{pt}(\pi)$, which may depend on the permutation, acts on one of the four inputs. By twirling, we may omit the pads and assume that the ciphertext-level attack is a Pauli $Q=I\otimes Q_2\otimes Q_3\otimes Q_4$ on the measured copies, which gives the circuit of \Cref{fig:distill-attack-flow-intro}.

In the figure, the plaintext-level attack acts on the third copy. We expand it in the Pauli basis and follow one term $X^aZ^b$. The circuit copies $X^a$ to the first and to the fourth copy,
\[
    C_{dist}^{\otimes3\lambda}\bigl(I\otimes I\otimes X^aZ^b\otimes I\bigr)
    =
    \bigl(X^a\otimes I\otimes X^aZ^b\otimes X^a\bigr)C_{dist}^{\otimes3\lambda}.
\]
The fourth copy is measured in the computational basis, after the prover's Pauli $Q_4=X^{a'}Z^{b'}$. Its checks pass only if $X^aX^{a'}$ acts trivially on the encoding, that is, if $X^a\ket*{\widetilde{0}_\pi}=X^{a'}\ket*{\widetilde{0}_\pi}$.
So in every accepted term, the surviving copy has the error $X^{a'}$.
This error depends neither on $\pi$ nor on $A_{pt}$, so it commutes with the pad up to a phase and is a ciphertext-level attack. So the plaintext-level attack is removed.
For the full protocol, we apply this step recursively, and for $\ket{\mathsf{CCZ}}$ we use an analogous argument with the 14-to-1 routine.

\subsection{\texorpdfstring{$\qpip_1$}{QPIP1} Protocol: Evaluating the Circuit and Returning a Sample}

To complete the $\qpip_1$ protocol, we now gather all the pieces we have described in the previous sections. More concretely, the previously distilled resources allow the prover to evaluate the target circuit on authenticated data, while the verifier performs only classical operations. To do this, we first compile the target circuit using the universal set of gates $H$ and $\mathsf{CCZ}$, followed by the output measurements. Then, the prover implements these gates using the distilled resources and reports the outcomes of the required measurements. This gives the following guarantee. Let $\rho_C$ be the output distribution of the target circuit $C$, let $\rho$ be the distribution of the verifier's output, including rejection, and let $p$ be the probability of acceptance. For the security parameter $\secp$, the protocol uses resources polynomial in the circuit size and $\secp$, and against every prover, including a computationally unbounded one,
\[
    \frac12\norm{\rho-\bigl(p\rho_C+(1-p)\dyad{\rej}\bigr)}_1\le\negl[\secp].
\]
In other words, the verifier's output is negligibly close in total variation distance to an ideal experiment that accepts with probability $p$ and then draws an independent sample from $\rho_C$.

\subsection{Achieving Classical Verification: From \texorpdfstring{$\qpip_1$}{QPIP1} to \texorpdfstring{$\qpip_0$}{QPIP0}}

In the $\qpip_1$ protocol, the verifier's only quantum task is to prepare and send the single-qubit states used by MBQC. We now replace these messages by \emph{remote state preparation} (RSP): a classical interaction that leaves the required qubits with the prover and gives the verifier their classical descriptions. Our RSP protocol builds on \emph{self-testing}, which means that an untrusted device that does well enough in certain tests must behave as if it used the intended states and measurements. Holler and Natarajan~\cite{HN26} give a \emph{computational} self-test, in which the tests only use classical messages and the questions are hidden from the prover with quantum fully homomorphic encryption. We hide the questions instead with a blind delegation built from trapdoor claw-free functions (TCFs), following~\cite{BK24,BKM+25}, 
so that our protocol only assumes quantum-secure TCFs.

\subsubsection{Remote State Preparation}

To explain the main idea, consider the preparation of a single qubit $\ket{\psi_{a,b}}$, where $a$ specifies a basis and $b\in\set{0,1}$ one of its two states. For instance, the computational basis gives $\ket{\psi_{Z,0}}=\ket{0}$ and $\ket{\psi_{Z,1}}=\ket{1}$, and the Hadamard basis gives $\ket{\psi_{X,0}}=\ket{+}$ and $\ket{\psi_{X,1}}=\ket{-}$. The verifier should learn $a$ and $b$, while the prover holds the qubit without learning $a$ and $b$. The computational basis and the four bases $X$, $Y$ and $(Y\pm X)/\sqrt2$ on the equator of the Bloch sphere give all the states $\ket{+},T\ket{+},\ldots,T^7\ket{+},\ket{0},\ket{1}$ that the MBQC protocol needs.

The basic idea is to let the prover create an EPR pair and measure only its first half. If the basis of this measurement is chosen according to $a$ and the outcome is $b$, then the second half collapses to $\ket{\psi_{a,b}}$. Each round is either a preparation or a test. In each round, the verifier asks the prover a hidden question, which in a preparation specifies this measurement. The parties run the blind MBQC of \Cref{sec:intro-mbqc} on the circuit of the requested measurement, so the prover cannot tell which measurement it performs. This MBQC itself needs qubits $T^t\ket+$ with secret keys $t$, which a classical verifier cannot send. The parties therefore prepare them with a simpler TCF-based protocol~\cite{BK24,BKM+25}, which hides $t$ from the prover, but does not guarantee that a malicious prover really holds these qubits. This is enough to hide the measurement, but not to supply the qubits of the $\qpip_1$ protocol directly.
The prover returns masked outcomes, and the verifier removes the masks to learn the bit $b$. Only after this first response does the verifier reveal whether the round is a test or a preparation. In a preparation, the prover keeps the second half, which for an honest prover is $\ket{\psi_{a,b}}$ for a uniform $b$ that the verifier now knows. In a test, the verifier sends a second question in the clear, which asks for a measurement of the second half, and checks the answer together with $b$. These test rounds form our \emph{self-test}, which is based on~\cite{HN26}.

The verifier runs polynomially many rounds one after another, secretly chooses which of them are tests, and rejects if the prover passes too few tests compared with an honest prover. We call the probability that the prover passes a test its \emph{test score}. Even an honest prover fails some tests. The prover answers the first question of each round before it learns whether the round is a test, so its test score also bounds the errors in the preparation rounds.

\subsubsection{The Ideal Preparation}

If the test score is close to that of an honest prover, the self-test guarantees that the prover holds the state $\ket{\psi_{a,b}}$, up to an inverse-polynomial error. A malicious prover may store this state in a different form, for example spread over several qubits of its memory, so the guarantee holds up to an isometry, as in earlier work on RSP~\cite{GV19}. The isometry separates the prepared qubit $Q$ from the rest $M$ of the memory, and it may depend on the strategy of the prover, but not on $a$ and $b$. 
 We compare each real preparation with an \emph{ideal preparation}, which does what the $\qpip_1$ verifier does: it chooses a uniform $b$ and supplies a fresh qubit $\ket{\psi_{a,b}}$. Let $L$ be the register of the verifier's bit $b$. At the moment the qubit is supplied, the ideal joint state is
\[
    \rho^{\mathrm{ideal}}_{LQM}(a)
    =
    \left(
        \frac{1}{2}\sum_{b\in\{0,1\}}
        \ket{b}\bra{b}_L
        \otimes
        \ket{\psi_{a,b}}\bra{\psi_{a,b}}_Q
    \right)
    \otimes \sigma_M,
\]
where $\sigma_M$ may depend on the earlier interaction, but not on the new $a$ and $b$. This excludes, for example, a computational-basis preparation in which the qubit $Q$ is exactly $\ket b$, but the prover's memory keeps a copy of $b$. Showing that a real preparation is close to the ideal form uses both the self-test and the hiding of the questions.

An immediate difficulty is that a malicious prover can also run the complex conjugate of the honest strategy. This \emph{complex-conjugate attack}~\cite{Zhang22} changes no statistics. Therefore, the self-test 
certifies the prepared qubits only up to complex conjugation.
So even in an ideal preparation, a malicious prover may hold the complex conjugate of the requested state. The \emph{orientation} of a preparation says which of the two states the prover holds.

\subsubsection{Separating the Deviations}

Another difficulty is that the verifier can only check that the test score 
is within an inverse polynomial of the honest one, so the self-test only shows that each preparation is close to ideal up to an inverse-polynomial error. As in cut-and-choose, if $N-1$ rounds are tests and one is a preparation, a prover that cheats in one random round picks the preparation with probability $1/N$ and then passes all tests.
 Over many preparations, these errors add up to an inverse-polynomial error in the final result, while our goal is a negligible one. We therefore keep the errors of the preparations exactly, and follow them through the rest of the protocol. Let $\cR_i$ be the $i$-th preparation as run by the actual prover, and $\cI_i$ its ideal counterpart. Both are channels that act on the prover's memory and output the register $Q$, together with the verifier's description of the state that $Q$ should hold. We write
\[
    \cR_i=\cI_i+\cE_i,
\]
where the \emph{deviation} $\cE_i=\cR_i-\cI_i$ is a difference of two channels and not itself a physical operation. For example, with three preparations and the threshold $d=2$, we expand the preparations in their order and stop every term at its second deviation:
\begin{align*}
    \cR_3\circ\cR_2\circ\cR_1 &= \cI_3\circ\cI_2\circ\cI_1 + \cE_3\circ\cI_2\circ\cI_1 + \cI_3\circ\cE_2\circ\cI_1+\cI_3\circ\cI_2\circ\cE_1 \\
    & +\cE_3\circ\cE_2\circ\cI_1+\cE_3\circ\cI_2\circ\cE_1+\cR_3\circ\cE_2\circ\cE_1.
\end{align*}
The last term keeps $\cR_3$, since $\cE_1$ and $\cE_2$ already reach the threshold. For any threshold $d$, expanding all preparations in this way splits the accepted output into the terms with at least $d$ deviations, in which the preparations after the $d$-th deviation stay real, and the terms with fewer than $d$.

\subsubsection{Terms with Many Deviations}

We use the test score to bound the terms with at least $d$ deviations, with an intuition similar to cut-and-choose: many deviations should cause many failed tests. But a deviation is not a physical operation, so the test score does not bound it directly. We write the preparations with Kraus operators and split each Kraus operator $A_\gamma=G_\gamma+B_\gamma$ into a part $G_\gamma$ that passes the self-test and a part $B_\gamma$ that fails it, so that
\[
    A_\gamma\rho A_\gamma^\dagger=G_\gamma\rho G_\gamma^\dagger+G_\gamma\rho B_\gamma^\dagger+B_\gamma\rho G_\gamma^\dagger+B_\gamma\rho B_\gamma^\dagger.
\]
A deviation then becomes a sum of terms that only change the hidden question, plus a sum of terms $K\rho L^\dagger$ in which $K$ or $L$ is a failing part, like the last three terms above. The terms that only change the question are negligible, since the blind delegation hides the question from an efficient prover.
The test score bounds the probability of the failures, and choosing the positions of the deviations at random, independently in every preparation, lets one test score bound the sum over all positions at once.

With polynomially many rounds, every deviation then costs a factor $1/d_0$, so the terms with at least $d$ deviations contribute only $O(d_0^{-d})$ to the accepted output. Here $d_0$ is a parameter that grows linearly with the security parameter, and a larger $d_0$ means more rounds and a stricter threshold on the test score. The threshold $d$ is a constant that we choose large enough to make $O(d_0^{-d})$ smaller than any given inverse polynomial.
We \emph{discard} these terms, that is, we leave them out of the expression for the accepted output, at the cost of this small error.

\subsubsection{Terms with Few Deviations}

We now turn to the terms with fewer than $d$ deviations. These terms are not negligible, so instead of discarding them, we follow them through MBQC and distillation. Consider a term whose deviations occur at the preparations in a set $S$ with $\abs{S}<d$, and let $B(S)$ be the MBQC copies that receive the qubits of these preparations. Each preparation supplies one qubit to one MBQC copy, so
\[
    \abs{B(S)}\le\abs{S}<d.
\]
The difficulty is that a deviation may depend on the verifier's description of the prepared qubit, and hence on the one-time-pad keys of MBQC, whereas a factorizable attack does not depend on the keys. We remove this dependence with a Fourier expansion over the possible descriptions. For example, for a qubit $T^t\ket+$, every Kraus operator $K(t)$ of its preparation can be written as
\[
    K(t)=\sum_{j=0}^7e^{i\pi jt/4}A_j,
\]
where the operators $A_j$ do not depend on the key $t$.
In every term of this expansion, the description only enters through a phase, and during MBQC each phase splits into a public factor and signs, which we absorb by inserting Paulis on both sides of the pad, for example $(-1)^xX^xT^t=Z(X^xT^t)Z$.
After MBQC, each term is therefore a sum of components of the factorizable form of \Cref{sec:tech_overview_factorizable},
\[
    A_{ct}\bigl(\mathrm{OTP}_kA_{pt}\ket{\Phi}\otimes\ket{aux}\bigr),
\]
where $\ket{\Phi}$ is the ideal output of MBQC, and the plaintext-level attacks from RSP act only on the copies in $B(S)$.

The $\qpip_1$ analysis then applies to each component: cut-and-choose bounds the other faults of MBQC, distillation removes the plaintext-level attacks, both on $B(S)$ and on the copies that cut-and-choose lets through, provided that the trees are deep enough for all of them, and authentication detects attacks during evaluation. The density matrix also contains cross terms between two components, in which up to $2d$ copies have plaintext-level attacks from RSP, and we write them as combinations of positive terms with the polarization identity.

\subsubsection{Complex Conjugation}

Recall that the self-test cannot distinguish the requested state $\ket{\psi_{a,b}}$ from its complex conjugate $\ket*{\overline{\psi_{a,b}}}$. So even in an ideal preparation, a malicious prover can choose which of the two it holds, that is, the orientation of the preparation. Conjugating all preparations is harmless: the $\qpip_1$ protocol then evaluates the complex conjugate of the target circuit, which has the same output distribution, since $H$ and $\mathsf{CCZ}$ are real. However, if the prover conjugates only some of the preparations, then only part of the computation is conjugated, which can change the output distribution. So the verifier has to make sure that the preparations have the same orientation. 
We call the most common orientation the majority orientation, and the preparations with the other one the \emph{minority preparations}. The verifier compares the orientations of pairs of preparations, and rejects with high probability if more than a few preparations are in the minority.

A comparison destroys the compared qubits, so it cannot use the qubits for MBQC. Every preparation therefore also produces eight extra qubits in random bases, called the \emph{tag qubits}. All nine qubits of a preparation will have the same orientation, so comparing the tags of two preparations also compares their orientations.
The verifier places every preparation on a vertex of a fixed expander graph of degree eight, the Margulis--Gabber--Galil graph~\cite{HLW06}, assigns each of its eight tags to one of the eight edges at this vertex, and asks the prover to measure the two tags of every edge in the Bell basis. If the two tags were prepared in the same Pauli basis, the verifier knows the parity that the Bell measurement must give, and two preparations with different orientations fail this check with constant probability. If many preparations disagree with the majority orientation, then by the expansion of the graph, many edges join preparations with different orientations, and the run passes only with probability exponentially small in the number of minority preparations. So the terms with more than $O(d_0)$
minority preparations also contribute only $O(d_0^{-d})$ to the accepted output, and we can discard them.

To handle the remaining minority preparations, we use that the complex conjugate of a qubit state $\rho$ is a combination of Pauli conjugations,
\[
    \overline\rho=\frac12\bigl(\rho+X\rho X-Y\rho Y+Z\rho Z\bigr),
\]
so a minority preparation is the requested one, followed by Paulis on the encrypted qubit, which are ciphertext-level attacks.

\subsubsection{Combining the Bounds}

Finally, we can put everything together: every term of the accepted output is either small enough to discard, or describes an attack that the $\qpip_1$ protocol can already handle. The discarded terms are those with at least $d$ deviations or more than $O(d_0)$ minority preparations, and together they only add a negligible error, since we can choose $d$ as an arbitrarily large constant. The other terms also have a negligible total error by the $\qpip_1$ analysis, for large enough parameters of the $\qpip_1$ protocol. Therefore, against every efficient prover, the distribution $\rho$ of the verifier's output satisfies
\[
    \rho\;\approx_c\;p\rho_C+(1-p)\dyad{\rej},
\]
where $p$ is the probability of acceptance and $\approx_c$ denotes computational indistinguishability. This gives classical verification of quantum sampling with negligible soundness error, assuming only quantum-secure TCFs.

\newpage

\section{Preliminaries}

\subsection{Notations}
\label{sec:operator-channel-notation}

Let $\mathcal H$ be a finite-dimensional Hilbert space. We write $\mathcal L(\mathcal H)$ for the linear operators on $\mathcal H$ and $I_{\mathcal H}$ for the identity. For Hermitian $A,B$, we write $A\preceq B$ when $B-A$ is positive semidefinite.

We drop identity operators on registers that are not acted on when this is clear from context. A map $\mathcal M$ on $Q$ acts as $\mathcal M\otimes\operatorname{Id}_R$ on an untouched reference register $R$, where $\operatorname{Id}$ is the identity map.
For a unitary $U$ on $\mathcal H$, we write $\operatorname{Ad}_U(A)=UAU^\dagger$ for conjugation by $U$.

For an operator $A$, we use the trace norm, the Hilbert--Schmidt norm and the operator norm:
\[
    \|A\|_1=\operatorname{Tr}\sqrt{A^\dagger A},\qquad
    \|A\|_2=\sqrt{\operatorname{Tr}(A^\dagger A)},\qquad
    \|A\|=\sup_{\|v\|_2=1}\|Av\|_2.
\]
For a vector $v$, we write $\|v\|=\|v\|_2=\sqrt{\langle v|v\rangle}$ for its Euclidean norm. The trace distance between two states $\rho,\sigma$ is $\frac12\|\rho-\sigma\|_1$.

We view a probability distribution $p$ as the diagonal state $\sum_xp(x)|x\rangle\langle x|$. Classical registers are always in the computational basis, including any classical record kept by the prover. For two distributions $p,q$ we have
\[
 \|p-q\|_{\rm TV}=\frac12\sum_x|p(x)-q(x)|
 =\frac12\left\|\sum_x(p(x)-q(x))|x\rangle\langle x|\right\|_1.
\]
We also use signed sums $X=\sum_jc_j\rho_j$ with $c_j\in\mathbb R$. Such an $X$ may not be positive or have trace one, so we do not treat it as a probability distribution.

We denote the security parameter by $\secp$.

\subsection{Quantum Instruments}

A quantum instrument with outcome $a$ is a set of completely positive maps $\mathcal M_a:\mathcal L(\mathcal H_{\rm in})\to\mathcal L(\mathcal H_{\rm out})$ with Kraus operators $K_{a,r}:\mathcal H_{\rm in}\to\mathcal H_{\rm out}$:
\begin{equation}
    \mathcal M_a(A)=\sum_rK_{a,r}AK_{a,r}^\dagger,
    \qquad
    \sum_{a,r}K_{a,r}^\dagger K_{a,r}\preceq I_{\rm in}.
    \label{eq:instrument-normalization}
\end{equation}

If equality holds, the instrument is trace preserving. On input $\rho$, the outcome $a$ occurs with probability $\operatorname{Tr}\mathcal M_a(\rho)$, and the state with the outcome is $\sum_a|a\rangle\langle a|\otimes\mathcal M_a(\rho)$.

A completely positive map $A\mapsto\sum_\alpha K_\alpha AK_\alpha^\dagger$ has the same operators on the left and on the right of $A$. In our case, we will also rely on maps where they are different. For operators $L_\alpha,R_\alpha:\mathcal H_{\rm in}\to\mathcal H_{\rm out}$ indexed by the same $\alpha$, let
\begin{equation}\label{eq:bilinear-operation}
    \mathcal B(A)=\sum_\alpha L_\alpha A R_\alpha^\dagger,\qquad
    \mathcal B_L(A)=\sum_\alpha L_\alpha A L_\alpha^\dagger,\qquad
    \mathcal B_R(A)=\sum_\alpha R_\alpha A R_\alpha^\dagger.
\end{equation}

The maps $\mathcal B_L$ and $\mathcal B_R$ are completely positive, but the \emph{cross map} $\mathcal B$ is not in general, so a \emph{cross operator} $\mathcal B(\rho)$ is not necessarily a quantum state.

\subsection{Pauli Operators and One-Time Pad}

We denote the controlled-$Z$ gate by $\controlZ$. For $x,z\in\mathbb F_2^n$ we write $X^xZ^z:=\bigotimes_{k=1}^n X_k^{x_k}Z_k^{z_k}$. The set of $n$-qubit Pauli operators without phases is
\begin{equation}
    \cP_n:=\set{X^xZ^z : x,z\in\mathbb F_2^n},
\end{equation}
and the $n$-qubit Pauli group is
\begin{equation}
    \bbP_n
    :=
    \set{\omega P : \omega\in\set{\pm1,\pm i},\; P\in\cP_n}.
\end{equation}
We write $\cP$ and $\bbP$ when $n$ is clear from context. For a Pauli $P=\omega X^xZ^z$ with $\omega\in\set{\pm1,\pm i}$, we write $x(P)=x$, $z(P)=z$ and $\sigma(P)=(x,z)$.

\begin{definition}[Clifford group]
\label{def:clifford-group}
The $n$-qubit Clifford group is the normalizer of the $n$-qubit Pauli group in the unitary group:
\begin{equation}
    \cC_n
    :=
    \set{C\in U(2^n) : C\bbP_n C^\dagger=\bbP_n}.
\end{equation}

We write $\cC$ when $n$ is clear from context.
\end{definition}

\begin{definition}[Pauli one-time pad]
\label{def:pauli-one-time-pad}
The $n$-qubit Pauli one-time pad $\qotp$ has key space $\mathbb F_2^n\times\mathbb F_2^n$. For a key $(x,z)$, encryption and decryption are
\begin{equation}
    \begin{aligned}
        \qotp.\mathsf{Enc}_{x,z}(\rho) &:= X^xZ^z\rho Z^zX^x,\\
        \qotp.\mathsf{Dec}_{x,z}(\sigma) &:= Z^zX^x\sigma X^xZ^z .
    \end{aligned}
    \label{eq:qotp-enc-dec}
\end{equation}
On pure states we simply write $\qotp_{x,z}\ket{\psi}:=X^xZ^z\ket{\psi}$.
\end{definition}

\begin{definition}[Classical unpadding of Pauli-padded measurements]
\label{def:classical-unpadding}
For a one-qubit measurement outcome $c\in\set{0,1,+,-}$, let $\neg c$ be the other outcome in the same basis.

For $x,z\in\set{0,1}^n$ and a string of outcomes $c\in\set{0,1}^n\cup\set{+,-}^n$, define $\unpad(x,z,c)$ coordinatewise by
\begin{equation}
    \unpad(x,z,c)_i
    :=
    \begin{cases}
        \neg c_i, & c_i\in\set{0,1}\ \text{and }x_i=1,\ \text{or }
                    c_i\in\set{+,-}\ \text{and }z_i=1, \\
        c_i, & \text{otherwise.}
    \end{cases}
    \label{eq:classical-unpadding}
\end{equation}
This undoes the outcome flips caused by an $X^xZ^z$ pad before a computational-basis or Hadamard-basis measurement.
\end{definition}

\begin{lemma}[Perfect secrecy of the Pauli one-time pad]
\label{lemma:qotp-perfect-secrecy}
For every $n$-qubit message register $M$, reference register $R$, and joint state $\rho_{MR}$,
\begin{equation}
    \frac{1}{4^n}\sum_{x,z\in\mathbb F_2^n} \parens{X^xZ^z\otimes I_R} \rho_{MR} \parens{Z^zX^x\otimes I_R} = \frac{I_M}{2^n}\otimes\rho_R,
    \label{eq:qotp-perfect-secrecy}
\end{equation}
where $\rho_R:=\operatorname{Tr}_M(\rho_{MR})$.
\end{lemma}

We will also heavily use the \emph{Pauli twirling} tool. We state it for arbitrary operators, so that it also applies to the cross operators defined above.

\begin{lemma}[Pauli Twirling]\label{lemma:identity_twirling}
Let $P,P'\in\cP_1$ be one-qubit Paulis, and let $B$, $C$ and $\rho$ be arbitrary operators of compatible dimensions. Then
\[
 \frac14\sum_{Q\in\cP_1}
 (Q^\dagger PQ\otimes B)\,\rho\,(Q^\dagger P'Q\otimes C)^\dagger
 =
 \begin{cases}
   (P\otimes B)\,\rho\,(P\otimes C)^\dagger & \text{if }P=P',\\
   0 & \text{otherwise.}
 \end{cases}
\]
\end{lemma}

\subsection{Measurement-Based Quantum Computation}
\label{sec:prelim-mbqc}

In the measurement-based quantum computation model (MBQC), a computation is performed by measuring the qubits of a fixed entangled state one at a time, instead of applying gates. This model is as powerful as the circuit model. We refer to~\cite{Briegel_2009,ubqc} for more details.

The entangled state is the graph state $\ket G$ of a graph $G=(V,E)$, obtained by preparing a qubit in the state $\ket+$ for every vertex and applying $\controlZ$ along every edge. All performed measurements are single-qubit measurements. Let $T=\operatorname{diag}(1,e^{i\pi/4})$. For $c\in\mathbb Z_8$, \emph{measuring a qubit with angle $c$} means applying $HT^c$ to it and then measuring it in the computational basis, or equivalently measuring it in the basis $\set{T^{-c}\ket+,T^{-c}\ket-}$. We write $s\in\set{0,1}$ for the outcome.

The basic step of MBQC uses two qubits, the first in an arbitrary state $\ket\psi$ and the second in the state $\ket+$, to which we apply $\controlZ$. If we measure the first qubit with angle $c$ and get the outcome $s$, the second qubit is left in the state
\[
    X^sHT^c\ket\psi.
\]
So the state has moved to the second qubit and the gate $HT^c$ has been applied to it, up to the Pauli $X^s$ (see also \Cref{eq:teleport}).

The Pauli $X^s$ depends on the measurement outcome and has to be corrected. We do not apply this correction to the qubit. Instead, we remember it and adapt the later measurements. If the first qubit above is in the state $X^aZ^b\ket\psi$ and we measure it with angle $(-1)^ac$, the second qubit is left in the state
\[
    X^{s\oplus b}Z^aHT^c\ket\psi
\]
up to a global phase. So $HT^c$ is still applied to $\ket\psi$, and the Pauli correction changes from $X^aZ^b$ to $X^{s\oplus b}Z^a$. That is, an $X$ correction flips the sign of the next angle and a $Z$ correction flips the next outcome. Repeating this step along a path of qubits applies gates $HT^{c_1},HT^{c_2},\ldots$ to one logical qubit, which gives $H=HT^0$ and $T=(HT^0)(HT^1)$. An edge between two paths applies $\controlZ$ to the two logical qubits, and the Pauli corrections are updated using $\controlZ(X\otimes I)=(X\otimes Z)\controlZ$. Since $H$, $T$ and $\controlZ$ are universal, every circuit can be translated into a graph together with an angle for every measured qubit. The unmeasured qubits hold the output of the circuit, up to the Pauli corrections. If the output is measured in the computational basis, only the $X$ part of the correction matters, and it flips the outcome.

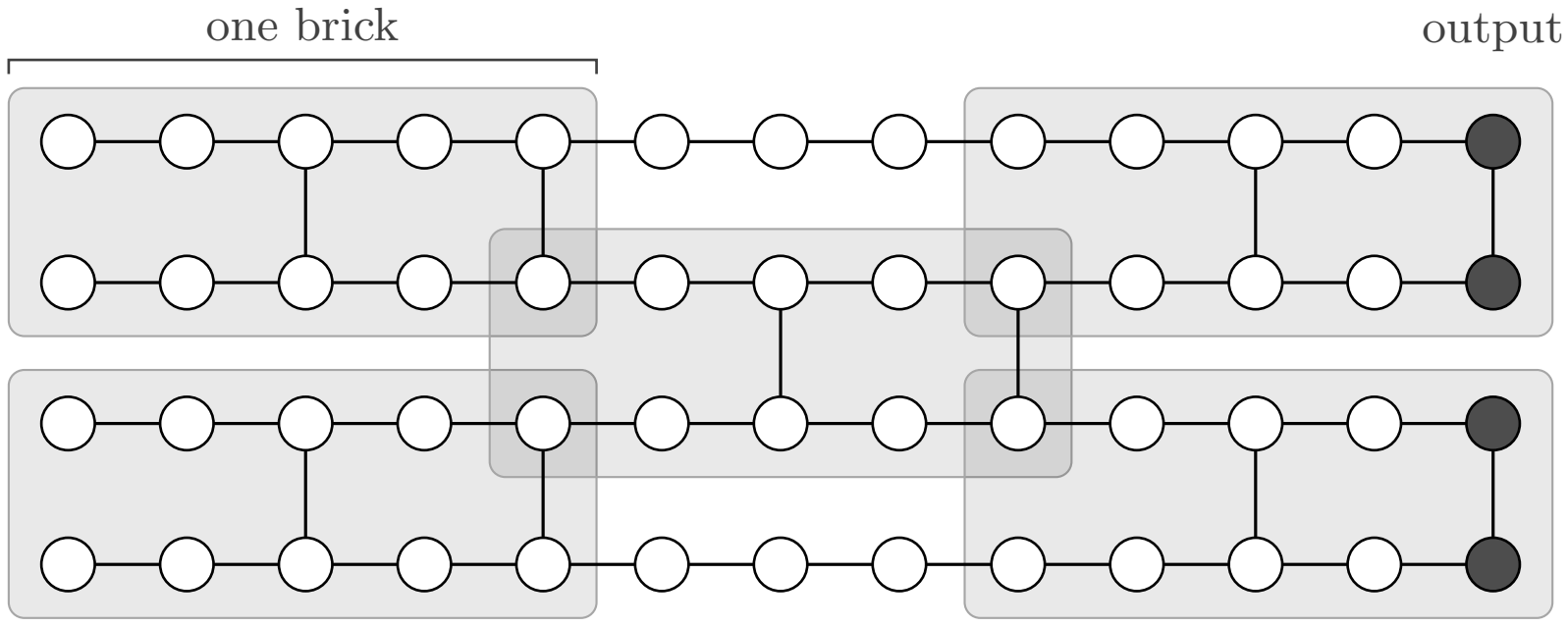
\begin{figure}
    \centering
    \begin{tikzpicture}[x=0.8cm,y=0.95cm,
    q/.style={circle,draw=black,line width=0.5pt,fill=white,inner sep=0pt,minimum size=3.6mm},
    qout/.style={q,fill=black!70},
    e/.style={line width=0.6pt},
    brick/.style={rounded corners=3pt,fill=black,fill opacity=0.09,draw=black!35,line width=0.4pt},
    note/.style={font=\footnotesize,text=black!75},
]
  \foreach \xa/\xb/\r in {0.5/5.45/1, 0.5/5.45/3, 4.55/9.45/2, 8.55/13.5/1, 8.55/13.5/3}
    \draw[brick] (\xa,-\r+0.38) rectangle (\xb,-\r-1.38);

  \foreach \r in {1,...,4}
    \draw[e] (1,-\r) -- (13,-\r);
  \foreach \x in {3,5,11,13}
    \foreach \r in {1,3}
      \draw[e] (\x,-\r) -- (\x,-\r-1);
  \foreach \x in {7,9}
    \draw[e] (\x,-2) -- (\x,-3);

  \foreach \r in {1,...,4} {
    \foreach \x in {1,...,12}
      \node[q] at (\x,-\r) {};
    \node[qout] at (13,-\r) {};
  }

  \draw[line width=0.5pt,black!75] (0.5,-0.52) -- (0.5,-0.42) -- (5.45,-0.42) -- (5.45,-0.52);
  \node[note,anchor=south] at (2.975,-0.42) {one brick};
  \node[note,anchor=south] at (13,-0.5) {output};
\end{tikzpicture}%
    \caption{The brickwork graph of~\cite{ubqc}. Every row carries one logical qubit. Each horizontal edge is a teleportation step, which applies $HT^{c_v}$ for the angle $c_v$ of the measured qubit at its left end, and each vertical edge applies $\controlZ$ between two neighboring rows. Each shaded brick consists of two rows and five columns and implements a gate on its two logical qubits, depending on its angles. The white qubits are measured column by column from left to right, and the dark qubits in the last column are not measured and hold the output.}
    \label{fig:brickwork-graph}
\end{figure}

In general the graph depends on the circuit. To avoid this we use the brickwork states of~\cite{ubqc} depicted in \Cref{fig:brickwork-graph}. A brickwork state is a graph state on a rectangular grid of qubits, where every row is a path carrying one logical qubit and neighboring rows are joined by vertical edges in a regular brick-like pattern. The qubits are measured column by column. As shown in~\cite{ubqc}, every circuit can be compiled efficiently into angles $c_v\in\mathbb Z_8$ for a brickwork state whose dimensions depend only on the number of qubits and the depth of the circuit. So the graph is fixed and public, and the computation is described by the angles alone.

The angles can also be hidden from the party holding the qubits. For $u\in\mathbb Z_8$, let $\ket{+_u}=T^u\ket+$, and suppose that the graph state is built from qubits in the states $\ket{+_{u_v}}$ instead of $\ket+$. Since $T$ commutes with $\controlZ$, measuring qubit $v$ of the resulting state with angle $c$ is the same as measuring qubit $v$ of $\ket G$ with angle $c+u_v$. So to measure with angle $c_v$ it is enough to announce $c_v-u_v$, which is uniformly random if $u_v$ is uniformly random and secret. This is the idea behind the blind delegation of quantum computations~\cite{ubqc}.

\subsection{Quantum Error Correction Codes}

A quantum error correction code encodes $k$ logical qubits into $n$ physical qubits, in such a way that errors on a small number of the physical qubits can be detected. We will typically refer to a quantum error correction code using the notation $\qecc$. Errors are described by Pauli operators, and the weight $\operatorname{wt}(P)$ of a Pauli $P$ is the number of qubits on which it acts nontrivially. The distance $d$ of a code is the smallest weight of an error that changes the encoded information without being detected, and a code with these parameters is called an $\llbracket n,k,d\rrbracket$ code.

In this paper we will work with \emph{stabilizer codes}. Such a code is described by a set of commuting Paulis, called checks, and consists of the states that are fixed by all of them.
\begin{definition}[Codespace of Pauli checks]
\label{def:pauli-check-codespace}
Let $\Gamma\subseteq\bbP_N$ be a set of commuting Hermitian Paulis on $N$ qubits. The codespace of $\Gamma$ is
\begin{equation}
    \Codespace(\Gamma)
    :=
    \set{
        \ket{\psi}\in(\bbC^2)^{\otimes N}:
        \forall g\in\Gamma,\; g\ket{\psi}=\ket{\psi}
    } .
\end{equation}
\end{definition}
We write $\Pi_\Gamma$ for the projector onto $\Codespace(\Gamma)$. When the checks form a group $\cS$, the number of logical qubits and the distance are determined by $\cS$ as follows.

\begin{definition}[$\llbracket n,k,d\rrbracket$ stabilizer code]
\label{def:stabilizer-code-distance}
Let $\cS\subseteq\bbP_n$ be an abelian subgroup of Hermitian Paulis with $-I\notin\cS$, and let
\begin{equation}
    \overline{\cS}
    :=
    \set{P\in\cP_n : \exists\omega\in\set{\pm1,\pm i}\text{ such that }\omega P\in\cS}
\end{equation}
be the same group without phases. If $\Codespace(\cS)$ has dimension $2^k$, the code encodes $k$ logical qubits. Its normalizer (without phases) is
\begin{equation}
    \cN(\cS)
    :=
    \set{P\in\cP_n : \forall g\in\cS,\; Pg=gP},
\end{equation}
and its distance is
\begin{equation}
    d
    :=
    \min\set{\operatorname{wt}(P): P\in\cN(\cS)\setminus\overline{\cS}}.
\end{equation}

\end{definition}
The next definition distinguishes the errors that a code detects from the errors that do not change the encoded state.

\begin{definition}[Detectable Pauli errors]
\label{def:detectable-pauli-errors}
Let $\cQ$ be a code with codespace projector $\Pi_\cQ$. A Pauli error $P$ is detectable by $\cQ$ if
\begin{equation}
    \Pi_\cQ P\Pi_\cQ=0,
\end{equation}
and logically trivial if $P\Pi_\cQ$ is a multiple of $\Pi_\cQ$. For an $\llbracket n,k,d\rrbracket$ stabilizer code, every Pauli $P$ with $\operatorname{wt}(P)<d$ is logically trivial or detectable.
\end{definition}

Our codes are \emph{CSS codes} \cite{Calderbank1996,Steane1996}, where every check consists either only of $X$ operators or only of $Z$ operators.

\begin{definition}[CSS code]
\label{def:css-code}
A stabilizer code is a \emph{CSS code} if its stabilizer group is generated by Paulis of the form $\pm X^u$ and $\pm Z^w$ with $u,w\in\mathbb F_2^n$. It is \emph{positive-sign} if all these generators have sign $+$. In this case
\begin{equation}
    \cS=\set{X^uZ^w : u\in U_X,\; w\in U_Z}
\end{equation}
for two subspaces $U_X,U_Z\subseteq\mathbb F_2^n$ such that $u\cdot w=0$ for all $u\in U_X$ and $w\in U_Z$.
\end{definition}

For a CSS code, a logical measurement in the computational or in the Hadamard basis can be performed by measuring every physical qubit in that basis and decoding the string of outcomes classically. We now fix the decoders that we use for this.

\begin{definition}[Measurement decoders]
\label{def:css-data-register-measurement-decoders}
Let $B\in\set{\mathsf X,\mathsf Z}$, where $\mathsf Z$ stands for the computational basis and $\mathsf X$ for the Hadamard basis. The decoder $\qecc.\mathsf{Dec}^{B}$ takes the string of $\lambda$ outcomes obtained by measuring all qubits of a codeword of $\qecc$ in the basis $B$. It returns the logical outcome if the string is one that a codeword can produce, and $\bot$ otherwise.
\end{definition}

We use two properties of these decoders. Let $c$ be a string that a codeword can produce, and let $e$ be a string of outcome flips. First, whether $c\oplus e$ is rejected depends only on $e$. Second, if $\abs{e}<d_{\qecc}$, where $d_{\qecc}$ is the distance of $\qecc$, and $c\oplus e$ is accepted, then
\begin{equation}
    \qecc.\mathsf{Dec}^{B}(c\oplus e)
    =
    \qecc.\mathsf{Dec}^{B}(c).
    \label{eq:css-decoder-low-weight-correctness}
\end{equation}

\subsection{Quantum Authentication and Trap Codes}

A quantum authentication scheme encodes a quantum state under a secret key in such a way that any tampering with the encoding is detected at decryption, except with small probability.

A quantum authentication scheme $\qa$ consists of algorithms $\qa.\mathsf{KeyGen}$, $\qa.\mathsf{Enc}_k$ and $\qa.\mathsf{Dec}_k$ for key generation, encryption and decryption, where decryption returns a plaintext state or rejects.

In this work we only use the \emph{trap code authentication}~\cite{BGS13,BW16}, defined as follows.

\begin{definition}[Trap code]
\label{def:trap-code-convention}
Let $\qecc$ be a CSS code that encodes one qubit into an odd number $\lambda$ of qubits, with logical Paulis $X^{\otimes\lambda}$ and $Z^{\otimes\lambda}$. A key of the trap code consists of a permutation $\pi\in\Sym(3\lambda)$ and two pad strings $x,z\in\mathbb F_2^{3\lambda}$. A qubit $\ket\psi$ is encoded into $3\lambda$ qubits as follows:
\begin{enumerate}
    \item Encode $\ket\psi$ with $\qecc$. This gives $\lambda$ \emph{data} qubits.
    \item Append $\lambda$ \emph{trap} qubits in the state $\ket0$ and $\lambda$ trap qubits in the state $\ket+$.
    \item Permute the $3\lambda$ qubits according to $\pi$.
    \item Apply the Pauli one-time pad $X^xZ^z$.
\end{enumerate}
That is,
\begin{equation}
    \TEnc_{\pi,x,z}(\ket{\psi})
    :=
    X^xZ^z
    \pi\left(
        \qecenc(\ket{\psi})
        \otimes
        \ket{0}^{\otimes\lambda}
        \otimes
        \ket{+}^{\otimes\lambda}
    \right).
\end{equation}
Decoding removes the pad and the permutation, and rejects if a trap has changed or if the data qubits fail the check of $\qecc$.
\end{definition}

We call $\lambda$ the block length and we write $d_{\qecc}$ for the distance of $\qecc$.

To authenticate several qubits, we encode each of them separately. These encodings may share the same permutation $\pi$, but every encoding has its own pad. Sharing the permutation lets us compute on ciphertexts. Since $\qecc$ is a CSS code, a logical $\CNOT$ between two encoded qubits is a $\CNOT$ between each pair of corresponding data qubits, and a $\CNOT$ between corresponding traps leaves them unchanged. So for two ciphertexts with the same $\pi$, applying $\CNOT^{\otimes3\lambda}$ position by position gives the two ciphertexts of the logical $\CNOT$, with the pads updated accordingly.

A ciphertext can also be measured qubit by qubit in the computational or in the Hadamard basis. Given the string of outcomes, the verifier first undoes the outcome flips of the pad with $\unpad$ (\Cref{def:classical-unpadding}), and then undoes the permutation to separate the outcomes of the data qubits from those of the traps. For the inner code we use the \emph{concatenated Steane code}.

\begin{lemma}[Concatenated Steane code]\label{lem:explicit-css-family}
For every integer $v\ge1$, concatenating the $\llbracket7,1,3\rrbracket$ Steane code with itself $v$ times gives a positive-sign CSS code with parameters $\llbracket 7^v,1,3^v\rrbracket$ and logical Paulis $X^{\otimes7^v}$ and $Z^{\otimes7^v}$. Its encoder and its measurement decoders run in time polynomial in $7^v$.
\end{lemma}

\begin{proof}
The Steane code is a positive-sign CSS code with logical Paulis $X^{\otimes7}$ and $Z^{\otimes7}$, and concatenation preserves these properties. A nontrivial logical Pauli of the concatenated code acts as a nontrivial logical Pauli on at least three blocks at each level, so the distance is $3^v$ by induction. The encoder and the decoders work level by level, and so they run in polynomial time.

\end{proof}

\subsection{Expander Graphs}

\label{sec:expander-graphs}

Expander graphs are sparse graphs in which every set of vertices that is not too large has many edges leaving it. We refer to the survey~\cite{HLW06} for background. All graphs here are undirected multigraphs, and edges are counted with multiplicity. For a set of vertices $A$, let $\partial A$ be the set of edges with exactly one endpoint in $A$. A graph $G=(V,E)$ has \emph{edge expansion at least $\alpha$} if $|\partial A|\ge\alpha|A|$ for every $A\subseteq V$ with $|A|\le|V|/2$. We use the following explicit family.

\begin{definition}[Margulis--Gabber--Galil graph {\cite{HLW06}}]\label{def:mgg-graph}
For an integer $r_G\ge1$, let $G_{r_G}$ be the degree-eight multigraph on $\mathbb Z_{r_G}^2$ where $(x,y)$ has the neighbors
\begin{equation}\label{eq:mgg-neighbors}
 (x\pm2y,y),\quad(x\pm(2y+1),y),\quad
 (x,y\pm2x),\quad(x,y\pm(2x+1)),
\end{equation}
with arithmetic modulo $r_G$.
\end{definition}

\begin{lemma}[Margulis--Gabber--Galil edge expansion]\label{lem:mgg-edge-expansion}
For every $r_G\ge1$, the graph $G_{r_G}$ has edge expansion at least $a_G=(8-5\sqrt2)/2$. That is, for every $A\subseteq\mathbb Z_{r_G}^2$ with $|A|\le r_G^2/2$,
\begin{equation}\label{src:tag-expansion}
 |\partial A|\ge a_G|A|.
\end{equation}
\end{lemma}
\begin{proof}
The case $r_G=1$ is trivial. For $r_G\ge2$, the nontrivial adjacency eigenvalues are at most $5\sqrt2$ in absolute value by~\cite[Theorem~8.2]{HLW06}, and the claim follows from the spectral bound on edge expansion~\cite[Theorem~2.4]{HLW06}.
\end{proof}

We will apply expansion to a labeling of the vertices by bits in which a few vertices are ignored.

\begin{lemma}[Disagreements after excluding vertices]\label{lem:expander-disagreements}
Let $G=(V,E)$ be a multigraph of maximum degree $\Delta$ and edge expansion at least $\alpha\ge0$. Let $S\subseteq V$, and give every vertex outside $S$ a label in $\set{0,1}$. Let $m$ be the size of the smaller label class, and let $c$ be the number of edges that join two vertices outside $S$ with different labels. Then
\begin{equation}\label{eq:expander-disagreements}
 c\ge\alpha m-\Delta|S|.
\end{equation}
\end{lemma}
\begin{proof}
Let $A$ be the smaller label class, so $|A|=m\le|V|/2$. At least $\alpha m$ edges leave $A$, and at most $\Delta|S|$ of them touch $S$. Every other edge joins two vertices outside $S$ with different labels.
\end{proof}

\subsection{Probability Tools}
\label{sec:probability-tools}

Throughout the work we will rely also on the following standard inequalities.

\begin{lemma}[Hoeffding's lemma~\cite{Hoeffding63}]\label{lem:conditional-hoeffding}
Let $Z$ be a random variable with mean zero that takes values in an interval of length $\ell$. Then $\E[e^{tZ}]\le e^{t^2\ell^2/8}$ for every $t\in\mathbb R$. The same holds for conditional expectations.
\end{lemma}

\begin{lemma}[Azuma--Hoeffding inequality~\cite{Azuma67,Hoeffding63}]\label{lem:azuma-hoeffding}
Let $S_0,\ldots,S_N$ be a martingale such that each difference $S_n-S_{n-1}$ lies in an interval of length one, which may depend on the previous steps. Then for every $a\ge0$,
\[
 \Pr[S_N-S_0\ge a]\le e^{-2a^2/N}
 \qquad\text{and}\qquad
 \Pr[S_N-S_0\le-a]\le e^{-2a^2/N}.
\]
\end{lemma}

We also use the following Chernoff-type bound for dependent variables.

\begin{lemma}[Exponential supermartingale bound]\label{lem:exponential-supermartingale}
Let $s,v\ge0$, and let $B_n$ and $D_n$, for $0\le n\le N$, be real random variables with $B_0=D_0=0$. Suppose that for every $n\ge1$ there is a constant $c_n>0$ such that
\[
 \E\bigl[e^{s(B_n-B_{n-1})-v(D_n-D_{n-1})}\bigm|
 B_1,D_1,\ldots,B_{n-1},D_{n-1}\bigr]\le c_n.
\]
Then for every $h\in\mathbb R$,
\begin{equation}\label{eq:weighted-event-moment}
 \E\bigl[e^{sB_N}\,\mathbf1[D_N\le h]\bigr]\le e^{vh}\,c_1\cdots c_N.
\end{equation}
\end{lemma}
\begin{proof}
Let $M_n=e^{sB_n-vD_n}/(c_1\cdots c_n)$. By assumption, $(M_n)$ is a supermartingale, so $\E[M_N]\le M_0=1$. Since $e^{vD_N}\le e^{vh}$ when $D_N\le h$, the left-hand side of~\Cref{eq:weighted-event-moment} is at most $e^{vh}\,\E[e^{sB_N-vD_N}]=e^{vh}\,c_1\cdots c_N\,\E[M_N]$.
\end{proof}

\subsection{Cryptographic Definitions}
\label{sec:computational-model}

Our verifier hides its questions with the blind delegation of \Cref{sec:blind-delegation}, which is built from a trapdoor claw-free function~\cite{BKM+25}.

\begin{definition}[Trapdoor claw-free function~{\cite[Definition~2.2]{BKM+25}}]
\label{def:tcf}\label{ass:quantitative-crypto}
A \emph{trapdoor claw-free function} (TCF) consists of classical polynomial-time algorithms $\mathsf{Gen}$ and $\mathsf{Invert}$ with the following properties, where $n_{\mathrm{TCF}}$ is a polynomial in the security parameter $\lambda_{\mathrm{TCF}}$.
\begin{enumerate}
    \item $\mathsf{Gen}(1^{\lambda_{\mathrm{TCF}}})$ outputs efficiently computable bijections $f_0,f_1:X\to Y$, for finite sets $X\subseteq\set{0,1}^{n_{\mathrm{TCF}}}$ and $Y$, and a trapdoor $\mathsf{td}$.
    \item For every $y\in Y$, $\mathsf{Invert}(\mathsf{td},y)$ outputs the \emph{claw} $(x_0,x_1)$ of $y$, which satisfies $f_0(x_0)=f_1(x_1)=y$.
    \item A polynomial-size quantum circuit prepares $\abs{X}^{-1/2}\sum_{x\in X}\ket x$ from $f_0$ and $f_1$.
    \item Every polynomial-size quantum circuit, possibly nonuniform, that gets $(f_0,f_1)\leftarrow\mathsf{Gen}(1^{\lambda_{\mathrm{TCF}}})$ outputs a claw with negligible probability in $\lambda_{\mathrm{TCF}}$.
\end{enumerate}
\end{definition}

The trapdoor claw-free functions of~\cite{BCM+18}, which are based on the quantum hardness of learning with errors, are \emph{noisy}: $f_b(x)$ is a distribution over $Y$ rather than a single point, so the states of an honest prover are correct only up to a negligible error. As in~\cite{BKM+25}, we state our protocols for the functions of \Cref{def:tcf} for ease of notation, and our results also hold for noisy trapdoor claw-free functions. The exact form is only used in the correctness part of \Cref{bd:delegation}, which only concerns the honest prover, and with noisy functions it holds up to a negligible error.

For $T\ge1$, let $\nu(T)$ be the largest probability with which a quantum circuit of size at most $T$ outputs a claw on the input $(f_0,f_1)\leftarrow\mathsf{Gen}(1^{\lambda_{\mathrm{TCF}}})$. By the last property, $\nu(T)$ is negligible in $\lambda_{\mathrm{TCF}}$ for every polynomial $T$.

We fix a TCF, whose security parameter $\lambda_{\mathrm{TCF}}$ is chosen in \Cref{qpip0:parameters}. A circuit is \emph{efficient} if its size is polynomial in $\lambda_{\mathrm{TCF}}$, and an efficient prover prepares its initial state with an efficient circuit, without quantum advice. Our bounds contain two cryptographic errors. The \emph{blindness error} $\eta_{\rm enc}$ is the largest distinguishing advantage $\abs{\Tr M(\sigma_0-\sigma_1)}$ in \Cref{bd:delegation} for the delegation of \Cref{src:test-api}, and $\eta$ is the error in the self-testing bounds of~\cite{HN26} with this delegation. Both are taken at the size of the circuits involved. If these circuits are efficient, $\eta_{\rm enc}$ is negligible in $\lambda_{\mathrm{TCF}}$ by \Cref{bd:delegation}, and so is $\eta$, by \Cref{src:HN-transfer}.

\section{Real-Copy Protocol}
\label{sec:mbqc}

In this section we describe the \emph{real-copy} protocol. It is an MBQC protocol in the setting described in \Cref{sec:prelim-mbqc}: the verifier sends single-qubit states that are encrypted with a one-time pad, and then guides the computation with classical instructions. We then analyze an arbitrary prover.

\subsection{Protocol Description}
\label{sec:ct-mbqc-construction}

The real-copy protocol runs the MBQC computation of \Cref{sec:prelim-mbqc} on the brickwork graph (\Cref{fig:brickwork-graph}), with every qubit hidden by a one-time pad $X^xT^t$. The key $(x,t)\in\{0,1\}\times\mathbb Z_8$ is known only to the verifier. Since $Z=T^4$, this pad contains the Pauli one-time pad, and its rotation $T^t$ hides the angles as in \Cref{sec:prelim-mbqc}.

Every edge of the brickwork graph corresponds to an operation of the prover. For a vertical edge, the prover applies $\controlZ$ to the two qubits at its endpoints (\Cref{proto:homomorphic-cz}). For a horizontal edge, let $v$ be its left endpoint, which is the qubit that will be measured, and let $c_v$ be the angle of $v$. The prover performs the teleportation step of MBQC homomorphically, that is, under the pad: it teleports the state of $v$ to the right endpoint of the edge and applies $HT^{c_v}$ to it (\Cref{proto:ct-teleport}). Since $v$ is padded, the verifier does not send the secret angle $c_v$, but an instruction $\delta$ that combines $c_v$ with the key of $v$. The edges are processed column by column, so that every vertical edge joins two qubits that currently carry the computation and every horizontal edge teleports into a fresh qubit. After each of these operations, the verifier updates the keys of the qubits involved, so that it always knows the pad on the prover's qubits. It uses the following two maps.
\begin{definition}[Key updates]
\label{def:updateCZ}
For $x,x_1,x_2,\beta\in\{0,1\}$ and $t,t_1,t_2\in\mathbb Z_8$, let
\begin{align}
    \czupdate(x_1, t_1, x_2, t_2) &= (x_1, t_1+4x_2, x_2, t_2+4x_1),
    \label{eq:updatecz}\\
    \commute(x, t, \beta) &= (x + \beta, (-1)^\beta t).
    \label{eq:commute}
\end{align}
The map $\czupdate$ moves the pad through a $\controlZ$ (\Cref{lemma:commute_CZ_otp}). It is its own inverse, and so it is a bijection.\label{lem:cz-bijective} The map $\commute$ absorbs a Pauli $X^\beta$ into the pad, since $X^xT^tX^\beta=X^{x+\beta}T^{(-1)^\beta t}$.
\end{definition}

\bigskip
\begin{breakablealgorithm}
\caption{Real-Copy Protocol}
\label{protocol:real_copy}
\textbf{Inputs}:
\begin{itemize}
    \item Both parties know a brickwork graph $G=(V, E)$ as in \Cref{fig:brickwork-graph}, with $V=V_{comp} \sqcup V_{out}$, where $V_{out}$ is the last column.
    \item The verifier holds angles $\set{c_v\in\mathbb Z_8:v\in V_{comp}}$ that specify the target computation.
\end{itemize}

\textbf{Protocol Steps}:
\begin{enumerate}
\item Verifier samples keys $x\gets \{0, 1\}^{\abs{V}}$ and $t\gets \mathbb Z_8^{\abs{V}}$, and sends the state $X^{x_v}T^{t_v}\ket{+}$ for every vertex $v$ to the prover.
\item Order the edges as $e_1,\ldots,e_{|E|}$, column by column from left to right. Within a column, first take the vertical edges from top to bottom, then the horizontal edges leaving the column from top to bottom.
\item For $i=1,\ldots,|E|$:
\begin{itemize}
    \item If $e_i$ is vertical, run \homcz{} (\Cref{proto:homomorphic-cz}) on its endpoints.
    \item If $e_i$ is horizontal, run \ctteleport{} (\Cref{proto:ct-teleport}) on its endpoints with angle $c_v$, where $v$ is its left endpoint.
\end{itemize}
\end{enumerate}
\end{breakablealgorithm}

\bigskip

In \homcz{}, the prover applies $\controlZ$ to two padded qubits, and the verifier updates their keys with $\czupdate$.

\bigskip

\begin{breakablealgorithm}
    \caption{\homcz}
    \label{proto:homomorphic-cz}
\textbf{Inputs}:
    \begin{itemize}
        \item Prover holds a two-qubit state $\ket{\psi}$.
        \item Verifier holds the keys $(x_1, t_1), (x_2, t_2)$ of the two qubits.
    \end{itemize}
\textbf{Protocol Steps}:
    \begin{enumerate}
        \item Prover applies $\controlZ$ to $\ket{\psi}$ and outputs the result.
        \item Verifier outputs $\czupdate(x_1, t_1, x_2, t_2)$.
    \end{enumerate}
\end{breakablealgorithm}

\bigskip

In \ctteleport{}, the prover teleports a padded qubit into a fresh padded qubit, as in the gate teleportation circuit of \Cref{fig:plaintext-mbqc}. On the plaintext, this applies the gate $HT^c$, while the prover only sees the instruction $\delta$, which hides the angle $c$.

\bigskip

\begin{breakablealgorithm}
    \caption{\ctteleport{} Protocol}
    \label{proto:ct-teleport}
\textbf{Inputs}:
\begin{enumerate}
    \item Prover holds the state
        \[
            \ket{\psi} := X^{x_1}T^{t_1}\ket{\phi}\otimes X^{x_2}T^{t_2}\ket{+},
        \]
    where $\ket{\phi}$ is an arbitrary single-qubit state.
    \item Verifier holds the keys $(x_1, x_2, t_1, t_2)$ and an angle $c \in \mathbb Z_8$.
\end{enumerate}

\textbf{Protocol Steps}:
\begin{enumerate}
    \item Verifier computes $(x_1', t_1', x_2', t_2')\gets\czupdate(x_1, t_1, x_2, t_2)$.
    \item Verifier samples a uniform bit $r\in\bool$.
    \item Verifier sends the instruction $\delta = (-1)^{x_1'} (c - t_1' + 4r)$ to Prover.
    \item Prover applies the unitary $(HT^\delta\otimes I)\controlZ$ to $\ket{\psi}$.
    \item Prover measures the first qubit in the computational basis, sends the outcome $b$ to Verifier, and outputs the second qubit.
    \item Verifier computes $\beta\gets b\oplus r$ and $(x', t')\gets\commute(x_2', t_2', \beta)$.
    \item Verifier outputs $(x', t')$ and deletes $b$, $r$, $\beta$ and the keys of the measured qubit.
\end{enumerate}
\end{breakablealgorithm}

\bigskip

\subsection{Analysis of Homomorphic CZ}

\begin{lemma}[Update Correctness]
\label{lemma:commute_CZ_otp}
\label{lem:commute_otp_cz}
For all $x_1, x_2 \in \{0,1\}$ and $t_1, t_2 \in \mathbb Z_8$, up to a global sign,
\begin{equation}
    \parens{X^{x_1}T^{t_1}\otimes X^{x_2}T^{t_2}} \controlZ =
    \controlZ \parens{X^{x_1'}T^{t_1'}\otimes X^{x_2'}T^{t_2'}},
\end{equation}
where $(x_1', t_1', x_2', t_2')=\czupdate(x_1, t_1, x_2, t_2)$. In particular, if the key on the left is uniformly random, then so is the key on the right.
\end{lemma}
\begin{proof}
The diagonal operator $T^{t_1}\otimes T^{t_2}$ commutes with $\controlZ$, and
\[
    (X^{x_1}\otimes X^{x_2})\controlZ
    =\pm\controlZ(X^{x_1}Z^{x_2}\otimes X^{x_2}Z^{x_1}).
\]
Since $Z=T^4$, this gives the key $\czupdate(x_1,t_1,x_2,t_2)$. The last claim holds because $\czupdate$ is a bijection.
\end{proof}

\begin{lemma}[An Attack Before \homcz]
\label{lem:homomorphic-cz-security}
\label{lem:commute-atk-CZ}
Let $A$ be an operator with norm at most $1$ and $\rho$ a quantum state, and suppose that the state before \homcz{} is
\[
    \E_{\substack{x \in \{0, 1\}^2 \\ t \in \mathbb Z_8^2}}
    AX^x T^t\rho( AX^x T^t)^\dag \otimes \dyad{x, t},
\]
where $X^xT^t$ stands for $X^{x_1}T^{t_1}\otimes X^{x_2}T^{t_2}$. Then the state after \homcz{} is
\[
    \E_{\substack{x \in \{0, 1\}^2 \\ t \in \mathbb Z_8^2}}
    A'X^{x} T^{t}\controlZ\rho(A'X^{x} T^{t}\controlZ)^\dag \otimes \dyad{x, t},
\]
where $A' = \controlZ A \controlZ^\dagger$ also has norm at most $1$.
\end{lemma}
\begin{proof}
We have $\controlZ A=A'\controlZ$. By \Cref{lemma:commute_CZ_otp}, up to a sign, we also have $\controlZ X^xT^t=X^{x'}T^{t'}\controlZ$ with $(x',t')=\czupdate(x,t)$. Since $\czupdate$ is a bijection, replacing the key by $(x',t')$ gives the claimed state.
\end{proof}

\subsection{Analysis of Ciphertext Teleportation}
\label{sec:ct-teleport-analysis}

Without the pad, the basic step of MBQC is the identity
\begin{equation}\label{eq:teleport}
    (HT^c\otimes\identity)\controlZ(\ket\phi\otimes\ket+)
    =\frac1{\sqrt2}\sum_{\gamma\in\{0,1\}}\ket\gamma\otimes X^\gamma HT^c\ket\phi,
\end{equation}
which holds for every single-qubit state $\ket\phi$ and every $c\in\mathbb Z_8$.

In \ctteleport{}, the honest prover applies
\[
    V^\delta = (HT^\delta \otimes \identity)\controlZ.
\]
After the pad is moved through $\controlZ$, the measured qubit carries the pad $X^{x_1'}T^{t_1'}$, and the instruction $\delta$ is chosen so that
\[
    HT^\delta X^{x_1'}T^{t_1'}=X^rZ^{x_1'}HT^c.
\]
That is, $T^{t_1'}$ shifts the angle, $X^{x_1'}$ flips its sign, and $4r$ flips the outcome. So the honest prover applies $HT^c$ to the plaintext, the bit $\beta=b\oplus r$ is the outcome $\gamma$ in \Cref{eq:teleport}, and the verifier absorbs $X^\beta$ into the key of the second qubit with $\commute$.

\begin{lemma}[Honest Teleportation Step]\label{lemma:uniform_teleport}
Fix $c\in\mathbb Z_8$ and a two-qubit state $\rho$, and let $\sigma_c:=V^c\rho(V^c)^\dagger$. Let $(x_1',t_1',x_2',t_2')=\czupdate(x_1,t_1,x_2,t_2)$ and $\delta=(-1)^{x_1'}(c-t_1'+4r)$, and suppose that the joint state is
\[
    \rho_{in}
    =\E_{\substack{x_1,x_2,r\in\{0,1\}\\t_1,t_2\in\mathbb Z_8}}
    \parens{X^{x_1}T^{t_1}\otimes X^{x_2}T^{t_2}}\rho\parens{X^{x_1}T^{t_1}\otimes X^{x_2}T^{t_2}}^\dagger
    \otimes\dyad{x_1,x_2,r,t_1,t_2}_V.
\]
If the prover applies $V^\delta$ and the verifier's register is replaced by $(r,x_2',x_1',t_2',\delta)$, the joint state becomes
\[
    \rho_{out}
    =\E_{\substack{u,x,z\in\{0,1\}\\t,d\in\mathbb Z_8}}
    \parens{X^uZ^z\otimes X^xT^t}\sigma_c\parens{X^uZ^z\otimes X^xT^t}^\dagger
    \otimes\dyad{u,x,z,t,d}_V.
\]
\end{lemma}
\begin{proof}
By \Cref{lemma:commute_CZ_otp}, moving the pad through $\controlZ$ gives a uniform key, namely $(x_1',t_1',x_2',t_2')$. For fixed $(x_1',r)$, the map $t_1'\mapsto\delta$ is a bijection, with inverse $t_1'=c+4r-(-1)^{x_1'}\delta$. Hence $(r,x_1',x_2',t_2',\delta)$ are independent and uniform. By the identity above, up to a global phase,
\[
    V^\delta\parens{X^{x_1}T^{t_1}\otimes X^{x_2}T^{t_2}}=\parens{X^rZ^{x_1'}\otimes X^{x_2'}T^{t_2'}}V^c,
\]
and renaming the coordinates gives the claim.
\end{proof}

Now consider an arbitrary prover. Let $Q$ be the measured qubit, $R$ the other qubit and $E$ the prover's auxiliary system. We may assume that the prover's operation is unitary and keeps everything the prover remembers in $E$. If the prover wants to use the outcome later, it copies $Q$ into $E$ before the measurement. The verifier uses the outcome only to update its keys.

We may also assume that the prover applies the honest $V^\delta$ first. Indeed, applying an operator $A$ before $V^\delta$ and an operator $U^\delta$ after it is the same as applying $V^\delta$ followed by
\begin{equation}\label{lem:ct-tele-commute-attack}
    M^\delta:=U^\delta V^\delta A(V^\delta)^\dagger,
\end{equation}
since $M^\delta V^\delta=U^\delta V^\delta A$. Here $V^\delta$ is extended by the identity to $E$.

Because the measured qubit is padded with a uniformly random Pauli, the prover's operation on that qubit is twirled. As a result, an arbitrary attack reduces to two parts: a Pauli $X$ error on the plaintext, right after the honest gate $HT^c$, and an operator that acts outside the pad, on the output qubit and the prover's auxiliary system.

\begin{lemma}[Attack on One Teleportation Step]
\label{lemma:partial_twirling_round}
\label{lemma:partial-twirl-and-commute}
\label{cor:ct-tele-after-commute}
Run \ctteleport{} with angle $c$, input plaintext $\ket\phi$ and uniformly random keys. Suppose that the prover starts with the auxiliary state $\ket{aux}$ and applies $V^\delta$ followed by an operator
\[
    M^\delta=\sum_{a,z\in\{0,1\}}X^aZ^z\otimes A_{a,z}^\delta
\]
that depends on the keys only through $\delta$, where $X^aZ^z$ acts on $Q$ and $A_{a,z}^\delta$ acts on $RE$. Then at the end of the protocol, the joint state of $RE$ and the verifier's key $(x,t)$ of $R$ is
\begin{equation}\label{eq:rho-out-after-commute-full}
    \rho_{out}
    =\E_{\delta}\E_{x,t}
    \sum_{a,z\in\{0,1\}}
    \dyad{\psi_{a,z,x,t}^\delta}_P\otimes\dyad{x,t}_V,
\end{equation}
where $\delta$, $x$ and $t$ are independent and uniform, and
\begin{equation}\label{eq:phi-out-after-commute}
    \ket{\psi_{a,z,x,t}^\delta}
    =A_{a,z}^\delta
    \left(X^xT^tX^aHT^c\ket\phi\otimes\ket{aux}\right).
\end{equation}
\end{lemma}

\begin{proof}
By \Cref{lemma:uniform_teleport}, after $V^\delta$ the qubits $Q$ and $R$ carry the pad $X^rZ^s\otimes X^{x_0}T^{t_0}$, where $s=x_1'$ and $(x_0,t_0)=(x_2',t_2')$, and $(r,s,x_0,t_0,\delta)$ are independent and uniform. The verifier only uses $\beta=b\oplus r$, which is the outcome obtained after applying $X^r$ to $Q$, and a $Z^s$ right before the measurement does not change the outcome. So with $K_{r,s}:=(X^rZ^s)_Q\otimes\identity_{RE}$, the outcome $\beta$ is obtained by measuring $Q$ after the operator
\begin{equation}\label{eq:advdecomp}
    \widetilde M_{r,s}^\delta
    (\identity_Q\otimes X^{x_0}T^{t_0}\otimes\identity_E)
    (V^c\otimes\identity_E),
    \qquad\text{where }
    \widetilde M_{r,s}^\delta:=K_{r,s}^\dagger M^\delta K_{r,s}.
\end{equation}
By the Pauli expansion of $M^\delta$,
\begin{equation}\label{eq:pauli-simplify}
    \widetilde M_{r,s}^\delta
    =\sum_{a,z}(-1)^{as+zr}X^aZ^z\otimes A_{a,z}^\delta.
\end{equation}
The average over $(r,s)$ is a Pauli twirl of $Q$, so by \Cref{lemma:identity_twirling} only the terms with the same Pauli on both sides remain. It is therefore enough to apply a single term $X^aZ^z\otimes A_{a,z}^\delta$ to the honest state, which by \Cref{eq:teleport} is $\frac1{\sqrt2}\sum_\gamma\ket\gamma\otimes X^{x_0}T^{t_0}X^\gamma HT^c\ket\phi\otimes\ket{aux}$. Since $X^aZ^z\ket\gamma=(-1)^{z\gamma}\ket{\gamma\oplus a}$, measuring $Q$ gives $\beta=\gamma\oplus a$ and leaves $RE$, up to a sign, in the state
\begin{equation}\label{eq:phi-out-single-round}
    \ket{\phi_{out}(a,z,\gamma)}
    =\frac1{\sqrt2}A_{a,z}^\delta
    \left(X^{x_0}T^{t_0}X^\gamma HT^c\ket\phi\otimes\ket{aux}\right).
\end{equation}
Finally, the verifier sets $(x,t)=\commute(x_0,t_0,\beta)$, and up to a global phase,
\[
    X^{x_0}T^{t_0}X^{\gamma}=X^{x_0}T^{t_0}X^{\beta}X^{a}=X^xT^tX^a.
\]
So the branch with outcome $\beta$ is $\frac1{\sqrt2}\ket{\psi_{a,z,x,t}^\delta}$. For each $\beta$, the map $(x_0,t_0)\mapsto(x,t)$ is a bijection, therefore $(x,t)$ is uniform, and summing over the two values of $\beta$ gives the conclusion.
\end{proof}

\subsection{Iterative Pauli Twirling for the Real-Copy Protocol}
\label{sec:MBQC-twirling}

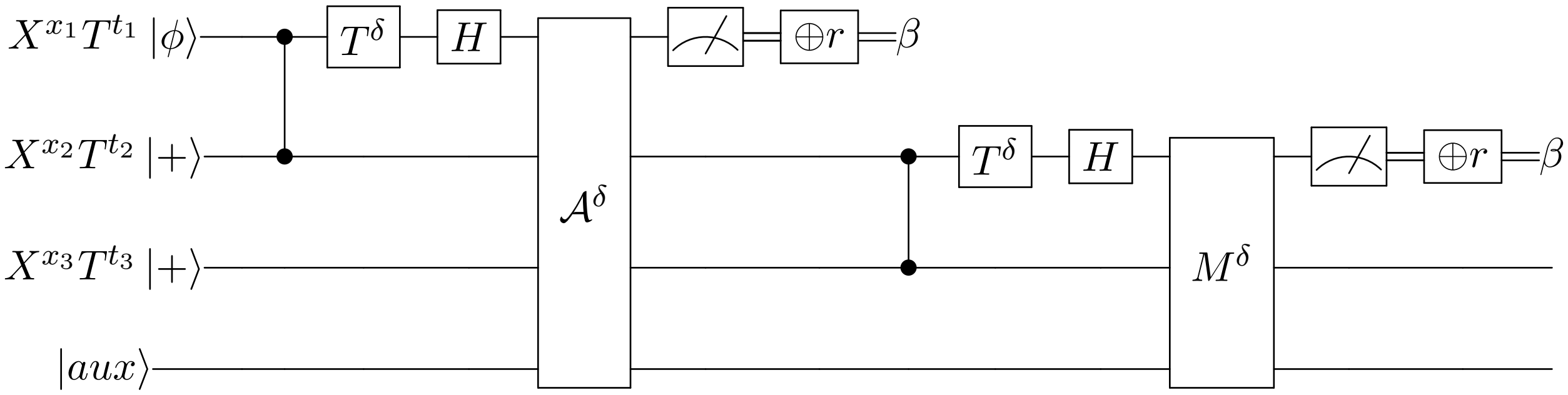
\begin{figure}
    \centering
    \resizebox{\linewidth}{!}{%
    $\Qcircuit @C=0.9em @R=1.4em {
    \push{X^{x_1}T^{t_1}\ket{\phi}}
        & \qw & \ctrl{1} & \gate{T^\delta} & \gate{H}
        & \multigate{3}{\mathcal A^\delta}
        & \meter & \cgate{\oplus r}\cw & \push{\beta}\cw
        & & & & & \\
    \push{X^{x_2}T^{t_2}\ket{+}}
        & \qw & \control\qw & \qw & \qw
        & \ghost{\mathcal A^\delta}
        & \qw & \qw & \ctrl{1} & \gate{T^\delta} & \gate{H}
        & \multigate{2}{M^\delta}
        & \meter & \cgate{\oplus r}\cw & \push{\beta}\cw \\
    \push{X^{x_3}T^{t_3}\ket{+}}
        & \qw & \qw & \qw & \qw
        & \ghost{\mathcal A^\delta}
        & \qw & \qw & \control\qw & \qw & \qw
        & \ghost{M^\delta} & \qw & \qw & \qw \\
    \push{\ket{aux}}
        & \qw & \qw & \qw & \qw
        & \ghost{\mathcal A^\delta}
        & \qw & \qw & \qw & \qw & \qw
        & \ghost{M^\delta} & \qw & \qw & \qw
    }$%
    }
    \caption{Two consecutive teleportation steps with a dishonest prover. In each step, the prover's operation acts after the honest unitary and before the measurement, on all unmeasured qubits and on its auxiliary system.}
    \label{fig:iter-twirl}
\end{figure}

Let $T$ be the number of horizontal edges and $m$ the number of output qubits, so the graph has $m+T$ vertices. We apply \Cref{lemma:partial_twirling_round} at every horizontal edge, in the order of the protocol (\Cref{fig:iter-twirl}). We call this technique \emph{iterative Pauli twirling}. The $k$-th application gives a Pauli $X^{a_k}Z^{z_k}$ on the measured qubit, together with an operator on the unmeasured qubits and the auxiliary system, which is carried to the next edge. After $i$ horizontal edges, we collect these Paulis in the strings $\mathbf a=(a_1,\ldots,a_i)$ and $\mathbf z=(z_1,\ldots,z_i)$.

\begin{definition}[Unitary Description of the Adversary]
\label{def:real-copy-unitary-charact-adv}
A prover strategy in \Cref{protocol:real_copy} is a tuple
\begin{equation}\label{eq:real-copy-unitary-charact-adv}
    \cA=(\{U_i\}_{i=1}^T,\ket{aux},A_0).
\end{equation}
Here $\ket{aux}$ is the prover's initial auxiliary state, and $A_0$ is an operator with norm at most $1$ acting on the graph qubits and the auxiliary system that does not depend on the keys. In round $i$, after receiving the instructions $\delta_i=(d_1,\ldots,d_i)\in\mathbb Z_8^i$, the prover applies the unitary $U_i^{\delta_i}:=U_i(d_1,\ldots,d_i)$ to the unmeasured graph qubits and the auxiliary system, after the honest $V^{d_i}$ and before the measurement.
\end{definition}

\begin{definition}[Recursive Description of Adversary]
\label{def:recursive_adv}
\label{def:round-for-edge}
For $0\le j\le\abs{E}$, let $\roundforedge(j)$ be the number of horizontal edges among $e_1,\ldots,e_j$. For a strategy $\cA$, we define operators $A_{j,\mathbf a,\mathbf z}^{\delta_i}$, for $i=\roundforedge(j)$, strings $\mathbf a,\mathbf z\in\{0,1\}^i$ and instructions $\delta_i$, as follows. Let $A_{0,\epsilon,\epsilon}^{\epsilon}=A_0$, where $\epsilon$ is the empty string. For edge $j+1$:
\begin{itemize}
    \item If $e_{j+1}$ is vertical, let
    \[
        A_{j+1,\mathbf a,\mathbf z}^{\delta_i}
        =\controlZ A_{j,\mathbf a,\mathbf z}^{\delta_i}\controlZ^\dagger,
    \]
    with $\controlZ$ acting on the endpoints of the edge.
    \item If $e_{j+1}$ is horizontal, let $d$ be its instruction, let $\delta_{i+1}=(\delta_i,d)$, and let $V^d=(HT^d\otimes\identity)\controlZ$ act on the endpoints of the edge. Define
    \begin{equation}\label{eq:real-copy-adv-recursive-commute}
        M_{j+1,\mathbf a,\mathbf z}^{\delta_{i+1}}
        =U_{i+1}^{\delta_{i+1}}V^d A_{j,\mathbf a,\mathbf z}^{\delta_i}(V^d)^\dagger,
    \end{equation}
    and expand it in the Pauli basis of the measured qubit:
    \begin{equation}\label{eq:real-copy-adv-recursive-pauli}
        M_{j+1,\mathbf a,\mathbf z}^{\delta_{i+1}}
        =\sum_{a,z\in\{0,1\}}X^aZ^z\otimes
        A_{j+1,\mathbf aa,\mathbf zz}^{\delta_{i+1}},
    \end{equation}
    where $\mathbf aa$ denotes the string $\mathbf a$ followed by the bit $a$.
\end{itemize}
\end{definition}
Each $A_{j,\mathbf a,\mathbf z}^{\delta_i}$ acts on the unmeasured graph qubits and the auxiliary system.

\begin{definition}[Iteratively Twirled Adversary Description]
\label{def:mbqc-adv-decomp}
For a strategy $\cA$, let
\begin{equation}
    \mathcal F(\cA)
    :=\left(\{\cA_{\mathbf a,\mathbf z}^\delta:\mathbf a,\mathbf z\in\{0,1\}^T,\
    \delta\in\mathbb Z_8^T\},\ket{aux}\right),
\end{equation}
where $\cA_{\mathbf a,\mathbf z}^\delta:=A_{\abs{E},\mathbf a,\mathbf z}^{\delta}$. When $A_0$ and $\ket{aux}$ are fixed, we also write $\mathcal F(\{U_i\})$.
\end{definition}

\begin{lemma}[Normalization of Attack]
\label{lem:real-copy-carried-normalization}
For every $0\le j\le\abs{E}$ and all instructions $\delta_i$, where $i=\roundforedge(j)$,
\[
    \sum_{\mathbf a,\mathbf z\in\{0,1\}^i}
    (A_{j,\mathbf a,\mathbf z}^{\delta_i})^\dagger A_{j,\mathbf a,\mathbf z}^{\delta_i}
    \leq\identity,
\]
with equality when $A_0=\identity$.
\end{lemma}
\begin{proof}

Let $S_j$ be the left-hand side. Then $S_0=A_0^\dagger A_0\leq\identity$, and $S_{j+1}=\controlZ S_j\controlZ^\dagger$ for a vertical edge. For a horizontal edge, $U_{i+1}^{\delta_{i+1}}$ is unitary and the one-qubit Paulis are orthogonal, so
\[
    S_{j+1}
    =\frac12\operatorname{Tr}_Q\left(V^d S_j(V^d)^\dagger\right)
    \leq\identity,
\]
where $Q$ is the measured qubit. If $A_0=\identity$, then $S_0=\identity$, and in this case $S_j=\identity$ for every $j$.
\end{proof}

So every $A_{j,\mathbf a,\mathbf z}^{\delta_i}$ has norm at most $1$, and for every $\delta$ the operators $\{\cA_{\mathbf a,\mathbf z}^\delta\}_{\mathbf a,\mathbf z}$ are the Kraus operators of a completely positive, trace non-increasing map, which is trace preserving when $A_0=\identity$.

\begin{definition}[Plaintext-level and ciphertext-level attacks]
\label{def:attack-levels}
\label{rmk:pt-ct_attack}
Suppose that the prover holds a plaintext state $\ket\psi$ under a one-time pad $O_k$, such as $X^xT^t$ or the Pauli pad $X^xZ^z$, whose key $k$ is known only to the verifier, and an auxiliary state $\ket{aux}$ that does not depend on the verifier's secrets. Consider a state of the form
\[
    A_{ct}\bigl(O_kA_{pt}\ket\psi\otimes\ket{aux}\bigr).
\]
The operator $A_{pt}$ is a \emph{plaintext-level attack} if it acts on the plaintext, under the pad, and does not depend on $k$. The operator $A_{ct}$ is a \emph{ciphertext-level attack} if it acts outside the pad, on the ciphertext and the auxiliary system, and does not depend on any of the verifier's secrets.
\end{definition}

\begin{theorem}[Characterization of Real-Copy Adversary and Output State]
\label{lemma:mbqc_adversary}
Let $C$ be the target circuit on $m$ qubits, let $\cA$ be a prover strategy, and let $\mathcal F(\cA)=(\{\cA_{\mathbf a,\mathbf z}^\delta\},\ket{aux})$. At the end of \Cref{protocol:real_copy}, the joint state of the output qubits, the prover's auxiliary system and the verifier's keys is
\begin{equation}
    \rho_{out}
    =\E_\delta\E_{x,t}\sum_{\mathbf a,\mathbf z\in\{0,1\}^T}
    \dyad{\psi_{out}(\mathbf a,\mathbf z,x,t,\delta)}_P\otimes\dyad{x,t}_V,
\end{equation}
where
\begin{equation}\label{eq:pt-ct_attack}
    \ket{\psi_{out}(\mathbf a,\mathbf z,x,t,\delta)}
    =A_{ct,\mathbf a,\mathbf z}^\delta
    \left[X^xT^t A_{pt,\mathbf a,\mathbf z}^\delta C\ket{+^m}\otimes\ket{aux}\right].
\end{equation}
Here $A_{pt,\mathbf a,\mathbf z}^\delta$ is a plaintext-level attack, which is a unitary on the output qubits, and $A_{ct,\mathbf a,\mathbf z}^\delta=\cA_{\mathbf a,\mathbf z}^\delta$ is a ciphertext-level attack. The averages are over independent uniform $\delta\in\mathbb Z_8^T$, $x\in\{0,1\}^m$ and $t\in\mathbb Z_8^m$. Moreover, $A_{pt,\mathbf a,\mathbf z}^\delta=\identity$ whenever $\mathbf a=0$.
\end{theorem}

\begin{proof}
For $0\le j\le\abs{E}$, let $i=\roundforedge(j)$ and $\mathbf a,\mathbf z\in\{0,1\}^i$. For edge $\ell$, let $G_\ell$ be the gate that the honest protocol applies to the plaintext: $\controlZ$ for a vertical edge, and $HT^{c_v}$ on its wire $w_\ell$ for a horizontal edge with left endpoint $v$. Let
\begin{equation}
    C_{\mathbf a}^j :=G_j^*\cdots G_1^*,
    \qquad
    G_\ell^* := \begin{cases} X_{w_\ell}^{a_{\roundforedge(\ell)}}G_\ell,&e_\ell\text{ is horizontal},\\ G_\ell,&e_\ell\text{ is vertical}. \end{cases}
    \label{eq:c_p_i}
\end{equation}
So $C_{\mathbf a}^j$ is the honest circuit up to edge $j$, with an extra $X$ after the $k$-th teleportation whenever $a_k=1$.

We order the unmeasured graph qubits as the $m$ qubits that carry the computation, followed by the $T-i$ unused qubits. After a teleportation, the other endpoint takes the place of the measured qubit. Let $\ket{\chi_j(\mathbf a)}:=C_{\mathbf a}^j\ket{+^m}\otimes\ket+^{\otimes(T-i)}$. We show by induction on $j$ that after edge $j$ the joint state is
\begin{equation}
    \rho_j^* =\E_{\delta_i}\E_{x,t}\sum_{\mathbf a,\mathbf z\in\{0,1\}^i}
    \dyad{\psi_j^*(x,t,\mathbf a,\mathbf z,\delta_i)}_P\otimes\dyad{x,t}_V,
    \label{eq:mbqc-inductive-claim}
\end{equation}
where
\[
    \ket{\psi_j^*(x,t,\mathbf a,\mathbf z,\delta_i)}
    :=A_{j,\mathbf a,\mathbf z}^{\delta_i}
    \left(X^xT^t\ket{\chi_j(\mathbf a)}\otimes\ket{aux}\right)
\]
and $(x,t)$ are the keys of the $m+T-i$ unmeasured graph qubits.

\smallskip

\emph{Base case.} For $j=0$, the verifier sends $\ket+^{\otimes(m+T)}$ under a uniform pad and the prover applies $A_0$. This is \Cref{eq:mbqc-inductive-claim} with empty strings.

\smallskip

\emph{Vertical edge.} Suppose that edge $j+1$ is vertical. By \Cref{lem:homomorphic-cz-security}, applied to its endpoints, the plaintext gate $\controlZ$ is applied to $\ket{\chi_j(\mathbf a)}$ and the keys stay uniform. The operator becomes $\controlZ A_{j,\mathbf a,\mathbf z}^{\delta_i}\controlZ^\dagger =A_{j+1,\mathbf a,\mathbf z}^{\delta_i}$.

\smallskip

\emph{Horizontal edge.} Suppose that edge $j+1$ is horizontal, with left endpoint $v$ and instruction $d$. By \Cref{lem:ct-tele-commute-attack}, the prover applies $V^d$ followed by $M_{j+1,\mathbf a,\mathbf z}^{\delta_{i+1}}$. We apply \Cref{lemma:partial-twirl-and-commute} to $v$ and its right neighbor, with the other graph qubits included in the auxiliary system, and with the Pauli expansion \Cref{eq:real-copy-adv-recursive-pauli}. The term with $X^aZ^z$ applies $X^aHT^{c_v}$ to the plaintext, which turns $\ket{\chi_j(\mathbf a)}$ into $\ket{\chi_{j+1}(\mathbf aa)}$, and it leaves the operator $A_{j+1,\mathbf aa,\mathbf zz}^{\delta_{i+1}}$. The new key and the instruction $d$ are uniform, so \Cref{eq:mbqc-inductive-claim} holds for $j+1$.

\smallskip

 After the last edge, $i=T$, so no unused qubits remain and $\ket{\chi_{\abs{E}}(\mathbf a)}=C_{\mathbf a}\ket{+^m}$, where $C_{\mathbf a}:=C_{\mathbf a}^{\abs{E}}$. Writing $C_{\mathbf a}=(C_{\mathbf a}C^\dagger)\,C$, we obtain \Cref{eq:pt-ct_attack} with
\[
    A_{pt,\mathbf a,\mathbf z}^\delta:=C_{\mathbf a}C^\dagger,
    \qquad
    A_{ct,\mathbf a,\mathbf z}^\delta:=A_{\abs{E},\mathbf a,\mathbf z}^{\delta}.
\]
The operator $A_{pt,\mathbf a,\mathbf z}^\delta$ is unitary, and it does not depend on the keys, because $C_{\mathbf a}$ only consists of the honest gates and the Paulis $X^{a_k}$. The operator $A_{ct,\mathbf a,\mathbf z}^\delta$ is built from the prover's unitaries and the public instructions, so it does not depend on the verifier's secrets. If $\mathbf a=0$, then $C_{\mathbf a}=C$ and $A_{pt,\mathbf a,\mathbf z}^\delta=\identity$.
\end{proof}

\section{Trap-Copy Protocol}
\label{sec:trap_copy}

In this section we introduce \emph{trap copies}, whose measurement outcomes allow the verifier to test the prover. The prover's inputs and instructions hide whether a copy is real or a trap, so the prover cannot tell which copies are tested.

\subsection{Protocol Description}
\label{sec:trap-copy-construction}

A trap copy runs on the same brickwork graph as the real copy, with the same edge order and the same sub-protocols, but the verifier knows the outcomes of the honest measurements in advance. For this, every vertex is either a \emph{trap}, prepared in the state $\ket+$, or a \emph{dummy}, prepared in the state $\ket0$, and every edge joins a trap and a dummy. Since
\[
    \controlZ\ket{0+}=\ket{0+},\qquad \controlZ\ket{+0}=\ket{+0},
\]
the honest $\controlZ$ gates then act trivially, and the qubits never become entangled. To make every edge join a trap and a dummy, we color the vertices with two colors so that every edge connects two vertices of different colors. The brickwork graph has such a coloring, by the parity of the row plus the column of a vertex (\Cref{def:trap-graph-partitions}). The verifier secretly chooses one of the two colors for the traps.

\begin{definition}[Brickwork Graph and Vertex Partitions]
\label{def:trap-graph-partitions}
Let $G=(V,E)$ be the brickwork graph of \Cref{fig:brickwork-graph}, with $V=[m]\times[L]$, where the vertex $(u,w)$ lies in row $u$ and column $w$. Its output vertices are those in the last column, and the other vertices are measured:
\[
    V_{out} :=\{(u,L):u\in[m]\},
    \qquad
    V_{comp} :=V\setminus V_{out}.
\]
We give the vertex $(u,w)$ color $1$ if $u+w$ is even and color $2$ otherwise, and write $V_1$ and $V_2$ for the sets of vertices of color $1$ and $2$:
\[
    V_1 :=\{(u,w)\in V:u+w \text{ is even}\},
    \qquad
    V_2 :=V\setminus V_1.
\]
Every edge joins a vertex of color $1$ and a vertex of color $2$. We write $T:=\abs{V_{comp}}=m(L-1)$, so that $\abs{V}=T+m$.
\end{definition}

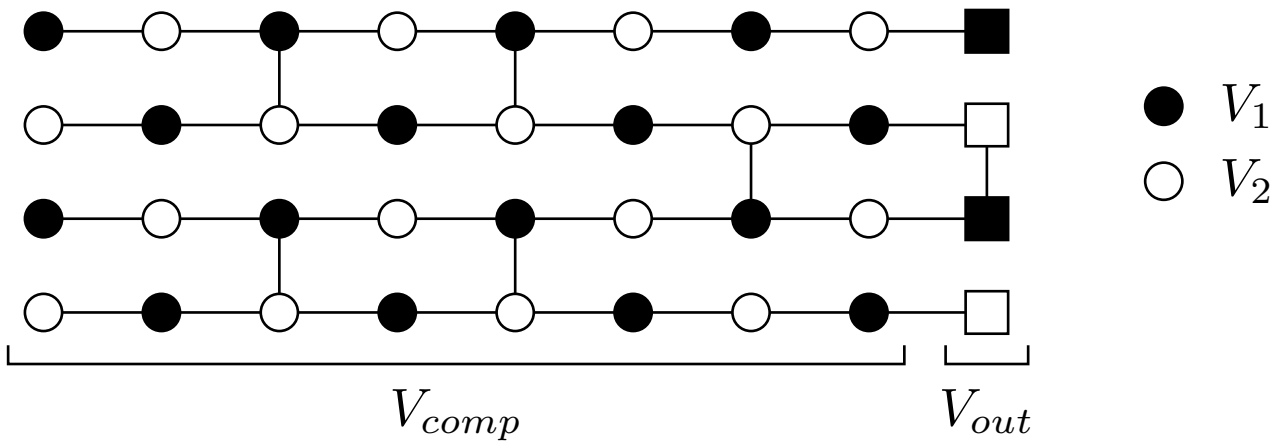
\begin{figure}[htbp]
    \centering
    \begin{tikzpicture}[
    x=0.78cm,y=0.62cm,
    vertex/.style={circle,draw=black,minimum size=7pt,inner sep=0pt,line width=0.5pt},
    output/.style={rectangle,draw=black,minimum size=8pt,inner sep=0pt,line width=0.5pt},
    font=\small
]
    \foreach \row in {1,...,4} {
        \foreach \col in {1,...,9} {
            \coordinate (v-\row-\col) at (\col,-\row);
        }
        \foreach \col [evaluate=\col as \nextcol using int(\col+1)] in {1,...,8} {
            \draw[line width=0.5pt] (v-\row-\col) -- (v-\row-\nextcol);
        }
    }
    \foreach \col in {3,5} {
        \draw[line width=0.5pt] (v-1-\col) -- (v-2-\col);
        \draw[line width=0.5pt] (v-3-\col) -- (v-4-\col);
    }
    \foreach \col in {7,9} {
        \draw[line width=0.5pt] (v-2-\col) -- (v-3-\col);
    }
    \foreach \row in {1,...,4} {
        \foreach \col in {1,...,9} {
            \pgfmathtruncatemacro{\parity}{mod(\row+\col,2)}
            \ifnum\parity=0
                \def\vertexfill{black}
            \else
                \def\vertexfill{white}
            \fi
            \ifnum\col=9
                \node[output,fill=\vertexfill] at (v-\row-\col) {};
            \else
                \node[vertex,fill=\vertexfill] at (v-\row-\col) {};
            \fi
        }
    }
    \draw[line width=0.5pt] (0.7,-4.35) -- (0.7,-4.55) -- (8.3,-4.55) -- (8.3,-4.35);
    \node[anchor=north] at (4.5,-4.6) {$V_{comp}$};
    \draw[line width=0.5pt] (8.65,-4.35) -- (8.65,-4.55) -- (9.35,-4.55) -- (9.35,-4.35);
    \node[anchor=north] at (9,-4.6) {$V_{out}$};
    \node[vertex,fill=black] at (10.5,-1.8) {};
    \node[anchor=west] at (10.8,-1.8) {$V_1$};
    \node[vertex,fill=white] at (10.5,-2.6) {};
    \node[anchor=west] at (10.8,-2.6) {$V_2$};
\end{tikzpicture}
    \caption{The two vertex partitions on a brickwork graph. Circles are computation vertices and squares are output vertices, while filled and open vertices form $V_1$ and $V_2$. Verifier samples $d$ uniformly from $\{1, 2\}$, which makes $V_d$ the trap set and $V_{3-d}$ the dummy set.}
    \label{fig:trap-graph-partitions}
\end{figure}

Both partitions are public (\Cref{fig:trap-graph-partitions}) and only the trap color $d\in\{1,2\}$ is secret. The vertices in $V_d$ are the traps and the vertices in $V_{3-d}$ are the dummies. Every teleportation in a trap copy uses the angle $c=0$ in \ctteleport{} (\Cref{proto:ct-teleport}). So the honest outcome at a trap is always $0$, since $H\ket+=\ket0$, while the outcome at a dummy is uniform, since $H\ket0=\ket+$. The verifier checks the outcome at every trap. As in the real copy, every qubit is padded with a key $(x,t)$. For a dummy, $T^t\ket0=\ket0$, but the verifier still uses $t$ to compute the instructions, so that they are uniform as in the real copy.

We number the measured vertices $v_1,\ldots,v_T$ in the order in which they are measured, and the output vertices $v_{T+1},\ldots,v_{T+m}$. For a color $d$ and $1\le i\le T+m+1$, the qubits at the vertices $v_i,\ldots,v_{T+m}$ before the pad is applied are:
\begin{equation}
    \ket{\nu_i(d)} :=\bigotimes_{k=i}^{T+m}\ket{v_k(d)},
    \qquad\text{where}\qquad
    \ket{v_k(d)} := \begin{cases} \ket+,&v_k\in V_d,\\ \ket0,&v_k\in V_{3-d}. \end{cases}
    \label{eq:trap-plaintext-product}
\end{equation}

\bigskip
\begin{breakablealgorithm}
\caption{Trap-Copy Protocol}
\label{protocol:trap_copy}
\textbf{Inputs}:
\begin{itemize}
    \item Both parties know the brickwork graph $G=(V,E)$ and its partitions $V=V_{comp}\sqcup V_{out}=V_1\sqcup V_2$ (\Cref{def:trap-graph-partitions}).
\end{itemize}

\textbf{Protocol Steps}:
\begin{enumerate}
\item Verifier samples a uniform color $d\gets\set{1,2}$ and sets its private flag $\flag\gets \acc$.
\item Verifier samples keys $x\gets\{0,1\}^{\abs{V}}$ and $t\gets\mathbb Z_8^{\abs{V}}$, and sends to the prover the state $X^{x_v}T^{t_v}\ket+$ for every trap $v\in V_d$ and the state $X^{x_v}T^{t_v}\ket0$ for every dummy $v\in V_{3-d}$.
\item For $\ell=1,\ldots,\abs{E}$, in the edge order of \Cref{protocol:real_copy}, and even if the flag is already $\rej$:
\begin{itemize}
    \item If $e_\ell$ is vertical, run \homcz{} (\Cref{proto:homomorphic-cz}) on its endpoints.
    \item If $e_\ell$ is horizontal, run \Cref{proto:ct-teleport-trap} on its endpoints.
\end{itemize}
\item Verifier outputs its flag.
\end{enumerate}
\end{breakablealgorithm}
\bigskip

The verifier does not stop when its flag becomes $\rej$, so the messages that the prover sees do not depend on the flag. The trap version of \ctteleport{} sends the instruction of \Cref{proto:ct-teleport} for the angle $c=0$, and checks the outcome if the measured vertex is a trap. Nothing is teleported, since the state of the remaining qubit under the pad does not change, so the verifier does not update its key with $\commute$.

\bigskip
\begin{breakablealgorithm}
\caption{\ctteleport{} Trap Sub-Protocol}
\label{proto:ct-teleport-trap}
\textbf{Inputs}:
\begin{itemize}
    \item Both parties know a horizontal edge $(v_i,v_j)$, where $v_i$ is the vertex that will be measured.
    \item Prover holds the state $X^{x_1}T^{t_1}\ket{v_i(d)}\otimes X^{x_2}T^{t_2}\ket{v_j(d)}$.
    \item Verifier holds the keys $(x_1,t_1,x_2,t_2)$, its color $d$ and its flag $\flag$.
\end{itemize}
\textbf{Protocol Steps}:
\begin{enumerate}
    \item Verifier computes
    \begin{equation}\label{eq:mbqc-trap-cz-update}
        (x_1',t_1',x_2',t_2')\gets\czupdate(x_1,t_1,x_2,t_2).
    \end{equation}
    \item Verifier samples a uniform bit $r$ and sends the instruction $\delta:=(-1)^{x_1'}(4r-t_1')$ to Prover. This is the instruction of \ctteleport{} with angle $c=0$.
    \item Prover applies $(HT^\delta\otimes\identity)\controlZ$, measures the first qubit in the computational basis, sends the outcome $b$ to Verifier, and keeps the second qubit.
    \item If $v_i\in V_d$, Verifier computes $\beta\gets b\oplus r$ and sets $\flag\gets \rej$ if $\beta=1$.
    \item Verifier outputs $(x_2',t_2')$ and $\flag$.
\end{enumerate}
\end{breakablealgorithm}
\bigskip

\subsection{Iterative Pauli Twirling for the Trap-Copy Protocol}
\label{sec:trap-copy-twirling}

Fix a prover strategy $\cA=(\{U_i\}_{i=1}^T,\ket{aux},A_0)$ as in \Cref{def:real-copy-unitary-charact-adv}, where $U_i$ is the prover's unitary in round $i$, $\ket{aux}$ its initial auxiliary state and $A_0$ its initial operator. Since the prover does not know the trap color $d$, that is, which qubits are traps, the strategy does not depend on $d$. As in \Cref{sec:ct-teleport-analysis}, the prover's operations are unitary and all the information the prover has, including any measurement outcome it wants to use later, is kept in its auxiliary system. Moreover, in every round the prover first applies the honest unitary $V^\delta$ and then its own operation (\Cref{lem:ct-tele-commute-attack}).

\begin{figure}[htbp]
    \centering
    \[
    \Qcircuit @C=1em @R=1.2em {
    & \lstick{X^{x_1}T^{t_1}\ket{v_i(d)}} & \ctrl{1} & \gate{T^\delta} & \gate{H} & \multigate{2}{M^\delta} & \meter & \cgate{\oplus r}\cw & \rstick{\beta}\cw \\
    & \lstick{X^{x_2}T^{t_2}\ket{v_j(d)}} & \control\qw & \qw & \qw & \ghost{M^\delta} & \qw & \qw & \qw \\
    & \lstick{\ket{aux}} & \qw & \qw & \qw & \ghost{M^\delta} & \qw & \qw & \qw
    }
    \]
    \caption{One trap teleportation step with a dishonest prover. The prover applies the honest unitary $V^\delta=(HT^\delta\otimes\identity)\controlZ$ followed by its own operation $M^\delta$, and the verifier decodes the outcome as $\beta=b\oplus r$.}
    \label{fig:trap-tele}
\end{figure}
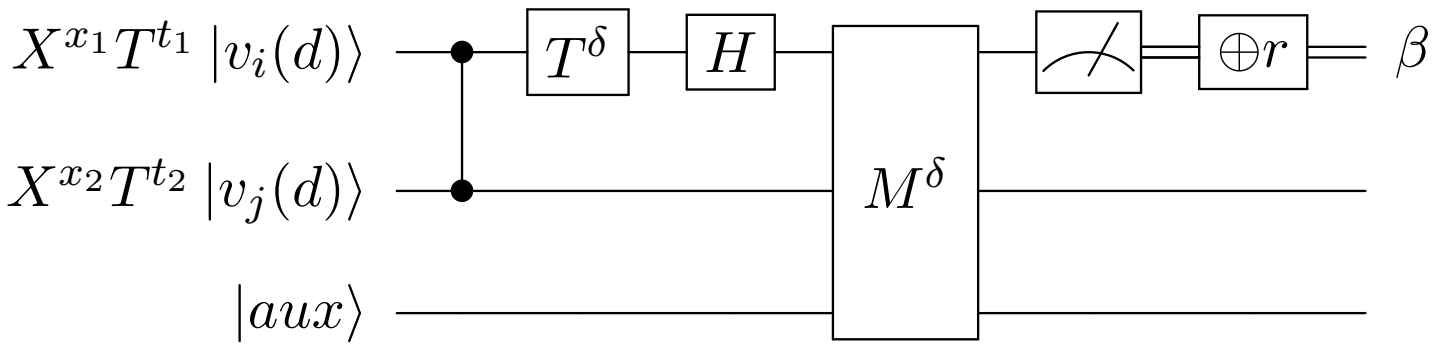

As in the real copy, applying Pauli twirling turns an attack on a teleportation step into a Pauli $X^aZ^z$ on the measured qubit and an operator that acts outside the pad. In a trap copy, the $X^a$ part flips the outcome of the measured qubit, so the verifier detects it whenever the measured vertex is a trap. \Cref{fig:trap-tele} shows one such step.

\begin{lemma}[Attack on One Trap Teleportation Step]
\label{claim:teleport_trap_security}
\label{sec:proof-trap-horizontal}
Consider a horizontal edge with measured vertex $v_i$ and other endpoint $v_j$. Under the pad, their qubits are in the state $\ket{v_i(d)}\otimes\ket{v_j(d)}$, which is $\ket{0+}$ or $\ket{+0}$. Run \Cref{proto:ct-teleport-trap} with uniformly random keys, and let $f\in\{\acc,\rej\}$ be the value of the verifier's flag at the start. Suppose that the prover starts with the auxiliary state $\ket{aux}$ and applies $V^\delta$ followed by an operator
\[
    M^\delta=\sum_{a,z\in\{0,1\}}X^aZ^z\otimes A_{a,z}^\delta
\]
that depends neither on the keys nor on $d$, where $X^aZ^z$ acts on $v_i$. Then at the end of the sub-protocol, the joint state is
\begin{equation}
    \E_\delta\E_{x,t}\sum_{a,z\in\{0,1\}}
    \dyad{\psi'_{a,z}}_P \otimes\dyad{x,t,d,f'(a)}_V,
    \label{eq:trap-after-horizontal-edge}
\end{equation}
where $\ket{\psi'_{a,z}}:=A_{a,z}^\delta\left(X^xT^t\ket{v_j(d)}\otimes\ket{aux}\right)$, the instruction $\delta$ and the key $(x,t)$ of $v_j$ are uniform and independent, and the new value $f'(a)$ of the flag is given by
\begin{equation}\label{eq:flag-after-horizontal-edge}
    f'(a)=\rej
    \quad\Longleftrightarrow\quad
    f=\rej
    \ \lor\
    \parens{v_i\in V_d\ \land\ a=1}.
\end{equation}
\end{lemma}

\begin{proof}
As in the proof of \Cref{lemma:partial-twirl-and-commute} with $c=0$, after $V^\delta$ the qubit $v_i$ carries a pad $X^rZ^s$, where $(r,s,\delta)$ and the key $(x,t):=(x_2',t_2')$ of $v_j$ are independent and uniform. Averaging over $(r,s)$ twirls $v_i$, so it is enough to apply a single term $X^aZ^z\otimes A_{a,z}^\delta$ to the honest state, and to read the outcome $\beta=b\oplus r$ directly. Since one endpoint is a dummy, $\controlZ$ acts trivially on $\ket{v_i(d)}\otimes\ket{v_j(d)}$, so the honest state is $H\ket{v_i(d)}\otimes X^xT^t\ket{v_j(d)}\otimes\ket{aux}$. After the term $X^aZ^z\otimes A_{a,z}^\delta$, the qubit $v_i$ is in the state $X^aZ^zH\ket{v_i(d)}$ and the other registers are in the state $\ket{\psi'_{a,z}}$.

If $v_i$ is a trap, then $H\ket{v_i(d)}=H\ket+=\ket0$, so $\beta=a$, and the verifier sets its flag to $f'(a)$. If $v_i$ is a dummy, then $H\ket{v_i(d)}=H\ket0=\ket+$, so $\beta$ is uniform and is not checked, and summing over its two values gives weight $1$. In both cases the verifier keeps the key $(x,t)$ of $v_j$, which gives \Cref{eq:trap-after-horizontal-edge}.
\end{proof}

Applying \Cref{claim:teleport_trap_security} at every horizontal edge gives the state of a trap copy after each edge. Under the pad, the qubits stay in the product state of traps and dummies. Outside the pad act the same operators $A_{\ell,\mathbf a,\mathbf z}^{\delta_i}$ as in the real copy (\Cref{def:recursive_adv}), since they only depend on the prover's strategy and the instructions. Recall that $A_{\ell,\mathbf a,\mathbf z}^{\delta_i}$ is the part of the prover's attack after the first $\ell$ edges that acts on the unmeasured qubits and the auxiliary system, in the term where the twirl left the Pauli $X^{a_k}Z^{z_k}$ on the $k$-th measured qubit, for $\mathbf a=(a_1,\ldots,a_i)$ and $\mathbf z=(z_1,\ldots,z_i)$. The verifier's flag records whether some $X^{a_k}$ hit a measured trap, that is, whether $a_k=1$ for some trap $v_k$.

\begin{lemma}[Trap-Copy State After Each Edge]
\label{claim:trap-state-edges}
\label{claim:trap-state-vertices}
\label{claim:controlZ_trap_security}
\label{sec:proof-trap-vertical}
Let $0\leq\ell\leq\abs{E}$, and let $i:=\roundforedge(\ell)$ be the number of vertices measured in the first $\ell$ edges. After the first $\ell$ edges, the joint state is
\begin{equation}
    \rho_\ell =\E_{\delta_i}\E_{x,t,d}\sum_{\mathbf a,\mathbf z\in\{0,1\}^i}
    \dyad{\phi_{\mathbf a,\mathbf z}}_P
    \otimes\dyad{x,t,d,\flag(\mathbf a,d)}_V,
    \label{eq:trap-joint-state-ith-edge}
\end{equation}
where $\ket{\phi_{\mathbf a,\mathbf z}}:=A_{\ell,\mathbf a,\mathbf z}^{\delta_i}\left(X^xT^t\ket{\nu_{i+1}(d)}\otimes\ket{aux}\right)$, the instructions $\delta_i$, the color $d$ and the keys $(x,t)$ of the unmeasured vertices are uniform and independent, and
\begin{equation}\label{eq:trap-flag}
    \flag(\mathbf a,d):=
    \begin{cases}
        \rej,&a_k=1\text{ for some measured trap }v_k,\\
        \acc,&\text{otherwise}.
    \end{cases}
\end{equation}
\end{lemma}

\begin{proof}
We prove the lemma by induction on $\ell$. Each step of the protocol acts on every term of \Cref{eq:trap-joint-state-ith-edge} separately, so it is enough to follow a single term, for fixed $(\mathbf a,\mathbf z,d,\delta_i)$.

\smallskip

\emph{Base case.} For $\ell=0$, the verifier sends $X^xT^t\ket{\nu_1(d)}$ and the prover applies $A_0$. This is \Cref{eq:trap-joint-state-ith-edge} with empty strings and $\flag=\acc$.

\smallskip

\emph{Induction step.} Suppose that the lemma holds after $\ell$ edges, and consider edge $\ell+1$.

\smallskip

If edge $\ell+1$ is vertical, its endpoints are a trap and a dummy, so under the pad they are in the state $\ket{0+}$ or $\ket{+0}$, which $\controlZ$ leaves unchanged. By \Cref{lem:homomorphic-cz-security}, the keys stay uniform and the operator becomes $\controlZ A_{\ell,\mathbf a,\mathbf z}^{\delta_i}\controlZ^\dagger=A_{\ell+1,\mathbf a,\mathbf z}^{\delta_i}$. The flag does not change.

\smallskip

If edge $\ell+1$ is horizontal, it measures $v_{i+1}$. By \Cref{lem:ct-tele-commute-attack}, the prover applies $V^\delta$ followed by the operator $M_{\ell+1,\mathbf a,\mathbf z}^{\delta_{i+1}}$ of \Cref{eq:real-copy-adv-recursive-commute}, where $\delta_{i+1}=(\delta_i,\delta)$, and its term with $X^aZ^z$ is $A_{\ell+1,\mathbf aa,\mathbf zz}^{\delta_{i+1}}$. We apply \Cref{claim:teleport_trap_security} to this operator, with the other graph qubits included in $\ket{aux}$ and with $f=\flag(\mathbf a,d)$. The qubit $v_{i+1}$ is removed and the other qubits do not change under the pad. The new flag is $f'(a)=\flag(\mathbf aa,d)$, since it rejects exactly if $\flag(\mathbf a,d)=\rej$, or $v_{i+1}$ is a trap and $a=1$. This gives \Cref{eq:trap-joint-state-ith-edge} for $\ell+1$.
\end{proof}

We write $\Delta_{i+1}:=\rho_\ell$ when edge $\ell+1$ is horizontal, which is the state right before the $(i+1)$-th teleportation, and $\Delta_{T+1}:=\rho_{\abs{E}}$ for the final state.

\subsection{Security of the Trap-Copy Protocol}
\label{sec:trap-copy-pauli-security}

We have shown in \Cref{claim:trap-state-edges} that an arbitrary attack reduces to a mixture of Pauli attacks. In each term of the final state, the $k$-th measured vertex $v_k$ carries the Pauli $X^{a_k}Z^{z_k}$, for $k=1,\ldots,T$, and the rest of the attack acts outside the pad. Whether the verifier accepts depends only on the bits $a_k$, which say where the prover applied an $X$ or a $Y$, and on the trap color $d$. Since $d$ is secret, we classify these errors by the color of the vertex they hit. An error on a vertex of color $c$ hits a trap exactly when $d=c$.

\begin{definition}[Types of Pauli Attacks]
\label{def:attack_type}
Let $\mathbf a,\mathbf z\in\{0,1\}^T$, where $X^{a_k}Z^{z_k}$ is the Pauli on the measured vertex $v_k$. For $c\in\{1,2\}$, we say that $(\mathbf a,\mathbf z)$ contains a \emph{type~$c$ attack} if $a_k=1$, that is, if the Pauli on $v_k$ is $X$ or $Y$, for some measured vertex $v_k$ of color $c$.
\end{definition}

\begin{theorem}[Characterization of the Trap-Copy State]
\label{thm:trap_adversary}
Let $\cA$ be a prover strategy, with $\mathcal F(\cA)=(\{\cA_{\mathbf a,\mathbf z}^\delta\},\ket{aux})$ as in \Cref{def:mbqc-adv-decomp}. At the end of \Cref{protocol:trap_copy}, the joint state of the output qubits, the prover's auxiliary system and the verifier's flag is
\begin{equation}\label{eq:trap-final-joint-state}
    \rho_{out}
    =\E_\delta\sum_{\mathbf a,\mathbf z\in\{0,1\}^T}
    \cA_{\mathbf a,\mathbf z}^\delta\left(\frac{\identity}{2^m}\otimes\dyad{aux}\right)
    (\cA_{\mathbf a,\mathbf z}^\delta)^\dagger\otimes\sigma_{\acc}(\mathbf a)_V,
\end{equation}
where $\delta\in\mathbb Z_8^T$ is uniform and
\[
    \sigma_{\acc}(\mathbf a):=
    \begin{cases}
        \dyad{\acc},&\text{no attack},\\
        \tfrac12\dyad{\acc}+\tfrac12\dyad{\rej},&\text{attacks of exactly one type},\\
        \dyad{\rej},&\text{attacks of both types}.
    \end{cases}
\]
\end{theorem}

\begin{proof}
For $\ell=\abs{E}$ in \Cref{claim:trap-state-edges}, we have $i=T$, so only the $m$ output vertices remain, and $A_{\abs{E},\mathbf a,\mathbf z}^{\delta}=\cA_{\mathbf a,\mathbf z}^\delta$ by \Cref{def:mbqc-adv-decomp}. This operator does not depend on $d$, since it is built only from the prover's unitaries and the instructions. For either color $d$, averaging the keys of the output vertices gives
\[
    \E_{x,t}X^xT^t\dyad{\nu_{T+1}(d)}(X^xT^t)^\dagger
    =\frac{\identity}{2^m}.
\]
It remains to average the flag value $\flag(\mathbf a,d)$ over $d$. If there is no attack, both colors accept. If there are attacks of exactly one type, one color accepts and the other rejects. If there are attacks of both types, both colors reject. This gives exactly the state $\sigma_{\acc}(\mathbf a)$.
\end{proof}

In particular, the verifier rejects every $(\mathbf a,\mathbf z)$ with $\mathbf a\neq0$ with probability at least $1/2$, and with probability $1$ if it contains attacks of both types. By \Cref{lemma:mbqc_adversary}, only these Paulis can change the plaintext of a real copy, since its plaintext-level attack is the identity when $\mathbf a=0$. Since the prover cannot tell trap copies from real ones, \Cref{sec:cut_and_choose} uses this to show that, if the verifier accepts, only a few real copies can have a plaintext-level attack.

\section{Combining Real and Trap Copies: Cut-and-Choose}
\label{sec:cut_and_choose}

In this section we combine the real-copy and trap-copy protocols by the \emph{cut-and-choose} method. The verifier runs many copies, secretly tests some of them, and keeps the outputs of the real copies for the later distillation stage.

\subsection{Protocol Description}
\label{sec:cut_and_choose_protocol}

The parties run $n$ copies of the same brickwork computation. For a constant $\alpha\in(0,1)$, the verifier chooses a uniformly random set of $\alpha n$ copies to be trap copies, and keeps this choice secret.

\bigskip
\begin{breakablealgorithm}
    \caption{Cut-and-Choose Protocol}
    \label{proto:cut-and-choose}
\textbf{Inputs}:
\begin{itemize}
    \item The number of copies $n$ and the fraction $\alpha\in(0,1)$ of trap copies, with $\alpha n\in\bbN$.
    \item The brickwork graph $G=(V_{comp}\sqcup V_{out}, E)$.
    \item The verifier holds the angles $\set{c_v: v\in V_{comp}}$ that specify the target computation.
\end{itemize}
\textbf{Protocol Steps}:
\begin{enumerate}
    \item Verifier samples a uniformly random set $\cT\subseteq[n]$ of $\alpha n$ trap copies.
    \item For $i=1,\ldots,n$, even if an earlier trap copy has rejected:
    \begin{itemize}
        \item If $i\notin \cT$, the parties run \Cref{protocol:real_copy} with the angles $\set{c_v}$. Verifier keeps the final keys $(x_i,t_i)$ of the output qubits, and Prover keeps the output qubits.
        \item If $i\in \cT$, the parties run \Cref{protocol:trap_copy}, and Verifier keeps its flag secret.
    \end{itemize}
    \item Verifier rejects if some trap copy has rejected, and accepts otherwise.
    \item The outputs of the real copies, in increasing order of $i$, and their keys $\set{(x_i,t_i):i\notin\cT}$ are the output of the protocol.
\end{enumerate}
\end{breakablealgorithm}
\bigskip

Distillation uses the Pauli pad $X^xZ^z$, while the outputs of the copies carry the pad $X^xT^t$. So before the outputs are used, the prover turns every pad $X^xT^t$ into a Pauli pad by applying a correction $T^\tau$ chosen by the verifier. This is done for every output qubit of every copy, real or trap, before the verifier reveals which copies are real. We call this step the \emph{Pauli-pad downgrade}. The protocol runs several instances of \Cref{proto:cut-and-choose}, for example one for each type of state that is prepared, and the verifier makes its decision only at the end.

\bigskip
\begin{breakablealgorithm}
    \caption{Cut-and-Choose with Pauli-Pad Downgrade}
    \label{proto:cut-and-choose-pauli-downgrade}
    \textbf{Inputs}: The inputs of $J$ runs of \Cref{proto:cut-and-choose}.\\
    \textbf{Protocol Steps:}
    \begin{enumerate}
        \item For $j=1,\ldots,J$, the parties run steps~1 and~2 of \Cref{proto:cut-and-choose} with the inputs of run $j$. Verifier keeps all final keys, all flags and the positions of the real copies secret.
        \item For every output qubit of every copy, with key $(x,t)$, Verifier sends the correction
        \[
            \tau\equiv -(-1)^{x}t \pmod 4,\qquad \tau\in\{0,1,2,3\}.
        \]
        \item Prover applies $T^{\tau}$ to the qubit, and Verifier computes the new key
        \[
            z=\frac{t+(-1)^{x}\tau}{4}\pmod 2.
        \]
        \item Verifier reveals which copies are real, and which of their outputs are used for distillation. Verifier rejects if some trap copy has rejected, and accepts otherwise.
    \end{enumerate}
\end{breakablealgorithm}
\bigskip

\subsection{Security Analysis}
\label{sec:cut_and_choose_security}

As before, we denote $T=\abs{V_{comp}}$ and $m=\abs{V_{out}}$, so the protocol has $Tn$ rounds in total. A prover strategy is as in \Cref{def:real-copy-unitary-charact-adv}, now with $Tn$ rounds. In each round, the prover's unitary may act on all qubits it holds, from all copies, and on its auxiliary system, and depend on all instructions so far. Since the prover does not know which copies are traps, the strategy depends neither on $\cT$ nor on the trap colors. Applying \Cref{def:recursive_adv} to the edges of all $n$ copies gives the description of the adversary with $A_0=\identity$, and operators $A_{\mathbf a,\mathbf z}^\delta$ for $\delta\in\mathbb Z_8^{Tn}$, where $\mathbf a,\mathbf z\in\{0,1\}^{Tn}$. We write $\mathbf a=(\mathbf a_1,\ldots,\mathbf a_n)$, where $\mathbf a_i\in\{0,1\}^T$ belongs to copy $i$, and similarly for $\mathbf z$. Each operator $A_{\mathbf a,\mathbf z}^\delta$ acts jointly on the output qubits of all copies and on the auxiliary system, and it does not depend on $\cT$, the trap colors or the keys.

As for a single copy, the final state is a mixture of terms, one for each $(\mathbf a,\mathbf z,\delta)$. In each term, every real copy $i$ holds, under its pad, the output of the circuit $C_{\mathbf a_i}$ of \Cref{eq:c_p_i}, which is the target circuit $C$ with an extra $X$ after the $k$-th teleportation whenever the $k$-th bit of $\mathbf a_i$ is $1$. In particular, $C_{\mathbf a_i}=C$ if $\mathbf a_i=0$. Every trap copy $i$ holds a maximally mixed state, and its flag depends only on $\mathbf a_i$, as in \Cref{thm:trap_adversary}. The operator $A_{\mathbf a,\mathbf z}^\delta$ acts outside all pads.

\begin{theorem}[Characterization of the Cut-and-Choose State]
\label{thm:cut-and-choose-joint-output}
Let $C$ be the target circuit on $m$ qubits and let $\cA$ be a prover strategy. After all copies, before the verifier combines the flags of the trap copies, the joint state of the prover and the verifier is
\begin{equation}
\label{eq:all-copies-joint-state}
    \rho_{pre}=\sum_{\mathbf a,\mathbf z}\E_\delta\E_{\cT}\E_{x,t}\,
    A_{\mathbf a,\mathbf z}^\delta\left[\bigotimes_{i=1}^n \rho_i^P
    \otimes\dyad{aux}\right](A_{\mathbf a,\mathbf z}^\delta)^\dagger
    \otimes\bigotimes_{i=1}^n \rho_i^V,
\end{equation}
where $\rho_i^P$ is the prover's state of copy $i$ and $\rho_i^V$ is the verifier's register for copy $i$:
\begin{align}
    \rho_i^P&=
    \begin{cases}
        X^{x_i}T^{t_i}C_{\mathbf a_i}\dyad{+^m}C_{\mathbf a_i}^\dagger(X^{x_i}T^{t_i})^\dagger,&i\notin\cT,\\
        \identity/2^m,&i\in\cT,
    \end{cases}
    \label{eq:all-copies-p-system-ith}\\
    \rho_i^V&=
    \begin{cases}
        \dyad{x_i,t_i},&i\notin\cT,\\
        \sigma_{\acc}(\mathbf a_i),&i\in\cT.
    \end{cases}
    \label{eq:all-copies-ver-system-ith}
\end{align}
Here $\delta$, the trap set $\cT$ and the keys $(x_i,t_i)$ of the real copies are uniform and independent.
\end{theorem}

\begin{proof}
We go through the copies one by one. For copy $r+1$, the operator obtained from the first $r$ copies plays the role of $A_0$ in \Cref{def:real-copy-unitary-charact-adv}, and the qubits of all other copies are part of the auxiliary system. So \Cref{lemma:mbqc_adversary} (for a real copy) or \Cref{claim:trap-state-edges} with $\ell=\abs{E}$ (for a trap copy) applies to copy $r+1$. We keep the trap colors $d_i$ until the end.

To keep the notation short, we collect the Paulis and instructions of the first $r$ copies in one index $\omega_r:=(\mathbf a_{\le r},\mathbf z_{\le r},\delta_{\le r})$, where $\mathbf a_{\le r}=(\mathbf a_1,\ldots,\mathbf a_r)$, and similarly for $\mathbf z_{\le r}$ and $\delta_{\le r}$. We write $A_{\omega_r}:=A_{\mathbf a_{\le r},\mathbf z_{\le r}}^{\delta_{\le r}}$, and $\sum_{\omega_r}$ for the sum over $(\mathbf a_{\le r},\mathbf z_{\le r})$ together with the uniform average over $\delta_{\le r}$. After the first $r$ copies, the joint state is
\begin{equation}
\label{eq:cut-and-choose-joint-state-inductive}
    \rho_r=\sum_{\omega_r}\E_{\cT,d,x,t}\,
    A_{\omega_r}\left[\bigotimes_{i=1}^n \rho_{i,r}^P\otimes\dyad{aux}\right]A_{\omega_r}^\dagger
    \otimes\bigotimes_{i=1}^n \rho_{i,r}^V,
\end{equation}
where the average over $(x,t)$ is over the keys that the verifier still holds. A copy $i\le r$ that is finished contributes $\rho_{i,r}^P=\rho_i^P$, with $\rho_{i,r}^V=\dyad{d_i,\flag(\mathbf a_i,d_i)}$ for a trap copy and $\rho_{i,r}^V=\rho_i^V$ for a real copy. A copy $i>r$ that has not started contributes its padded input $\rho_{i,r}^P=X^{x_i}T^{t_i}\dyad{\nu_1(d_i)}(X^{x_i}T^{t_i})^\dagger$ for a trap copy, or $X^{x_i}T^{t_i}\dyad{+}^{\otimes\abs{V}}(X^{x_i}T^{t_i})^\dagger$ for a real copy, together with its keys in $\rho_{i,r}^V$.

For $r=0$, this is the input of all copies, with $A_{\omega_0}=\identity$ for the empty index $\omega_0$. Going from $r$ to $r+1$ is one application of \Cref{lemma:mbqc_adversary} or \Cref{claim:trap-state-edges}, as explained above. These results hold when the copy is entangled with other registers, which are carried along unchanged, so we obtain a single operator $A_{\omega_{r+1}}$ for all copies. For $r=n$ we discard the colors. The trap outputs are $\identity/2^m$ for either color, and $\E_{d_i}\dyad{\flag(\mathbf a_i,d_i)}=\sigma_{\acc}(\mathbf a_i)$, which gives \Cref{eq:all-copies-joint-state}.
\end{proof}

The trap set stays uniformly random even if we condition on a fixed $(\mathbf a,\mathbf z,\delta)$. Indeed, after averaging the keys, every real copy is also $\identity/2^m$, so the term of $(\mathbf a,\mathbf z,\delta)$ in \Cref{eq:all-copies-joint-state} has weight
\[
    \operatorname{Tr}\left[
    A_{\mathbf a,\mathbf z}^\delta\left(\frac{\identity}{2^{mn}}\otimes\dyad{aux}\right)
    (A_{\mathbf a,\mathbf z}^\delta)^\dagger\right],
\]
which depends neither on $\cT$ nor on the colors. These weights sum to $1$ by \Cref{lem:real-copy-carried-normalization}.

By \Cref{lemma:mbqc_adversary}, a real copy $i$ can only have a plaintext-level attack if $\mathbf a_i\neq0$, and by \Cref{thm:trap_adversary}, a trap copy $i$ with $\mathbf a_i\neq0$ rejects with probability at least $1/2$. So we only need to count the copies with $\mathbf a_i\neq0$. For this we fix a parameter $\beta\in(0,1)$, which is chosen in \Cref{thm:MBQC-output}.

\begin{definition}[High-Weight and Low-Weight Pauli Attacks]
\label{def:high_weight_beta}
For $\mathbf a=(\mathbf a_1,\ldots,\mathbf a_n)\in\{0,1\}^{Tn}$, let
\[
    w(\mathbf a):=\abs{\set{i\in[n]:\mathbf a_i\neq0}}
\]
be the number of copies whose Pauli attack contains an $X$ or a $Y$. We call $(\mathbf a,\mathbf z)$ \emph{high-weight} if $w(\mathbf a)>\beta n$, and \emph{low-weight} otherwise.
\end{definition}

\begin{lemma}[Rejection of High-Weight Attacks]
\label{lem:high-weight-rejected}
Let $\alpha=1/2$ and $h=\beta n$, and fix a high-weight term $(\mathbf a,\mathbf z,\delta)$ of \Cref{eq:all-copies-joint-state}. Then the probability that the verifier accepts in \Cref{proto:cut-and-choose}, given this term, is
\begin{equation}
    \Pr\left[\acc\mid \mathbf a,\mathbf z,\delta\right]\leq 2e^{-h/16}.
    \label{eq:high-weight-acceptance}
\end{equation}
In particular, this bound is $\negl[\secp]$ if $h=\omega(\log\secp)$.
\end{lemma}
\begin{proof}
Let $w=w(\mathbf a)>h$, and let $Y$ be the number of copies with $\mathbf a_i\neq0$ in the trap set. Since the trap set is uniform even given $(\mathbf a,\mathbf z,\delta)$, $Y$ is hypergeometric with mean $w/2>h/2$. By the Chernoff bound, which also holds for sampling without replacement,
\[
    \Pr\left[Y<h/4\right]\leq\Pr\left[Y<w/4\right]
    \leq e^{-w/16}\leq e^{-h/16}.
\]
The trap colors are independent, so by \Cref{thm:trap_adversary} each of these $Y$ trap copies rejects with probability at least $1/2$, independently of the others. Hence
\[
    \Pr\left[\acc\mid \mathbf a,\mathbf z,\delta\right]
    \leq
    \Pr\left[Y<h/4\right]+2^{-h/4}
    \leq
    e^{-h/16}+2^{-h/4}\leq2e^{-h/16}.
\]
\end{proof}

For example, one can take $\beta n=n^{0.1}$. Then, up to a negligible error, every accepting term has at most $\lfloor\beta n\rfloor$ real copies with a plaintext-level attack.

The output of the real copies then has the following form, and it will be the input of distillation.

\begin{definition}[Good distillable form]
\label{def:good_subspace}
Let $N$ and $k$ be positive integers, and let $\ket{\psi_\pi}$ be a $q$-qubit state that may depend on a secret parameter $\pi$, such as the permutation of the trap code. A state $\rho_{RV}$ on $N$ registers $R=R_1\cdots R_N$ of $q$ qubits each and the verifier's keys is in the set $\Good_k(\psi_\pi)$ if
\begin{equation}
    \rho_{RV}
    =\sum_{\kappa\in\cI}p_\kappa
    \E_{\substack{x\in\set{0,1}^{qN}\\t\in\mathbb Z_8^{qN}}}
    \dyad{\gamma_{\kappa,\pi,x,t}}_R\otimes\dyad{x,t}_{V},
    \label{eq:good-distillable-form}
\end{equation}
where $\ket{\gamma_{\kappa,\pi,x,t}}:=X^xT^tA_{pt,\kappa,S_\kappa}(\pi)\ket{\psi_\pi}^{\otimes N}$, the index set $\cI$ is finite, the weights $p_\kappa\ge0$ satisfy $\sum_{\kappa\in\cI}p_\kappa=1$, and for every $\kappa$ there are a set $S_\kappa\subseteq[N]$ of at most $k$ copies and unitaries $A_{pt,\kappa,i}(\pi)$ on $R_i$ such that
\begin{equation}
    A_{pt,\kappa,S_\kappa}(\pi) := \parens{\bigotimes_{i\in S_\kappa}A_{pt,\kappa,i}(\pi)} \otimes\identity_{R_{[N]\setminus S_\kappa}}.
    \label{eq:good-copywise-plaintext-attack}
\end{equation}
We call $S_\kappa$ the \emph{bad support} of $\kappa$.
\end{definition}

The bound $\abs{S_\kappa}\le k$ holds for every $\kappa$ separately. The definition only describes the state under the pad. A ciphertext-level attack may still act jointly on all copies and on the prover's auxiliary system.

\begin{theorem}[Output State of Cut-and-Choose]
\label{thm:MBQC-output}
Let $\alpha=1/2$ and $\beta\in(0,1)$ with $\beta n=\omega(\log\secp)$, and let $N=n/2$ and $k=\lfloor\beta n\rfloor$. Suppose that the target circuit $C_\pi$ has the output $\ket{\psi_\pi}=C_\pi\ket{+^q}$ on $q$ qubits, where $\pi$ is secret. If $\pi$ is random, $\E_\pi$ below is over the verifier's distribution, and otherwise it can be omitted. Let $\sigma$ be the final state of \Cref{proto:cut-and-choose}, with the verifier's flag and the keys of the real copies, and without the trap colors and the keys of the trap outputs. Then there is a state
\begin{equation}
    \sigma^*=\sigma^*_{\acc}+\sigma^*_{\rej},
    \label{eq:good-decomp}
\end{equation}
where $\sigma^*_{\rej}$ has the flag $\rej$, such that
\begin{equation}
    \frac12\norm{\sigma-\sigma^*}_1\leq
    \negl[\secp],
    \label{eq:mbqc-complete-output-distance}
\end{equation}
and
\begin{equation}
    \sigma^*_{\acc}
    =
    \E_{\pi}\sum_{\kappa\in\cI_{\acc}}
    \E_{\substack{x\in\set{0,1}^{qN}\\t\in\mathbb Z_8^{qN}}}
    \dyad{\phi_{\kappa,\pi,x,t}}
    \otimes\dyad{\acc},
    \label{eq:good-decomp-accepted}
\end{equation}
\begin{equation}
    \ket{\phi_{\kappa,\pi,x,t}}
    =
    A_{ct,\kappa}
    \left[
        X^xT^tA_{pt,\kappa,S_\kappa}(\pi)
        \ket{\psi_\pi}^{\otimes N}
        \otimes\ket{aux}
    \right]
    \otimes\ket{x,t,\pi}_{V}.
    \label{eq:mbqc-accepted-component}
\end{equation}
For every $\kappa$, the bad support satisfies $\abs{S_\kappa}\leq k$, and $A_{pt,\kappa,S_\kappa}(\pi)$ has the form in \Cref{eq:good-copywise-plaintext-attack}. The operator $A_{ct,\kappa}$ has norm at most $1$ and does not depend on $(\pi,x,t)$. It may act jointly on all $N$ output copies and on the prover's auxiliary system, which contains the outputs of the trap copies.
\end{theorem}
\begin{proof}
By \Cref{thm:cut-and-choose-joint-output}, $\sigma$ is a mixture over $\delta$, $\cT$, the colors and $(\mathbf a,\mathbf z)$. We write each trap output $\identity/2^q$ as the uniform mixture of the basis states $X^u\ket{0^q}$, and collect $\delta$, $\cT$, the colors, $(\mathbf a,\mathbf z)$ and these $u$ in one index $\kappa$. Consider an accepting term $\kappa$.

By \Cref{lemma:mbqc_adversary}, the real copy $i$ has the plaintext-level attack $C_{\mathbf a_i,\pi}C_\pi^\dagger$, where $C_{\mathbf a_i,\pi}$ is the circuit $C_{\mathbf a_i}$ for the target $C_\pi$. Together, these give the product in \Cref{eq:good-copywise-plaintext-attack}. We number the real copies $1,\ldots,N$ in increasing order, using the map $r_{\cT}:[n]\setminus\cT\to[N]$, and let
\begin{equation}
    S_\kappa
    =
    \set{r_{\cT}(i):i\notin\cT,\ \mathbf a_i\neq0}.
    \label{eq:mbqc-component-bad-support}
\end{equation}
If $r_{\cT}(i)\notin S_\kappa$, then $\mathbf a_i=0$ and the plaintext-level attack on copy $i$ is the identity.

The operator $A_{\mathbf a,\mathbf z}^\delta$ does not depend on $\pi$ or the keys. We absorb into it the square roots of the probabilities of $\delta$, $\cT$, the colors and $u$, the preparation of $X^u\ket{0^q}$, and the renumbering of the registers. This gives $A_{ct,\kappa}$, which does not depend on $(\pi,x,t)$. By \Cref{lem:real-copy-carried-normalization}, $\sum_{\kappa}A_{ct,\kappa}^\dagger A_{ct,\kappa}\leq\identity$, so every $A_{ct,\kappa}$ has norm at most $1$.

If $(\mathbf a,\mathbf z)$ is low-weight, then $\abs{S_\kappa}\leq w(\mathbf a)\leq k$, so every accepting low-weight term has the form of \Cref{eq:good-decomp-accepted}. Rejecting terms go into $\sigma^*_{\rej}$.

It remains to remove the accepting high-weight terms. By \Cref{lem:high-weight-rejected}, every high-weight $(\mathbf a,\mathbf z,\delta)$ is accepted with probability at most $2e^{-\beta n/16}$. Since the weights of all terms sum to at most $1$, the accepting high-weight terms have total weight at most $2e^{-\beta n/16}$. We obtain $\sigma^*$ from $\sigma$ by replacing each of them by a fixed rejecting state of the same weight, which changes the trace distance by at most this total weight. This proves \Cref{eq:mbqc-complete-output-distance}.
\end{proof}

\subsection{Pauli-Pad Downgrade for Trap-Code Outputs}
\label{sec:pauli-pad-downgrade}

Recall the Pauli-pad downgrade of \Cref{proto:cut-and-choose-pauli-downgrade}. Up to a global phase, we have the identity
\begin{equation}
    T^\tau X^xT^t
    =
    X^x T^{t+(-1)^x\tau}
    =
    X^xZ^z,
\end{equation}
since $t+(-1)^x\tau$ is divisible by $4$ by the choice of $\tau$. The map $(x,t)\mapsto(x,z,\tau)$ is a bijection from $\set{0,1}\times\mathbb Z_8$ to $\set{0,1}\times\set{0,1}\times\set{0,1,2,3}$, with inverse
\begin{equation}
    t\equiv -(-1)^x\tau+4z \pmod 8 .
\end{equation}
So if $(x,t)$ is uniform, then $(x,z,\tau)$ is uniform, and the public correction $\tau$ is independent of the new key $(x,z)$.

The correction only changes the ciphertext-level attack. If the output of a real copy is
\[
    \ket{\psi_{out}(\mathbf a,\mathbf z,x,t,\delta)}
    =
    A_{ct,\mathbf a,\mathbf z}^{\delta}
    \left[
        X^xT^t
        A_{pt,\mathbf a,\mathbf z}^{\delta} C\ket{+^{m}}
        \otimes \ket{aux}
    \right]
\]
as in \Cref{lemma:mbqc_adversary}, then after the correction it is
\begin{equation}\label{eq:pt-ct_attack2}
    T^\tau\ket{\psi_{out}(\mathbf a,\mathbf z,x,t,\delta)}
    =
    A_{ct,\mathbf a,\mathbf z}^{\delta,\tau}
    \left[
        X^x Z^z
        A_{pt,\mathbf a,\mathbf z}^{\delta} C\ket{+^{m}}
        \otimes \ket{aux}
    \right],
\end{equation}
where $A_{ct,\mathbf a,\mathbf z}^{\delta,\tau}:=T^\tau A_{ct,\mathbf a,\mathbf z}^{\delta} T^{-\tau}$ and $T^\tau$ applies the corrections to all output qubits.

\begin{corollary}[Output State after the Downgrade]
\label{cor:downgrade-output}
\Cref{thm:MBQC-output} also holds for \Cref{proto:cut-and-choose-pauli-downgrade}, with the Pauli pad $X^xZ^z$ instead of $X^xT^t$, and with the corrections $\tau$ added to the index $\kappa$ of the terms. For the $J$ runs, with parameters $h_j=\beta n_j$ for $j=1,\ldots,J$, the error is at most $\sum_{j=1}^J2e^{-h_j/16}$.
\end{corollary}
\begin{proof}
By \Cref{eq:pt-ct_attack2}, the correction leaves the bad supports $S_\kappa$ and the plaintext-level attacks $A_{pt,\kappa,S_\kappa}(\pi)$ unchanged. If the prover deviates in this step, its operation is the honest $T^\tau$ followed by a unitary $B^\tau$, and the ciphertext-level attack becomes $B^\tau T^\tau A_{ct,\kappa}T^{-\tau}$. This still does not depend on $\pi$ or on the new keys.

For the trap copies, we apply the change of variables $(x,t)\mapsto(x,z,\tau)$ to the keys of the trap outputs before we discard them, using \Cref{claim:trap-state-edges}. The trap flag still depends only on $\mathbf a_i$ and the color, and averaging the new Pauli keys of the trap outputs again gives $\identity/2^m$. The same operator $B^\tau T^\tau(\cdot)T^{-\tau}$ is applied for every secret and every $(\mathbf a,\mathbf z)$, so the weight of every term is unchanged, and the proof of \Cref{lem:high-weight-rejected} gives the same bound. Removing the accepting high-weight terms as in the proof of \Cref{thm:MBQC-output} proves the claim for one run. The $J$ runs share one operator, and a union bound over the runs gives the total error. Public operations after the verifier's announcement in step~4 are part of the ciphertext-level attack.
\end{proof}

A real copy may also have outputs that distillation does not use. Under the pad, these outputs may still be entangled with the used ones through the plaintext-level attack. Once the verifier deletes their keys, they can be moved into the prover's auxiliary system, as follows.

\begin{lemma}[Removing Unused Outputs]\label{lem:unused-output-refinements}
Suppose that the output of an honest real copy consists of a register $R$, which is used for distillation, and a register $W$, which is not, in the state $\ket{\psi_\pi}_R\otimes\ket\chi_W$, where $\ket\chi_W$ does not depend on $\pi$. Let $U(\pi)$ be a plaintext-level attack on $RW$, or more generally an operator on $RW$ with $U(\pi)^\dagger U(\pi)\leq\identity$. If the verifier deletes the Pauli keys of $W$, then $W$ becomes maximally mixed and can be included in the prover's auxiliary system, and $U(\pi)$ is replaced by the map on $R$ with the Kraus operators
\begin{equation}
    L_{\gamma}(\pi) :=(\identity_R\otimes\bra\gamma_W)U(\pi)(\identity_R\otimes\ket\chi_W),
    \qquad
    \sum_\gamma L_{\gamma}(\pi)^\dagger L_{\gamma}(\pi) \leq\identity_R,
    \label{eq:unused-output-kraus}
\end{equation}
where $\{\ket\gamma\}$ is an orthonormal basis of $W$, with equality when $U(\pi)$ is unitary. For several copies these maps act copy by copy, so the bad support does not change.
\end{lemma}

\begin{proof}
Averaging over a uniformly random Pauli pad on $W$ gives, for every operator $Y$ on $RW$,
\[
    \E_{P_W}(\identity_R\otimes P_W)Y(\identity_R\otimes P_W^\dagger)
    =\operatorname{Tr}_W(Y)\otimes\frac{\identity_W}{\dim W}.
\]
We apply this to $Y=U(\pi)(\rho_R\otimes\dyad\chi_W)U(\pi)^\dagger$. Writing the partial trace in the basis $\{\ket\gamma\}$ gives the Kraus operators in \Cref{eq:unused-output-kraus}, and their sum is $(\identity_R\otimes\bra\chi_W)U(\pi)^\dagger U(\pi)(\identity_R\otimes\ket\chi_W)\leq\identity_R$, with equality when $U(\pi)$ is unitary, since $\langle\chi|\chi\rangle=1$. The identity holds for every operator $Y$, so the same replacement applies to a cross operator $Y=U(\pi)(\rho_R\otimes\dyad\chi_W)U'(\pi)^\dagger$ of two such operators, with the operators $L_\gamma(\pi)$ of $U$ on the left and those of $U'$ on the right. The identity also holds with other registers present, so the ciphertext-level attack is not affected. For several copies, we take tensor products over the copies.
\end{proof}

\section{Distillation of Trap-Encoded EPR Pairs, Hadamard Magic States and Ancillas}
\label{sec:distillation}

In this section we show how to distill trap-code ciphertexts. The prover holds the ciphertexts and applies the distillation circuits, while the verifier keeps the keys, updates them, and checks the prover's measurement outcomes. The ciphertexts come from the MBQC stage of \Cref{sec:upfront-mbqc-resource-preparation}. By \Cref{thm:MBQC-output} and \Cref{cor:downgrade-output}, a few of them may carry a plaintext-level attack, and a ciphertext-level attack may act on all of them (\Cref{def:attack-levels}). The prover may also deviate during distillation. We show that, if the verifier accepts, distillation removes the plaintext-level attacks, so that only a ciphertext-level attack remains, which is handled later by the trap code.

The protocol needs several fixed states that the prover cannot be trusted to prepare: the ancillas $\ket{0}$ and $\ket+$, EPR pairs $\ket{\EPR}$, Hadamard magic states $\ket{H}=(I\otimes H)\ket{\EPR}$, the gadget pairs of \Cref{sec:garden-hose-gadgets}, and the $\ket{\ccz}$ states of \Cref{sec:ccz_and_universal}. For simplicity we call all of them \emph{magic states}, although all of them except $\ket{\ccz}$ are stabilizer states. This section distills $\ket0$, $\ket+$, $\ket\EPR$ and $\ket H$. We refer to $\ket0$, $\ket\EPR$ and $\ket H$ by
\begin{equation}
    M\in\set{0,\EPR,H},
    \label{eq:magic-state-label}
\end{equation}
and write $\ket{M}$ for the corresponding state on $\mssize$ qubits, so $\mssize=1$ for $M=0$ and $\mssize=2$ for $M\in\set{\EPR,H}$.

\subsection{Construction Overview}
\label{sec:distillation-overview}

We call a copy \emph{plaintext-bad} if it carries a plaintext-level attack under its pad, and \emph{plaintext-good} otherwise. After the MBQC stage, all but a few copies are plaintext-good, and one ciphertext-level attack may act on all copies and on the prover's memory (\Cref{thm:MBQC-output} and \Cref{cor:downgrade-output}). Unlike in earlier work on authenticated magic states in secure two-party and multiparty quantum computation~\cite{DNS10,DNS12,DGJ+20}, a plaintext-bad copy is not necessarily a correct authentication codeword, so the prover can also deviate during distillation.

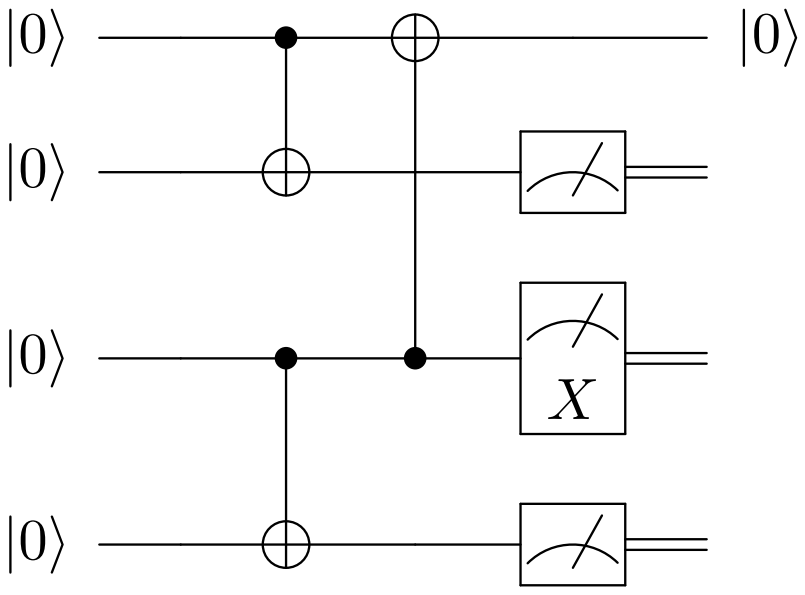
\begin{figure}[H]
   \centering
\[
\begin{array}{c}
    \Qcircuit @C=1.4em @R=1.2em {
    \lstick{\ket0} & \qw & \ctrl{1} & \targ  & \qw & \rstick{\ket0}\qw \\
    \lstick{\ket0} & \qw & \targ & \qw & \meter & \cw \\
    \lstick{\ket0} & \qw & \ctrl{1} & \ctrl{-2}&\meterB{X} & \cw \\
    \lstick{\ket0} & \qw & \targ & \qw &\meter & \cw \\
    }
\end{array}
\]
    \caption{The 4-to-1 distillation circuit for $\ket0$. The first copy is kept, and the other three are measured.}
    \label{fig:distill-overview-bare}
\end{figure}

The basic step is a 4-to-1 block (\Cref{fig:distill-overview-bare}). For $\ket0$, it applies the circuit $C_{dist}$ of three CNOTs, keeps the first copy, measures copies $2$ and $4$ in the computational basis and copy $3$ in the Hadamard basis, and checks that copies $2$ and $4$ give the outcome $0$. Since $C_{dist}\ket{0^4}=\ket{0^4}$, honest inputs pass. If one input is wrong, an error that reaches the first copy also reaches a checked copy, so the block either rejects or keeps $\ket0$. Applying $C_{dist}$ to both halves gives $(C_{dist}\otimes C_{dist})\ket{\EPR}^{\otimes4}=\ket{\EPR}^{\otimes4}$, and a change of basis gives the circuit for $\ket H$. The circuits are transversal for the trap code, and the verifier checks the traps, the code and the decoded outcomes (\Cref{sec:distillation-protocols}). Repeating the block in a tree of depth $\ell$ turns $4^\ell$ copies into one. Since a block removes the attack on one plaintext-bad input, its output can be plaintext-bad only if at least two of its four inputs are. Going up the tree, a plaintext-bad root therefore needs at least $2^\ell$ plaintext-bad leaves, which is more than the MBQC stage leaves, except with negligible probability, if the depth is large enough.

To see why one plaintext-bad input is removed even if the prover deviates, write a ciphertext as $X^xZ^z\ket{\widetilde\psi_\pi}$, where $\ket{\widetilde\psi_\pi}$ is the encoding before the pad (\Cref{def:plaintext-trap-encoding}). Four copies of $\ket0$, of which copy $i$ is plaintext-bad, have the form
\begin{equation}
    A_{ct}
    X^xZ^z
    A_{pt}(\pi)
    \ket{\widetilde{0}_\pi}^{\otimes 4},
    \label{eq:distillation-overview-attack-form}
\end{equation}
where $A_{pt}(\pi)$ acts on copy $i$, and $A_{ct}$ on all copies and the prover's memory. With $C:=C_{dist}^{\otimes 3\lambda}$,
\begin{align}
    C
    A_{ct}
    X^xZ^z
    A_{pt}(\pi)
    \ket{\widetilde{0}_\pi}^{\otimes 4}
    &=
    A'_{ct}
    C
    X^{x}Z^{z}
    A_{pt}(\pi)
    \ket{\widetilde{0}_\pi}^{\otimes 4}
    \label{eq:distillation-overview-commute-atk}\\
    &=
    A'_{ct}
    X^{x'}Z^{z'}
    C
    A_{pt}(\pi)
    \ket{\widetilde{0}_\pi}^{\otimes 4}
    \label{eq:distillation-overview-commute-otp}\\
    &\mapsto
    \parens{B_Q\otimes Q}
    \parens{X^{x'_1}Z^{z'_1}\otimes I}
    C
    A_{pt}(\pi)
    \ket{\widetilde{0}_\pi}^{\otimes 4}.
    \label{eq:distillation-overview-one-bad-component}
\end{align}

\begin{figure}[H]
   \centering
\[
\begin{array}{c}
    \Qcircuit @C=1.15em @R=1.2em {
    \lstick{\ket{\widetilde{0}_\pi}} & \qw & \ctrl{1} & \targ  & \qw & \qw &\rstick{\text{kept}}\qw \\
    \lstick{\ket{\widetilde{0}_\pi}} & \qw & \targ & \qw & \gate{Q_2} & \meter &\rstick{\text{checked}}\cw \\
    \lstick{\ket{\widetilde{0}_\pi}} & \gate{A_{pt}} & \ctrl{1} & \ctrl{-2}& \gate{Q_3} &\meterB{X} &\rstick{\text{checked}}\cw \\
    \lstick{\ket{\widetilde{0}_\pi}} & \qw & \targ & \qw & \gate{Q_4} &\meter &\rstick{\text{checked}}\cw \\
    }
\end{array}
\]
    \caption{The circuit of \Cref{eq:distillation-overview-one-bad-component}, with the plaintext-level attack on copy $3$. The pad and the operator $B_Q$ of the first copy are not shown.}
    \label{fig:distill-attack-flow}
\end{figure}
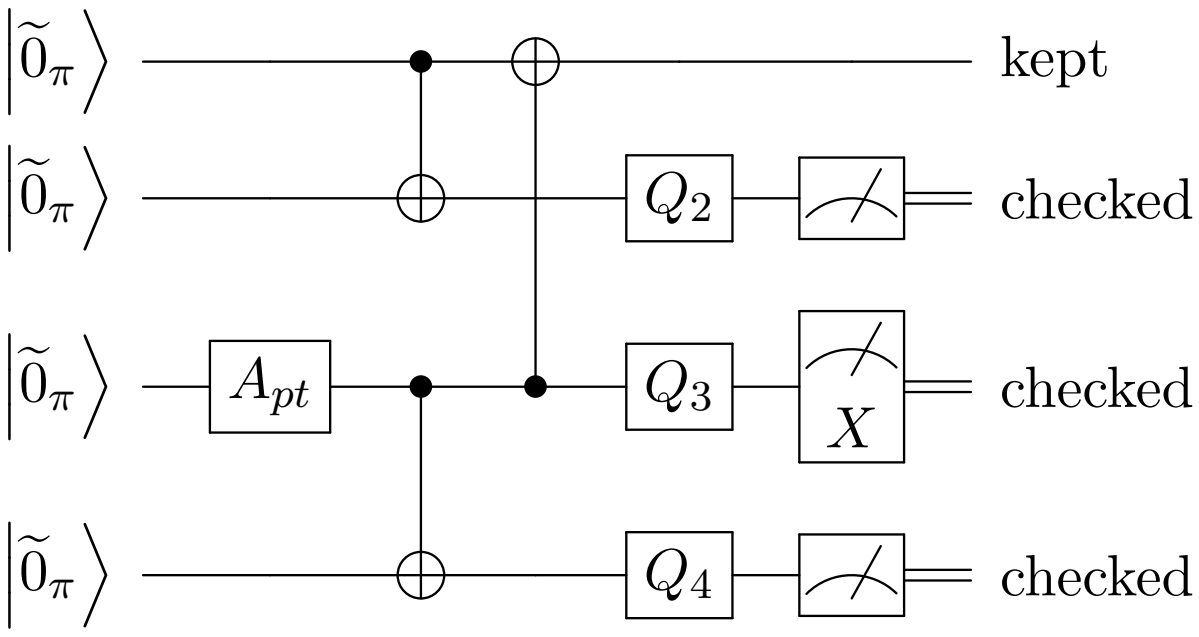

First, the ciphertext-level attack, together with any deviation during the circuit, is moved after the honest circuit. Second, the pad is moved through $C$, which only changes the keys. Third, the verifier removes the pads of the measured copies, and averaging over their keys, which is a Pauli twirl, leaves one Pauli $Q=Q_2\otimes Q_3\otimes Q_4$ on them, with an operator $B_Q$ on the first copy and the prover's memory (\Cref{lem:twirling-during-distillation} and \Cref{fig:distill-attack-flow}).

Now follow one Pauli term $X^aZ^b$ of $A_{pt}(\pi)$. For $i=3$, the circuit maps $X_3^a$ to $X_1^aX_3^aX_4^a$ and leaves $Z_3^b$ on copy $3$. If copy $4$ is accepted, $X^a$ equals the $X$ part of $Q_4$ up to a stabilizer of the encoding (\Cref{lem:stabilizer-support-check}), so the first copy is
\begin{equation}
    X^{x'_1}Z^{z'_1}P_{\out}\ket{\widetilde{0}_\pi},
    \label{eq:distillation-overview-one-bad-output}
\end{equation}
where $P_{\out}$ is the $X$ part of $Q_4$. In general, $P_{\out}=P_{\out}(i,Q)$ depends only on $i$ and $Q$ (\Cref{sec:distillation-circuit-propagation} and \Cref{def:one-bad-input-reduction}), and the same holds for the whole operator $A_{pt}(\pi)$ (\Cref{thm:collapse-superposed-attack}). Since $P_{\out}$ commutes with the pad up to a phase, $B_QP_{\out}$ is a ciphertext-level attack, so the plaintext-level attack is removed (\Cref{lem:one-bad-input-reduction}). With two or more plaintext-bad inputs, the output carries a plaintext-level attack on one copy at most (\Cref{lem:multi-bad-4-to-1}), and the counting argument above shows that the root is plaintext-good if fewer than $2^\ell$ leaves are plaintext-bad (\Cref{thm:iterative-distill-soundness}).

\Cref{sec:distillation-protocols} and \Cref{sec:distillation-circuit-propagation} give the protocols and the propagation property, \Cref{sec:distillation-adv-model} and \Cref{sec:distillation-magic-state-codes} the attacker model and the stabilizer description of the checks, and \Cref{sec:4-1_distill}, \Cref{sec:4-to-1-other-cases} and \Cref{sec:iterative_distil} the soundness proofs.

\subsection{Distillation Protocols}
\label{sec:distillation-protocols}

\subsubsection{4-to-1 Distillation}

The building block is the 4-to-1 distillation protocol, which takes four trap-code ciphertexts of the same magic state $\ket{M}$, keeps the first one, and measures and checks the other three.

\begin{definition}[4-to-1 distillation circuits]
\label{def:four-to-one-distillation-circuits}
Define the circuits
\begin{align}
    C_{dist}
    &:=
    \CNOT_{31}\CNOT_{12}\CNOT_{34},
    \label{eq:c-dist}\\
    \overline{C}_{dist}
    &:=
    \CNOT_{13}\CNOT_{21}\CNOT_{43}.
    \label{eq:c-dist-bar}
\end{align}
Then the distillation circuit $C_M$ for the magic state $\ket{M}$ is defined as:
\begin{align}
    C_0
    &:=
    C_{dist},
    \label{eq:c-dist-0}\\
    C_{\EPR}
    &:=
    C_{dist}\otimes C_{dist},
    \label{eq:c-dist-Phi}\\
    C_{H}
    &:=
    C_{dist}\otimes \overline{C}_{dist}.
    \label{eq:c-dist-H}
\end{align}
\end{definition}

We write $C_M^{\otimes3\lambda}$ for $C_M$ applied transversally: at each of the $3\lambda$ positions of a trap-code block, $C_M$ acts on the qubits at this position in the four copies. After the prover applies it, the first copy is kept and copies $2,3,4$ are measured. The measurement bases are determined by the stabilizer generators of $\ket{M}$, as follows.

A measurement basis on $N$ qubits is a string $\mathbf p=(p_1,\ldots,p_N)\in\set{\sfX,\sfZ}^N$, and measuring in the basis $\mathbf p$ means measuring qubit $i$ in the eigenbasis of $p_i$. The \emph{complement} $\overline{\mathbf p}$ of $\mathbf p$ is obtained by exchanging $\sfX$ and $\sfZ$ in every coordinate.\label{def:complementary-basis-pattern}

\begin{definition}[Logical magic-state stabilizers and measurement bases]
\label{def:logical-magic-state-stabilizers}
For $M\in\set{0,\EPR,H}$, the stabilizer generators of $\ket{M}$ are the tuples
\begin{align}
    \Gamma_0
    &:=
    \parens{Z},
    \\
    \Gamma_{\EPR}
    &:=
    \parens{Z\otimes Z,\; X\otimes X},
    \\
    \Gamma_H
    &:=
    \parens{Z\otimes X,\; X\otimes Z},
    \label{eq:logical-magic-state-stabilizers}
\end{align}
and we write $\Gamma_M(k)$ for the $k$-th entry. Let
\[
    \mathbf b_0:=\sfZ,
    \qquad
    \mathbf b_{\EPR}:=\sfZ\sfZ,
    \qquad
    \mathbf b_H:=\sfZ\sfX
\]
be the bases in which the first generator $\Gamma_M(1)$ can be checked. Copy $j\in\set{2,3,4}$ is measured in the basis
\begin{equation}
    \distbasis{M}{j}
    :=
    \begin{cases}
        \mathbf b_M & j\in\set{2,4},\\
        \overline{\mathbf b_M} & j=3.
    \end{cases}
    \label{eq:dist-measurement-bases}
\end{equation}
\end{definition}

For $M\in\set{\EPR,H}$, the complementary basis $\overline{\mathbf b_M}$ is the basis of the second generator $\Gamma_M(2)$, so copy $3$ checks this generator. For $M=0$ there is only one generator, so copy $3$ has no logical check. An outcome is accepted if its basis vector is a $+1$ eigenvector of the generator checked in that basis.

\begin{definition}[Accepted outcomes of 4-to-1 distillation]
\label{def:four-to-one-measurement-supports}
Let $\operatorname{Supp}_{M,j}$ be the set of decoded logical outcomes that are accepted on copy $j$. We write computational-basis outcomes as $\mathtt{0},\mathtt{1}$ and Hadamard-basis outcomes as $\mathtt{+},\mathtt{-}$. The accepted outcomes for copies $2$ and $3$ are
\begin{equation}
\begin{array}{c|cc}
    M & \operatorname{Supp}_{M,2} & \operatorname{Supp}_{M,3} \\
    \hline
    0 & \set{\mathtt{0}} & \set{\mathtt{+},\mathtt{-}} \\
    \EPR & \set{\mathtt{00},\mathtt{11}} & \set{\mathtt{++},\mathtt{--}} \\
    H & \set{\mathtt{0+},\mathtt{1-}} & \set{\mathtt{+0},\mathtt{-1}}
\end{array}
\label{eq:distillation-measurement-supports}
\end{equation}
and $\operatorname{Supp}_{M,4}:=\operatorname{Supp}_{M,2}$.
\end{definition}

We can now describe the 4-to-1 distillation protocol formally.

\bigskip
\begin{breakablealgorithm}
    \caption{4-to-1 Distillation Protocol}
    \label{alg:4-to-1-distill}
    \textbf{Inputs}:
    \begin{itemize}
        \item Both parties know the magic state $M\in\set{0,\EPR,H}$, on $\mssize$ qubits.
        \item Verifier holds the Pauli keys $x_1, \ldots, x_4, z_1, \ldots, z_4\in \set{0, 1}^{\mssize\cdot3\lambda}$ and the permutation $\pi\in\Sym(3\lambda)$.
        \item Prover holds four registers $R_1,\ldots,R_4$ of $\mssize\cdot3\lambda$ qubits each, whose honest state is $\bigotimes_{i=1}^4\TEnc_{\pi,x_i,z_i}(\ket M)$.
    \end{itemize}

    \textbf{Outputs}:
    \begin{itemize}
        \item On acceptance, Verifier outputs the updated key $(x_1',z_1')$ of the first copy, and Prover outputs the register $R_1$ of the first copy. In the honest case, $R_1$ is then the ciphertext $\TEnc_{\pi,x_1',z_1'}(\ket M)$. Otherwise, Verifier outputs $\rej$.
    \end{itemize}

\textbf{Protocol Steps:}
\begin{enumerate}
        \item Prover applies $C_M^{\otimes 3\lambda}$, measures every qubit of copy $j\in\set{2,3,4}$ in the basis given by $\distbasis{M}{j}$, and sends the outcomes $\tilde m_j=(\tilde m_{j,q})_{q\in[\mssize]}$ to Verifier.
        \item Verifier updates the keys by moving the pad through the Clifford: with $x=(x_1,\ldots,x_4)$ and $z=(z_1,\ldots,z_4)$, it computes $(x',z')$ from
        \begin{equation}
            X^{x'}Z^{z'}
            =
            C_M^{\otimes 3\lambda}
            X^xZ^z
            \parens{C_M^{\otimes 3\lambda}}^\dag.
            \label{eq:distillation-key-update}
        \end{equation}
        \item For each measured copy $j$ and logical register $q\in[\mssize]$, Verifier removes the pad, undoes the permutation and splits the result into
        \begin{equation}
            m_{j,q}
            :=
            \pi^{-1}\left(
                \unpad(x'_{j,q},z'_{j,q},\tilde m_{j,q})
            \right)
            =
            \parens{d_{j,q},t^0_{j,q},t^+_{j,q}},
            \label{eq:distillation-unpad-measurement}
        \end{equation}
        where $d_{j,q}$ are the outcomes of the data qubits and $t^0_{j,q}$, $t^+_{j,q}$ those of the $\ket{0}$-traps and the $\ket{+}$-traps.
        \item Verifier checks the traps:
        \begin{equation}
            \begin{aligned}
                t^0_{j,q} &=0^\lambda \quad\text{if }\parens{\distbasis{M}{j}}_q=\mathsf Z,\\
                t^+_{j,q} &=+^\lambda \quad\text{if }\parens{\distbasis{M}{j}}_q=\mathsf X.
            \end{aligned}
            \label{eq:distillation-trap-check}
        \end{equation}
        If a check fails, Verifier outputs $\rej$.
        \item Verifier decodes the data qubits in the measured basis:
        \begin{equation}
            a_{j,q}
            :=
            \qecc.\mathsf{Dec}^{(\distbasis{M}{j})_q}(d_{j,q}).
            \label{eq:distillation-data-decode}
        \end{equation}
        The decoder corrects no errors and returns $\bot$ if the syndrome of $d_{j,q}$ is nonzero (\Cref{def:css-data-register-measurement-decoders}). If $a_{j,q}=\bot$ for some $j,q$, Verifier outputs $\rej$. Let $a_j=(a_{j,q})_{q\in[\mssize]}$. If
        \begin{equation}
            a_j\notin\operatorname{Supp}_{M,j}
            \quad
            \text{for some }j\in\set{2,3,4},
            \label{eq:distillation-acceptance-predicate}
        \end{equation}
        then Verifier outputs $\rej$.
        \item Otherwise, Verifier accepts and outputs the key $(x_1',z_1')$, and Prover outputs the register $R_1$.
    \end{enumerate}
\end{breakablealgorithm}
\bigskip

\begin{lemma}[Correctness of 4-to-1 distillation]
    \label{lem:four-to-one-distill-correctness}
    \label{sec:distillation-correctness}
    Fix $M\in\set{0,\EPR,H}$ and a permutation $\pi$. On honest trap-code ciphertexts, \Cref{alg:4-to-1-distill} accepts with probability $1$, and its output is an honest ciphertext of $\ket M$ under $\pi$ and the updated key.
\end{lemma}

\begin{proof}
This follows by stepping through the protocol. The trap code allows transversal CNOTs, and $C_M\ket{M}^{\otimes4}=\ket{M}^{\otimes4}$ (\Cref{sec:distillation-overview}), so the measured copies are honest ciphertexts of $\ket M$ under the updated keys. Their traps and data qubits pass the checks, and their decoded outcomes are eigenvalues $+1$ of the generators checked in their bases (\Cref{def:logical-magic-state-stabilizers}).
\end{proof}

\subsubsection{Iterative Distillation}
\label{sec:iterative-distillation-protocol}

One 4-to-1 block can only remove the error of one wrong input (\Cref{sec:distillation-overview}). The MBQC stage guarantees that only a few copies are plaintext-bad, but not where they are, so several of them may end up in the same block. We therefore apply the 4-to-1 block repeatedly, arranged in a \emph{tree}, as in magic-state distillation~\cite{BK05}.

The iterative protocol arranges $N=4^\ell$ initial ciphertexts as the leaves of a complete tree of depth $\ell$ in which every internal node has four children. The root is the empty string $\epsilon$, a node at depth $d$ is a string $v\in[4]^d$, its children are $v_1,v_2,v_3,v_4$, and the leaves are the strings in $[4]^\ell$. So every internal node, together with its four children, has the structure of one 4-to-1 block. To every node we assign a trap-code ciphertext of $\ket{M}$, held by the prover, and the verifier's current Pauli key for it. The block at node $v$ runs the 4-to-1 distillation protocol (\Cref{alg:4-to-1-distill}) on its children: $v_1$ is kept, and $v_2,v_3,v_4$ are measured and checked. All leaves of a tree use the same permutation $\pi$, and only the Pauli keys differ.

\bigskip
\begin{breakablealgorithm}
    \caption{Tree Distillation Protocol}
    \label{alg:iterative-distill}
    \textbf{Inputs}:
    \begin{itemize}
        \item Both parties know the magic state $M\in\set{0,\EPR,H}$ and the depth $\ell$.
        \item Verifier holds a permutation $\pi\in\Sym(3\lambda)$ and the Pauli keys of the leaves
        \begin{equation}
            \set{(x_u,z_u)}_{u\in[4]^\ell},
            \qquad
            x_u,z_u\in\set{0,1}^{\mssize\cdot 3\lambda}.
        \end{equation}
        \item Prover holds $N=4^\ell$ registers, one for each leaf $u\in[4]^\ell$, whose honest state is the corresponding trap-code ciphertexts of $\ket M$.
    \end{itemize}

    \textbf{Outputs}:

    \noindent On acceptance, Verifier outputs the final key $(x_\epsilon,z_\epsilon)$ and Prover outputs the ciphertext at the root. Otherwise, Verifier outputs $\rej$.

    \textbf{Protocol Steps:}
    \begin{enumerate}
        \item The ciphertext at leaf $u\in[4]^\ell$ is the input register $u$, with key $(x_u,z_u)$.
        \item For $d=\ell-1,\ell-2,\ldots,0$ and every node $v\in[4]^d$, run \Cref{alg:4-to-1-distill} for $M$ on the ciphertexts at $v_1,v_2,v_3,v_4$, in this order, with the verifier input being: $\pi,\quad x_{v_1},\ldots,x_{v_4},\quad z_{v_1},\ldots,z_{v_4}.$ If \Cref{alg:4-to-1-distill} outputs $\rej$, Verifier outputs $\rej$. Otherwise the output ciphertext is placed at node $v$, and Verifier sets $(x_v,z_v):=(x'_1,z'_1)$.
        \item If all blocks accept, Prover outputs the ciphertext at the root $\epsilon$ and Verifier outputs $(x_\epsilon,z_\epsilon)$.
    \end{enumerate}
\end{breakablealgorithm}
\bigskip

\begin{lemma}[Correctness of iterative distillation]
    \label{lem:iterative-distill-correctness}
    Fix $M\in\set{0,\EPR,H}$ and a depth $\ell$. If the inputs of \Cref{alg:iterative-distill} are honest trap-code ciphertexts of $\ket{M}$ under the leaf keys and $\pi$, then the honest prover is accepted with probability $1$, and the output is a ciphertext of $\ket{M}$ with some final key $(x_\epsilon,z_\epsilon)$ and permutation $\pi$.
\end{lemma}
\begin{proof}
    By \Cref{lem:four-to-one-distill-correctness}, every block at the bottom level accepts and leaves an honest ciphertext of $\ket{M}$ at its parent, with the correct key. So every parent looks like a fresh honest input for the next level, and we repeat this up to the root.
\end{proof}

So far we have considered $M\in\set{0,\EPR,H}$. The fourth state, $\ket+$,\label{sec:plus-distillation} is distilled by the protocol for $M=0$ with the $\sfX$ and $\sfZ$ bases exchanged, that is, with the circuit
\begin{equation}
    C_+
    :=
    \overline C_{dist}
    =
    H^{\otimes4}C_{dist}H^{\otimes4}
    \label{eq:c-dist-plus}
\end{equation}
and with the outcome $\mathtt+$ accepted on copies $2$ and $4$. Up to a Hadamard on every qubit, this is the protocol for $\ket0$ with the dual CSS code, whose encoding is $H^{\otimes\lambda}\qecenc(H\ket\psi)$. The Hadamards only exchange the two types of traps, which relabels $\pi$, so the whole analysis below carries over to $\ket+$.

\subsection{Propagation of Paulis through Distillation Circuits}
\label{sec:distillation-circuit-propagation}

The 4-to-1 block works because of the following property of $C_{dist}$, outlined in \Cref{sec:distillation-overview}: whenever a Pauli on one input copy reaches the surviving copy, it also reaches a copy measured in the complementary basis. An error that would change the output also changes the outcome of a checked copy, so either the block rejects, or the error is determined by the ciphertext-level attack on that copy (\Cref{lem:fixed-pauli-4-to-1}).

In the rest of this section, we fix the magic state $M$ and write $\mathbf b:=\mathbf b_M$ for the basis in which copies $2$ and $4$ are measured (\Cref{eq:dist-measurement-bases}), so copy $3$ is measured in the complementary basis $\overline{\mathbf b}$. On a whole trap-code copy, $\mathbf b$ means that every coordinate of logical register $q$ is measured in the basis $b_q$. Every Pauli splits into a part in the basis $\mathbf b$ and a part in the basis $\overline{\mathbf b}$, and the two parts propagate through the circuit separately.

\begin{definition}[Pauli restrictions]
\label{def:pauli-components-basis-pattern}
Let $\mathbf p\in\set{\mathsf X,\mathsf Z}^N$ be a measurement basis, and write a Pauli as $P=\omega X^xZ^z$. Its restriction to $\mathbf p$ is
\begin{equation}
    P_{\mathbf p}
    :=
    \bigotimes_{i=1}^N P_{i,\mathbf p},
    \qquad\text{where}\qquad
    P_{i,\mathbf p}
    :=
    \begin{cases}
        X^{x_i}, & p_i = \mathsf{X},\\
        Z^{z_i}, & p_i = \mathsf{Z}.
    \end{cases}
\end{equation}
\end{definition}

We call a Pauli $P=\omega\bigotimes_{i=1}^NP_i$ \emph{$\mathbf p$-diagonal} if $P_i\in\set{I,p_i}$ for every $i$, that is, if it is diagonal in the eigenbasis of a measurement in the basis $\mathbf p$.\label{def:typed-pauli-operators} So $P_{\mathbf p}$ is $\mathbf p$-diagonal and $P_{\overline{\mathbf p}}$ is $\overline{\mathbf p}$-diagonal. Every Pauli $P$ on one copy is, up to a global phase,
\begin{equation}
    P
    =
    P_{\overline{\mathbf b}}
    \,
    P_{\mathbf b} .
    \label{eq:copy-pauli-splitting}
\end{equation}

For an operator $K$ on one copy, we write $K_i$ for $K$ on copy $i$ and the identity on the other three copies. Conjugating each single-qubit Pauli by $C_{dist}$ gives
\begin{equation}
    \begin{array}{c|cccc}
        i & 1 & 2 & 3 & 4 \\
        \hline
        C_{dist}X_iC_{dist}^\dagger
        & X_1X_2 & X_2 & X_1X_3X_4 & X_4 \\
        C_{dist}Z_iC_{dist}^\dagger
        & Z_1Z_3 & Z_1Z_2Z_3 & Z_3 & Z_3Z_4
    \end{array}.
    \label{eq:single-qubit-propagation-table}
\end{equation}

We write $\mathsf{Prop}(i)$ and $\mathsf{Prop}'(i)$ for the sets of copies in the $X$ row and in the $Z$ row of column $i$ of this table, that is, the copies to which an $X$ and a $Z$ on copy $i$ propagate.\label{def:single-qubit-pauli-propagation-sets}\label{eq:pauli-propagation-sets} For example, $\mathsf{Prop}(3)=\set{1,3,4}$ and $\mathsf{Prop}'(3)=\set{3}$.

For the circuit $C_M$, the part in the basis $\overline{\mathbf b}$ propagates as an $X$, and the part in the basis $\mathbf b$ propagates as a $Z$. Indeed, the circuit and the two restrictions act coordinate by coordinate, so for every input copy $i$ and every Pauli $K$ on one plaintext copy, up to a global phase,
\begin{align}
    C_M^{\otimes3\lambda}
    \parens{K_{\overline{\mathbf b}}}_i
    \parens{C_M^{\otimes3\lambda}}^\dagger
    &=
    \prod_{j\in\mathsf{Prop}(i)}
    \parens{K_{\overline{\mathbf b}}}_j,
    \label{eq:x-like-magic-state-component-propagation}\\
    C_M^{\otimes3\lambda}
    \parens{K_{\mathbf b}}_i
    \parens{C_M^{\otimes3\lambda}}^\dagger
    &=
    \prod_{j\in\mathsf{Prop}'(i)}
    \parens{K_{\mathbf b}}_j.
    \label{eq:z-like-magic-state-component-propagation}
\end{align}

\begin{lemma}[Errors on the surviving copy are checked]
\label{lem:x-like-magic-state-component-propagation}
\label{lem:z-like-magic-state-component-propagation}
Let $K$ be a Pauli on one plaintext copy, applied to input copy $i\in[4]$ before $C_M^{\otimes3\lambda}$.
\begin{enumerate}
    \item The part $K_{\overline{\mathbf b}}$ reaches the surviving copy $1$ exactly when $i\in\set{1,3}$, and then it also reaches copy $2$ if $i=1$, and copy $4$ if $i=3$.
    \item The part $K_{\mathbf b}$ reaches the surviving copy $1$ exactly when $i\in\set{1,2}$, and then it also reaches copy $3$.
\end{enumerate}
Since copies $2$ and $4$ are measured in $\mathbf b$ and copy $3$ in $\overline{\mathbf b}$, every part of $K$ that reaches the surviving copy also reaches a copy measured in the complementary basis.
\end{lemma}
\begin{proof}
By \Cref{eq:x-like-magic-state-component-propagation} and \Cref{eq:z-like-magic-state-component-propagation}, the two parts reach the copies in $\mathsf{Prop}(i)$ and $\mathsf{Prop}'(i)$. By \Cref{eq:single-qubit-propagation-table}, $1\in\mathsf{Prop}(i)$ exactly when $i\in\set{1,3}$, with $\mathsf{Prop}(1)=\set{1,2}$ and $\mathsf{Prop}(3)=\set{1,3,4}$, and $1\in\mathsf{Prop}'(i)$ exactly when $i\in\set{1,2}$, with $\mathsf{Prop}'(1)=\set{1,3}$ and $\mathsf{Prop}'(2)=\set{1,2,3}$.
\end{proof}

\subsection{Attacker Model and Iterative Twirling}
\label{sec:distillation-adv-model}

By \Cref{thm:MBQC-output} and \Cref{cor:downgrade-output}, the output of the MBQC stage is negligibly close to a mixture of \emph{factorizable} terms: under a Pauli pad, a few bad copies carry plaintext-level attacks that act copy by copy, and outside the pad a ciphertext-level attack may act on all copies. We first describe this form, which distillation keeps, and then the prover's deviations during distillation.

\subsubsection{Factorizable Distillation Invariant}

\begin{definition}[Factorizable attack map]
    \label{def:factorizable-attack-map}
    Let $R_1,\ldots,R_N$ be registers held by the prover, let $S\subseteq[N]$ be a non-empty set of registers, which will be the plaintext-bad copies (\Cref{sec:distillation-overview}), and let $R_{aux}$ be the prover's auxiliary register. Write $\bar S=[N]\setminus S$. For every $i\in S$, let $A_{pt,i}$ be an operator acting on $R_i$, and let
    \begin{equation}
        A_{pt,S}
        :=
        \parens{\bigotimes_{i\in S}A_{pt,i}}
        \otimes\identity_{R_{\bar S}}.
        \label{eq:copywise-plaintext-attack}
    \end{equation}
    Let $A_{ct}$ be an operator acting on $R_1,\ldots,R_N$ and $R_{aux}$. For a key $(x,z)$, let
    \begin{equation}
        B_{x,z}
        :=
        A_{ct}\parens{\parens{X^xZ^zA_{pt,S}}\otimes\identity_{R_{aux}}}.
    \end{equation}
    The \emph{factorizable attack map} with \emph{bad support} $S$ is the completely positive, trace non-increasing map
    \begin{equation}
        \cE^*\parens{\rho\otimes\dyad{x,z}_{V}}
        =
        B_{x,z}\rho B_{x,z}^\dagger\otimes\dyad{x,z}_{V}.
        \label{eq:factorizable-attack-map}
    \end{equation}
\end{definition}

\begin{definition}[Ciphertext-level attack map]
    \label{def:ciphertext-level-attack-map}
    Let $R_1,\ldots,R_N$ and $R_{aux}$ be as above, and let $A_{ct}$ be an operator acting on these registers. For a key $(x,z)$, let $B^{ct}_{x,z}:=A_{ct}\parens{X^xZ^z\otimes\identity_{R_{aux}}}$. The \emph{ciphertext-level attack map} is
    \begin{equation}
        \cE^*_{ct}\parens{\rho\otimes\dyad{x,z}_{V}}
        =
        B^{ct}_{x,z}\rho \parens{B^{ct}_{x,z}}^\dagger\otimes\dyad{x,z}_{V}.
        \label{eq:ciphertext-level-attack-map}
    \end{equation}
\end{definition}

So the plaintext-level attack $A_{pt,S}$ acts under the pad, copy by copy on the bad registers, while the ciphertext-level attack $A_{ct}$ acts outside the pad and may act on all registers, including the prover's auxiliary register. In particular, the ciphertexts may be entangled even though the plaintext-level attack is a product.

Each map describes one term of a decomposition of the prover's attack. We prove security for each term and combine the terms by linearity. During distillation, the bad terms are factorizable and the good terms are ciphertext-level. We show below that a block with at most one bad input outputs a ciphertext-level term, and a block with at least two bad inputs outputs another factorizable term.

\begin{definition}[Distillation invariant form]
    \label{def:distillation-invariant}
    \label{eq:distillation-invariant-form}
    Let $\ket{\widetilde{M}_\pi}$ be a trap-encoded magic state as in \Cref{def:plaintext-trap-encoding}, let $R=R_1\cdots R_N$ be $N$ copy registers, and fix a normalized auxiliary state $\ket{aux}$. Write
    \[
        \Phi_{\pi,x,z}
        :=
        \dyad{\widetilde{M}_\pi}^{\otimes N}
        \otimes\dyad{aux}
        \otimes\dyad{x,z}_{V}
    \]
    for $N$ ideal copies with the pad key $(x,z)$. A joint state of the verifier and the prover has the \emph{distillation invariant form} if it is a finite sum $\sum_{\kappa}\rho_\kappa$ of terms of the following two types, where $\pi\in\Sym(3\lambda)$ and $x,z\in\set{0,1}^{\mssize\cdot3\lambda N}$ are uniform and independent.
    \begin{enumerate}
        \item A \emph{bad} term has the form
        \[
            \rho_\kappa=\sum_{\alpha\in\cI_{pt}}
            \E_{\pi,x,z}
            \sqparen{
                \cE^*_{\kappa,\alpha,\pi}
                \parens{\Phi_{\pi,x,z}}
                \otimes\dyad{\pi}
            },
        \]
        where $\cE^*_{\kappa,\alpha,\pi}$ is the factorizable attack map of an operator $A_{ct,\kappa}$ and of plaintext-level operators $A_{pt,\kappa,\alpha,S_\kappa}(\pi)$ on a non-empty set $S_\kappa$ of bad copies. These plaintext-level operators form a family indexed by $\alpha\in\cI_{pt}$, which satisfies, for every $\pi$,
        \begin{equation}
            \sum_{\alpha\in\cI_{pt}}
            A_{pt,\kappa,\alpha,S_\kappa}(\pi)^\dagger
            A_{pt,\kappa,\alpha,S_\kappa}(\pi)
            \leq
            \identity.
            \label{eq:plaintext-instrument-condition}
        \end{equation}
        \item A \emph{good} term has the form
        \[
            \rho_\kappa=\E_{\pi,x,z}
            \sqparen{
                p_\kappa(\pi)\,
                \cE^*_{ct,\kappa}
                \parens{\Phi_{\pi,x,z}}
                \otimes\dyad{\pi}
            },
        \]
        where $\cE^*_{ct,\kappa}$ is the ciphertext-level attack map of an operator $A_{ct,\kappa}$, and $p_\kappa(\pi)\in[0,1]$ is a weight.
    \end{enumerate}
    In both cases, $A_{ct,\kappa}$ and $S_\kappa$ depend neither on $\pi$ nor on the keys. We write $\cI_{ct}^{\mathrm{bad}}$ and $\cI_{ct}^{\mathrm{good}}$ for the sets of indices $\kappa$ of bad and good terms, and $\cI_{ct}:=\cI_{ct}^{\mathrm{bad}}\mathbin{\dot\cup}\cI_{ct}^{\mathrm{good}}$.
\end{definition}

In a bad term, one ciphertext-level operator acts on a whole family of plaintext-level operators, indexed by $\alpha$. When a measurement during distillation splits a plaintext-level operator according to its outcome, the outcome is added to $\alpha$. Once all bad copies of a term are removed, its plaintext-level operators lead to the same plaintext-good state, and we combine them into the weight $p_\kappa(\pi)$.

The terms must also be normalized together. We always require that
\begin{equation}
    \mu_\kappa:=\Tr\parens{A_{ct,\kappa}\Omega_R A_{ct,\kappa}^\dagger},
    \qquad
    \Omega_R:=\frac{\identity_R}{\dim R}\otimes\dyad{aux},
    \label{eq:ciphertext-reference-budget}
\end{equation}
satisfy
\begin{equation}
    \sum_{\kappa\in\cI_{ct}}\mu_\kappa\leq1.
    \label{eq:ciphertext-instrument-condition}
\end{equation}
Averaging the pads, a bad term has weight
\begin{equation}
    \ell_\kappa(\pi)
    =\mu_\kappa
      \sum_\alpha
      \norm{A_{pt,\kappa,\alpha,S_\kappa}(\pi)
      \ket{\widetilde M_\pi}^{\otimes N}}^2
    \leq\mu_\kappa,
    \label{eq:distillation-live-mass-budget}
\end{equation}
and a good term has weight $p_\kappa(\pi)\mu_\kappa\leq\mu_\kappa$. So the terms together form a subnormalized state, even when acceptance biases $\pi$. We use this scalar condition rather than the operator inequality $\sum_\kappa A_{ct,\kappa}^\dagger A_{ct,\kappa}\le\identity$, because absorbing a Pauli that depends on the term into $A_{ct,\kappa}$ preserves $\mu_\kappa$ but not the operator inequality.

The inputs of the distillation come from the MBQC stage. The next lemma shows that they have the distillation invariant form of \Cref{def:distillation-invariant}, satisfy the normalization condition \Cref{eq:ciphertext-instrument-condition}, and have only a few plaintext-bad copies in every bad term.

\begin{lemma}[MBQC output satisfies distillation invariant form]
    \label{thm:good-subspace-restate-distill}
    Let $\ket{\psi_\pi}$ be the output of one honest real copy in \Cref{proto:cut-and-choose-pauli-downgrade}, and let $\sigma$ be the final state of this protocol. Then $\sigma$ is negligibly close to a state $\sigma^*$,
    \begin{equation}
        \frac12\norm{\sigma-\sigma^*}_1\leq\negl[\secp],
        \label{eq:mbqc-to-invariant-complete-output-distance}
    \end{equation}
    whose accepting part $\sigma^*_{\acc}$, given by $\sigma^*=\sigma^*_{\acc}\otimes\dyad{\acc}+\sigma^*_{\rej}\otimes\dyad{\rej}$ with the verifier's decision in the last register, has the distillation invariant form of \Cref{def:distillation-invariant} with the ideal copy $\ket{\psi_\pi}$, satisfies \Cref{eq:ciphertext-instrument-condition}, and in which every bad term has at most $\mbqchighweight\mbqcreps$ bad copies:
    \begin{equation}
        \abs{S_\kappa}\leq\mbqchighweight\mbqcreps.
        \label{eq:mbqc-initial-bad-support-bound}
    \end{equation}
    Here $\mbqcreps$ is the number of copies in the Cut-and-Choose \Cref{proto:cut-and-choose} and $\mbqchighweight$ is the threshold of \Cref{def:high_weight_beta}.
\end{lemma}
\begin{proof}
    Let $\sigma_0$ be the final state before the downgrade, so that $\sigma$ is obtained by applying the downgrade to $\sigma_0$. Applying the same downgrade to the state that \Cref{thm:MBQC-output} gives for $\sigma_0$ does not increase the trace distance, so \Cref{eq:mbqc-complete-output-distance} gives \Cref{eq:mbqc-to-invariant-complete-output-distance}, and rejection stays rejection. For a good term we set $S_\kappa=\emptyset$.

    For every term $\kappa$ of \Cref{eq:good-decomp-accepted} with $S_\kappa\neq\emptyset$, we take one plaintext index, $\cI_{pt}=\set{0}$, with
    \begin{equation}
        A_{pt,\kappa,0,S_\kappa}(\pi)
        =
        A_{pt,\kappa,S_\kappa}(\pi).
        \label{eq:mbqc-singleton-plaintext-index}
    \end{equation}
    This is the product in \Cref{eq:good-copywise-plaintext-attack}, its support satisfies \Cref{eq:mbqc-initial-bad-support-bound}, and its factors are unitary, so \Cref{eq:plaintext-instrument-condition} holds with equality. If $S_\kappa=\emptyset$, the term is ciphertext-level. If unused outputs are removed after the downgrade, we use the Kraus operators of \Cref{lem:unused-output-refinements}, which sum to the identity.

    It remains to show $\sum_\kappa A_{ct,\kappa}^\dagger A_{ct,\kappa}\le\identity$, which gives \Cref{eq:ciphertext-instrument-condition} after taking the trace against $\Omega_R$. Before the downgrade, this follows from \Cref{lem:real-copy-carried-normalization} for the operators of \Cref{thm:cut-and-choose-joint-output}, into which we absorb, as in the proof of \Cref{thm:MBQC-output}, the square roots of the probabilities of $\delta$, the trap set, the colors and the trap outputs, which do not depend on $\pi$. Keeping only the accepting low-weight terms, with indices in a set $\cI_{ct}^0$, only decreases the sum:
    \begin{equation}
        \sum_{\kappa\in\cI_{ct}^0}
        A_{ct,\kappa}^\dagger A_{ct,\kappa}
        \leq
        \identity.
        \label{eq:mbqc-ciphertext-instrument-before-downgrade}
    \end{equation}
    The downgrade replaces each operator by
    \begin{equation}
        \widehat A_{ct,(\kappa,\tau)} = \frac{1}{\sqrt{\abs{\Theta}}} B^\tau T^\tau A_{ct,\kappa}T^{-\tau},
        \label{eq:mbqc-downgraded-ciphertext-operator}
    \end{equation}
    with the uniform correction $\tau$ in the set $\Theta$ and the unitary operation $B^\tau$ of the prover in the proof of \Cref{cor:downgrade-output}, and it leaves the plaintext-level operator unchanged by \Cref{eq:pt-ct_attack2}. So the operators $\widehat A_{ct,(\kappa,\tau)}$ do not depend on $\pi$, and
    \begin{equation}
        \sum_{\kappa,\tau}
        \widehat A_{ct,(\kappa,\tau)}^\dagger
        \widehat A_{ct,(\kappa,\tau)}
        =
        \E_\tau
        T^\tau
        \parens{
            \sum_{\kappa\in\cI_{ct}^0}
            A_{ct,\kappa}^\dagger A_{ct,\kappa}
        }
        T^{-\tau}
        \leq\identity.
        \label{eq:mbqc-ciphertext-instrument-after-downgrade}
    \end{equation}
    The terms $(\kappa,\tau)$ with $S_\kappa\neq\emptyset$ are the bad terms of \Cref{def:distillation-invariant}, and the others are its good terms, with $p_{(\kappa,\tau)}(\pi)=1$.

\end{proof}

\subsubsection{Twirling Attacks During Distillation}

In this subsection we describe the prover's deviations during distillation. We call one execution of the 4-to-1 distillation protocol (\Cref{alg:4-to-1-distill}), at one node of the distillation tree of \Cref{alg:iterative-distill}, a \emph{round}. In round $t$, the honest prover applies $C_M^{\otimes3\lambda}$ and measures the register $R_t$ of copies $2,3,4$. Let $T$ be the number of rounds.

As in \Cref{sec:ct-teleport-analysis}, the prover's operation in round $t$ is a unitary $U_t$ that keeps all of the prover's information in its auxiliary system, and the prover does not act on $R_t$ after the measurement. So we may assume that the prover sends $R_t$ to the verifier before the measurement, and that the verifier measures it, removes the pad and checks the outcome. The operation $U_t$ does not depend on the verifier's keys or permutation. As before, we may assume that the prover applies the honest Clifford first.

We expand the prover's operation in the Pauli basis of the measured register, round by round. A sequence $h=(P_1,\ldots,P_{t-1})$ of such Paulis is called a \emph{history}.

\begin{definition}[Twirled distillation adversary]
    \label{def:twirled-distillation-adversary}
    Fix a prover strategy $\{U_t\}_{t=1}^T$ and a term $\kappa$ of the input, with ciphertext-level operator $A_{ct,\kappa}$. Write $C_t$ for $C_M^{\otimes3\lambda}$ at the node of round $t$, with the identity on all other registers, and for an $r$-qubit register $R$ let
    \begin{equation}
        \mathsf{Pauli}(R):=\set{\identity,X,Y,Z}^{\otimes r}.
        \label{eq:paulis-on-register}
    \end{equation}
    Starting from $A_\emptyset:=A_{ct,\kappa}$ for the empty history, define the operators $A_h$ by
    \begin{equation}
        U_t C_t A_h C_t^\dagger
        =
        \sum_{P\in\mathsf{Pauli}(R_t)}
        P\otimes A_{(h,P)},
        \label{eq:recursive-distillation-pauli-decomposition}
    \end{equation}
    where $h$ has length $t-1$, $(h,P)$ is the history $h$ followed by $P$, and $A_{(h,P)}$ acts on the unmeasured registers and the auxiliary system. The term of a history $h=(P_1,\ldots,P_t)$ applies $P_s$ to $R_s$ under the pad before its measurement, for every $s\leq t$, and then the operator $A_{ct,\kappa}^{h}:=A_h$.
\end{definition}

\begin{lemma}[Equivalence of original and twirled adversary]
    \label{lem:twirling-during-distillation}
    For every term $\kappa$ and every prover strategy, the final state of the term is the sum, over all histories $h$, of the final states of the terms of \Cref{def:twirled-distillation-adversary}:
    \begin{equation}
        \rho_{\mathrm{out}}
        =
        \sum_{h}\rho_{\mathrm{out}}^{h}.
        \label{eq:twirled-distillation-equivalence}
    \end{equation}
    The operators $A_{ct,\kappa}^{h}$ depend neither on the plaintext index $\alpha$ nor on the keys or $\pi$.
\end{lemma}
Here a history of length $t<T$ describes the executions that first reject in round $t$, and a history of length $T$ also describes the accepting executions. At a fixed round, the index of the term becomes
\begin{equation}
    \kappa'=(\kappa,h).
    \label{eq:twirled-distillation-outer-index-update}
\end{equation}
\begin{proof}
    By applying Hadamards to the coordinates measured in the $\mathsf X$ basis, we may assume that the measured $m$-qubit register is measured in the basis $\mathsf Z^m$. The copy of the outcome that the prover keeps is included in $M=\sum_Q Q\otimes B_Q$. For every operator $\tau$ on the measured register and all other systems, and every decoded outcome $y$,
    \begin{align}
    &4^{-m}\sum_{a,b}
       (\bra{y\oplus a}\otimes I)M(X^aZ^b\otimes I)\tau
       (Z^bX^a\otimes I)M^\dagger(\ket{y\oplus a}\otimes I)
       \nonumber\\[-1mm]
    &\qquad=
       \sum_Q B_Q\bigl[(\bra y Q\otimes I)\tau
                    (Q^\dagger\ket y\otimes I)\bigr]B_Q^\dagger.
       \label{eq:distillation-retained-report-identity}
    \end{align}
    Indeed, move $X^aZ^b$ to the left through each $Q$. The bra becomes $\bra y$ up to a common phase, which cancels, and the remaining cross terms vanish since $4^{-m}\sum_{a,b}\chi_{a,b}(Q)\overline{\chi_{a,b}(Q')}=\mathbf1_{Q=Q'}$, where $\chi_{a,b}(Q)\in\{\pm1\}$ is defined by $QX^aZ^b=\chi_{a,b}(Q)X^aZ^bQ$.

    This holds for every $\tau$, also entangled with the prover's memory, and for all fixed keys of the remaining copies and secrets. The copy of the outcome that the prover keeps is part of the output of $B_Q$, and the verifier checks $y$ and then deletes it and its keys. Since the key update is a bijection, the remaining keys stay uniform, so the next round has the same form, and induction proves \Cref{eq:twirled-distillation-equivalence}. The recursion uses no plaintext-level data, so the operators $A_{ct,\kappa}^{h}$ depend neither on the plaintext index nor on the secrets.

\end{proof}

It remains to check that the terms stay normalized, even though a term may split into several terms at every round.

\begin{lemma}[Ciphertext normalization]
\label{lem:ciphertext-budget-propagation}
Consider a state of the distillation invariant form (\Cref{def:distillation-invariant}), and let $A_{ct,\kappa}$ be the ciphertext-level operator of its term $\kappa$. Suppose that the numbers $\mu_\kappa$ of \Cref{eq:ciphertext-reference-budget} satisfy $\sum_\kappa\mu_\kappa\leq1$. Then the numbers $\mu_\kappa$ of the new terms still satisfy this condition after each of the following steps:
\begin{enumerate}
    \item Prover applies the honest Clifford or any other trace non-increasing operation;
    \item A term is split into the terms of its Pauli expansion on a measured register, as in \Cref{eq:recursive-distillation-pauli-decomposition};
    \item The ciphertext-level operator $A_{ct,\kappa}$ of a term is replaced by $A_{ct,\kappa}P$, for a Pauli $P$ on the padded registers that may depend on $\kappa$.
\end{enumerate}
\end{lemma}

\begin{proof}
Fix a term $\kappa$, and let $U$ be the prover's operation, which keeps all of the prover's information in its memory. For the honest Clifford $C$, let $R_m$ be the register that is measured, $R'=R\setminus R_m$ and $d_m=\dim R_m$, and write
\[
    M=UCA_{ct,\kappa}C^\dagger
      =\sum_{Q\in\{I,X,Y,Z\}^{\otimes |R_m|}}
        Q_{R_m}\otimes B_{\kappa,Q},
    \qquad
    B_{\kappa,Q}:=\frac1{d_m}\operatorname{Tr}_{R_m}
    \left[(Q^\dagger\otimes I)M\right].
\]
Since $C$ preserves the maximally mixed state on $R$, the orthogonality of the Paulis gives
\begin{equation}
    \sum_Q\Tr\parens{B_{\kappa,Q}\Omega_{R'}B_{\kappa,Q}^\dagger}
    =\Tr\parens{M\Omega_R M^\dagger}
    \leq\mu_\kappa,
    \label{eq:partial-twirl-scalar-budget}
\end{equation}
with equality if $U$ is an isometry. Summing the outcomes of a trace non-increasing operation of the prover gives the same bound, and so does splitting a public record into its values. Each $B_{\kappa,Q}$ still has norm at most $1$, since the normalized partial trace does not increase the norm. Finally, for every Pauli $P$ on $R$,
\begin{equation}
    A_{ct,\kappa}P\Omega_RP^\dagger A_{ct,\kappa}^\dagger
    =A_{ct,\kappa}\Omega_RA_{ct,\kappa}^\dagger,
    \label{eq:pauli-absorption-scalar-budget}
\end{equation}
so replacing $A_{ct,\kappa}$ by $A_{ct,\kappa}P$ does not change $\mu_\kappa$. Summing over all terms proves the claim.
\end{proof}

\begin{corollary}[Larger normalization]
\label{cor:homogeneous-distillation-reference}
If $\sum_\kappa\mu_\kappa\leq B$ for some $B\geq0$, then the same steps preserve $\sum_\kappa\mu_\kappa\leq B$, and the trace of the state is at most $B$.
\end{corollary}
\begin{proof}
Apply \Cref{lem:ciphertext-budget-propagation} to $A_{ct,\kappa}/c_\kappa$, where $c_\kappa=\max\{1,\norm{A_{ct,\kappa}}\}$, and multiply the resulting terms by $c_\kappa^2$.
\end{proof}

In particular, the operators $A_{ct,\kappa}^h$ of \Cref{lem:twirling-during-distillation} satisfy \Cref{eq:ciphertext-instrument-condition} at every fixed round, by \Cref{eq:partial-twirl-scalar-budget}.

So in the soundness analysis below it is enough to fix one term, with its whole family of plaintext-level operators if it is bad, or its weight if it is good. Its final ciphertext-level attack acts outside the pad and is handled by the trap code, so it remains to show that accepted distillation removes the plaintext-level attacks.

\subsection{Stabilizer Description of the Checks}
\label{sec:distillation-magic-state-codes}

To show that accepted distillation removes the plaintext-level attacks, we describe the encoded magic states and the verifier's checks with stabilizers. A measured copy then passes the checks exactly when it lies in the codespace of the stabilizers that its measurement basis can check.

We denote by $\qecc$ the CSS code used in the trap code (\Cref{def:trap-code-convention}), with encoding map $\qecenc$. We work with the trap-code encoding after the permutation and before the Pauli pad. In this form, every encoded magic state is a stabilizer state.

\begin{definition}[Plaintext trap encoding]
\label{def:plaintext-trap-encoding}
Fix the permutation $\pi\in\Sym(3\lambda)$. For a one-qubit state $\ket{\psi}$, let
\begin{equation}
\label{eq:single-qubit-ptenc}
\ptenc_\pi(\ket{\psi})
=
\pi
\left(
\qecenc(\ket{\psi})
\otimes
\ket{0}^{\otimes \lambda}\otimes \ket{+}^{\otimes \lambda}
\right),
\end{equation}
and for an $m$-qubit state, apply this map to every qubit:
\begin{equation}
\label{eq:ptenc}
\ptenc_\pi^{\otimes m}(\ket{\psi})
=
\pi^{\otimes m}
\left(
\qecenc^{\otimes m}(\ket{\psi})
\otimes
\parens{\ket{0}^{\otimes \lambda}\otimes \ket{+}^{\otimes \lambda}}^{\otimes m}
\right).
\end{equation}
For a magic state $\ket{M}$ on $\mssize$ qubits, the encoded copy is
\begin{equation}
\label{eq:plaintext-encoded-magic-state}
    \ket{\widetilde{M}_\pi}
    :=
    \ptenc_\pi^{\otimes \mssize}(\ket{M}).
\end{equation}
\end{definition}

The states $\ket{0}$, $\ket{\EPR}$ and $\ket{H}$, and their encodings,\label{sec:trap-encoded-stabilizers} can be prepared by Clifford circuits, so they are stabilizer states. We write $\cS_\pi(M)$ for the stabilizer group of $\ket{\widetilde{M}_\pi}$, that is, the group of Paulis $P$ with $P\ket{\widetilde{M}_\pi}=\ket{\widetilde{M}_\pi}$, and $\langle\Gamma\rangle$ for the group generated by a set $\Gamma$ of Paulis. The measurements check generators of this group, so we fix a set of generators.

\begin{definition}[Generators of the trap code]
\label{def:trap-encoded-magic-state-stabilizers}
Let $\Gamma_{\qecc}^{X}$ and $\Gamma_{\qecc}^{Z}$ be $X$-type and $Z$-type check generators of $\qecc$. Before the permutation, the generators for the data qubits and for the two types of traps are
\begin{align*}
    \Gamma_D
    &:=
    \set{
        h\otimes I^{\otimes 2\lambda}:
        h\in\Gamma_{\qecc}^{X}\cup\Gamma_{\qecc}^{Z}
    },\\
    \Gamma_{T^0}
    &:=
    \set{
        I^{\otimes\lambda}\otimes Z_i\otimes I^{\otimes\lambda}:
        i\in[\lambda]
    },\\
    \Gamma_{T^+}
    &:=
    \set{
        I^{\otimes 2\lambda}\otimes X_i:
        i\in[\lambda]
    },
\end{align*}
where $Z_i$ and $X_i$ act on the $i$-th qubit of the trap register. Let
\begin{equation}
\label{eq:single-qubit-stabilizers}
    \tcgens
    :=
    \Gamma_D\cup\Gamma_{T^0}\cup\Gamma_{T^+},
\end{equation}
and for $n\ge 1$, let $\tcgens^n$ be the set of these generators on each of $n$ blocks:
\begin{equation}
    \tcgens^n
    :=
    \set{
        I^{\otimes 3\lambda(j-1)}
        \otimes h
        \otimes I^{\otimes 3\lambda(n-j)}
        :
        h\in\tcgens,\; j\in[n]
    } .
\end{equation}
For $g=\bigotimes_{j=1}^{\mssize} g_j$ with $g_j\in\set{I,X,Z}$, the encoded version of $g$ is
\begin{equation}
    g_L
    :=
    \bigotimes_{j=1}^{\mssize}
    \parens{g_j^{\otimes\lambda}\otimes I^{\otimes 2\lambda}}.
\end{equation}
\end{definition}

A measurement in a basis can only check the generators that are diagonal in this basis (\Cref{def:typed-pauli-operators}). For example, the mixed bases of \Cref{def:logical-magic-state-stabilizers} for $\ket H$ check its two generators $Z\otimes X$ and $X\otimes Z$. The measured copies of the 4-to-1 protocol use a basis $\mathbf p$ and its complement, so all generators are checked only if each of them is diagonal in one of the two.

\begin{definition}[Restriction and separability]
\label{def:basis-pauli-supports}
\label{def:visible-generators}
\label{def:basis-components-separability}
\label{def:separable-stabilizer-state}
\label{def:visible-trap-encoded-stabilizer-subgroups}
Let $\mathbf p\in\set{\mathsf X,\mathsf Z}^N$ be a measurement basis. The restriction of a set $\mathcal P$ of Paulis on $N$ qubits to $\mathbf p$ is
\begin{equation}
    \brestrict{\mathcal P}{\mathbf p}
    :=
    \set{
        P\in\mathcal P:
        P\text{ is }\mathbf p\text{-diagonal}
    }.
\end{equation}
The stabilizers checked by a measurement in a basis $\mathbf r\in\set{\mathsf X,\mathsf Z}^{3\lambda\mssize}$ form the subgroup $\cS_{\pi,\mathbf r}(M):=\brestrict{\cS_\pi(M)}{\mathbf r}$, since a product of $\mathbf r$-diagonal Paulis is $\mathbf r$-diagonal. A set $\Gamma$ of Pauli generators is \emph{$\mathbf p$-separable} if
\begin{equation}
\label{eq:basis-separability}
    \Gamma
    =
    \brestrict{\Gamma}{\mathbf p}\cup\brestrict{\Gamma}{\overline{\mathbf p}} ,
\end{equation}
and a stabilizer state is $\mathbf p$-separable if its stabilizer group has a $\mathbf p$-separable set of generators.
\end{definition}

So $\Gamma$ is $\mathbf p$-separable if and only if it is $\overline{\mathbf p}$-separable. For CSS codes, this is the usual split into $X$-type and $Z$-type generators, and for $\ket{H}$ the split is into the mixed types $\mathsf X\mathsf Z$ and $\mathsf Z\mathsf X$.

\begin{lemma}[Stabilizers of the encoded magic states]
\label{lem:trap-encoded-magic-state-codeword}
\label{lem:magic-state-stabilizer-separability}
\label{lem:magic-state-separability}
For $M\in\set{0,\EPR,H}$, let
\[
    \Gamma_\pi(M)
    :=
    \pi^{\otimes \mssize}
    \left(
        \tcgens^{\mssize}
        \cup
        \set{g_L: g\in\Gamma_M}
    \right),
\]
where we view the tuple $\Gamma_M$ as the set of its entries. Then
\begin{equation}
\label{eq:ptenc-stabilizer}
    \cS_\pi(M)
    =
    \langle \Gamma_\pi(M)\rangle ,
\end{equation}
and the generators $\Gamma_\pi(0)$, $\Gamma_\pi(\EPR)$ and $\Gamma_\pi(H)$ are separable for the bases $\mathsf X^{3\lambda}$, $\mathsf X^{3\lambda}\mathsf X^{3\lambda}$ and $\mathsf X^{3\lambda}\mathsf Z^{3\lambda}$, respectively, and for their complements.
\end{lemma}
\begin{proof}
Before the permutation, $\tcgens^{\mssize}$ fixes the code and the traps, and $\set{g_L:g\in\Gamma_M}$ fixes the encoded magic state. So these generators give a full-rank stabilizer group of the encoding, and conjugating by $\pi^{\otimes \mssize}$ gives $\cS_\pi(M)$. The code and trap generators are of pure $X$ or $Z$ type on each block, and the encoded logical generators have the types $Z$ for $M=0$, $ZZ$ and $XX$ for $M=\EPR$, and $ZX$ and $XZ$ for $M=H$. So every generator has the stated type or its complement, and the permutation acts within each block and preserves these types.
\end{proof}

We replace plaintext-level attacks by ciphertext-level ones only up to stabilizers of the encoded state.\label{sec:distillation-stabilizer-support-check}

For a Pauli subgroup $\cG\subseteq\bbP_N$ and Paulis $P,Q$ on $N$ qubits, we write
\begin{equation}
    P\sim_{\cG} Q
    \qquad\text{if}\qquad
    PQ=\omega G
    \text{ for some }G\in\cG\text{ and }\omega\in\set{\pm1,\pm i}.
    \label{eq:pauli-subgroup-stabilizer-equivalence}
\end{equation}
\label{def:stabilizer-equivalence}%

If $\cG$ stabilizes $\ket{\psi}$ and $P\sim_{\cG}Q$, then $P\ket{\psi}=Q\ket{\psi}$ up to a global phase. We use this as follows. If a measured copy is accepted, the part of the plaintext-level attack that reaches it equals, up to stabilizers, the part of the fixed ciphertext-level attack on that copy (\Cref{lem:stabilizer-support-check}). The conclusions for the two measured bases are then combined by \Cref{cor:two-basis-stabilizer-replacement}.

\begin{lemma}[Basis check for separable generators]
\label{lem:stabilizer-support-check}
Let $\Gamma$ be a full-rank set of commuting Pauli generators on $N$ qubits that is $\mathbf p$-separable for some $\mathbf p\in\set{\mathsf X,\mathsf Z}^N$, and let
\begin{equation}
    \cS_{\mathbf p} := \langle\brestrict{\Gamma}{\mathbf p}\rangle,
    \qquad
    \cS_{\overline{\mathbf p}} := \langle\brestrict{\Gamma}{\overline{\mathbf p}}\rangle .
\end{equation}
Let $P,Q$ be $\overline{\mathbf p}$-diagonal Paulis. If $PQ$ commutes with every element of $\cS_{\mathbf p}$, then $P\sim_{\cS_{\overline{\mathbf p}}} Q$.
\end{lemma}
\begin{proof}
By applying Hadamards to the qubits with $p_i=\mathsf X$, which preserves commutation and equality up to stabilizers, we may assume that $\mathbf p=\mathsf Z^N$. Then $\mathbf p$-diagonal Paulis are of $Z$ type and $\overline{\mathbf p}$-diagonal Paulis are of $X$ type. Let
\begin{align*}
    V
    &:=
    \set{
        v\in\mathbb F_2^N:
        \omega Z^v\in\cS_{\mathbf p}
        \text{ for some }\omega\in\set{\pm1,\pm i}
    },\\
    W
    &:=
    \set{
        w\in\mathbb F_2^N:
        \omega X^w\in\cS_{\overline{\mathbf p}}
        \text{ for some }\omega\in\set{\pm1,\pm i}
    }.
\end{align*}
Since $\Gamma$ is full-rank and $\mathbf p$-separable, $\dim V+\dim W=N$, and since the generators commute, $W\subseteq V^\perp$. Hence $W=V^\perp$. Since $P$ and $Q$ are $\overline{\mathbf p}$-diagonal, $PQ=\omega X^x$ for some $x\in\mathbb F_2^N$, and the commutation assumption says that $x\in V^\perp=W$. So $PQ=\omega' S$ for some $S\in\cS_{\overline{\mathbf p}}$ and some phase $\omega'$, that is, $P\sim_{\cS_{\overline{\mathbf p}}}Q$.
\end{proof}

\begin{lemma}[Combining the two bases]
\label{cor:two-basis-stabilizer-replacement}
Fix $M$, $\pi$ and a basis $\mathbf p$, and write $\cS:=\cS_\pi(M)$, $\cS_{\mathbf p}:=\cS_{\pi,\mathbf p}(M)$ and $\cS_{\overline{\mathbf p}}:=\cS_{\pi,\overline{\mathbf p}}(M)$. Let $L,Q,R$ be Paulis on one copy such that, in the notation of \Cref{def:stabilizer-equivalence},
\begin{equation}
    L_{\overline{\mathbf p}} \sim_{\cS_{\overline{\mathbf p}}} Q_{\overline{\mathbf p}}
    \qquad\text{and}\qquad
    L_{\mathbf p} \sim_{\cS_{\mathbf p}} R_{\mathbf p},
    \label{eq:two-basis-component-replacement}
\end{equation}
that is, the two parts of $L$ are equal to the corresponding parts of $Q$ and $R$ up to stabilizers. Then
\begin{equation}
    L\sim_{\cS} R_{\mathbf p}Q_{\overline{\mathbf p}} .
    \label{eq:two-basis-product-replacement}
\end{equation}
\end{lemma}
\begin{proof}
By assumption, $L_{\overline{\mathbf p}}Q_{\overline{\mathbf p}}$ and $L_{\mathbf p}R_{\mathbf p}$ are, up to phases, stabilizers in $\cS_{\overline{\mathbf p}}$ and in $\cS_{\mathbf p}$. Since $L=L_{\mathbf p}L_{\overline{\mathbf p}}$ up to a phase, and Paulis commute up to a phase, $LR_{\mathbf p}Q_{\overline{\mathbf p}}$ is, up to a phase, the product of these two stabilizers, which lies in $\cS$.
\end{proof}

\subsection{Soundness of 4-to-1 Distillation: At Most One Bad Copy}
\label{sec:4-1_distill}

We now prove the soundness of the main building block, the 4-to-1 distillation protocol, when at most one input is plaintext-bad: conditioned on acceptance, the output has only a ciphertext-level attack. We fix one term of \Cref{lem:twirling-during-distillation}, with a plaintext-bad input $i\in[4]$, its plaintext-level operator $A_{pt,i}(\pi)$ and a fixed Pauli $P^*$ on the measured copies $2,3,4$. A ciphertext-level attack on the surviving copy acts outside the pad and is part of the ciphertext-level attack of the output, so we leave it out. We first analyze each Pauli $L$ in the expansion of $A_{pt,i}(\pi)$, and then combine the terms.

For $M\in\set{0,\EPR,H}$, a permutation $\pi$ and a Pauli $L$ on one plaintext copy, write $L_i$ for $L$ applied to copy $i$. Before the measurement, the state is
\begin{equation}
    \ket{\psi_{\mathrm{dist}}^M(i,L,P^*)}
    :=
    \parens{\identity_1\otimes P^*}
    C_M^{\otimes 3\lambda}
    L_i
    \ket{\widetilde{M}_\pi}^{\otimes 4}.
    \label{def:accepted-output-component-one-block}
\end{equation}
The verifier's checks on the measured copies are the projection
\begin{equation}
    \Pi^{\pi,M}_{\acc}
    :=
    \bigotimes_{j=2}^4
    \Pi_{\cS_{\pi,\mathbf r_j}(M)},
    \qquad
    \mathbf r_j:=\parens{\distbasis{M}{j}}^{3\lambda},
\end{equation}
the accepted state is
\begin{equation}
    \ket{\psi_{\acc}^M(i,L,P^*)}
    :=
    \parens{\identity_1\otimes\Pi^{\pi,M}_{\acc}}
    \ket{\psi_{\mathrm{dist}}^M(i,L,P^*)},
\end{equation}
and the output on the surviving copy is
\begin{equation}
    \rho_{\out}^M(i,L,P^*)
    :=
    \Tr_{2,3,4}\!\left[
        \dyad{\psi_{\acc}^M(i,L,P^*)}
    \right].
\end{equation}

The projection $\Pi^{\pi,M}_{\acc}$ is exactly the verifier's test in \Cref{alg:4-to-1-distill}, since the stabilizers that are diagonal in the measurement bases are exactly the ones that can be checked from the outcomes (\Cref{def:visible-trap-encoded-stabilizer-subgroups}, \Cref{lem:trap-encoded-magic-state-codeword} and \Cref{lem:magic-state-stabilizer-separability}). For $M=0$, copy $3$ is measured in the Hadamard basis, in which $\ket0$ gives a uniformly random outcome, so only its traps and its code are checked.

We reduce the real attack to the following ciphertext-level attack, which is always accepted. We show that whenever the real attack is accepted, it leaves the same surviving copy as this ciphertext-level attack. So in the analysis we may replace the real attack by the ciphertext-level attack, which removes the plaintext-level attack and can only increase the acceptance probability.

\begin{definition}[One-bad-input reduction]
\label{def:one-bad-input-reduction}
Fix $M\in\set{0,\EPR,H}$, an input copy $i\in[4]$, and a Pauli $P^*=Q_2\otimes Q_3\otimes Q_4$ on the measured copies. With $\mathbf b=\mathbf b_M$ as in \Cref{sec:distillation-circuit-propagation}, let
\begin{equation}
    P_{\out}(i,P^*)
    :=
    \begin{cases}
        (Q_2)_{\overline{\mathbf b}}
        (Q_3)_{\mathbf b}, & i=1,\\
        (Q_3)_{\mathbf b}, & i=2,\\
        (Q_4)_{\overline{\mathbf b}}, & i=3,\\
        I, & i=4,
    \end{cases}
    \label{eq:one-bad-input-output-pauli}
\end{equation}
with the restrictions of \Cref{def:pauli-components-basis-pattern}. The adversary $\cR^*_{i,P^*}$ against one 4-to-1 block applies no plaintext-level attack, applies the circuit and the measurements honestly and reports the honest outcomes, and applies $P_{\out}(i,P^*)$ to the surviving copy.
\end{definition}

\Cref{lem:fixed-pauli-4-to-1} shows that the real attack and $\cR^*_{i,P^*}$ leave the same surviving copy when the plaintext-level attack is a fixed Pauli, and \Cref{lem:one-bad-input-reduction} extends this to a general plaintext-level operator.

\begin{lemma}[Reduction for a fixed Pauli]
    \label{lem:fixed-pauli-4-to-1}
    Fix $M\in\set{0,\EPR,H}$, a permutation $\pi$, an input copy $i\in[4]$, a plaintext Pauli $L$ on one copy, and a Pauli $P^*$ on the measured copies. The state $\ket{\psi_{\mathrm{dist}}^M(i,L,P^*)}$ is either rejected with certainty, or accepted, and then the output state on the surviving copy is the same as for $\cR^*_{i,P^*}$.
\end{lemma}
\begin{proof}
    Write $P^*=Q_2\otimes Q_3\otimes Q_4$, and split $L=L_{\overline{\mathbf b}}L_{\mathbf b}$ as in \Cref{eq:copy-pauli-splitting}. By \Cref{lem:x-like-magic-state-component-propagation}, a part $L_{\mathbf p}$, with $\mathbf p\in\set{\mathbf b,\overline{\mathbf b}}$, that reaches the surviving copy also reaches a copy $j$ measured in $\overline{\mathbf p}$, where it meets $(Q_j)_{\mathbf p}$, and a part that does not reach the surviving copy gives the missing factor in \Cref{eq:one-bad-input-output-pauli}. Acceptance of copy $j$ means that
    \begin{equation}
        L_{\mathbf p}
        (Q_j)_{\mathbf p}
        \ket{\widetilde{M}_\pi}
        \in
        \Codespace\!\left(
            \cS_{\pi,\overline{\mathbf p}}(M)
        \right),
    \end{equation}
    so the $\mathbf p$-diagonal Pauli $L_{\mathbf p}(Q_j)_{\mathbf p}$ commutes with every element of $\cS_{\pi,\overline{\mathbf p}}(M)$. Since $\Gamma_\pi(M)$ is separable for both measured bases (\Cref{lem:magic-state-stabilizer-separability}), \Cref{lem:stabilizer-support-check} gives $L_{\mathbf p}\sim_{\cS_{\pi,\mathbf p}(M)}(Q_j)_{\mathbf p}$, so we may replace $L_{\mathbf p}$ by $(Q_j)_{\mathbf p}$ on the surviving copy, up to a global phase. If both parts reach the surviving copy, \Cref{cor:two-basis-stabilizer-replacement} combines the two replacements, and in all cases the result is $P_{\out}(i,P^*)$.

    Finally, the state before the measurement is a Pauli applied to the honest output, which is a stabilizer state, so every stabilizer checked by $\Pi^{\pi,M}_{\acc}$ has a definite eigenvalue on it. So the projection either maps the state to $0$, or leaves it unchanged, and then the surviving copy is $P_{\out}(i,P^*)\ket{\widetilde{M}_\pi}$ up to a global phase.

\end{proof}

The plaintext-level attack $A_{pt,i}(\pi)$ is a coherent sum of Paulis, while Pauli twirling turns the ciphertext-level attack into a mixture of Paulis. The following lemma handles such coherent sums: if every term is either rejected or accepted with the same pure output, then so is the sum.\label{sec:accepted-component-linearity}

\begin{lemma}[Accepted-component linearity]
    \label{thm:collapse-superposed-attack}
    Let $\set{\ket{\phi_i}}_i$ be a finite set of possibly subnormalized states such that $\ket{\Phi}:=\sum_i \ket{\phi_i}$ is normalized, and let $\ket{\psi_{\acc}}$ be a pure state. Let $C$ be a channel that outputs a classical flag in $\set{\acc,\rej}$ and an output register, where the output register is set to a fixed state $\ket{\bot}$ on rejection. Suppose that for every $i$, with $\gamma_i=\norm{\ket{\phi_i}}^2$, either
    \begin{equation}
        C(\dyad{\phi_i})=\gamma_i\dyad{\acc}\otimes \dyad{\psi_{\acc}}
        \qquad\text{or}\qquad
        C(\dyad{\phi_i})=\gamma_i\dyad{\rej}\otimes\dyad{\bot}.
    \end{equation}
    Then there is a $w_\acc\in[0,1]$ such that
    \begin{equation}
        C\parens{\dyad{\Phi}}
        =
        w_\acc \dyad{\acc}\otimes \dyad{\psi_\acc}
        +(1-w_\acc)\dyad{\rej}\otimes\dyad{\bot} .
    \end{equation}
\end{lemma}
\begin{proof}
    Let $\{A_a\}_a$ and $\{B_b\}_b$ be Kraus operators of the accepting and the rejecting part. By positivity, every $A_a$ maps each rejected term to $0$, and since the accepted output is pure, it maps each accepted term into the span of $\ket{\psi_\acc}$. Similarly, every $B_b$ maps the accepted terms to $0$ and the rejected terms into the span of $\ket\bot$. By linearity, there are scalars $\beta_a,\eta_b$ with $A_a\ket\Phi =\beta_a\ket{\psi_\acc}$ and $B_b\ket\Phi =\eta_b\ket\bot$. So the two weights are $w_\acc=\sum_a|\beta_a|^2$ and $w_\rej=\sum_b|\eta_b|^2$, and $w_\acc+w_\rej=1$ since $C$ is trace preserving and $\ket\Phi$ is normalized.
\end{proof}

By \Cref{thm:collapse-superposed-attack}, this extends to a general plaintext-level operator. At this point, the plaintext-level operator acts only on the bad copy and $P^*$ only on the measured copies, so all other copies and the auxiliary register are untouched. They, and the ciphertext-level attack on the surviving copy, are added back when we combine the blocks.

\begin{lemma}[One-bad-input reduction]
\label{lem:one-bad-input-reduction}
\label{cor:ordinary-one-bad-instrument}
Fix $M\in\set{0,\EPR,H}$, a permutation $\pi$, an input copy $i\in[4]$, and a Pauli $P^*$ on the measured copies. Let $A_{pt,i}(\pi)$ be a plaintext-level operator on the bad copy. If the block accepts with nonzero probability, then, conditioned on acceptance, the surviving copy is
\begin{equation}
    P_{\out}(i,P^*)\dyad{\widetilde{M}_\pi}
    P_{\out}(i,P^*)^\dag .
\end{equation}
Equivalently, if the other three inputs are ideal, the Kraus operators of the accepted map from the bad copy to the surviving copy, for the decoded outcomes $\beta$, are
\begin{equation}
    K_\beta =P_{\out}(i,P^*)\ket{\widetilde M_\pi}\bra{v_\beta}
    \qquad\text{with}\qquad
    \sum_\beta\dyad{v_\beta} \leq I.
    \label{eq:ordinary-rank-one-instrument}
\end{equation}
\end{lemma}
\begin{proof}
By \Cref{lem:fixed-pauli-4-to-1}, every Pauli $L$ is either rejected with certainty or accepted with the surviving copy $P_{\out}(i,P^*)\ket{\widetilde M_\pi}$. So $K_\beta$ maps every state $L\ket{\widetilde M_\pi}$ to a multiple of $P_{\out}(i,P^*)\ket{\widetilde M_\pi}$, possibly zero. These states span the input space, so $K_\beta$ has rank one as stated, and $\sum_\beta K_\beta^\dagger K_\beta\leq I$ gives the inequality. For the first claim, write $A_{pt,i}(\pi)=\sum_L\alpha_LL$ in the Pauli basis. If the sum is nonzero, we normalize it, and \Cref{thm:collapse-superposed-attack} gives some $p_{\acc}\in[0,1]$ such that the accepted part is $p_{\acc}\,P_{\out}(i,P^*)\dyad{\widetilde{M}_\pi}P_{\out}(i,P^*)^\dag$.
\end{proof}

So, conditioned on acceptance, the surviving copy is plaintext-good. The same argument covers a block without a bad copy, which may still carry a ciphertext-level attack: take any $i\in[4]$ and $A_{pt,i}(\pi)=I$ in \Cref{lem:one-bad-input-reduction}.

\subsection{Soundness of 4-to-1 Distillation: Two or More Bad Copies}
\label{sec:4-to-1-other-cases}

If two or more inputs are plaintext-bad, the checks may not detect their plaintext-level attacks, so the surviving copy may also be plaintext-bad. We show that, conditioned on acceptance, the output is again factorizable: what remains of these attacks acts on the surviving copy only, under its updated pad, and any dependence on the permutation stays under this pad. So the same analysis applies at the next level of the tree.

Formally, fix $M\in\set{0,\EPR,H}$ and a permutation $\pi$, which we do not write in the notation, and let $\ket{\widetilde M}:=\ket{\widetilde M_\pi}$. Let $\cI_{pt}$ be a finite index set, and for every $\alpha\in\cI_{pt}$ let
\begin{equation}
    L_\alpha
    :=
    \bigotimes_{j=1}^4 L_{\alpha,j}
    \label{eq:multi-bad-input-plaintext-operator}
\end{equation}
be a plaintext-level operator on the four inputs, where $L_{\alpha,j}$ acts on input $j$, such that
\begin{equation}
    \sum_{\alpha\in\cI_{pt}}
    L_\alpha^\dagger L_\alpha
    \leq
    \identity.
    \label{eq:multi-bad-input-plaintext-instrument}
\end{equation}
The input of the block is
\begin{equation}
    \rho_{\mathrm{in}}
    := \E_{x,z}\sum_{\alpha\in\cI_{pt}}
    X^xZ^zL_\alpha\dyad{\widetilde M}^{\otimes4}L_\alpha^\dagger Z^zX^x
    \otimes\dyad{x,z}_{V},
    \label{eq:multi-bad-factorizable-input}
\end{equation}
and the prover applies a Pauli $P^*=Q_2\otimes Q_3\otimes Q_4$ on the measured copies, which does not depend on $\pi$ or on the keys, right before the measurements.

\begin{lemma}[Factorizable attacks stay factorizable]
    \label{lem:multi-bad-4-to-1}
    Let $\rho_{\acc}$ be the accepted state of the surviving copy and the verifier's key register, and let $(x',z')$ be the updated key of the surviving copy. Then there are a finite index set $\cI'_{pt}$ and plaintext-level operators $L'_{\alpha'}$ on the surviving copy, which do not depend on the keys, such that
    \begin{equation}
        \rho_{\acc}
        = \E_{x',z'}\sum_{\alpha'\in\cI'_{pt}}
        X^{x'}Z^{z'}L'_{\alpha'}\dyad{\widetilde M}L_{\alpha'}'^{\dagger}Z^{z'}X^{x'}
        \otimes\dyad{x',z'}_{V}
        \label{eq:multi-bad-factorizable-output}
    \end{equation}
    and
    \begin{equation}
        \sum_{\alpha'\in\cI'_{pt}}
        L_{\alpha'}'^{\dagger}L'_{\alpha'}
        \leq
        \identity.
        \label{eq:multi-bad-output-plaintext-instrument}
    \end{equation}
    The Pauli $P^*$ and any ciphertext-level operation after the block are the same for all $\alpha'$.
\end{lemma}

\begin{proof}
Let $C:=C_M^{\otimes3\lambda}$. After moving the pad through the Clifford as in \Cref{eq:distillation-key-update}, the state under the updated pad is
\begin{equation}
    \ket{\phi_{\alpha}}
    :=
    C L_\alpha
    \ket{\widetilde M}^{\otimes4},
    \label{eq:multi-bad-post-clifford-state}
\end{equation}
which does not depend on the keys. We expand it in the basis $\set{\ket\beta}_{\beta\in\cI_M}$ of the outcomes of the measured copies, in their bases,
\begin{equation}
    \ket{\phi_{\alpha}}
    =
    \sum_{\beta\in\cI_M}
    \ket{\phi_{\alpha,\beta}}_1\otimes\ket{\beta}_{234}.
    \label{eq:multi-bad-measurement-expansion}
\end{equation}
\label{eq:multi-bad-measurement-outcomes}%
The Pauli $P^*$ permutes this basis up to phases,
\begin{equation}
    P^*\ket{\beta}
    =
    \omega_\beta\ket{\sigma(\beta)},
    \label{eq:multi-bad-pauli-outcome-permutation}
\end{equation}
and we let $\chi(\beta)\in\{0,1\}$ indicate whether the verifier accepts $\sigma(\beta)$. This does not depend on the keys, since the verifier undoes the outcome flips of the pad. With $\cI'_{pt}:=\cI_{pt}\times\cI_M$ and, for $\alpha'=(\alpha,\beta)$,
\begin{equation}
    L'_{\alpha'}
    :=
    \chi(\beta)\,
    \omega_\beta
    \ket{\phi_{\alpha,\beta}}\bra{\widetilde M},
    \label{eq:multi-bad-output-plaintext-operator}
\end{equation}
the accepted terms under the updated pad are $L'_{\alpha'}\ket{\widetilde M}$, and the orthogonality of the basis gives
\begin{equation}
    \sum_{\alpha'\in\cI'_{pt}}
    L_{\alpha'}'^{\dagger}L'_{\alpha'}
    =
    \parens{
        \sum_{\alpha,\beta}
        \chi(\beta)
        \norm{\ket{\phi_{\alpha,\beta}}}^2
    }
    \dyad{\widetilde M}
    \leq
    \parens{
        \sum_{\alpha}
        \norm{\ket{\phi_{\alpha}}}^2
    }
    \dyad{\widetilde M}
    \leq
    \identity.
    \label{eq:multi-bad-output-plaintext-instrument-proof}
\end{equation}
Finally, the key update is a bijection, so the updated keys are uniform, and the accepted outcomes do not depend on the keys. So averaging over the keys of the measured copies leaves the key $(x',z')$ of the surviving copy uniform and independent of $(\alpha,\beta)$, which gives \Cref{eq:multi-bad-factorizable-output}, with the same $P^*$ and later ciphertext-level operations for all $\alpha'$.

\end{proof}

\subsection{Soundness of Iterative Distillation}
\label{sec:iterative_distil}

We now extend the analysis of one block to the full distillation tree. The results for one block give the rule we need: an accepted block with at most one plaintext-bad child has a plaintext-good parent, and a block with two or more plaintext-bad children may have a plaintext-bad parent.

In the tree, the plaintext-level operators of a term act on all bad copies together, so they may correlate the current block with bad copies that are not processed yet. The results for one block still apply in this case.

\begin{lemma}[Correlated bad copies]
\label{lem:distillation-spectator-closure}
Let the plaintext-level operators of a term be $B_\alpha\otimes C_\alpha$, where $B_\alpha$ acts on the inputs of the current block and $C_\alpha$ on the other bad copies, with
\begin{equation}
    \sum_\alpha B_\alpha^\dagger B_\alpha\otimes
    C_\alpha^\dagger C_\alpha\leq I.
    \label{eq:distillation-joint-inner-input}
\end{equation}
After the block accepts, they have the same form, with the $B$'s acting on the output copy of the block, and they still satisfy \Cref{eq:distillation-joint-inner-input}. If the block has at most one bad input, its output copy is plaintext-good and the new $B$'s are scalars.
\end{lemma}
\begin{proof}
For ease of notation, we fix the secrets and the Pauli history and do not write them. For two or more bad copies, let $\ket\psi=\ket{\widetilde M_\pi}$, let $F_\beta$ be the accepted operations of the block, including the fixed Pauli and the checks, and let $\ket{\phi_{\alpha\beta}}=F_\beta B_\alpha\ket\psi^{\otimes4}$ and $B'_{\alpha\beta}=\ket{\phi_{\alpha\beta}}\bra\psi$. Then
\begin{align}
 \sum_{\alpha,\beta}B_{\alpha\beta}'{}^\dagger B'_{\alpha\beta}
                 \otimes C_\alpha^\dagger C_\alpha
 &=\dyad\psi\otimes\sum_{\alpha,\beta}
                 \norm{\phi_{\alpha\beta}}^2 C_\alpha^\dagger C_\alpha
                 \nonumber\\
 &\leq\dyad\psi\otimes\sum_\alpha
       \bra\psi^{\otimes4}B_\alpha^\dagger B_\alpha\ket\psi^{\otimes4}
                         C_\alpha^\dagger C_\alpha
 \leq I,
 \label{eq:distillation-joint-inner-output}
\end{align}
where the first inequality uses $\sum_\beta F_\beta^\dagger F_\beta\leq I$, and the second is the partial matrix element of \Cref{eq:distillation-joint-inner-input} at $\ket\psi^{\otimes4}$. The new operator acts on one whole copy, so the product form on the other copies is preserved.

For one bad copy, let $B_\alpha$ act on that copy only. The common Pauli $P_{\out}$ of \Cref{cor:ordinary-one-bad-instrument} is moved into the ciphertext-level attack, and we let $a_{\alpha\beta}=\bra{v_\beta}B_\alpha\ket\psi$ as in \Cref{cor:ordinary-one-bad-instrument}. Then
\begin{equation}
 \sum_{\alpha,\beta}|a_{\alpha\beta}|^2 C_\alpha^\dagger C_\alpha
 \leq\sum_\alpha\bra\psi B_\alpha^\dagger B_\alpha\ket\psi\,
                    C_\alpha^\dagger C_\alpha\leq I.
 \label{eq:ordinary-one-bad-inner-normalization}
\end{equation}
So the multiples $a_{\alpha\beta}$ can be absorbed into one of the remaining bad factors, or $|a_{\alpha\beta}|^2$ can be added to the weight if no bad copy remains. The case without a bad copy is the same calculation with a one-dimensional input space. In all cases, the whole family is normalized, not each of its operators separately.
\end{proof}

We now follow one term $\kappa$ through the tree, together with a history $h_{ct}$ of the prover's deviations from \Cref{lem:twirling-during-distillation}. We process the blocks from the leaves to the root and keep track of the set $S$ of plaintext-bad copies, starting from $S_\kappa$, where $S_\kappa=\emptyset$ for a good term. Let $k$ be the number of plaintext-bad children of the block at node $v$. If $k\leq1$, the output copy at $v$ is plaintext-good (\Cref{lem:one-bad-input-reduction}).\label{eq:one-bad-factorizable-to-ciphertext-level} If $k\geq2$, it may be plaintext-bad (\Cref{lem:multi-bad-4-to-1}). So after the block, the set of plaintext-bad copies is
\begin{equation}
    S'
    :=
    \parens{S\setminus\set{v_1,v_2,v_3,v_4}}
    \cup
    \begin{cases}
        \emptyset, & k\leq1,\\
        \set{v}, & k\geq2.
    \end{cases}
    \label{eq:iterative-bad-support-update}
\end{equation}
In both cases, the plaintext-level operators of the term stay normalized by \Cref{lem:distillation-spectator-closure}.

\begin{lemma}[A bad root needs many bad leaves]
    \label{lem:iterative-distill}
    Consider a tree of depth $\ell$ in which every internal node has $c\geq2$ children, and let $S_0$ be the initial bad support. After every accepted block, the support is updated as in \Cref{eq:iterative-bad-support-update}, with the $c$ children of the block. If the final support contains the root, then $\abs{S_0}\geq2^\ell$. For the tree of \Cref{alg:iterative-distill}, $c=4$ and $2^\ell=\sqrt N$.
\end{lemma}

\begin{proof}
    For a set $S$ of nodes, let\label{def:bad-support-potential}
    \begin{equation}
        \Phi(S)=\sum_{v\in S}2^{h(v)},
        \label{eq:bad-support-potential}
    \end{equation}
    where $h(v)$ is the height of the node $v$ above the leaves. Leaves have height $0$, so $\Phi(S_0)=\abs{S_0}$. A block whose parent has height $h$ removes $k$ terms of weight $2^{h-1}$, and adds nothing if $k\leq1$, or one term of weight $2^h$ if $k\geq2$. Since $2^h\leq k2^{h-1}$ in the second case, $\Phi$ never increases. If the final support contains the root, its potential is at least $2^\ell$, so $\abs{S_0}=\Phi(S_0)\geq2^\ell$.
\end{proof}

Together with the two results for one block, \Cref{lem:iterative-distill} gives the main result of this section: if fewer than $2^\ell$ leaves of a term are plaintext-bad, then the accepted output at the root has only a ciphertext-level attack.

\begin{theorem}[Soundness of iterative distillation]
    \label{thm:iterative-distill-soundness}
    Fix $M\in\set{0,\EPR,H}$ and a depth $\ell$. Let $\kappa$ be a term of the distillation invariant with fewer than $2^\ell$ plaintext-bad leaves,
    \begin{equation}
        \abs{S_\kappa}<2^\ell,
        \label{eq:iterative-distill-soundness-threshold}
    \end{equation}
    and let $h_{ct}$ be a history of the prover's deviations during \Cref{alg:iterative-distill}. Then the accepted output at the root has only a ciphertext-level attack: there are an operator $A_{\out}$ and a weight $p_{\out}(\pi)\in[0,1]$, both depending on $\kappa$ and $h_{ct}$, such that
    \begin{equation}
        \rho_{\out}^{\pi}
        =
        p_{\out}(\pi)
        \E_{x,z}\sqparen{
            A_{\out}
            \parens{
                X^{x}Z^{z}
                \dyad{\widetilde M_\pi}
                Z^{z}X^{x}
                \otimes\dyad{aux}
            }
            A_{\out}^\dagger
            \otimes\dyad{x,z}_{V}
        },
        \label{eq:iterative-distill-sound-output}
    \end{equation}
    where $(x,z)$ is the key of the root and $A_{\out}$ depends neither on $\pi$ nor on $(x,z)$.
\end{theorem}
\begin{proof}
    We follow the term through the tree, block by block. By \Cref{lem:one-bad-input-reduction}, \Cref{lem:multi-bad-4-to-1} and \Cref{lem:distillation-spectator-closure}, the plaintext-level operators stay a normalized family, including the copies that are not processed yet, their set of plaintext-bad copies is updated by \Cref{eq:iterative-bad-support-update}, and the decoded outcomes of the blocks with two or more plaintext-bad children are added to the plaintext index. The output Pauli of a block with at most one plaintext-bad child depends only on the position of this child and on $h_{ct}$, not on the plaintext index, so it is part of one ciphertext-level operator for the whole family, and its acceptance amplitudes are absorbed by \Cref{eq:ordinary-one-bad-inner-normalization}.

    By \Cref{lem:iterative-distill} and \Cref{eq:iterative-distill-soundness-threshold}, the root is not plaintext-bad. So all plaintext indices give the same plaintext-good root and the same ciphertext-level operator $A_{\out}$, which depends neither on $\pi$ nor on the keys, and their weights add up to $p_{\out}(\pi)\leq1$, by the normalization in the bad case and by $p_\kappa(\pi)\leq1$ in the good case. \Cref{lem:ciphertext-budget-propagation} keeps the normalization of the ciphertext-level operators, and the pad of the root stays uniform, since the key updates are bijections and the accepted outcomes do not depend on the keys, as shown in the proof of \Cref{lem:multi-bad-4-to-1}.

\end{proof}

In summary, by \Cref{thm:good-subspace-restate-distill}, every term produced by the MBQC stage has at most $\mbqchighweight\mbqcreps$ plaintext-bad copies, up to a negligible error. If the depth of the tree satisfies $\mbqchighweight\mbqcreps<2^\ell$, then \Cref{thm:iterative-distill-soundness} applies to every term. So the accepted output of the distillation is a trap-code ciphertext of the ideal state with only a ciphertext-level attack, which acts outside the pad. The accepting part of the distillation protocol is trace non-increasing, so the negligible error of the MBQC stage stays negligible. The remaining ciphertext-level attack is handled by the trap code during the evaluation (\Cref{sec:non-ccz-evaluation}).

\section{Distillation of Garden-Hose Gadget Pairs}
\label{sec:garden-hose-gadgets}

In this section we define and distill \emph{garden-hose gadget pairs}. A gadget pair lets the prover apply a gate $E\in\set{\CNOT,H}$ to encrypted data or not, depending on a bit known only to the verifier, without learning this bit. It contains two teleportation gadgets: one applies $E$, and the other leaves the input unchanged, up to Pauli corrections. The verifier keeps their order secret, tells the prover which gadget to use with a masked bit, and updates the one-time-pad keys from the teleportation outcomes. Such controlled gates are needed in the evaluation (\Cref{sec:non-ccz-evaluation}), where a correction may depend on a bit known only to the verifier. For the Pauli corrections $X$ and $Z$ no gadget is needed, since the verifier simply updates the keys. The gadgets are inspired by the teleportation constructions of verifiable quantum homomorphic encryption~\cite{ADSS17}, and we distill them with the protocols of \Cref{sec:distillation-protocols}.

\subsection{Garden-Hose Gadget Pairs}
\label{sec:distill-gadget-pairs}

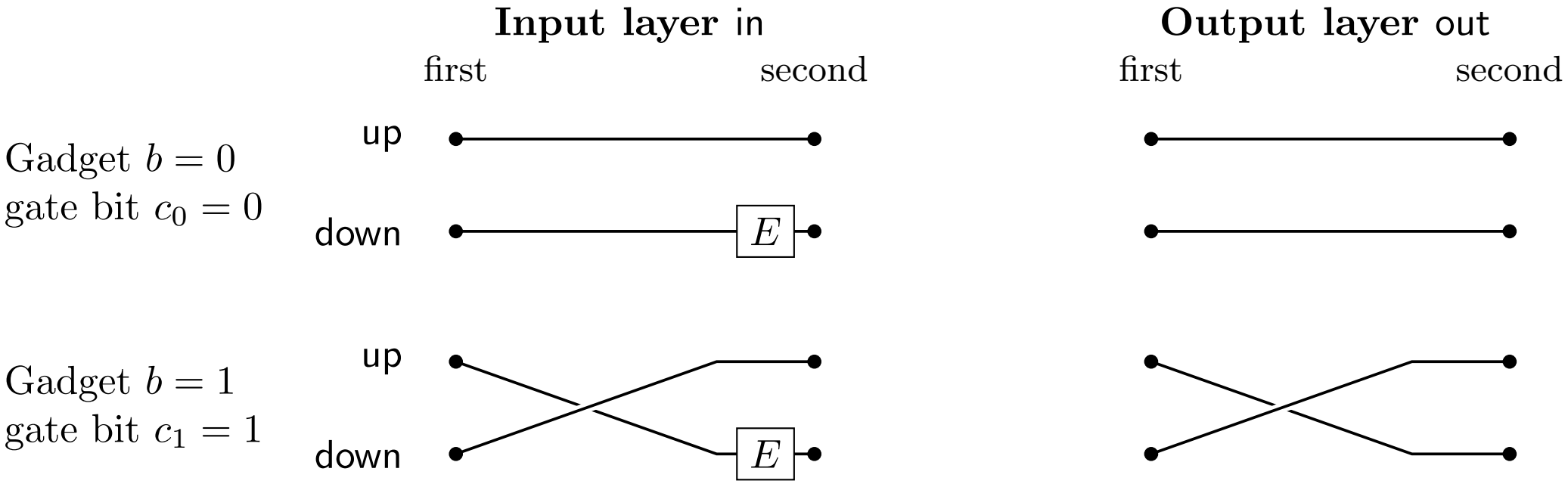
\begin{figure}[H]
    \centering
    \begingroup
    \def\gadgetfigureorder{0}
    \begin{tikzpicture}[
    x=0.95cm,y=0.95cm,
    font=\small,
    pairs/.style={draw=black,line width=0.7pt},
    endpoint/.style={circle,fill=black,inner sep=0pt,minimum size=3.5pt},
    gate/.style={draw=black,fill=white,minimum width=0.5cm,minimum height=0.45cm,inner sep=2pt},
    heading/.style={font=\small\bfseries}
]
    \node[heading] at (5.3,1.05) {Input layer $\gadgetin$};
    \node[heading] at (11.7,1.05) {Output layer $\gadgetout$};
    \foreach \xx in {3.7,10.1} {
        \node[font=\footnotesize] at (\xx,0.65) {first};
    }
    \foreach \xx in {7,13.4} {
        \node[font=\footnotesize] at (\xx,0.65) {second};
    }

    \foreach \gb in {0,1} {
        \pgfmathtruncatemacro{\cb}{mod(\gb+\gadgetfigureorder,2)}
        \pgfmathsetmacro{\uppery}{-2.05*\gb}
        \pgfmathsetmacro{\lowery}{\uppery-0.85}
        \pgfmathsetmacro{\labely}{\uppery-0.425}
        \node[anchor=west,align=left] at (-0.6,\labely)
            {Gadget $b=\gb$\\gate bit $c_{\gb}=\cb$};
        \node[anchor=east] at (3.35,\uppery) {$\gadgetup$};
        \node[anchor=east] at (3.35,\lowery) {$\gadgetdown$};

        \foreach \firstx/\secondx/\bendx in {3.7/7/6.1,10.1/13.4/12.5} {
            \ifnum\cb=0
                \draw[pairs] (\firstx,\uppery) -- (\secondx,\uppery);
                \draw[pairs] (\firstx,\lowery) -- (\secondx,\lowery);
            \else
                \draw[pairs] (\firstx,\uppery) -- (\bendx,\lowery) -- (\secondx,\lowery);
                \draw[pairs,preaction={draw=white,line width=2.5pt}]
                    (\firstx,\lowery) -- (\bendx,\uppery) -- (\secondx,\uppery);
            \fi
            \foreach \yy in {\uppery,\lowery} {
                \node[endpoint] at (\firstx,\yy) {};
                \node[endpoint] at (\secondx,\yy) {};
            }
        }
        \node[gate] at (6.55,\lowery) {$E$};
    }
\end{tikzpicture}
    \endgroup
    \caption{Gadget pair with order bit $\gadgetperm=0$. Each line represents $\gadgetsz$ EPR pairs, and lines that cross do not interact.}
    \label{fig:gadget-0}
\end{figure}

\begin{figure}[H]
    \centering
    \begingroup
    \def\gadgetfigureorder{1}
    \begin{tikzpicture}[
    x=0.95cm,y=0.95cm,
    font=\small,
    pairs/.style={draw=black,line width=0.7pt},
    endpoint/.style={circle,fill=black,inner sep=0pt,minimum size=3.5pt},
    gate/.style={draw=black,fill=white,minimum width=0.5cm,minimum height=0.45cm,inner sep=2pt},
    heading/.style={font=\small\bfseries}
]
    \node[heading] at (5.3,1.05) {Input layer $\gadgetin$};
    \node[heading] at (11.7,1.05) {Output layer $\gadgetout$};
    \foreach \xx in {3.7,10.1} {
        \node[font=\footnotesize] at (\xx,0.65) {first};
    }
    \foreach \xx in {7,13.4} {
        \node[font=\footnotesize] at (\xx,0.65) {second};
    }

    \foreach \gb in {0,1} {
        \pgfmathtruncatemacro{\cb}{mod(\gb+\gadgetfigureorder,2)}
        \pgfmathsetmacro{\uppery}{-2.05*\gb}
        \pgfmathsetmacro{\lowery}{\uppery-0.85}
        \pgfmathsetmacro{\labely}{\uppery-0.425}
        \node[anchor=west,align=left] at (-0.6,\labely)
            {Gadget $b=\gb$\\gate bit $c_{\gb}=\cb$};
        \node[anchor=east] at (3.35,\uppery) {$\gadgetup$};
        \node[anchor=east] at (3.35,\lowery) {$\gadgetdown$};

        \foreach \firstx/\secondx/\bendx in {3.7/7/6.1,10.1/13.4/12.5} {
            \ifnum\cb=0
                \draw[pairs] (\firstx,\uppery) -- (\secondx,\uppery);
                \draw[pairs] (\firstx,\lowery) -- (\secondx,\lowery);
            \else
                \draw[pairs] (\firstx,\uppery) -- (\bendx,\lowery) -- (\secondx,\lowery);
                \draw[pairs,preaction={draw=white,line width=2.5pt}]
                    (\firstx,\lowery) -- (\bendx,\uppery) -- (\secondx,\uppery);
            \fi
            \foreach \yy in {\uppery,\lowery} {
                \node[endpoint] at (\firstx,\yy) {};
                \node[endpoint] at (\secondx,\yy) {};
            }
        }
        \node[gate] at (6.55,\lowery) {$E$};
    }
\end{tikzpicture}
    \endgroup
    \caption{The same gadget pair with order bit $\gadgetperm=1$, where the gate bits of the two gadgets are exchanged.}
    \label{fig:gadget-1}
\end{figure}
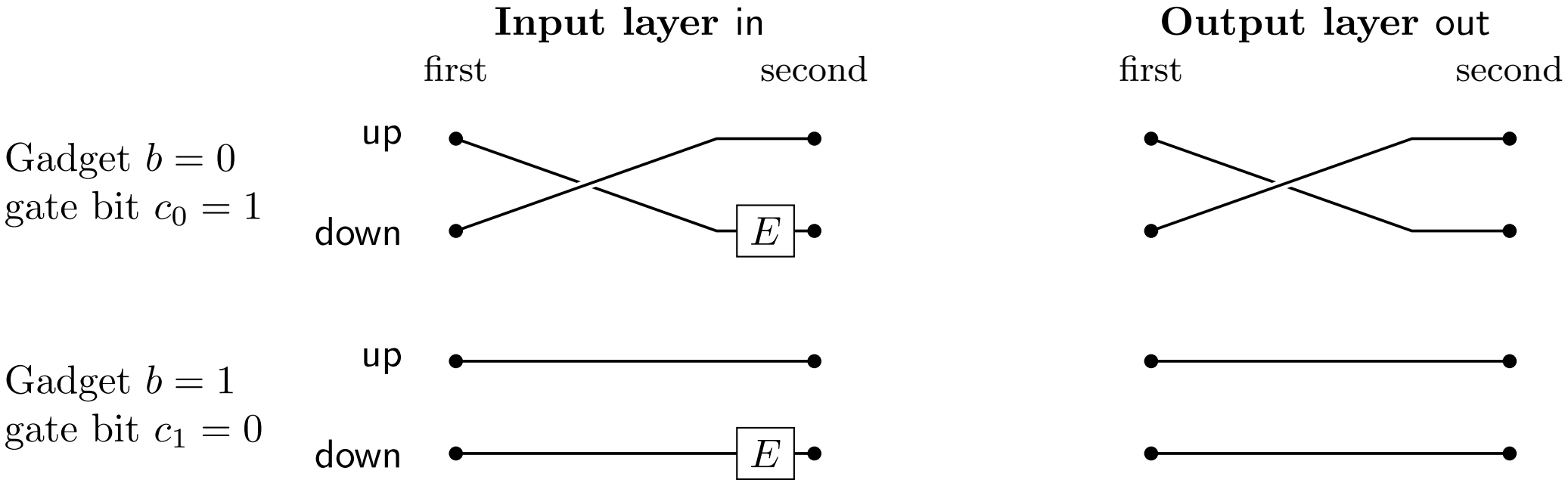

A gadget pair for a gate $E$ on $\gadgetsz$ qubits consists of two gadgets, indexed by $b\in\set{0,1}$. Each gadget is a teleportation network with an input layer and an output layer. Each layer has an upper and a lower row of $\gadgetsz$ EPR pairs, so a gadget uses $4\gadgetsz$ EPR pairs, and a gadget pair uses $8\gadgetsz$ EPR pairs on $16\gadgetsz$ qubits. The data enters in the upper row of the input layer and is teleported through the input layer and then through the output layer. The gate $E$ acts on the second halves of the lower row of the input layer. Each gadget $b$ has a \emph{gate bit} $c_b$. If $c_b=0$, every EPR pair joins two endpoints in the same row, so the data stays in the upper row and $E$ is not applied. If $c_b=1$, every EPR pair joins endpoints in different rows, so the input layer moves the data to the lower row, where $E$ is applied, and the output layer moves it back to the upper row. So teleporting through gadget $b$ applies $E$ to the data exactly when $c_b=1$, up to Pauli corrections. The gate bits are $c_b=b\oplus\gadgetperm$ for a secret order bit $\gadgetperm$, so exactly one of the two gadgets applies $E$, and only the verifier knows which one. \Cref{fig:gadget-0} and \Cref{fig:gadget-1} show the gadget pair for both values of $\gadgetperm$. Besides $E\in\set{\CNOT,H}$, the definition also allows $E=I$, which gives the teleportation network without a gate, used to prepare the $\CNOT$ gadgets.

\begin{definition}[Garden-hose gadget pair]
\label{def:garden-hose-gadget-pair}
Let $\cG_{\mathrm{gad}}=\set{\CNOT,H}$ be the gates that gadget pairs can apply. Fix a gate $E\in\set{I,\CNOT,H}$ on $\gadgetsz$ qubits and a gate bit $c\in\set{0,1}$, and write $\ket{\EPR_{\gadgetsz}}:=\ket{\EPR}^{\otimes\gadgetsz}$ for $\gadgetsz$ EPR pairs. Each gadget has an input layer $\gadgetin$ and an output layer $\gadgetout$. Each layer holds $\ket{\EPR_{\gadgetsz}}\otimes\ket{\EPR_{\gadgetsz}}$, where the first factor is the upper row $\gadgetup$ and the second factor is the lower row $\gadgetdown$. Let $\SWAP_2$ exchange the second halves of the EPR pairs between the two rows, and let $E_2$ apply $E$ to the second halves in the lower row. The two layers are
\begin{align}
    \ket{\gadget^{\gadgetin}(E,c)}
    &:=
    E_2\,\SWAP_2^c
    \parens{\ket{\EPR_{\gadgetsz}}\otimes\ket{\EPR_{\gadgetsz}}},
    \label{eq:gadget-input-layer}
    \\
    \ket{\gadget^{\gadgetout}(E,c)}
    &:=
    \SWAP_2^c
    \parens{\ket{\EPR_{\gadgetsz}}\otimes\ket{\EPR_{\gadgetsz}}}.
    \label{eq:gadget-output-layer}
\end{align}
With separate registers for the two layers, the gadget state is
\begin{equation}
    \ket{\gadget(E,c)}
    :=
    \ket{\gadget^{\gadgetin}(E,c)}
    \otimes
    \ket{\gadget^{\gadgetout}(E,c)}.
    \label{eq:gadget-state}
\end{equation}
For an order bit $\gadgetperm\in\set{0,1}$, the gadget pair is
\begin{equation}
    \ket{\gadgetpair(E,\gadgetperm)}
    :=
    \ket{\gadget(E,\gadgetperm)}
    \otimes
    \ket{\gadget(E,1-\gadgetperm)}.
    \label{eq:gadget-pair-state}
\end{equation}
\end{definition}

\subsection{Gadget-Pair Distillation}
\label{sec:gadget-pair-distillation-protocol}

A gadget pair consists of EPR pairs and Hadamard magic states, which we call its \emph{slots}. We distill noisy trap-encoded gadget pairs slot by slot with the tree distillation protocol (\Cref{alg:iterative-distill}), and the distillation must keep the order bit hidden from the prover. For a controlled $\CNOT$ gadget, we distill the teleportation network without a gate, with $E=I$, and then apply the trap-code $\CNOT$ homomorphism to the lower row of the input layer. The Hadamard cannot be applied in the same way, since $H^{\otimes3\lambda}$ exchanges the $\ket0$ and $\ket+$ traps of a ciphertext (\Cref{def:trap-code-convention}). So for a controlled $H$ gadget, the slots on the lower row of the input layer are Hadamard magic states, and they are distilled directly. With $E_{\mathrm{base}}=I$ if $E=\CNOT$ and $E_{\mathrm{base}}=H$ if $E=H$, the input ciphertexts encrypt $\ket{\gadgetpair(E_{\mathrm{base}},\gadgetperm)}$, and the desired output is $\ket{G_{\gadgetsz,E,\gadgetperm}}:=\ket{\gadgetpair(E,\gadgetperm)}$. The public set of slots is
\begin{equation*}
    \mathsf{Slot}_{\gadgetsz}
    :=
    \set{0,1}\times\set{\gadgetin,\gadgetout}\times\set{\gadgetup,\gadgetdown}\times[\gadgetsz].
\end{equation*}

A slot $\gamma$ is named after its second endpoint, that is, by the gadget $b$, the layer, the row and the position in $[\gadgetsz]$ of this endpoint. Its first endpoint is in the same row if the gate bit $c_\gamma:=b\oplus\gadgetperm$ of gadget $b$ is $0$, and in the other row if it is $1$. So the second endpoints are public, and only the verifier knows which first endpoint belongs to each of them. Every slot $\gamma$ has a public type $M_\gamma\in\set{\EPR,H}$, the magic state as which it is distilled. For $E=\CNOT$, all slots have type $\EPR$. For $E=H$, the slots whose second endpoints lie on the lower row of the input layer have type $H$, and all other slots have type $\EPR$.

\bigskip

\begin{breakablealgorithm}
    \caption{Gadget-Pair Distillation}
    \label{alg:gadget-pair-distill}
    \textbf{Inputs}:
    \begin{itemize}
        \item Both parties know the gate $E\in\set{\CNOT,H}$, the number $\gadgetsz$ of qubits on which $E$ acts, and the depth $\ell$.
        \item Verifier holds the order bit $\gadgetperm\in\set{0,1}$, a permutation $\pi\in\Sym(3\lambda)$, and the Pauli keys of the leaves
        \begin{equation*}
            \set{(x_u,z_u)}_{u\in[4]^\ell},
            \qquad
            x_u,z_u\in\set{0,1}^{16\gadgetsz\cdot 3\lambda}.
        \end{equation*}
        \item Prover holds $N=4^\ell$ registers, one for each leaf $u\in[4]^\ell$, whose honest state is the trap-code ciphertext of $\ket{\gadgetpair(E_{\mathrm{base}},\gadgetperm)}$.
    \end{itemize}

    \textbf{Outputs}:

    \noindent On acceptance, Verifier outputs the updated key $(x_\epsilon,z_\epsilon)$, and Prover outputs the register at the root. In the honest case, this register holds a ciphertext of $\ket{G_{\gadgetsz,E,\gadgetperm}}$. Otherwise, Verifier outputs $\rej$. \\

    \textbf{Protocol Steps:}
    \begin{enumerate}
        \item Both parties compute the slots $\mathsf{Slot}_{\gadgetsz}$ and their types $M_\gamma$. Verifier also computes the gate bit $c_\gamma$ of every slot $\gamma$.
        \item For each leaf $u$, Verifier splits the key $(x_u,z_u)$ into the keys $(x_{\gamma,u},z_{\gamma,u})$ of the slots $\gamma\in\mathsf{Slot}_{\gadgetsz}$. The key of a slot consists of the key of its first endpoint followed by the key of its second endpoint.
        \item For every slot $\gamma$, the parties run the tree distillation protocol (\Cref{alg:iterative-distill}) for the magic state $M_\gamma$ and the depth $\ell$, where Verifier uses the permutation $\pi$ and the keys $\set{(x_{\gamma,u},z_{\gamma,u})}_{u\in[4]^\ell}$. All these runs proceed together, level by level, and Prover acts on the endpoint registers as follows:
        \begin{itemize}
            \item On both first-endpoint rows, Prover applies $C_{dist}$ and measures copies $2,4$ in the $\mathsf Z$ basis and copy $3$ in the $\mathsf X$ basis.
            \item On second endpoints of type $\EPR$, Prover does the same. On second endpoints of type $H$, Prover applies $\overline C_{dist}$ and measures in the complementary bases.
        \end{itemize}
        Prover sends the outcomes of every endpoint register to Verifier, who pairs them using $c_\gamma$ and performs the checks of every slot. If a check fails, Verifier outputs $\rej$.
        \item If all checks pass, every slot $\gamma$ ends with a key $(x_{\gamma,\epsilon},z_{\gamma,\epsilon})$ for its ciphertext at the root. Verifier combines these keys into the key $(x_\epsilon,z_\epsilon)$ of the gadget pair, placing the key of every endpoint on its row according to $c_\gamma$. 
        \item If $E=\CNOT$, Prover applies the trap-code $\CNOT$ homomorphism to the two second halves in the lower row of the input layer of each gadget, and Verifier updates the corresponding parts of $(x_\epsilon,z_\epsilon)$. 
        \item Prover outputs the gadget-pair ciphertext at the root, and Verifier outputs its key $(x_\epsilon,z_\epsilon)$. 
    \end{enumerate}
\end{breakablealgorithm}

\bigskip

To distill several gadget pairs, the parties run \Cref{alg:gadget-pair-distill} on disjoint groups of $4^\ell$ input ciphertexts, with an independent order bit for every tree.

\begin{lemma}[Correctness of gadget-pair distillation]
\label{lem:gadget-pair-distill-correctness}
If the inputs of \Cref{alg:gadget-pair-distill} are honest trap-code ciphertexts of $\ket{\gadgetpair(E_{\mathrm{base}},\gadgetperm)}$ under the leaf keys and $\pi$, then the honest prover is accepted with probability $1$, and the output is a trap-code ciphertext of $\ket{\gadgetpair(E,\gadgetperm)}$ under the key $(x_\epsilon,z_\epsilon)$ and the permutation $\pi$.
\end{lemma}

\begin{proof}
This follows by stepping through the protocol. For honest inputs, $c_\gamma$ pairs every second endpoint with its first endpoint, so \Cref{lem:iterative-distill-correctness} applies to every slot, and combining the slots gives a ciphertext of $\ket{\gadgetpair(E_{\mathrm{base}},\gadgetperm)}$ under the combined key. For $E=\CNOT$, the trap-code $\CNOT$ homomorphism turns it into a ciphertext of $\ket{\gadgetpair(\CNOT,\gadgetperm)}$.
\end{proof}

\subsection{Soundness of Gadget-Pair Distillation}
\label{sec:soundness-gadget-pair-distillation}

A dishonest prover may attack all slots of a gadget pair jointly, so we treat the whole gadget pair as one copy, whose plaintext-level attack may act on all its slots.

\begin{lemma}[Soundness of gadget-pair distillation]
\label{lem:gadget-pair-distill-soundness}
Fix $E\in\set{\CNOT,H}$ and a depth $\ell$. Let $\kappa$ be a term of the invariant with fewer than $2^\ell$ plaintext-bad leaves, $\abs{S_\kappa}<2^\ell$, and let $h_{ct}$ be a history of the prover's deviations during \Cref{alg:gadget-pair-distill}, for all slots together. Then the accepted output at the root has only a ciphertext-level attack: there are an operator $A_{\out}$ and a weight $p_{\out}(\pi,\gadgetperm)\in[0,1]$, both depending on $\kappa$ and $h_{ct}$, such that
\begin{equation*}
    \rho_{\out}^{\pi,\gadgetperm}
    =
    p_{\out}(\pi,\gadgetperm)
    \E_{x,z}\sqparen{
        A_{\out}
        \parens{
            X^{x}Z^{z}
            \dyad{\widetilde G'_{\pi,\gadgetperm}}
            Z^{z}X^{x}
            \otimes\dyad{aux}
        }
        A_{\out}^\dagger
        \otimes\dyad{x,z}_{V}
    },
\end{equation*}
where $\ket{\widetilde G'_{\pi,\gadgetperm}}$ is the plaintext trap encoding of $\ket{\gadgetpair(E,\gadgetperm)}$, $(x,z)$ is the key of the root, and $A_{\out}$ depends neither on $\pi$, nor on $\gadgetperm$, nor on $(x,z)$.
\end{lemma}
\begin{proof}
We go through the steps of the proof of \Cref{thm:iterative-distill-soundness} and check that they hold for the whole gadget pair.

The twirling of \Cref{lem:twirling-during-distillation} applies to all measured registers of a round together. Both first-endpoint rows get the same instructions, so the prover's instructions do not depend on $\gadgetperm$, and the fixed Pauli on the measured copies and the ciphertext-level operators depend neither on $\gadgetperm$ nor on $\pi$ or the keys.

The analysis of one plaintext-bad child needs a basis in which the encoded gadget pair is separable. Let $\mathbf b$ be the public basis that is $\mathsf X$ on the second endpoints of the slots of type $H$, and $\mathsf Z$ on all other endpoint registers. In every round, copies $2$ and $4$ are measured in the basis $\mathbf b$ and copy $3$ in $\overline{\mathbf b}$, and the circuit applies $C_{dist}$ on the registers where $\mathbf b$ is $\mathsf Z$ and $\overline C_{dist}$ on the registers where it is $\mathsf X$. The code and trap generators of $\ket{\widetilde G_{\pi,\gadgetperm}}$, together with the two generators of every slot, generate its stabilizer group: the code and trap generators leave only the logical qubits of the endpoints, and the slot generators fix a product of EPR pairs and Hadamard states on them. Each of these generators is $\mathbf b$-diagonal or $\overline{\mathbf b}$-diagonal, since exchanging the first endpoints keeps them on registers where $\mathbf b$ is $\mathsf Z$. So $\ket{\widetilde G_{\pi,\gadgetperm}}$ is $\mathbf b$-separable for both values of $\gadgetperm$ (\Cref{def:basis-components-separability}).

With this basis, we repeat the analysis of one plaintext-bad child. The circuit of a round maps four honest copies to four honest copies, as in \Cref{lem:four-to-one-distill-correctness}, since both first-endpoint rows get the same instructions. Its checks, that is, the code checks, the trap checks and the accepted outcomes of every slot, are exactly the stabilizers checked by a measurement in $\mathbf b$ on copies $2$ and $4$ and in $\overline{\mathbf b}$ on copy $3$ (\Cref{def:visible-trap-encoded-stabilizer-subgroups}). The proof of \Cref{lem:fixed-pauli-4-to-1} uses only these facts, the propagation of \Cref{lem:x-like-magic-state-component-propagation}, and separability. So it applies to the whole gadget pair. With one plaintext-bad child $i$ and a fixed Pauli $P^*$ on the measured copies, the states $P\ket{\widetilde G_{\pi,\gadgetperm}}$ for Paulis $P$ span the input space. So, as in \Cref{lem:one-bad-input-reduction}, the Kraus operator, for a decoded outcome $\beta$, of the accepted map from the bad copy to its parent is
\begin{equation}
    K_\beta =P_{\out}(i,P^*)\ket{\widetilde G_{\pi,\gadgetperm}}\bra{v_\beta},
    \qquad
    \sum_\beta\dyad{v_\beta} \leq I,
    \label{eq:gadget-whole-pair-instrument}
\end{equation}
where $P_{\out}$ is given by \Cref{eq:one-bad-input-output-pauli} with the restrictions to $\mathbf b$ and $\overline{\mathbf b}$. This Pauli depends neither on $\pi$, nor on $\gadgetperm$, nor on the plaintext index. This holds even when the plaintext-level operator acts jointly on all slots of the bad copy.

Blocks with two or more plaintext-bad children and the counting over the tree work as for one magic state. \Cref{lem:multi-bad-4-to-1} gives one plaintext-level operator on the whole gadget pair at the parent. In both cases, \Cref{lem:distillation-spectator-closure} keeps the plaintext family normalized, together with all gadget pairs and other magic states that are not processed yet. The bad support is updated by \Cref{eq:iterative-bad-support-update}, and as in \Cref{thm:iterative-distill-soundness} the root is plaintext-good if $\abs{S_\kappa}<2^\ell$. The output Paulis depend only on the bad support and on $h_{ct}$, so they combine with the ciphertext-level operator into one operator $A_{\out}$ for all plaintext indices, and summing over the plaintext indices only changes the weight. The normalizations are preserved by \Cref{thm:iterative-distill-soundness} and \Cref{lem:ciphertext-budget-propagation}.

If $E=\CNOT$, the final trap-code $\CNOT$ homomorphism is a public Clifford circuit. Moving $A_{\out}$ through it gives another operator that depends on no secret, and the key update maps the root to $\ket{\widetilde G'_{\pi,\gadgetperm}}$. A deviation of the prover in this step is one more operation that depends only on the public history, and it is included in $A_{\out}$. If $E=H$, the root is already the required state, since then $\ket{\widetilde G'_{\pi,\gadgetperm}}=\ket{\widetilde G_{\pi,\gadgetperm}}$. By \Cref{cor:homogeneous-distillation-reference}, the same holds when the input satisfies $\sum_\kappa\mu_\kappa\le B$ instead of \Cref{eq:ciphertext-instrument-condition}.
\end{proof}

\section{Evaluation of Clifford Gates and Measurements}
\label{sec:non-ccz-evaluation}

In this section we evaluate gates on trap-code ciphertexts: Pauli gates, $\CNOT$ and Hadamard gates, measurements in the computational and in the Hadamard basis, and the gates $X$, $Z$, $\CNOT$ and $H$ controlled by a bit known only to the verifier. The inputs are the ciphertexts produced by the distillation (\Cref{sec:distillation} and \Cref{sec:garden-hose-gadgets}), together with their keys.

We prove two main properties. If the inputs are plaintext-good, every deviation of the prover during the evaluation is either detected, or the output is the same as with an honest prover, except with probability exponentially small in the code distance $d_{\qecc}$. If the inputs have factorizable attacks, the accepted output again has factorizable form.

\subsection{Basic Operations on Trap-Code Ciphertexts}
\label{sec:eval-basic-operations}

Pauli gates, $\CNOT$ and Pauli-basis measurements can be evaluated directly on trap-code ciphertexts with their keys~\cite{ADSS17}. For a ciphertext $\TEnc_{\pi,x,z}(\rho)$, the verifier holds the permutation $\pi$ and the key $(x,z)$ of the pad $X^xZ^z$. For an operator $A$ on $3\lambda$ qubits, we write $\pi(A)$ for $A$ with its qubits permuted by $\pi$.

\bigskip
\begin{breakablealgorithm}
    \caption{Pauli Gate Evaluation}
    \label{proto:eval-pauli}
    \textbf{Inputs}:
    \begin{itemize}
        \item Both parties know a Pauli $Q\in\set{X,Z}$.
        \item Verifier holds the permutation $\pi$ and the key $(x,z)$.
        \item Prover holds the ciphertext $\TEnc_{\pi,x,z}(\rho)$.
    \end{itemize}
    \textbf{Protocol Steps}:
    \begin{itemize}
        \item Verifier replaces its key by the key $(x',z')$ with $X^{x'}Z^{z'}=X^xZ^z\,\pi\parens{Q^{\otimes\lambda}\otimes\identity^{\otimes2\lambda}}$, up to a sign.
    \end{itemize}
\end{breakablealgorithm}
\bigskip

Only the verifier acts in this protocol. After the update, the prover's register is the ciphertext $\TEnc_{\pi,x',z'}(Q\rho Q^\dagger)$, since $\pi\parens{Q^{\otimes\lambda}\otimes\identity^{\otimes2\lambda}}$ applies the logical $Q$ to the data qubits (\Cref{def:trap-code-convention}).

A measurement is done qubit by qubit. The verifier checks the traps that are measured in the basis in which they were prepared: the $\ket0$-traps in a computational-basis measurement, and the $\ket+$-traps in a Hadamard-basis measurement.

\bigskip
\begin{breakablealgorithm}
    \caption{Pauli-Basis Measurement}
    \label{proto:eval-meas}
    \label{proto:eval-had-meas}
    \textbf{Inputs}:
    \begin{itemize}
        \item Both parties know basis $B\in\set{\mathsf Z,\mathsf X}$, where $\mathsf Z$ is the computational basis and $\mathsf X$ the Hadamard basis.
        \item Verifier holds the permutation $\pi$ and the key $(x,z)$.
        \item Prover holds the ciphertext $\TEnc_{\pi,x,z}(\rho)$.
    \end{itemize}
    \textbf{Protocol Steps}:
    \begin{enumerate}
        \item Prover measures all $3\lambda$ qubits in the basis $B$ and sends the outcomes $\tilde m$ to Verifier.
        \item Verifier removes the outcome flips with $\unpad$ (\Cref{def:classical-unpadding}) and undoes the permutation. This gives $(d,t^0,t^+):=\pi^{-1}\parens{\unpad(x,z,\tilde m)}$, where $d$ are the outcomes of the data qubits and $t^0,t^+$ those of the two types of traps.
        \item Verifier rejects if $B=\mathsf Z$ and $t^0\neq0^\lambda$, or if $B=\mathsf X$ and $t^+\neq+^\lambda$. Otherwise it computes $m:=\qecc.\mathsf{Dec}^{B}(d)$, rejects if $m=\bot$, and outputs $m$ otherwise.
    \end{enumerate}
\end{breakablealgorithm}
\bigskip

A $\CNOT$ is applied transversally, and the verifier updates the corresponding keys.

\bigskip
\begin{breakablealgorithm}
    \caption{$\CNOT$ Evaluation}
    \label{proto:eval-cnot}
    \textbf{Inputs}:
    \begin{itemize}
        \item Verifier holds the permutation $\pi$ and the keys $(x_1,z_1)$ and $(x_2,z_2)$.
        \item Prover holds two ciphertexts with these keys.
    \end{itemize}
    \textbf{Protocol Steps}:
    \begin{enumerate}
        \item Prover applies $\CNOT^{\otimes3\lambda}$ to the two ciphertexts, position by position.
        \item Verifier replaces $x_2$ by $x_1\oplus x_2$ and $z_1$ by $z_1\oplus z_2$.
    \end{enumerate}
\end{breakablealgorithm}
\bigskip

\begin{figure}[H]
    \[
    \hspace*{2em}
    \Qcircuit @C=1.4em @R=1.2em {
        \lstick{\ket\phi} & \ctrl{1} & \qw & \measureD{X}\cwx[2] & \\
        & \targ & \measureD{Z}\cwx[1] & & \\
        & \qw & \gate{Z} & \gate{X} & \rstick{H\ket\phi}\qw
        \inputgroupv{2}{3}{1em}{1.4em}{\ket H\hspace{1em}}
    }
    \]
    \caption{Hadamard evaluation circuit.}
    \label{fig:hadamard-magic-state-usage}
\end{figure}
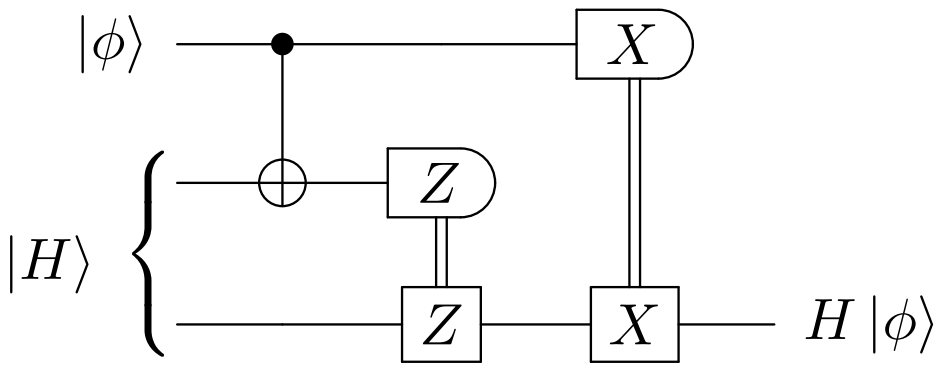

A Hadamard is evaluated by consuming a Hadamard magic state $\ket H=(I\otimes H)\ket{\EPR}$ with the circuit of \Cref{fig:hadamard-magic-state-usage}. It uses only a $\CNOT$, Pauli-basis measurements and Pauli corrections, and the corrections are key updates.

\bigskip
\begin{breakablealgorithm}
    \caption{Hadamard Evaluation}
    \label{proto:eval-hadamard}
    \textbf{Inputs}:
    \begin{itemize}
        \item Verifier holds the permutation $\pi$, the key $(x_1,z_1)$ of the input $\rho$ and the keys $(x_2,z_2)$, $(x_3,z_3)$ of the magic state $\ket H$ (\Cref{fig:hadamard-magic-state-usage}).
        \item Prover holds the ciphertexts $\TEnc_{\pi,x_1,z_1}(\rho)$ and $\TEnc_{\pi,(x_2,x_3),(z_2,z_3)}(\dyad H)$.
    \end{itemize}
    \textbf{Protocol Steps}:
    \begin{enumerate}
        \item The parties evaluate the circuit in \Cref{fig:hadamard-magic-state-usage}. They evaluate the $\CNOT$ gate using \Cref{proto:eval-cnot}, perform the measurements using \Cref{proto:eval-meas}, and then do the corrections, which depend on the decoded outcomes, by updating the key of the output as in \Cref{proto:eval-pauli}.
    \end{enumerate}
\end{breakablealgorithm}
\bigskip

\subsection{Controlled Gates}

For a gate $E\in\set{X,Z,\CNOT,H}$ and a bit $c$ known only to the verifier (for example the outcome of an earlier measurement) we write $E^c$ for the gate that applies $E$ if $c=1$ and the identity if $c=0$. For $E\in\set{X,Z}$, the verifier evaluates $E^c$ by updating the keys when $c=1$. For $E\in\cG_{\mathrm{gad}}=\set{\CNOT,H}$, the prover uses a distilled gadget pair for $E$ (\Cref{sec:garden-hose-gadgets}). Every controlled gate uses a new gadget pair, with its own order bit, which hides from the prover which of the two gadgets of the pair applies $E$ (\Cref{sec:distill-gadget-pairs}).

We first describe how a gadget pair is used on plaintexts. For a Clifford gate $E$ on $\gadgetsz$ qubits and a key $(x,z)\in\set{0,1}^{2\gadgetsz}$, let $\updateOTP(E,x,z)$ be the key $(x',z')$ such that $EX^xZ^z=X^{x'}Z^{z'}E$, up to a phase. We write the outcomes of the Bell measurements of a teleportation as the key of the pad that it leaves on the teleported state.

\bigskip
\begin{breakablealgorithm}
    \caption{Gadget-Pair Evaluation}
    \label{proto:eval_gadget}
    \textbf{Inputs}:
    \begin{itemize}
        \item Both parties know a gate $E\in\cG_{\mathrm{gad}}$ on $\gadgetsz$ qubits.
        \item Verifier holds the control bit $c\in\set{0,1}$ and the order bit $\gadgetperm$.
        \item Prover holds the gadget pair $\ket{\gadgetpair(E,\gadgetperm)}=\ket{\gadget(E,\gadgetperm)}\otimes\ket{\gadget(E,1-\gadgetperm)}$, an input state $\ket\phi$ on $\gadgetsz$ qubits, and an ancilla state $\ket\chi$ on $\gadgetsz$ qubits (\Cref{def:garden-hose-gadget-pair}).
    \end{itemize}
    \textbf{Outputs}:

    \noindent Verifier outputs a key $(x,z)$, and Prover outputs a state on $\gadgetsz$ qubits, which in the honest case is $X^xZ^zE^c\ket\phi$. \\

    \textbf{Protocol Steps}:
    \begin{enumerate}
        \item Verifier sends the masked bit $u:=c\oplus\gadgetperm$. Prover uses gadget $u$ of the pair, which is $\ket{\gadget(E,c)}$.
        \item Prover teleports $\ket\phi$ into the upper row of the input layer, using the first halves of its EPR pairs, and $\ket\chi$ into the lower row in the same way. Prover sends the outcomes $(x_\gadgetup,z_\gadgetup)$ and $(x_\gadgetdown,z_\gadgetdown)$ of the two teleportations.
        \item Verifier computes the key of the input state after the input layer. If $c=0$, the input state is in the upper row, with key $(x_\gadgetup,z_\gadgetup)$. If $c=1$, it is in the lower row, where $E$ was applied, with key $\updateOTP(E,x_\gadgetup,z_\gadgetup)$.
        \item Prover teleports both rows through the output layer and sends the outcomes $(x'_\gadgetup,z'_\gadgetup)$ and $(x'_\gadgetdown,z'_\gadgetdown)$.
        \item Verifier adds to the key of the input state the outcome of the row that held it: $(x'_\gadgetup,z'_\gadgetup)$ if $c=0$, and $(x'_\gadgetdown,z'_\gadgetdown)$ if $c=1$. In both cases, the output layer leaves the input state in the upper row.
        \item Prover outputs the second halves of the upper row of the output layer, and Verifier outputs the key of the input state.
    \end{enumerate}
\end{breakablealgorithm}
\bigskip

\begin{lemma}[Correctness of gadget-pair evaluation]
\label{lem:eval-gadget-correctness}
With an honest prover, the outputs of \Cref{proto:eval_gadget} satisfy $\ket\psi=X^xZ^zE^c\ket\phi$, up to a global phase.
\end{lemma}
\begin{proof}
Gadget $u$ has gate bit $u\oplus\gadgetperm=c$, so the input state is teleported through $E$ exactly when $c=1$ (\Cref{sec:distill-gadget-pairs}). Each teleportation leaves a Pauli whose key is its outcome. If $c=1$, the gate $E$ is applied after the Pauli of the input layer, and $\updateOTP$ gives the key of this Pauli after $E$, since $EX^xZ^z=X^{x'}Z^{z'}E$.
\end{proof}

On trap-code ciphertexts, the verifier holds the control bit, which is typically the decoded outcome of an earlier measurement. The same bit may control several gates. Every teleportation is done with a $\CNOT$ and two measurements, as described below.

\bigskip
\begin{breakablealgorithm}
    \caption{Controlled-Gate Evaluation}
    \label{proto:eval-measurement-controlled-clifford}
    \textbf{Inputs}:
    \begin{itemize}
        \item Both parties know a gate $E\in\set{X,Z}\cup\cG_{\mathrm{gad}}$.
        \item Prover holds the input ciphertext $\sigma_{\mathrm{in}}$. For $E\in\cG_{\mathrm{gad}}$, it also holds a distilled ciphertext $\sigma_{\mathrm{gad}}$ of the gadget pair for $E$, and $\gadgetsz$ fresh distilled ciphertexts $\sigma_{\mathrm{anc}}$ of $\ket0$.
        \item Verifier holds the control bit $c$, the permutation $\pi$ and the keys of these ciphertexts. For $E\in\cG_{\mathrm{gad}}$, it also holds the order bit $\gadgetperm$ of the gadget pair.
    \end{itemize}
    \textbf{Protocol Steps}:
    \begin{enumerate}
        \item If $E\in\set{X,Z}$ and $c=1$, Verifier updates the key of $\sigma_{\mathrm{in}}$ as in \Cref{proto:eval-pauli}.
        \item If $E\in\cG_{\mathrm{gad}}$, the parties run \Cref{proto:eval_gadget} with $\sigma_{\mathrm{gad}}$, the input $\sigma_{\mathrm{in}}$ and the ancilla $\sigma_{\mathrm{anc}}$. Each teleportation applies \Cref{proto:eval-cnot} from the teleported qubit to the first half of an EPR pair, followed by a Hadamard-basis measurement of the teleported qubit and a computational-basis measurement of this half (\Cref{proto:eval-meas}). Verifier rejects if a check fails, and computes all keys from the decoded outcomes.
        \item If $E\in\set{X,Z}$, Prover outputs $\sigma_{\mathrm{in}}$ and Verifier outputs its updated key. If $E\in\cG_{\mathrm{gad}}$, Prover and Verifier output the ciphertext and the key that \Cref{proto:eval_gadget} outputs. Verifier deletes all other keys of this step.
    \end{enumerate}
\end{breakablealgorithm}
\bigskip

\begin{lemma}[Correctness of the evaluation]
    \label{lem:non-ccz-evaluation-correctness}
    Suppose that the prover and the distilled states (\Cref{sec:distillation} and \Cref{sec:garden-hose-gadgets}) are honest. After a gate $E$ or $E^c$ with $E\in\set{X,Z,\CNOT,H}$, the prover holds a ciphertext of the ideal output under the verifier's key, and after a measurement in a basis $B\in\set{\mathsf Z,\mathsf X}$, the verifier holds the ideal outcome.
\end{lemma}
\begin{proof}
    For Pauli gates, $\CNOT$ and the measurements, this follows from the transversal operations and the key updates. The Hadamard follows from the circuit in \Cref{fig:hadamard-magic-state-usage}, and the controlled gates from \Cref{lem:eval-gadget-correctness}, applied to the verifier's control bit.
\end{proof}

\subsection{Security of the Evaluation}
\label{sec:non-ccz-evaluation-security}
\label{sec:non-ccz-evaluation-secure-ct}
\label{sec:non-ccz-evaluation-secure-factorizable}

We now put these protocols together, and consider a sequential composition of them, where each protocol may depend on the decoded outcomes of the earlier ones.\label{def:non-ccz-evaluation-segment} Let $R_{\mathrm{in}}$ be the ciphertexts at the beginning of the composition, including the magic states and gadget pairs that it uses, $R_{\mathrm{out}}$ the ciphertexts that the composition outputs, and $R_{aux}$ the prover's other registers. The \emph{decoded transcript} $t$ records the decoded outcomes, the results of the checks and the masked bits, and it is \emph{accepted} if all checks pass. As in \Cref{sec:distillation-adv-model}, we expand the prover's operation in the Pauli basis of each measured register (\Cref{def:twirled-distillation-adversary}), and we include a ciphertext-level attack on the input in the prover's first operation. We do not condition on acceptance: a rejected branch is replaced by the flag $\rej$ with the same weight.\label{eq:eval-unconditioned-permutation-state}

We proceed by analyzing the attacks on each measurement, depending on how many outcomes they flip. After the twirling, an attack on a measured register is a Pauli $Q$ applied right before the measurement, which flips the outcomes of the qubits where it does not commute with the measurement basis.

\begin{definition}[Weight of attack on measurement]
    \label{def:evaluation-pauli-history-weight}
    For a measurement in the basis $B\in\set{\mathsf X,\mathsf Z}$ and a Pauli $Q=\bigotimes_{j=1}^{3\lambda}Q_j$, let
    \begin{equation}
        W_B(Q)
        :=
        \set{j\in[3\lambda]:Q_jB=-BQ_j}
        \label{eq:trap-measurement-flip-support}
    \end{equation}
    be the set of flipped outcomes. So $W_{\mathsf Z}(Q)$ is the set of positions where $Q$ is $X$ or $Y$, and $W_{\mathsf X}(Q)$ the set where it is $Z$ or $Y$. A history of Paulis on the measured registers is \emph{low weight} if $\abs{W_B(Q)}<d_{\qecc}$ at every measurement, and \emph{high weight} otherwise.
\end{definition}

A low-weight history either flips a checked trap, or flips fewer than $d_{\qecc}$ outcomes of the data qubits, which the decoder detects or corrects. So the branch is either rejected or equal to the honest branch.

\begin{lemma}[Low-weight attacks]
    \label{lem:low-weight-evaluation-correctness}
    Consider plaintext-good inputs, that is, inputs with only a ciphertext-level attack (\Cref{def:ciphertext-level-attack-map}), and a low-weight history $\vec Q$ that depends neither on $\pi$ nor on the keys. For every $\pi$ and every decoded transcript $t$, the branch of $\vec Q$ with transcript $t$ is either equal to the branch of the honest prover with transcript $t$, or it is rejected with the same weight.
\end{lemma}

\begin{proof}
    Consider one measurement in the basis $B$ with the Pauli $Q$, and let $W=W_B(Q)$. Since $\abs{W}<d_{\qecc}$, either $W$ contains a checked trap and the branch is rejected, or the flip on the data qubits has weight less than $d_{\qecc}$. In the second case, by \Cref{eq:css-decoder-low-weight-correctness}, the decoder either rejects or returns the same logical outcome as in the honest branch, and whether it rejects depends only on the flip, not on the logical value. The parts of $Q$ that commute with the basis only give phases. So an accepted measurement acts as the ideal measurement, also on a reference register entangled with the measured qubit.

    The pad of the measured register makes the raw outcomes uniform. Shifting the pad by $W$ is a bijection that makes the raw outcomes equal to those of the honest branch. The key updates of the protocols are bijections of the remaining keys, so these keys stay uniform and independent of the decoded outcomes. By induction over the measurements, every accepted branch of $\vec Q$ corresponds to the honest branch with the same transcript and the same weight. If a check rejects, we continue the honest branch only to complete the transcript $t$, and replace it by $\rej$ with the same weight. The same final ciphertext-level operator acts on both branches.

    More concretely, let $\sigma_t^{\pi}$ be the state of the honest branch with transcript $t$, on all registers except $\pi$, before the final ciphertext-level operator. Then there are bits $a_t(\pi)\in\set{0,1}$, depending on $\vec Q$, such that the final state of $\vec Q$ is
    \begin{equation}
        \E_{\pi\leftarrow\Sym(3\lambda)}
        \sqparen{
            \sum_t s_t(\pi)
            \otimes\dyad{\pi}_V
        },
        \qquad\text{where}\quad
        s_t(\pi)
        :=
        a_t(\pi)\,\sigma_t^{\pi}
        +
        \parens{1-a_t(\pi)}
        \Tr\parens{\sigma_t^{\pi}}
        \dyad{\rej}.
        \label{eq:low-weight-evaluation-permutation-normal-form}
    \end{equation}
    \label{eq:low-weight-evaluation-branch-normal-form}%
    Here $a_t(\pi)=1$ if the branch with transcript $t$ is accepted, and summing over the transcripts gives the claim.
\end{proof}

Next we show that a high-weight attack is accepted only with small weight: the traps detect it, except with probability at most $(2/3)^{d_{\qecc}}$.

\begin{lemma}[High-weight attacks]
    \label{lem:high-weight-evaluation-rejection}
    Consider a measurement of a plaintext-good ciphertext in a basis $B\in\set{\mathsf X,\mathsf Z}$, preceded by a Pauli $Q$ that does not depend on $\pi$, with $w:=\abs{W_B(Q)}\geq d_{\qecc}$. Suppose that the weight $\ell_Q(\pi)$ of this branch right before the measurement satisfies
    \begin{equation}
        0\leq\ell_Q(\pi)\leq\mu_Q
        \label{eq:high-weight-live-mass-domination}
    \end{equation}
    for every $\pi$, where $\mu_Q$ is the trace of the ciphertext-level operator of this branch on the maximally mixed state, as in \Cref{eq:ciphertext-reference-budget}. Then the probability $p_{\acc}(Q)$ that the measurement accepts this branch, averaged over a uniform $\pi$, satisfies
    \begin{equation}
        p_{\acc}(Q)
        \leq
        \mu_Q
        \parens{\frac23}^{d_{\qecc}}.
        \label{eq:single-high-weight-measurement-bound}
    \end{equation}
    Hence, for the terms $Q_\kappa$ of the twirled ciphertext-level attack (\Cref{lem:twirling-during-distillation}), with $\sum_\kappa\mu_\kappa\leq1$, the total probability of acceptance at this measurement is at most $(2/3)^{d_{\qecc}}$.
\end{lemma}

\begin{proof}
    Let $W:=W_B(Q)$, and let $T$ be the set of positions of the $\lambda$ traps that a $B$-basis measurement checks. For a uniform $\pi$, $T$ is a uniform set of $\lambda$ of the $3\lambda$ positions. If $W$ contains a position of $T$, the Pauli flips a checked trap and the measurement rejects. The $w$ positions of $W$ avoid $T$ with probability
    \begin{equation*}
        \Pr_\pi\sqparen{W\cap T=\emptyset}
        =
        \frac{\binom{2\lambda}{w}}{\binom{3\lambda}{w}}
        \leq
        \parens{\frac23}^{w},
    \end{equation*}
    which is zero if $w>2\lambda$. Since the weight of the branch is at most $\mu_Q$ for every $\pi$, we get $p_{\acc}(Q)\leq\mu_Q\Pr_\pi\sqparen{W\cap T=\emptyset}\leq\mu_Q(2/3)^{d_{\qecc}}$. Summing over $\kappa$ gives the last claim.
\end{proof}

Together, the low-weight and high-weight lemmas bound the weight with which the prover is accepted after a deviation that changes the output. A low-weight history gives the honest output or is rejected. Every other history has a first measurement where it has high weight, and the measured ciphertext is still plaintext-good there. The terms of the ciphertext-level attack at this measurement, indexed by $\kappa$ as in \Cref{lem:twirling-during-distillation}, satisfy $\ell_\kappa(\pi)\leq\mu_\kappa$ and $\sum_\kappa\mu_\kappa\leq1$ by \Cref{eq:distillation-live-mass-budget} and \Cref{eq:ciphertext-instrument-condition}, and earlier checks only decrease the weights. So \Cref{lem:high-weight-evaluation-rejection} bounds their accepted weight by $(2/3)^{d_{\qecc}}$.

This argument needs the normalization $\sum_\kappa\mu_\kappa\leq1$ at every measurement. Controlled gates could break it, since a controlled gate reveals the masked bit $u=c\oplus\gadgetperm$, and the later operations of the prover may depend on it. Every order bit is used for one masked bit only, and the gadget pairs that are not used yet are in their ideal state. The next lemma shows that, as a consequence, the normalization still holds after summing over the masked bits.

\begin{lemma}[Masked bits preserve normalization]
\label{lem:fresh-gadget-mask-budgets}
If every order bit is uniform and used for one masked bit only, then summing over the masked bits and decoded outcomes preserves the normalization condition \Cref{eq:ciphertext-instrument-condition}.
\end{lemma}

\begin{proof}
In our protocols, the masked bits determine which gates and measurements the prover applies, and an order bit that is not used yet appears only in its own gadget pair, which is in its ideal state, and in weights in $[0,1]$ of the other plaintext-level operators. Let $D=(d_1,\ldots,d_m)$ be the order bits of the gadget pairs, $U=(u_1,\ldots,u_m)$ the masked bits $u_j=c_j\oplus d_j$, and $w_{\kappa,\alpha}(\pi,D)\in[0,1]$ the weights. Fix $U$ and a sequence $\alpha$ of decoded outcomes. The order bits that are used can be recovered one by one from
\begin{equation}
    d_j=u_j\oplus c_j(\alpha_{<j},U_{<j},D_{<j}),
    \label{eq:fresh-mask-reindexing}
\end{equation}
where the earlier order bits are given by the same equation. For a fixed $\alpha$, this is a bijection between the order bits and the masked bits. The control bit of a gadget pair does not depend on its own order bit, and after this substitution, the gadget that is used is $\ket{\gadget(E_j,c_j(\alpha))}$. So, without the weights, the plaintext evolution is an ordinary adaptive instrument, in which the decoded outcomes select the gadgets. The ancillas of the lower row are fresh ciphertexts of $\ket0^{\otimes\gadgetsz}$, which do not depend on the order bits, so the teleportations of both rows are part of the same instrument. Deleting the keys of the lower output row makes it maximally mixed before the ciphertext-level operator acts, as for the unused gadgets. For fixed $\kappa$, $U$ and $\pi$, let $F_{\kappa,U,\alpha}^{\pi}$ be the Kraus operators of this instrument. They satisfy
\begin{equation}
    \begin{aligned}
        \sum_\alpha (F_{\kappa,U,\alpha}^{\pi})^\dagger F_{\kappa,U,\alpha}^{\pi}&\leq I,\\
        \sum_\alpha w_{\kappa,\alpha}(\pi,D(U,\alpha)) (F_{\kappa,U,\alpha}^{\pi})^\dagger F_{\kappa,U,\alpha}^{\pi}&\leq I,
    \end{aligned}
    \label{eq:fresh-mask-inner-normalization}
\end{equation}
where the weights also include all earlier checks. For fixed $U$, \Cref{lem:ciphertext-budget-propagation} bounds the sum of the $\mu$'s over the histories by the incoming bound. The uniform order bits contribute a factor $2^{-m}$ after the substitution \Cref{eq:fresh-mask-reindexing}. So multiplying every ciphertext-level operator for fixed $U$ by $2^{-m/2}$ and summing over the $2^m$ values of $U$ preserves the incoming bound. After a controlled gate, the same argument applies to the order bits used so far. The plaintext-level operators do not depend on the unused order bits, which still appear only in their own ideal gadget pairs and in the weights, so the assumptions hold again after every controlled gate.
\end{proof}

If the inputs have plaintext-level attacks, the evaluation cannot remove them, since, unlike distillation, it does not compare several copies of the same state. What we need instead is that the evaluation keeps the factorizable form, so that the dependence on the permutation stays under the pad. For this we use a version of the factorizable form in which the plaintext-level operators may act on the whole register. It is stated relative to a reference state, which in our uses is the trap encoding of the honest output, for example the encoded magic states produced in the CCZ distillation.

\begin{definition}[Factorizable form relative to a reference state]
    \label{def:reference-factorizable-form}
    Fix a normalized trap-encoded reference state $\ket{\widetilde\Psi_\pi}$ on a register $R$ and a normalized auxiliary state $\ket{aux}$. A family of states $\set{\rho^\pi}_\pi$ has \emph{factorizable form relative to $\ket{\widetilde\Psi_\pi}$} if
    \begin{equation}
        \rho^\pi
        =
        \sum_{\kappa,\alpha}
        \E_{x,z}
        \sqparen{
            A_{ct,\kappa}
            \parens{
                X^xZ^z A_{pt,\kappa,\alpha}(\pi)
                \dyad{\widetilde\Psi_\pi}
                A_{pt,\kappa,\alpha}(\pi)^\dagger Z^zX^x
                \otimes\dyad{aux}
            }
            A_{ct,\kappa}^\dagger
            \otimes\dyad{x,z}_{V}
        },
        \label{eq:reference-factorizable-form}
    \end{equation}
    \label{eq:reference-factorizable-component}%
    where the ciphertext-level operators $A_{ct,\kappa}$ act on $RR_{aux}$, depend neither on $\pi$ nor on the keys, and satisfy, with $\Omega_R$ as in \Cref{eq:ciphertext-reference-budget},
    \begin{equation}
        \sum_{\kappa}
        \Tr\parens{A_{ct,\kappa}\Omega_RA_{ct,\kappa}^\dagger}
        \leq1,
        \label{eq:reference-factorizable-ciphertext-instrument}
    \end{equation}
    and the plaintext-level operators $A_{pt,\kappa,\alpha}(\pi)$ act on $R$ and satisfy, for every $\kappa$ and $\pi$,
    \begin{equation}
        \sum_{\alpha}
        A_{pt,\kappa,\alpha}(\pi)^\dagger
        A_{pt,\kappa,\alpha}(\pi)
        \leq
        \identity.
        \label{eq:reference-factorizable-plaintext-instrument}
    \end{equation}
\end{definition}

This is essentially the form of a bad term of the distillation invariant (\Cref{def:distillation-invariant}), except that the plaintext-level operators may act on the whole register $R$.

Finally, we show that the evaluation keeps the factorizable form. This is used when Clifford gates are evaluated on copies that may be plaintext-bad, as in the CCZ distillation of \Cref{sec:ccz_and_universal}. Such an evaluation never moves the dependence on the permutation outside the pad, so its output can be treated like the output of the MBQC stage, and distilled or checked further.

\begin{lemma}[Evaluation preserves factorizable form]
    \label{lem:non-ccz-evaluation-preserves-factorizable-attacks}
    Consider a sequential composition of the protocols of this section whose input has factorizable form. If gadget pairs are used, assume that the assumptions of \Cref{lem:fresh-gadget-mask-budgets} hold. Then for every accepted decoded transcript $t$, the accepted output has factorizable form relative to any normalized trap-encoded reference state $\ket{\widetilde\Psi_{\mathrm{out},t,\pi}}$ on $R_{\mathrm{out}}$. The normalization holds jointly over all transcripts and masked bits.
\end{lemma}

\begin{proof}
    Let the input have factorizable form relative to $\ket{\widetilde\Psi_{\mathrm{in},\pi}}$. Include each operator $A_{ct,\kappa_0}$ of the input in the prover's first operation, and apply the twirling of \Cref{lem:twirling-during-distillation} along the sequence. This extends $\kappa_0$ by a history $h$ to the index $\kappa'=(\kappa_0,h)$. The final ciphertext-level operator $A'_{ct,\kappa'}$ depends neither on the plaintext index nor on $\pi$ or the keys, and by \Cref{lem:ciphertext-budget-propagation} and \Cref{lem:fresh-gadget-mask-budgets},
    \begin{equation}
        \sum_{\kappa'}
        \Tr\parens{A'_{ct,\kappa'}\Omega_{R_{\mathrm{out}}}
                    (A'_{ct,\kappa'})^\dagger}\leq1.
        \label{eq:non-ccz-evaluation-output-ciphertext-instrument}
    \end{equation}

    Fix $\kappa'$, $\pi$ and $t$. It remains to describe the state under the pad. We follow the measurements in the order given by $t$, start the plaintext index with $\alpha_0\in\cI_{pt}^{\mathrm{in}}$, and add every decoded outcome to it. Right before a measurement of a register $R_i$, expand each state under the pad in the measurement basis $\set{\ket\mu}_{\mu\in\cI_i}$:
    \begin{equation}
        \ket{\phi_\alpha^\pi}
        =
        \sum_{\mu\in\cI_i}
        \ket{\phi_{\alpha,\mu}^\pi}
        \otimes\ket{\mu}_{R_i}.
        \label{eq:non-ccz-evaluation-measurement-expansion}
    \end{equation}
    The Pauli fixed by $h$ permutes this basis up to phases. So the next decoded outcome in $t$ selects a set of values $\mu$, which may depend on $\kappa'$, $\pi$ and $t$, but not on the keys of the remaining registers. Values that are rejected or do not occur give zero. The key updates of the protocols are bijections, so averaging over the key of the measured register leaves the keys of the remaining registers uniform and independent of the plaintext index. An outcome that the prover keeps is already part of the action of $A'_{ct,\kappa'}$ on $R_{aux}$.

    If the key of an unmeasured register $F$ is deleted, we expand its plaintext in a fixed basis and add the basis state to the plaintext index. Averaging over the deleted key traces out this plaintext and gives a maximally mixed $\identity_F/\dim F$ before the ciphertext-level operator acts. Preparing a basis state of it contributes $(\dim F)^{-1/2}$ to the ciphertext-level operator and a basis label to its index, and summing over the labels preserves the normalization, as in \Cref{lem:ciphertext-budget-propagation}.

    After all measurements, the plaintext indices $\alpha\in\cI_{pt}^{\mathrm{out}}$ consist of an input index, the decoded outcomes and the basis labels of deleted registers. Each $\alpha$ gives a subnormalized state $\ket{\phi_{\kappa',\alpha,t}^\pi}$ on $R_{\mathrm{out}}$ under a uniform pad. The input normalization and the fact that the protocols are trace non-increasing give
    \begin{equation}
        \sum_{\alpha\in\cI_{pt}^{\mathrm{out}}}
        \norm{\ket{\phi_{\kappa',\alpha,t}^\pi}}^2
        \leq
        \sum_{\alpha_0\in\cI_{pt}^{\mathrm{in}}}
        \norm{
            A_{pt,\kappa_0,\alpha_0}(\pi)
            \ket{\widetilde\Psi_{\mathrm{in},\pi}}
        }^2
        \leq
        1.
        \label{eq:non-ccz-evaluation-output-plaintext-mass}
    \end{equation}
    For a normalized trap-encoded output reference $\ket{\widetilde\Psi_{\mathrm{out},t,\pi}}$, let
    \begin{equation}
        A'_{pt,\kappa',\alpha,t}(\pi)
        :=
        \ket{\phi_{\kappa',\alpha,t}^\pi}
        \bra{\widetilde\Psi_{\mathrm{out},t,\pi}}.
        \label{eq:non-ccz-evaluation-output-plaintext-operator}
    \end{equation}
    Then $A'_{pt,\kappa',\alpha,t}(\pi)\ket{\widetilde\Psi_{\mathrm{out},t,\pi}}=\ket{\phi_{\kappa',\alpha,t}^\pi}$, and \Cref{eq:non-ccz-evaluation-output-plaintext-mass} gives
    \begin{equation}
        \sum_{\alpha\in\cI_{pt}^{\mathrm{out}}}
        A'_{pt,\kappa',\alpha,t}(\pi)^\dagger
        A'_{pt,\kappa',\alpha,t}(\pi)
        =
        \parens{\sum_{\alpha\in\cI_{pt}^{\mathrm{out}}}
            \norm{\ket{\phi_{\kappa',\alpha,t}^\pi}}^2}
        \dyad{\widetilde\Psi_{\mathrm{out},t,\pi}}
        \leq
        \identity.
        \label{eq:non-ccz-evaluation-output-plaintext-instrument}
    \end{equation}

    If $t$ is not fixed, all decoded outcomes stay in the plaintext index, and the sum of the squared norms is still at most one, since they are branches of the same instrument. For masked bits, we use \Cref{eq:fresh-mask-inner-normalization}, including the weights, so an unused order bit appears only in its own ideal gadget pair and in the weights. Registers whose keys are deleted give independent maximally mixed factors, which preserves the normalization.

    Finally, we restore the uniform pad of the output and apply $A'_{ct,\kappa'}$ outside it. With \Cref{eq:non-ccz-evaluation-output-ciphertext-instrument} and \Cref{eq:non-ccz-evaluation-output-plaintext-instrument}, summing over $\kappa'$ gives the factorizable form of \Cref{def:reference-factorizable-form}.
\end{proof}

\section{Distillation of Trap-Encoded CCZ Magic States}
\label{sec:ccz_and_universal}

The previous section shows how to evaluate Clifford gates and measurements on trap-code ciphertexts. To make the evaluation universal, it remains to distill the magic state
\begin{equation}
    \ket{\ccz}
    :=
    \parens{I\otimes I\otimes H}
    \ccz\ket{+}^{\otimes3}.
    \label{eq:ccz-magic-state}
\end{equation}
\label{def:ccz-magic-state}%

The target circuit is then compiled into $H$ and $\ccz$ gates in \Cref{sec:evaluation}, and we distill one copy of $\ket{\ccz}$ for each of its $\ccz$ gates.

\begin{figure}[htbp]
    \centering
    \resizebox{0.72\linewidth}{!}{%
    $
    \Qcircuit @C=0.85em @R=0.65em {
    & \push{\ket{+}}
        & \ctrl{2}
        & \ctrl{3}
        & \qw
        & \qw
        & \qw
        & \ctrl{1}
        & \qw
        & \ctrl{2}
        & \gate{X}
        & \qw
        & \qw \\
    & \push{\ket{+}}
        & \ctrl{1}
        & \qw
        & \ctrl{3}
        & \qw
        & \qw
        & \control \qw
        & \gate{X}
        & \qw
        & \qw
        & \ctrl{1}
        & \qw \\
    & \push{\ket{0}}
        & \targ
        & \qw
        & \qw
        & \qw
        & \targ
        & \gate{Z}\cwx[-1]
        & \qw
        & \targ
        & \qw
        & \targ
        & \gate{H}
        & \qw \\
    & \lstick{a}
        & \qw
        & \targ
        & \qw
        & \qw
        & \qw
        & \qw
        & \qw
        & \qw
        & \measureD{Z}\cwx[-3]
        & \cctrl{-1} \\
    & \lstick{b}
        & \qw
        & \qw
        & \targ
        & \qw
        & \qw
        & \qw
        & \measureD{Z}\cwx[-3]
        & \cctrl{-2} \\
    & \lstick{c}
        & \qw
        & \qw
        & \gate{H}
        & \qw
        & \ctrl{-3}
        & \measureD{X}\cwx[-3]
        \gategroup{1}{2}{3}{3}{.7em}{--}
        \gategroup{1}{8}{2}{8}{.7em}{-}
        \gategroup{1}{10}{3}{10}{.7em}{-}
        \gategroup{2}{12}{3}{12}{.7em}{-}
    }
    $%
    }
    \caption{$\ccz$ state injection with $\ket{\ccz}$~\cite[Figure~3]{PR13}.}
    \label{fig:ccz-use}
\end{figure}
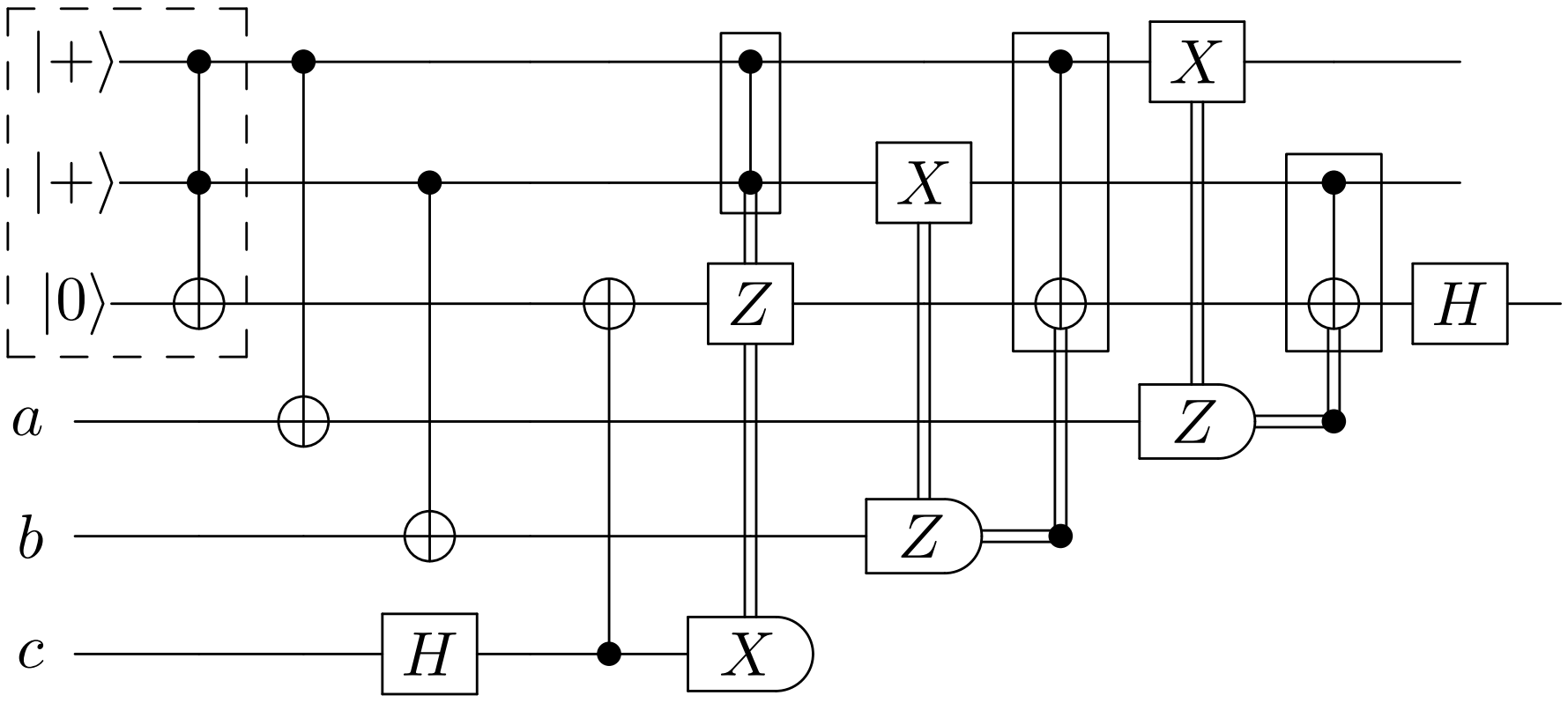

We distill $\ket{\ccz}$ using the $\llbracket14,2,2\rrbracket$ triorthogonal code~\cite{BH12,PR13}.
One block of the distillation takes fourteen copies of $\ket{\ccz}$ and has two outputs, of which we keep the first. As in \Cref{sec:distillation}, we analyze one block with at most one plaintext-bad input or with two or more, and combine the blocks along a tree. Inside the block, a $\ccz$ gate is applied by consuming one copy of $\ket{\ccz}$ with the circuit of \Cref{fig:ccz-use}, which we call a \emph{state injection}.

\begin{lemma}[Correctness of $\ccz$ injection]
\label{lem:ccz-magic-state-injection-correctness}
Let $\mathcal F_{\ccz}$ be the channel of \Cref{fig:ccz-use}, including the corrections that depend on the measurement outcomes, with the measured registers discarded. For every three-qubit state $\rho$,
\begin{equation}
    \mathcal F_{\ccz}
    \parens{\dyad{\ccz}\otimes\rho}
    =
    \ccz\rho\ccz^\dag.
    \label{eq:ccz-magic-state-injection-correctness}
\end{equation}
\end{lemma}
\begin{proof}
 This is the state injection circuit of~\cite{PR13} (Figure 3). Write $\ket{\ccz}=\frac12\sum_{x,y}\ket{x,y,xy}$, and take an input basis state $\ket{a,b,c}$ and measurement outcomes $m_a,m_b,m_c$. The $\CNOT$ gates and the measurements of $a$ and $b$ fix $x=a\oplus m_a$ and $y=b\oplus m_b$. The Hadamard gate, the $\CNOT$ gate and the measurement of $c$ map the third qubit of the magic state to $\frac1{\sqrt2}\sum_z(-1)^{(c\oplus m_c)z}\ket{xy\oplus z}=(-1)^{(c\oplus m_c)xy}H\ket{c\oplus m_c}$, and the branch has amplitude $1/\sqrt8$. The corrections $Z^{m_c}$ and $\controlZ^{m_c}$ turn the magic state into $(-1)^{cxy}\ket{x,y}H\ket c$. The corrections $X^{m_b}$ and $\CNOT^{m_b}$ replace $y$ by $b$ and the phase by $(-1)^{cxb}$, and $X^{m_a}$ and $\CNOT^{m_a}$ replace $x$ by $a$ and the phase by $(-1)^{abc}$. After the final Hadamard gate, every branch has applied $\ccz/\sqrt8$, and summing over the branches proves the claim, also for inputs entangled with a reference register.
\end{proof}

\subsection{The \texorpdfstring{$\llbracket14,2,2\rrbracket$}{[[14,2,2]]} Triorthogonal Code}
\label{sec:k2-triorthogonal-code}

We use the $\llbracket14,2,2\rrbracket$ code of the triorthogonal family of Bravyi and Haah~\cite{BH12}, with $k=2$, and the transversal $\ccz$ of Paetznick and Reichardt~\cite{PR13}. The code encodes two logical qubits into fourteen physical qubits and detects every error on one physical qubit. We write $\oenc$ for its encoding map. Its triorthogonal matrix is
\begin{equation}
G
:=
\left[
\begin{array}{rrrrrrrrrrrrrr}
1&1&1&1&1&1&1&0&0&0&0&0&0&0\\
0&0&0&0&0&0&0&1&1&1&1&1&1&1\\ \hline
1&0&1&0&1&0&1&1&0&1&0&1&0&1\\
0&1&1&0&0&1&1&0&1&1&0&0&1&1\\
0&0&0&1&1&1&1&0&0&0&1&1&1&1
\end{array}
\right]
=:
\begin{bmatrix}G_1\\G_0\end{bmatrix},
\label{eq:k2-triorthogonal-matrix}
\end{equation}
where $G_1$ contains the two rows $f^{(1)},f^{(2)}$ of odd weight, and $G_0$ the three rows of even weight. The matrix is triorthogonal, as defined in~\cite{BH12}: any two and any three distinct rows overlap on an even number of coordinates.
The code is a CSS code, and its check matrices are
\begin{equation}
    H_X :=G_0
    \label{eq:k2-css-check-spaces}
\end{equation}
and a fixed matrix $H_Z$ of full row rank with
\begin{equation}
    \operatorname{rowspan}(H_Z) =\operatorname{rowspan}(G)^\perp.
    \label{eq:k2-z-check-matrix}
\end{equation}
The stabilizer generators are $X(g)$ for the three rows $g$ of $H_X$ and $Z(h)$ for the nine rows $h$ of $H_Z$, and they leave two logical qubits, with the logical Paulis
\begin{equation}
    \overline X_a =X(f^{(a)}),
    \qquad
    \overline Z_a =Z(f^{(a)}),
    \qquad a\in[2].
    \label{eq:k2-logical-paulis}
\end{equation}
Since the code detects every error on one qubit, every column of $H_X$ and of $H_Z$ is nonzero.

\begin{lemma}[Transversal $\ccz$ for $\oenc$]
\label{lem:k2-oenc-transversal-ccz}
Consider three code blocks $B_1,B_2,B_3$, where block $B_r$ has the logical qubits $L_{r,1},L_{r,2}$. Applying $\ccz$ to the fourteen triples of corresponding physical qubits applies two logical $\ccz$ gates: for every state $\ket\psi$ on the six logical qubits,
\begin{align}
\ccz^{\otimes14}
\parens{\bigotimes_{r=1}^3\oenc_{B_r}}
\ket\psi
=
\parens{\bigotimes_{r=1}^3\oenc_{B_r}}
\ccz_{L_{1,1}L_{2,1}L_{3,1}}
\ccz_{L_{1,2}L_{2,2}L_{3,2}}
\ket\psi.
\label{eq:k2-oenc-transversal-ccz}
\end{align}
\end{lemma}
\begin{proof}
This is the case $k=2$ of~\cite{PR13}. For $x=(x_1,x_2)\in\mathbb F_2^2$, the encoded basis state is the uniform superposition of $\ket{x_1f^{(1)}+x_2f^{(2)}+g}$ over $g\in\operatorname{rowspan}(G_0)$. By triorthogonality, the transversal $\ccz$ on three such states gives the phase $(-1)^{x_1y_1z_1+x_2y_2z_2}$, which is the phase of the two logical $\ccz$ gates.
\end{proof}

We fix encoding and decoding circuits with CNOT and Hadamard gates, as standard for CSS codes~\cite{Gottesman97}. Let
\begin{equation}
    A_{\oenc}
    :=
    \begin{bmatrix}G\\ E_{\oenc}\end{bmatrix}
    \in\operatorname{GL}_{14}(\mathbb F_2)
    \label{eq:k2-linear-encoder}
\end{equation}
for a fixed matrix $E_{\oenc}$ of nine standard basis rows, and let $U_{A_{\oenc}}$ be a fixed CNOT circuit with $U_{A_{\oenc}}\ket v=\ket{vA_{\oenc}}$. The encoder and the decoder are
\begin{equation}
    \oenc(\ket\psi) := U_{A_{\oenc}} \parens{ \ket\psi\otimes\ket{+}^{\otimes3}\otimes\ket0^{\otimes9} }
    \label{eq:k2-encoder}
\end{equation}
and
\begin{equation}
    D_{\oenc} := \parens{I^{\otimes2}\otimes H^{\otimes3}\otimes I^{\otimes9}} U_{A_{\oenc}}^\dag,
    \label{eq:k2-decoder}
\end{equation}
so the decoder uses three Hadamard gates, and
\begin{equation}
D_{\oenc}\oenc(\ket\psi)
=
\ket\psi\otimes\ket0^{\otimes12}.
\label{eq:k2-decoder-correctness}
\end{equation}

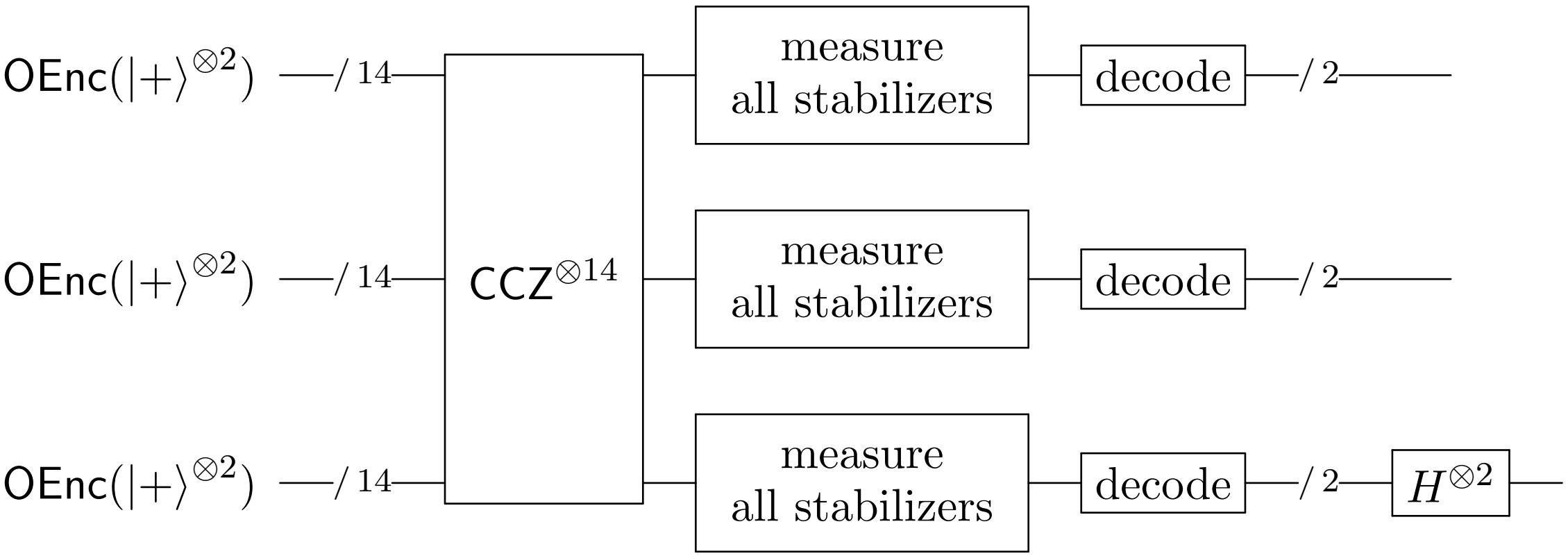
\begin{figure}[htbp]
    \centering
    \makebox[\linewidth][c]{%
    \hspace*{0.16\linewidth}%
    \resizebox{0.74\linewidth}{!}{%
    $
    \Qcircuit @C=1.15em @R=1.45em {
    \lstick{\oenc(\ket{+}^{\otimes 2})}
        & \push{\scriptstyle /\,14}\qw
        & \multigate{2}{\ccz^{\otimes 14}}
        & \gate{\begin{array}{c}\text{measure}\\[-1pt]\text{all stabilizers}\end{array}}
        & \gate{\mathrm{decode}}
        & \push{\scriptstyle /\,2}\qw
        & \qw \\
    \lstick{\oenc(\ket{+}^{\otimes 2})}
        & \push{\scriptstyle /\,14}\qw
        & \ghost{\ccz^{\otimes 14}}
        & \gate{\begin{array}{c}\text{measure}\\[-1pt]\text{all stabilizers}\end{array}}
        & \gate{\mathrm{decode}}
        & \push{\scriptstyle /\,2}\qw
        & \qw \\
    \lstick{\oenc(\ket{+}^{\otimes 2})}
        & \push{\scriptstyle /\,14}\qw
        & \ghost{\ccz^{\otimes 14}}
        & \gate{\begin{array}{c}\text{measure}\\[-1pt]\text{all stabilizers}\end{array}}
        & \gate{\mathrm{decode}}
        & \push{\scriptstyle /\,2}\qw
        & \gate{H^{\otimes 2}} & \qw
    }
    $%
    }
    }
    \caption{One block of $\ket{\ccz}$ distillation with the $\llbracket14,2,2\rrbracket$ triorthogonal code~\cite[Figure~4]{PR13}. Each wire represents fourteen physical qubits before decoding and two logical qubits after decoding. The transversal $\ccz$ uses fourteen state injections, and all stabilizers are measured.}
    \label{fig:ccz-dist}
\end{figure}

\Cref{fig:ccz-dist} shows one block of the distillation.

\begin{lemma}[Correctness of one block]
\label{lem:ccz-block-correctness}
On fourteen copies of $\ket{\ccz}$, the circuit of \Cref{fig:ccz-dist}, with the state injections of \Cref{fig:ccz-use}, gives zero syndromes and outputs $\ket{\ccz}$ on $L_{1,1}L_{2,1}L_{3,1}$ and on $L_{1,2}L_{2,2}L_{3,2}$.
\end{lemma}
\begin{proof}
By \Cref{lem:ccz-magic-state-injection-correctness}, the state injections apply $\ccz^{\otimes14}$. So by \Cref{lem:k2-oenc-transversal-ccz}, the three code blocks encode $\ccz\ket+^{\otimes3}$ on $L_{1,a}L_{2,a}L_{3,a}$ for both $a\in[2]$. This is a codeword, so all syndromes are zero, and by \Cref{eq:k2-decoder-correctness}, the decoders output these two states. The final Hadamard gates give $\ket{\ccz}^{\otimes2}$, by \Cref{eq:ccz-magic-state}.
\end{proof}

\subsection{Distillation Protocol for \texorpdfstring{$\ket{\ccz}$}{CCZ}}
\label{sec:ccz-dist-construction}

\begin{figure}[H]
    \centering
    \includegraphics[width=0.42\linewidth]{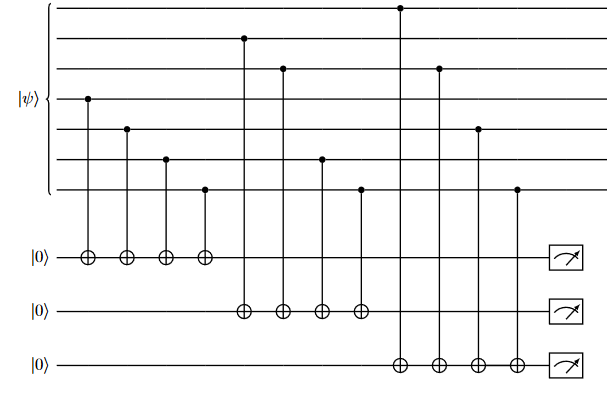}
    \caption{Example of a syndrome measurement: the $Z$-type stabilizers $Z_4Z_5Z_6Z_7$, $Z_2Z_3Z_6Z_7$ and $Z_1Z_3Z_5Z_7$ of the Steane code.}
    \label{fig:qecc_syn}
\end{figure}

One block of the distillation consumes fourteen trap-encoded copies of $\ket{\ccz}$, one for each of the fourteen state injections of a transversal $\ccz$ on three code blocks of $\oenc$ (\Cref{lem:k2-oenc-transversal-ccz}). The standard analysis of distillation assumes that the distillation circuit is applied honestly. Here the prover applies it and may deviate arbitrarily, so we measure all $X$-type and $Z$-type stabilizer generators of $\oenc$ (\Cref{fig:qecc_syn}).

Let $\mathcal C_{\mathsf{use}}$ be the circuit of \Cref{fig:ccz-use}, with the controlled $\controlZ$ written as a controlled $\CNOT$ between two Hadamard gates. It consists of $\CNOT$ and Hadamard gates, Pauli-basis measurements, and the controlled gates $X^c$, $Z^c$ and $\CNOT^c$, so a state injection can be evaluated with the protocols of \Cref{sec:non-ccz-evaluation}, with one gadget pair for each of its three controlled $\CNOT$ gates.

\bigskip
\begin{breakablealgorithm}
\caption{14-to-1 $\ket{\ccz}$ Distillation Protocol}
\label{proto:ccz-distillation}
\textbf{Inputs}:
\begin{itemize}
    \item Verifier holds the permutation $\pi\in\Sym(3\lambda)$, the keys of all ciphertexts below, and the order bits of the gadget pairs.
    \item Prover holds fourteen trap-code ciphertexts $M_1,\ldots,M_{14}$ of $\ket{\ccz}$, each consisting of three trap-code blocks, one for each qubit of $\ket{\ccz}$, and distilled ciphertexts of the auxiliary states that the steps below use: copies of $\ket+$ and $\ket0$, Hadamard magic states, and $\CNOT$ gadget pairs with their copies of $\ket0$ (\Cref{sec:distillation} and \Cref{sec:garden-hose-gadgets}).
\end{itemize}

\textbf{Outputs}:

\noindent On acceptance, Prover outputs the first decoded output and Verifier outputs its keys. Otherwise, Verifier outputs $\rej$. \\

\textbf{Protocol Steps}:
\begin{enumerate}
    \item For $r\in[3]$, the parties take fourteen ciphertexts $B_r=(B_{r,1},\ldots,B_{r,14})$ of $\ket+^{\otimes5}\otimes\ket0^{\otimes9}$ and evaluate the CNOT circuit $U_{A_{\oenc}}$ of the encoder \Cref{eq:k2-encoder} with \Cref{proto:eval-cnot}, so that $B_r$ encrypts $\oenc(\ket+^{\otimes2})$.
    \item For $i\in[14]$, the parties apply $\ccz$ to $B_{1,i},B_{2,i},B_{3,i}$ by a state injection with $M_i$, that is, they evaluate $\mathcal C_{\mathsf{use}}$ with the protocols of \Cref{sec:non-ccz-evaluation}.
    \item For $r\in[3]$, the parties measure the stabilizer generators of $B_r$, as in \Cref{fig:qecc_syn}:
    \begin{enumerate}
        \item For the $a$-th row of $H_X$, they apply $\CNOT$ gates from an ancilla $A_{r,X,a}$ in $\ket+$ to the qubits of $B_r$ in the support of the row, and measure $A_{r,X,a}$ in the Hadamard basis.
        \item For the $a$-th row of $H_Z$, they apply $\CNOT$ gates from the qubits of $B_r$ in the support of the row to an ancilla $A_{r,Z,a}$ in $\ket0$, and measure $A_{r,Z,a}$ in the computational basis.
        \item Verifier rejects if a syndrome bit is $1$.
    \end{enumerate}
    \item For $r\in[3]$, the parties evaluate the decoder $D_{\oenc}$ of \Cref{eq:k2-decoder} on $B_r$. By \Cref{eq:k2-decoder-correctness}, the two logical qubits of $B_r$ are then on its first two qubits, which we call $L_{r,1}$ and $L_{r,2}$, as in \Cref{lem:k2-oenc-transversal-ccz} and \Cref{fig:ccz-dist}. The parties apply a Hadamard to $L_{3,1}$ and to $L_{3,2}$.
    \item Verifier rejects if a check of the evaluation protocols in the steps above fails (\Cref{sec:non-ccz-evaluation}).
    \item Prover outputs $L_{1,1}L_{2,1}L_{3,1}$, and Verifier outputs their keys.
\end{enumerate}
\end{breakablealgorithm}

\bigskip

One block removes the plaintext-level attack of one plaintext-bad input, but not of two or more, and the MBQC stage bounds the number of plaintext-bad copies but not their positions. So, as in \Cref{sec:iterative-distillation-protocol}, \Cref{proto:ccz-distillation} is one block, and the tree protocol below applies it level by level, which ensures that a plaintext-bad root needs many plaintext-bad leaves. Every internal node of the tree has fourteen children. We keep only the first output of each block, since two outputs of the same block may be correlated, and the counting argument needs the children of a block to come from different blocks. A node at depth $d$ is a string $v\in[14]^d$, the root is the empty string $\epsilon$, and the children of $v$ are $v_1,\ldots,v_{14}$. A tree of depth $\ell\geq1$ has $N=14^\ell$ leaves and $B_\ell:=\sum_{d=0}^{\ell-1}14^d=(14^\ell-1)/13$ internal nodes, one for each block.

\bigskip
\begin{breakablealgorithm}
    \caption{Tree Distillation of $\ket{\ccz}$}
    \label{alg:iterative-ccz-distill}
    \textbf{Inputs}:
    \begin{itemize}
        \item Both parties know the depth $\ell\geq1$.
        \item Verifier holds the permutation $\pi$, the keys of all ciphertexts below, and the order bits of their gadget pairs.
        \item Prover holds the leaf ciphertexts
        \begin{equation}
            C_u
            :=
            \parens{
                \bigotimes_{r=1}^3
                \TEnc_{\pi,x_{u,r},z_{u,r}}
            }
            \parens{\ket\ccz},
            \qquad u\in[14]^\ell,
            \label{eq:iterative-ccz-leaf-ciphertexts}
        \end{equation}
        and, for every internal node $v$, the auxiliary inputs of one run of \Cref{proto:ccz-distillation}.
    \end{itemize}

    \textbf{Outputs}:

    \noindent On acceptance, Prover outputs the ciphertext $C_\epsilon$ at the root, and Verifier outputs its keys $\set{(x_{\epsilon,r},z_{\epsilon,r})}_{r\in[3]}$. Otherwise, Verifier outputs $\rej$. \\

    \textbf{Protocol Steps}:
    \begin{enumerate}
        \item For $d=\ell-1,\ell-2,\ldots,0$ and every node $v\in[14]^d$, the parties run \Cref{proto:ccz-distillation} with the ciphertexts at $v_1,\ldots,v_{14}$ as $M_1,\ldots,M_{14}$ and the auxiliary inputs of $v$, and place its output at $v$. Verifier rejects if a block rejects.
        \item Prover outputs $C_\epsilon$ and Verifier outputs its keys.
    \end{enumerate}
\end{breakablealgorithm}
\bigskip

\label{sec:ccz-dist-correctness}%

\begin{theorem}[Correctness of tree distillation of $\ket{\ccz}$]
\label{thm:iterative-ccz-distill-correctness}
For every depth $\ell\geq1$, the honest execution of \Cref{alg:iterative-ccz-distill} accepts with probability $1$, and its output is
\begin{equation}
C_\epsilon
=
\parens{
    \bigotimes_{r=1}^3
    \TEnc_{\pi,x_{\epsilon,r},z_{\epsilon,r}}
}
\parens{\ket\ccz}.
\label{eq:iterative-ccz-correct-output}
\end{equation}
\end{theorem}
\begin{proof}
At an internal node with honest children, \Cref{lem:non-ccz-evaluation-correctness} shows that the block applies the circuit of \Cref{fig:ccz-dist} under the trap code. So by \Cref{lem:ccz-block-correctness}, the syndrome checks accept and the kept output is an honest ciphertext of $\ket\ccz$. Applying this level by level proves the claim.
\end{proof}

\subsection{Soundness of \texorpdfstring{$14$-to-$1$ $\ket{\ccz}$}{14-to-1 CCZ} Distillation: At Most One Plaintext-Bad Input}
\label{sec:ccz-one-bad}

We first describe how a state injection acts on a plaintext-bad input.\label{sec:ccz-use-factorizability} For $i\in[14]$, let $M_i$ be the $i$-th input magic state, and $D_i:=B_{1,i}B_{2,i}B_{3,i}$ the data triple on which the $i$-th state injection applies $\ccz$. Let
\begin{equation}
    \ket{\widetilde{\ccz}_\pi}
    :=
    \ptenc_\pi^{\otimes3}(\ket{\ccz})
    \label{eq:ccz-one-block-plaintext-state}
\end{equation}
be the plaintext trap encoding of one magic state, and
\begin{equation}
    \ket{\widetilde\Psi_{\use,\pi}}
    :=
    \ptenc_\pi^{\otimes42}
    \parens{
        \ccz^{\otimes14}
        \parens{\oenc\parens{\ket+^{\otimes2}}}^{\otimes3}
    }
    \label{eq:ccz-honest-post-injection-state}
\end{equation}
the honest plaintext state of the fourteen data triples after the state injections, where $\ccz^{\otimes14}$ acts on the fourteen data triples.

\begin{lemma}[Factorizable attacks after $\ccz$ injection]
\label{lem:ccz-use-layer-factorizability}
Let $S\subseteq[14]$, and consider an input that has factorizable form relative to its honest plaintext, with plaintext-level operators on the magic states $M_i$ with $i\in S$. Fix an accepted decoded transcript, and a history without attack on the state injections $j\notin S$. Then the accepted state right before the syndrome measurement has factorizable form relative to $\ket{\widetilde\Psi_{\use,\pi}}$, with plaintext-level operators acting on the data triples $D_i$ with $i\in S$.
\label{eq:ccz-use-input-plaintext-operator}%
\end{lemma}
\begin{proof}
The state injections $i\in S$ act only on the magic states $M_i$, on the data triples $D_i$ and on their own fresh registers. So the plaintext-level operators, the prover's Paulis on the measurements of these injections and the Kraus operators of these measurements give a trace non-increasing map on the data triples $D_i$ with $i\in S$, which we write as an attack after the ideal injections. Its Kraus operators are the new plaintext-level operators, and their indices and the decoded outcomes extend the plaintext index. For $j\notin S$, the injection is ideal by \Cref{lem:ccz-magic-state-injection-correctness}. The rest is as in the proof of \Cref{lem:non-ccz-evaluation-preserves-factorizable-attacks}: the history extends the term index, \Cref{lem:fresh-gadget-mask-budgets} and \Cref{lem:ciphertext-budget-propagation} keep the normalizations, and the ciphertext-level operator depends neither on $\pi$ nor on the keys.
\end{proof}

So a state injection moves a plaintext-level attack from the magic state to the data triple, but does not remove it.\label{rem:ccz-use-one-to-one} For one plaintext-bad input $i$, the syndrome checks then fix this attack up to stabilizers, as the checks on the measured copies do in the 4-to-1 blocks (\Cref{lem:one-bad-input-reduction}). It becomes a Pauli $\widehat P$ given by the prover's Paulis on the syndrome ancillas, and we move $\widehat P$ through the decoders into the ciphertext-level operator. On a plaintext-good input, only an attack of high weight on the measurements of a state injection can make its data triple plaintext-bad, and the traps detect such an attack as in the evaluation of \Cref{sec:non-ccz-evaluation}.

Fix a factorizable attack whose plaintext-level operator acts only on $M_i$, or the identity if no input is plaintext-bad, include its ciphertext-level operator in the prover's first operation, and fix a decoded transcript and a history of the prover's Paulis (\Cref{lem:twirling-during-distillation}). Fix a row $a$ of $H_X$ and a row $b$ of $H_Z$ that contain the coordinate $i$, which exist since every column of $H_X$ and $H_Z$ is nonzero. For $r\in[3]$, let $u_r$ be the $X$ part of the prover's Pauli on the ancilla $A_{r,Z,b}$ and $v_r$ the $Z$ part of its Pauli on $A_{r,X,a}$, and let
\begin{equation}
    \widehat P
    :=
    \bigotimes_{r=1}^3
    X_{B_{r,i}}^{u_r}
    Z_{B_{r,i}}^{v_r}.
    \label{eq:ccz-reconstructed-coordinate-pauli}
\end{equation}
Propagating $\widehat P$ through the honest decoders and the final Hadamards gives Paulis on their measured qubits and a Pauli on the outputs. We say that the attack has \emph{low weight in the block} if the prover's Paulis on the measurements of the thirteen plaintext-good state injections, and its Paulis on the measurements of the decoders and the final Hadamards multiplied with those from $\widehat P$, have low weight (\Cref{def:evaluation-pauli-history-weight}). Let $A^*$ be the final ciphertext-level operator multiplied with the Pauli from $\widehat P$ on the outputs. Finally, let $\rho^*$ be the output obtained by running the rest of the block honestly, that is, the syndrome measurement, the decoders and the final Hadamards, on the honest state $\ket{\widetilde\Psi_{\use,\pi}}$ under its pad, and then applying $A^*$:
\begin{equation}
    \rho^*
    =
    \E_{x,z}\sqparen{
        A^*\parens{
            X^xZ^z\dyad{\widetilde{\ccz}_\pi}Z^zX^x
            \otimes\Omega'
        }A^{*\dagger}
        \otimes\dyad{x,z}_V
    },
    \label{eq:ccz-one-bad-reference-output}
\end{equation}
where $(x,z)$ is the key of the kept output $L_{1,1}L_{2,1}L_{3,1}$, and $\Omega'$ is the maximally mixed state on the other registers of the block, together with $\ket{aux}$. So $\rho^*$ is a plaintext-good output with only the ciphertext-level attack $A^*$, like the surviving copy in \Cref{lem:one-bad-input-reduction}.

\begin{lemma}[One plaintext-bad input]
\label{lem:ccz-one-bad-input-reduction}
\label{def:ccz-one-bad-input-reduction}
If the attack has low weight in the block, then every accepted term of the block is $q\rho^*$ for some $q\in[0,1]$, which may depend on $\pi$ and on the decoded transcript but not on the keys of the remaining registers. In other words, the output of the block is plaintext-good.
\end{lemma}

\begin{proof}
By \Cref{lem:low-weight-evaluation-correctness}, the prover's Paulis on the measurements of the thirteen plaintext-good state injections can be removed without changing an accepted branch, and \Cref{lem:ccz-use-layer-factorizability} with $S=\set{i}$ leaves a plaintext-level operator $K$ on $D_i$. Let $\mathsf S_X$ and $\mathsf S_Z$ be the groups generated by the $X$-type and by the $Z$-type code and trap stabilizers of one ciphertext (\Cref{def:trap-encoded-magic-state-stabilizers}). They stabilize every valid plaintext trap-code ciphertext, whatever its logical state. Expand $K=\sum_{s,w}c_{s,w}\bigotimes_{r=1}^3X_{B_{r,i}}^{s_r}Z_{B_{r,i}}^{w_r}$ in the Pauli basis, and consider a term that passes the syndrome checks. On block $r$, its $X$ part $X^{s_r}$ reaches the ancilla $A_{r,Z,b}$ together with $X^{u_r}$, and this ancilla, an encoded $\ket0$, is measured in the computational basis. In the same way, $Z^{w_r}$ reaches $A_{r,X,a}$ together with $Z^{v_r}$. So acceptance and \Cref{lem:stabilizer-support-check} give
\begin{equation}
    X^{s_r}\sim_{\mathsf S_X}X^{u_r}
    \qquad\text{and}\qquad
    Z^{w_r}\sim_{\mathsf S_Z}Z^{v_r},
    \label{eq:ccz-selected-z-check-equivalence}
\end{equation}
and every accepted term acts on the honest state as $\widehat P$, up to a phase. The parts of the prover's Paulis on the ancillas that commute with the measurements only give phases. By \Cref{thm:collapse-superposed-attack}, $K$ gives zero or a multiple of the honest state after the syndrome measurement with $\widehat P$ applied, also on the whole state, since shifting the pads of the ancillas by their flips makes the raw outcomes equal to the honest ones. Then the decoders act on a plaintext-good input, with Paulis of low weight on their measurements, which \Cref{lem:low-weight-evaluation-correctness} removes. What remains is $q\rho^*$, where $q$ is the squared modulus of the multiple.

It remains to show that $q\leq1$ and that the plaintext-level operators of the term stay normalized. Let $V_\pi:=\ptenc_\pi^{\otimes3}$, and let $K_\alpha\otimes C_\alpha$ be the plaintext-level operators after the state injections, on $D_i$ and on the other plaintext-bad registers, with $\sum_\alpha K_\alpha^\dagger K_\alpha\otimes C_\alpha^\dagger C_\alpha\leq I$, where $C_\alpha=1$ if there is no other plaintext-bad register. Every column of $H_X$ and $H_Z$ is nonzero, so every Pauli on a coordinate triple other than the identity has zero compression to the joint codespace of the three code blocks. The honest state after the state injections lies in this codespace, so its reduced state on $D_i$ is
\begin{equation}
    \Tr_{\bar D_i}
    \dyad{\widetilde\Psi_{\use,\pi}}
    =\frac{V_\pi V_\pi^\dagger}{8},
    \label{eq:ccz-coordinate-reduced-state}
\end{equation}
where $\bar D_i$ are the other data triples. The accepted Pauli terms differ from $\widehat P$ only by code and trap stabilizers, so the accepted coefficient of $\alpha$ is $\gamma_\alpha=\frac18\Tr\parens{V_\pi^\dagger\widehat P^\dagger K_\alpha V_\pi}$, and
\begin{equation}
    \sum_\alpha\abs{\gamma_\alpha}^2 C_\alpha^\dagger C_\alpha \leq\frac18\sum_\alpha \Tr\parens{V_\pi^\dagger K_\alpha^\dagger K_\alpha V_\pi} C_\alpha^\dagger C_\alpha \leq I,
    \label{eq:ccz-one-bad-aggregate-mass}
\end{equation}
by the Cauchy--Schwarz inequality and the normalized partial trace over $\mathbb C^8$ of the normalization, since $V_\pi^\dagger V_\pi=I_8$. The honest syndrome and decoder branches keep their amplitudes, so we never divide by the probability of a transcript. So, as in \Cref{lem:distillation-spectator-closure}, the multiples $\gamma_\alpha$ can be absorbed into a remaining plaintext-bad factor, or added to the weight if none remains, and $q\in[0,1]$. Finally, $\widehat P$ depends neither on $\alpha$ nor on $\pi$ or the keys, so absorbing its propagation into $A^*$ keeps the normalization of the ciphertext-level operators (\Cref{lem:ciphertext-budget-propagation}).
\end{proof}

The remaining terms have a high-weight attack at some measurement, which the traps detect except with small probability.

\begin{corollary}[High-weight attacks in one $\ccz$ block]
\label{lem:ccz-one-block-high-weight}
Let $N_{\mathsf{block}}$ be the number of trap-code measurements in the thirteen plaintext-good state injections and in the decoders and final Hadamards of one block, and suppose that the ciphertext-level attack satisfies \Cref{eq:ciphertext-instrument-condition} right before each of these measurements. Then the accepted terms in which the attack does not have low weight in the block have total weight at most
\begin{equation}
    \varepsilon_{\mathsf{block}} := N_{\mathsf{block}}\parens{\frac23}^{d_{\qecc}}.
    \label{eq:ccz-one-block-high-weight}
\end{equation}
\end{corollary}

\begin{proof}
At the first measurement where the attack has high weight, the measured ciphertext is plaintext-good, also at a measurement of a decoder, since the syndrome argument in the proof of \Cref{lem:ccz-one-bad-input-reduction} does not use that the Paulis on the decoders have low weight. The flipped outcomes do not depend on $\pi$, since $\widehat P$ is fixed by the prover's Paulis on the ancillas. So \Cref{lem:high-weight-evaluation-rejection} bounds the accepted weight at this measurement by $(2/3)^{d_{\qecc}}$, the rest of the block cannot increase it, and summing over the $N_{\mathsf{block}}$ measurements proves the claim.
\end{proof}

So the accepted output of a block with at most one plaintext-bad input is plaintext-good, up to accepted terms of total weight at most $\varepsilon_{\mathsf{block}}$, and its ciphertext-level attack depends neither on $\pi$ nor on the keys.

\subsection{Soundness of \texorpdfstring{$14$-to-$1$ $\ket{\ccz}$}{14-to-1 CCZ} Distillation: Two or More Plaintext-Bad Inputs}
\label{sec:ccz-multi-bad}

If two or more inputs are plaintext-bad, the output may be plaintext-bad, but its attack stays factorizable, as in \Cref{sec:4-to-1-other-cases}. Let $O_1$ and $O_2$ be the two decoded outputs of a block, where $O_1$ is the one that is kept. The verifier deletes the key of $O_2$, which then belongs to the prover's auxiliary register.

\begin{lemma}[Factorizable attacks stay factorizable for $\ket{\ccz}$]
\label{lem:multi-bad-ccz-distillation}
Suppose that the input of one block has factorizable form relative to its honest plaintext, with the normalizations \Cref{eq:reference-factorizable-ciphertext-instrument} and \Cref{eq:reference-factorizable-plaintext-instrument}, that its auxiliary inputs are plaintext-good, and that every order bit of its gadget pairs is uniform and used for one masked bit only, as in \Cref{lem:fresh-gadget-mask-budgets}. Then, for every accepted decoded transcript, the accepted output has factorizable form relative to $\ket{\widetilde{\ccz}_\pi}$.
\end{lemma}
\begin{proof}
The block is a sequential composition of the protocols of \Cref{sec:non-ccz-evaluation}, so by \Cref{lem:non-ccz-evaluation-preserves-factorizable-attacks}, its accepted output on $O_1O_2$ has factorizable form relative to $\ket{\widetilde{\ccz}_\pi}^{\otimes2}$. Fix a term, with plaintext-level operators $C_\alpha$ and ciphertext-level operator $C$. Deleting the key of $O_2$ makes $O_2$ maximally mixed before $C$ acts, by the averaging identity in the proof of \Cref{lem:unused-output-refinements}. Tracing $O_2$ out in a basis $\set{\ket r}_r$, the states $\ket{\eta_{\alpha,r}}:=\parens{\identity\otimes\bra r_{O_2}}C_\alpha\ket{\widetilde{\ccz}_\pi}^{\otimes2}$ give the plaintext-level operators $\ket{\eta_{\alpha,r}}\bra{\widetilde{\ccz}_\pi}$ on $O_1$, and these are normalized, since
\begin{equation}
    \sum_{\alpha,r}
    \norm{\ket{\eta_{\alpha,r}}}^2
    =
    \sum_\alpha
    \norm{C_\alpha\ket{\widetilde{\ccz}_\pi}^{\otimes2}}^2
    \leq1.
    \label{eq:ccz-multi-bad-active-plaintext-instrument}
\end{equation}
With other plaintext-bad registers, the same holds for the products with their operators, by the calculation in the proof of \Cref{lem:distillation-spectator-closure}. Finally, we move the maximally mixed $O_2$ into the prover's register, with the auxiliary state $\ket0_{O_2}\ket{aux}$, by replacing $C$ by the operators $CJ_q$ with $J_q:=\ket q\bra0_{O_2}/\sqrt{\dim O_2}$, for a basis $\set{\ket q}_q$ of $O_2$. With $\Omega$ and $\Omega'$ the states of \Cref{eq:ciphertext-reference-budget} before and after, $\sum_qJ_q\Omega'J_q^\dagger=\Omega$, so
\begin{equation}
    \sum_q
    \Tr\parens{
        CJ_q\Omega'J_q^\dagger C^\dagger
    }
    =\Tr\parens{
        C\Omega C^\dagger
    },
    \label{eq:ccz-multi-bad-active-ciphertext-instrument}
\end{equation}
and the normalization of the ciphertext-level operators is kept.
\end{proof}

\subsection{Soundness of Tree Distillation of \texorpdfstring{$\ket{\ccz}$}{CCZ}}
\label{sec:iterative-ccz-distill}

To show the soundness of the whole tree distillation (\Cref{alg:iterative-ccz-distill}), we combine the two results for one block along the tree, as for the 4-to-1 blocks in \Cref{sec:iterative_distil}, and follow one term through the tree. Let $S$ be the set of nodes that may be plaintext-bad, and let $k$ be the number of plaintext-bad children of the block at $v$. If $k\leq1$, the output is plaintext-good (\Cref{lem:ccz-one-bad-input-reduction}), and if $k\geq2$, its attack stays factorizable (\Cref{lem:multi-bad-ccz-distillation}). So $S$ is updated as in \Cref{eq:iterative-bad-support-update},
\begin{equation}
    S'
    :=
    \parens{
        S\setminus\set{v_1,\ldots,v_{14}}
    }
    \cup
    \begin{cases}
        \emptyset, & k\leq1,\\
        \set{v}, & k\geq2.
    \end{cases}
    \label{eq:iterative-ccz-bad-support-update}
\end{equation}
A ciphertext-level attack from earlier blocks is included in the prover's next operation.

\begin{corollary}[A bad root needs many bad leaves for $\ket{\ccz}$]
\label{lem:iterative-ccz-distill-counting}
If the final set contains the root, then the initial set $S_0$ of plaintext-bad leaves satisfies
\begin{equation}
    \abs{S_0}\geq2^\ell.
    \label{eq:iterative-ccz-counting-threshold}
\end{equation}
\end{corollary}
\begin{proof}
This is \Cref{lem:iterative-distill} with $c=14$.
\end{proof}

Recall that a tree of depth $\ell$ has $B_\ell=(14^\ell-1)/13$ blocks. We assume that the input has the distillation invariant form, where every term has fewer than $2^\ell$ plaintext-bad leaves,
\begin{equation}
    \abs{S_\kappa}<2^\ell,
    \label{eq:iterative-ccz-soundness-threshold}
\end{equation}
that the auxiliary magic states and gadget pairs are plaintext-good, with their ciphertext-level attacks included in the prover's attack, and that the assumptions of \Cref{lem:fresh-gadget-mask-budgets} hold. Let $\rho_{\ccz}$ be the output of \Cref{alg:iterative-ccz-distill}, where on rejection we replace the whole state by $\rej$ with the same weight.

\begin{theorem}[Soundness of tree distillation of $\ket{\ccz}$]
\label{thm:ccz-distillation-soundness}
Under these assumptions, there is a normalized state $\rho_{\ccz}^*$ such that
\begin{equation}
    \frac12\norm{\rho_{\ccz}-\rho_{\ccz}^*}_1 \leq \varepsilon_{\ccz},
    \qquad
    \varepsilon_{\ccz} := B_\ell\varepsilon_{\mathsf{block}},
    \label{eq:iterative-ccz-soundness-comparison}
\end{equation}
and every accepted term of $\rho_{\ccz}^*$ has a plaintext-good root under a fresh uniform pad, followed by a ciphertext-level attack that depends neither on $\pi$ nor on the keys. In particular, $\varepsilon_{\ccz}$ is negligible if the tree has polynomial size and $d_{\qecc}=\omega(\log\secp)$, as for the code of \Cref{lem:explicit-css-family} with $d_{\qecc}=3^v$.
\end{theorem}
\begin{proof}
By \Cref{lem:fresh-gadget-mask-budgets} and \Cref{lem:ciphertext-budget-propagation}, \Cref{eq:ccz-one-bad-aggregate-mass} and \Cref{eq:ccz-multi-bad-active-ciphertext-instrument}, the operators of every term stay normalized through the tree. We stop each branch at its first high-weight attack at a block with at most one plaintext-bad child. There the measured ciphertext is plaintext-good, also at a decoder measurement, since the syndrome argument in the proof of \Cref{lem:ccz-one-bad-input-reduction} does not use that the decoder history has low weight. So \Cref{lem:ccz-one-block-high-weight} bounds the accepted weight of these branches by $\varepsilon_{\mathsf{block}}$ per block, which gives $\varepsilon_{\ccz}$ over the $B_\ell$ blocks. For the other accepted terms, \Cref{lem:ccz-one-bad-input-reduction} and \Cref{lem:multi-bad-ccz-distillation} give the two cases of \Cref{eq:iterative-ccz-bad-support-update}, and by \Cref{lem:iterative-ccz-distill-counting} and \Cref{eq:iterative-ccz-soundness-threshold}, the root is plaintext-good. All output Paulis and earlier operations are part of a ciphertext-level operator outside the pad of the root. Removing the set-aside terms from the accepted output and adding their weight to $\rej$ gives $\rho_{\ccz}^*$, at trace distance at most $\varepsilon_{\ccz}$.
\end{proof}

For the inputs from the MBQC stage, every term has at most $\mbqchighweight\mbqcreps$ plaintext-bad leaves, up to the negligible error of \Cref{thm:good-subspace-restate-distill}. So if every tree of $\ket{\ccz}$ has a depth $\ell$ with $\mbqchighweight\mbqcreps<2^\ell$,\label{eq:ccz-mbqc-tree-threshold} then \Cref{thm:ccz-distillation-soundness} applies, and, as for the other magic states (\Cref{thm:iterative-distill-soundness}), the distilled copies of $\ket{\ccz}$ have only a ciphertext-level attack, which the trap code handles during the evaluation. The error is at most $\varepsilon_{\ccz}=B_\ell N_{\mathsf{block}}(2/3)^{d_{\qecc}}$ per tree plus the negligible error of the MBQC stage, since the rest of the protocol is trace non-increasing.

\section{\texorpdfstring{$\qpip_1$}{QPIP1} Verification Protocol}
\label{sec:evaluation}

We now combine the previous sections into a protocol that verifies the output distribution of a quantum circuit $C$. It prepares magic states and gadget pairs with MBQC and cut-and-choose, distills them, and evaluates $C$ on trap-code ciphertexts. The verifier only prepares and sends single qubits, and all later communication is classical.

We assume that $C$ consists of $H$ and Toffoli gates followed by computational-basis measurements. This gate set is universal~\cite{Aharonov03}, up to an approximation error that adds to that of \Cref{thm:evaluation-general-soundness}. Replacing every Toffoli gate by $H_3\ccz_{123}H_3$ gives a circuit $C_{target}$ of $H$ and $\ccz$ gates with the same output distribution as $C$.

\subsection{Preparing the Magic States}
\label{sec:upfront-mbqc-resource-preparation}

The protocol uses one distillation tree for each magic state and gadget pair it needs, including the auxiliary states of the $\ccz$ distillation, the $\ket0$ ancillas of the lower rows of the gadget pairs, and the copies of $\ket0$ that initialize the computation and its work qubits. A tree $T$ has depth $\ell_T$ and $L_T$ leaves, with $L_T=14^{\ell_T}$ for a $\ccz$ tree and $L_T=4^{\ell_T}$ otherwise. It gets its inputs from its own run of \Cref{proto:cut-and-choose} within \Cref{proto:cut-and-choose-pauli-downgrade}, and all runs end before the distillation begins.

The preparations must hide the permutation $\pi$ of the trap code and the order bit of each gadget pair. The MBQC stage hides the measurement angles but not the graph, so each type and size of preparation uses a fixed public brickwork graph and measurement schedule, and the secrets may only change angles. For this, we implement $\pi$ by a fixed network of $O(\lambda^2)$ controlled-SWAP gates on neighboring wires, and an order bit by controlled-SWAP gates that exchange the two gadgets of a pair. The control wire for a secret bit $b$ is prepared as $HT^{4b}\ket+=\ket b$ and returned to $\ket+$ afterwards.

Verifier samples a uniform $\pi\in\Sym(3\lambda)$ for all trees and a uniform order bit $\gadgetperm_T$ for every gadget-pair tree $T$. An input of a tree is a state $\ket{\psi}$ on $q$ qubits: a magic state, $\ket{\ccz}$, or the gadget pair $\ket{\gadgetpair(E_{\mathrm{base}},\gadgetperm_T)}$ of \Cref{sec:gadget-pair-distillation-protocol}, with $E_{\mathrm{base}}=I$ for $\CNOT$ and $E_{\mathrm{base}}=H$ for $H$. Its preparation circuit $C_T=C_{\mathsf{leaf}}(\ket\psi)$ prepares $\ket\psi$ from $\ket+^{\otimes q}$, encodes every qubit with $\qecc$, adds the traps $\ket0^{\otimes\lambda}\ket+^{\otimes\lambda}$ and applies $\pi$, all from ancillas in $\ket+$. So $C_{\mathsf{leaf}}(\ket\psi)\ket+^{\otimes3\lambda q}=\ptenc_\pi^{\otimes q}(\ket\psi)$, the trap encoding without the pad, which the MBQC stage adds.\label{lem:gadget-pair-preparation-correctness}\label{alg:gadget-pair-circuit} The run of $T$ compiles $C_T$ into the brickwork graph of its type and size. It uses $n_T$ copies, half of them as trap copies, and the threshold $\beta_T$, where
\begin{equation}
    \ell_T:=\lceil\log_2\secp\rceil,
    \qquad
    n_T:=2b^{\ell_T},
    \qquad
    \beta_T:=n_T^{-9/10},
    \label{eq:upfront-mbqc-parameters}
\end{equation}
with $b=14$ for a $\ccz$ tree and $b=4$ otherwise, and we write $h_T:=\lfloor\beta_Tn_T\rfloor$.

\subsection{The Complete Protocol}

In the complete protocol, the verifier updates the keys and checks the reported outcomes throughout.

\bigskip
\begin{breakablealgorithm}
\caption{$\qpip_1$ Verification of Quantum Sampling}
\label{alg:eval_protocol}
\textbf{Inputs}: Both parties know a quantum circuit $C$ with classical output.\\

\textbf{Outputs}: Verifier outputs a decoded sample, or $\rej$ if a check fails.\\

\textbf{Protocol Steps}:
\begin{enumerate}
    \item The parties compile $C$ into the circuit $C_{target}$ as above and determine the trees. Every controlled $\CNOT$ or $H$ uses a new gadget pair and new copies of $\ket0$. Verifier chooses $\pi$, the order bits and the runs of the trees as in \Cref{sec:upfront-mbqc-resource-preparation}.
    \item The parties execute every run, including its change of pad, and all runs end before any list of real copies is revealed. Prover holds the real copies, which are the inputs of the trees, and Verifier holds their keys and $\pi$.
    \item The parties distill the magic states and gadget pairs (\Cref{sec:distillation} and \Cref{sec:garden-hose-gadgets}), and then the copies of $\ket{\ccz}$ (\Cref{alg:iterative-ccz-distill}).
    \item The parties initialize the computation and its work qubits with distilled copies of $\ket0$ and evaluate $C_{target}$ with the protocols of \Cref{sec:non-ccz-evaluation}. Every $\ccz$ gate consumes one distilled copy of $\ket{\ccz}$ (\Cref{fig:ccz-use}), and every gadget pair is used once.
    \item If all checks pass, Verifier decodes the final measurements of the output qubits of $C_{target}$ and outputs the result, and no check depends on these values. Otherwise, Verifier outputs $\rej$.
\end{enumerate}
\end{breakablealgorithm}
\bigskip

With an honest prover, all checks pass, and the verifier outputs a sample of the output distribution of $C$. This follows from the correctness of the MBQC preparation (\Cref{sec:mbqc}), of the distillation (\Cref{lem:iterative-distill-correctness}, \Cref{lem:gadget-pair-distill-correctness} and \Cref{thm:iterative-ccz-distill-correctness}) and of the evaluation (\Cref{lem:non-ccz-evaluation-correctness} and \Cref{lem:ccz-magic-state-injection-correctness}).

\subsection{Combining Preparation and Distillation}
\label{sec:full-evaluation-security}

\Cref{thm:MBQC-output} describes the output of one run, and we now extend it to all runs together. While taking part in one preparation, the prover may also attack the states of earlier runs, so the analysis keeps all unused states and the prover's memory. Up to a small error, every tree has few plaintext-bad inputs, and all other deviations are a ciphertext-level attack on all trees and the prover's memory.

We write $\theta=(\pi,D)$ for the permutation and the order bits of all gadget pairs. For a tree $T$, let $\ket{\psi_{T,\theta}}=C_T(\theta)\ket{+}^{\otimes q_T}$ be its ideal input, where $q_T$ is the number of qubits of $C_T$, and let $\varepsilon_{\mathsf{base},T}:=2e^{-\beta_Tn_T/16}$ be the bound of \Cref{lem:high-weight-rejected} on accepting with more than $h_T$ plaintext-bad real copies.

The analysis uses three properties of the parameters in \Cref{eq:upfront-mbqc-parameters}:
\begin{equation}
    \frac{n_T}{2}\geq L_T,
    \qquad
    \beta_Tn_T=\omega(\log\secp),
    \qquad
    h_T<2^{\ell_T}.
    \label{alg:upfront-mbqc-preparation-schedule}
\end{equation}
The first gives a real copy for every leaf. The second makes $\varepsilon_{\mathsf{base},T}$ negligible, so that, up to this error, the tree has at most $h_T$ plaintext-bad inputs, which by the third is fewer than the $2^{\ell_T}$ that it tolerates (\Cref{lem:iterative-distill} and \Cref{lem:iterative-ccz-distill-counting}). They hold since $n_T=2L_T$, $\beta_Tn_T=n_T^{1/10}=\omega(\log\secp)$, and $\beta_Tn_T<2^{\ell_T}$ for large $\secp$, as $\frac1{10}\log_2 14<1$.

\begin{lemma}[Joint preparation]
\label{lem:joint-upfront-preparation}
For every prover strategy, the final state $\sigma$ of all preparation runs, including rejection, is close to a state $\sigma^*$,
\[
    \frac12\|\sigma-\sigma^*\|_1
    \le
    \sum_T
    \varepsilon_{\mathsf{base},T},
\]
whose accepting part is
\begin{align}
    \sigma^*_{\acc} &= \E_{\theta,x,z}\sum_\kappa \dyad{\phi_{\kappa,\theta,x,z}} \otimes\dyad{\theta,x,z,\acc}_V,
    \label{eq:joint-upfront-preparation-form}
    \\
    \ket{\phi_{\kappa,\theta,x,z}} &= A_{ct,\kappa} \parens{ X^xZ^z\ket{\chi_\kappa(\theta)}_R \otimes\ket{aux} },
    \notag
\end{align}
where $R$ contains all inputs of the trees, $\ket{aux}$ is a fixed normalized state, $T$ runs over all trees, and
\begin{equation}
    \ket{\chi_\kappa(\theta)} = \bigotimes_T A_{pt,\kappa,T,S_{\kappa,T}}(\theta) \ket{\psi_{T,\theta}}^{\otimes L_T},
    \qquad
    \abs{S_{\kappa,T}} \le h_T.
    \label{eq:joint-upfront-preparation-plaintext}
\end{equation}
Each $A_{pt,\kappa,T,S_{\kappa,T}}(\theta)$ is a product of unitaries on the inputs in $S_{\kappa,T}$ and depends only on the secrets used by $C_T$. The ciphertext-level operators $A_{ct,\kappa}$ depend neither on $\theta$ nor on the keys and satisfy
\begin{equation}
    \sum_\kappa
    A_{ct,\kappa}^\dagger A_{ct,\kappa}
    \le I
    \qquad\text{and}\qquad
    \sum_\kappa\operatorname{Tr}\!\left(
        A_{ct,\kappa}
        \parens{
            \frac{I_R}{\dim R}\otimes\dyad{aux}
        }
        A_{ct,\kappa}^\dagger
    \right)
    \le1.
    \label{eq:joint-upfront-preparation-budget}
\end{equation}
\end{lemma}
\begin{proof}
We go through the runs one after the other, and keep all inputs of the earlier runs, with their keys, in the register $R$. We show by induction that after every accepted run the state has the form \Cref{eq:joint-upfront-preparation-form}, with a product of the plaintext states of the completed runs and ciphertext-level operators that satisfy the first inequality of \Cref{eq:joint-upfront-preparation-budget}. Before the first run, the only operator is $I$.

For the next run, we extend every operator by the identity on the new inputs, and apply the analysis of the real and trap copies (\Cref{lemma:mbqc_adversary} and \Cref{claim:trap-state-edges}) to this run, while the operators also act on all other registers. The recursion and its normalization (\Cref{lem:real-copy-carried-normalization}) are the same for this larger family. So, for every instruction string $\delta$, the new operators $A^\delta_{\kappa,\mathbf a,\mathbf z}$ satisfy $\sum_{\kappa,\mathbf a,\mathbf z}(A^\delta_{\kappa,\mathbf a,\mathbf z})^\dagger A^\delta_{\kappa,\mathbf a,\mathbf z}\leq I$. They depend neither on $\theta$ nor on the trap set and the colors of this run, and the plaintext-level operator of a real copy $i$ is $C_{T,\mathbf a_i}(\theta)C_T(\theta)^\dagger$. It depends on $(\pi,\gadgetperm_T)$ for a gadget-pair tree and on $\pi$ otherwise.

Before the verifier's decision on the run, we average over all keys, also those of the earlier runs. Every normalized plaintext becomes maximally mixed, so the weight of $(\kappa,\mathbf a,\mathbf z,\delta)$ is
\[
    \nu_{\kappa,\mathbf a,\mathbf z,\delta}
    =\Tr\!\left[
    A^\delta_{\kappa,\mathbf a,\mathbf z}\parens{
    \frac{I_{R'}}{\dim R'}\otimes\dyad{aux}}
    (A^\delta_{\kappa,\mathbf a,\mathbf z})^\dagger\right],
\]
where $R'$ contains the earlier inputs and the outputs of the real copies of this run. This weight depends neither on the trap choices of the run nor on $\theta$, and $\E_\delta\sum_{\kappa,\mathbf a,\mathbf z}\nu_{\kappa,\mathbf a,\mathbf z,\delta}\leq1$. So \Cref{lem:high-weight-rejected} bounds the accepted weight of the high-weight terms of this run by $\varepsilon_{\mathsf{base},T}$, also under the attack on the earlier runs. We move this weight to $\rej$ and keep the accepted low-weight terms, which have at most $h_T$ plaintext-bad real copies. This changes the state by at most $\varepsilon_{\mathsf{base},T}$ in trace distance.

Deleting the keys of the trap copies and of the real copies that the tree does not use, as in the proof of \Cref{thm:MBQC-output}, and the change of pad, by \Cref{eq:mbqc-ciphertext-instrument-after-downgrade}, keep the first inequality of \Cref{eq:joint-upfront-preparation-budget}. This proves the induction step, also if the changes of pad and later runs are interleaved. Summing the errors of the runs and using that the remaining steps are trace non-increasing gives the bound on $\sigma-\sigma^*$. Taking the trace of the first inequality of \Cref{eq:joint-upfront-preparation-budget} against the displayed state gives the second.
\end{proof}

Every order bit masks one gate bit in the distillation of $\ket{\ccz}$ or in the evaluation. There, \Cref{lem:fresh-gadget-mask-budgets} needs that an order bit that is not used yet appears only in its own gadget pair, which is in its ideal state. The next lemma shows that this holds after the distillation of the magic states and gadget pairs, even under a joint attack on all preparations. At a high level, this is due to the fact that the circuits that prepare $\ket{\ccz}$ do not use the order bits.

\begin{lemma}[Independence of the unused order bits]
\label{lem:joint-preparation-unused-masks}
Start from the state $\sigma^*$ of \Cref{lem:joint-upfront-preparation}, and distill the magic states and gadget pairs. Then the remaining inputs of the $\ccz$ trees and the auxiliary states satisfy \Cref{eq:ciphertext-instrument-condition}, and in every term, the plaintext inputs of the $\ccz$ trees do not depend on the unused order bits.
\end{lemma}
\begin{proof}
For a term $\kappa$, the plaintext state of \Cref{lem:joint-upfront-preparation} is a product
\[
    \ket{\chi_\kappa(\pi)}_{\mathrm{CCZ}}
    \otimes\ket{\eta_\kappa(\pi,D)}_{\mathrm{aux}},
\]
since \Cref{eq:good-copywise-plaintext-attack} is a product over the copies, and the circuits of the $\ccz$ trees use $\pi$ but not $D$. The correlations between the runs are in the ciphertext-level operator. During the distillation of the auxiliary states, all other trees stay in $R$. The honest circuits only act on the current block, while the ciphertext-level operators may act on all registers. The reductions of \Cref{thm:iterative-distill-soundness} and \Cref{lem:gadget-pair-distill-soundness} only change the plaintext-level operators of the current block, so they act as the identity on the other registers, and \Cref{lem:ciphertext-budget-propagation} keeps the normalization.

For a fixed history, let $K_\alpha(\pi,D)$ be the resulting plaintext maps on the auxiliary registers, after the output Paulis are moved into the ciphertext-level operator, which keeps the normalization by \Cref{lem:ciphertext-budget-propagation}. They act as the identity on the $\ccz$ registers, satisfy $\sum_\alpha K_\alpha(\pi,D)^\dagger K_\alpha(\pi,D)\leq I$, and their accepted outputs are
\[
    K_\alpha(\pi,D)\ket{\eta_\kappa(\pi,D)} =c_\alpha(\pi,D)\ket{G_{\pi,D}},
    \qquad
    p_\kappa(\pi,D) :=\sum_\alpha\abs{c_\alpha(\pi,D)}^2\leq1,
\]
where $\ket{G_{\pi,D}}$ is the product of the ideal auxiliary states and gadget pairs. The common output follows from \Cref{thm:iterative-distill-soundness} and \Cref{lem:gadget-pair-distill-soundness}, and the inequality from the normalization of the plaintext-level operators and \Cref{eq:ordinary-one-bad-inner-normalization}. So the accepted plaintext state is $p_\kappa(\pi,D)\dyad{\chi_\kappa(\pi)}\otimes\dyad{G_{\pi,D}}$, and the order bits appear only in the weight $p_\kappa(\pi,D)$ and in the ideal gadget pairs.
\end{proof}

So the assumptions of \Cref{lem:fresh-gadget-mask-budgets} hold for the gadget pairs used in the $\ccz$ distillation and in the evaluation. Together with \Cref{eq:ccz-one-bad-aggregate-mass}, this keeps the normalization at most one through all remaining steps: at every later measurement $m$, the terms of the ciphertext-level attack, indexed by $\kappa$, satisfy
\begin{equation}
    \mu_{\kappa,m} :=\Tr\parens{A_{ct,\kappa,m}\Omega_{R_m}A_{ct,\kappa,m}^\dagger},
    \qquad
    \sum_\kappa\mu_{\kappa,m} \leq1,
    \label{eq:full-evaluation-outer-budget}
\end{equation}
where $R_m$ contains the remaining registers under a pad, and $\kappa$ includes a factor $2^{-1/2}$ for every masked bit. These operators do not depend on $\pi$, and the bounds are kept by \Cref{eq:partial-twirl-scalar-budget}, and by \Cref{eq:pauli-absorption-scalar-budget} when output Paulis are absorbed.

We now collect the errors before the evaluation of the target circuit. The MBQC preparations contribute $\varepsilon_{\mathsf{base},T}$ for every tree $T$,\label{eq:full-mbqc-preparation-error} the distillation of the magic states and gadget pairs adds no error (\Cref{thm:iterative-distill-soundness} and \Cref{lem:gadget-pair-distill-soundness}), and a tree $T$ of $\ket{\ccz}$ adds the error $\varepsilon_{\ccz,T}=B_{\ell_T}N_{\mathsf{block}}(2/3)^{d_{\qecc}}$ of \Cref{thm:ccz-distillation-soundness}. With $\varepsilon_{\ccz,T}=0$ for the other trees, the total error is
\begin{equation}
    \varepsilon_{\mathsf{res}}
    :=
    \sum_T\parens{\varepsilon_{\mathsf{base},T}+\varepsilon_{\ccz,T}}.
    \label{eq:full-resource-reduction-error}
\end{equation}
Each comparison includes the other encrypted states, the prover's memory and rejection, and later steps do not increase the distance, so the errors add up even under a joint attack. So, at a cost of at most $\varepsilon_{\mathsf{res}}$, we analyze the evaluation of the target circuit with ideal encoded magic states and all remaining attacks outside the pads.

\subsection{Soundness of the Sampling Output}
\label{sec:sampling-soundness}

Every $\ccz$ gate is applied by a state injection, which uses a copy of $\ket{\ccz}$ and the protocols of \Cref{sec:non-ccz-evaluation}, so the analysis of \Cref{sec:non-ccz-evaluation-security} applies to the whole computation. Authentication bounds the probability that a wrong outcome passes the checks. For sampling, we also show that acceptance does not favor particular output values. With $N_{\mathsf{target}}$ the number of checked trap-code measurements in the evaluation of the target circuit, \Cref{lem:high-weight-evaluation-rejection} gives the error $\varepsilon_{\mathsf{target}}:=N_{\mathsf{target}}(2/3)^{d_{\qecc}}$.\label{eq:full-target-reduction-error} We write the ideal output distribution of $C$ as the classical state
\begin{equation}
    \rho_C
    :=
    \sum_y
    \Pr[C\text{ outputs }y]\dyad{y}.
    \label{eq:ideal-target-output-state}
\end{equation}

\begin{theorem}[Soundness of the verification of quantum sampling]
\label{thm:evaluation-general-soundness}
For every circuit $C$ of polynomial size and every prover, let $\rho_Y^{\mathsf{real}}$ be the output of the verifier in \Cref{alg:eval_protocol}, including rejection. Then for some $p\in[0,1]$,
\begin{equation}
    \frac12\left\| \rho_Y^{\mathsf{real}} - \bigl(p\rho_C+(1-p)\dyad{\rej}\bigr) \right\|_1 \le \varepsilon_{\mathsf{tot}},
    \qquad
    \varepsilon_{\mathsf{tot}} := \varepsilon_{\mathsf{res}} +\varepsilon_{\mathsf{target}}.
    \label{eq:full-evaluation-soundness}
\end{equation}
So the output is close to that of an experiment that returns an independent sample of $C$ with probability $p$, and rejects otherwise. The acceptance probability $p_{\mathsf{acc}}$ of the protocol satisfies $\abs{p-p_{\mathsf{acc}}}\le\varepsilon_{\mathsf{tot}}$, so the same holds with $p_{\mathsf{acc}}$ in place of $p$ and the error $2\varepsilon_{\mathsf{tot}}$. With the error correction code of \Cref{lem:explicit-css-family} and $d_{\qecc}=3^v=\omega(\log\secp)$, the error $\varepsilon_{\mathsf{tot}}$ is negligible.
\end{theorem}
\begin{proof}
The proof combines the earlier results, except for one step specific to sampling: acceptance does not depend on the decoded sample.
We keep rejection as the flag $\rej$ and never condition on acceptance. By \Cref{sec:full-evaluation-security}, the execution is at distance at most $\varepsilon_{\mathsf{res}}$ from one in which all resources are plaintext-good and \Cref{eq:full-evaluation-outer-budget} holds at every measurement $m$. The decoded outcomes and the results of the checks stay in the plaintext index, whose total weight is at most one, so the weight $\ell_{\kappa,m}(\pi)$ of a term right before $m$, averaged over the pads as in \Cref{eq:distillation-live-mass-budget}, satisfies
\begin{equation}
    \ell_{\kappa,m}(\pi)\leq\mu_{\kappa,m}.
    \label{eq:full-evaluation-live-mass-domination}
\end{equation}

Consider the first high-weight measurement in the evaluation of the target circuit, if there is one. The earlier accepted measurements have low weight and act ideally by \Cref{lem:low-weight-evaluation-correctness}, so the measured ciphertext is plaintext-good. For a term $\kappa$ at this measurement, the flipped outcomes do not depend on $\pi$, so by \Cref{lem:high-weight-evaluation-rejection} and \Cref{eq:full-evaluation-live-mass-domination}, the term is accepted with weight at most $\mu_{\kappa,m}(2/3)^{d_{\qecc}}$. Summing over the terms and over the at most $N_{\mathsf{target}}$ measurements, and since the rest of the protocol is trace non-increasing, the accepted high-weight terms have total weight at most $\varepsilon_{\mathsf{target}}$.

It remains to identify the accepted low-weight output. The compiled circuit is unitary until the final measurements, and every branch of a teleportation in the evaluation, with its corrections, applies its gate up to a scalar, such as $\omega\ccz/\sqrt8$ with $\abs{\omega}=1$ for a state injection.

The low-weight checks depend on the physical errors, on $\pi$ and on the internal outcomes, but not on the final logical values. For the final measurements, we sum the physical outcomes that decode to each logical value. By \Cref{eq:distillation-retained-report-identity}, a copy of a raw outcome that the prover keeps is part of the ciphertext-level operator, and since the keys of the measured registers are deleted, the plaintext coefficient does not depend on the decoded value. For any correlation between $Y$ and the remaining plaintext registers $R$, the pads give
\begin{equation}
    \E_{x,z}\sqparen{
        (X^xZ^z\otimes I_Y)\tau_{RY}(Z^zX^x\otimes I_Y)
    }
    =\frac{I_R}{\dim R}\otimes\tau_Y.
    \label{eq:final-output-pad-decoupling}
\end{equation}
So for a fixed term $\kappa$, fixed secrets and internal outcomes $r$, with remaining weight $w\geq0$ and ciphertext-level operator $A=A_{ct,\kappa}$, the contribution to the output is
\[
   w\abs{\alpha_r}^2\,
   \Tr\!\left[A\parens{\frac{I_R}{\dim R}\otimes\dyad{aux}}
                A^\dagger\right]\rho_C,
\]
whose coefficient does not depend on the final sample. Summing over the accepted low-weight terms gives $p\rho_C$, with $p\in[0,1]$ since these terms are part of the normalized execution.

Moving the accepted high-weight terms to $\rej$ costs at most $\varepsilon_{\mathsf{target}}$ and gives $p\rho_C+(1-p)\dyad{\rej}$, and adding the errors proves \Cref{eq:full-evaluation-soundness}.

Applying \Cref{eq:full-evaluation-soundness} to the event of acceptance gives $\abs{p-p_{\mathsf{acc}}}\le\varepsilon_{\mathsf{tot}}$, and replacing $p$ by $p_{\mathsf{acc}}$ in the ideal experiment changes it by $\abs{p-p_{\mathsf{acc}}}$ in trace distance. Finally, there are polynomially many trees and measurements. So $\varepsilon_{\mathsf{tot}}$ is negligible, since $\varepsilon_{\mathsf{base},T}$ is negligible by \Cref{alg:upfront-mbqc-preparation-schedule}, and the other terms are polynomial multiples of $(2/3)^{d_{\qecc}}$.
\end{proof}

\section{Classical Remote State Preparation}
\label{sec:source}

In this section, a classical verifier and a quantum prover prepare the single-qubit inputs of the MBQC protocol with a new remote state preparation (RSP) protocol, given in \Cref{src:module}. It repeats the RSP subprotocol of Holler and Natarajan~\cite{HN26}, which we call $\Pi_{\rm HN}$ and whose properties we recall in \Cref{src:imported-interface}.

\subsection{The Holler--Natarajan Subprotocol}
\label{src:imported-interface}

With the Pauli observables $X,Y,Z$, let $F=(Y-X)/\sqrt2$, $G=(Y+X)/\sqrt2$ and $\mathcal W=\set{X,Y,Z,F,G}$.\label{src:axes} The eigenstates of $X,Y,F,G$ are the eight states $\ket{+_u}=(\ket0+e^{i\pi u/4}\ket1)/\sqrt2$ with $u\in\mathbb Z_8$, and those of $Z$ are $\ket0$ and $\ket1$. These are the MBQC inputs $X^xT^t\ket+$ and the dummy qubits $X^xT^t\ket0$. One call of $\Pi_{\rm HN}$ prepares nine qubits at once: a \emph{computation qubit} for the MBQC protocol and eight \emph{tag qubits}, which are only used to test the prover. The verifier chooses the observables of the nine qubits, called the \emph{request} $W\in\mathcal W^9$, and an honest $\Pi_{\rm HN}$ call prepares the eigenstate
\begin{equation}
    \tau_W^v=\bigotimes_{i=1}^9\frac{I+(-1)^{v_i}W_i}{2}
    \label{src:bank-state}
\end{equation}
for a uniform $v\in\set{0,1}^9$ that the verifier can learn efficiently.

\begin{definition}[The HN-RSP subprotocol]
\label{src:test-api}
The honest prover of $\Pi_{\rm HN}$~\cite{HN26} answers a first question $a\in\mathcal Q_1$ by applying a circuit $C_a$ consisting of $H$, $T$ and $\controlZ$ gates to $k$ qubits and measuring them in the computational basis. The first question is encrypted, and we call the encrypted answer of the prover the \emph{first response}, its decryption the \emph{decoded answer} $v$, and the private randomness of Verifier, which it samples at the start of the call independently of the incoming state, its \emph{secret key}. With the algorithms $\mathsf{Question}$, $\mathsf{Sample}$ and $\mathsf{Check}$ of~\cite{HN26}, the subprotocol has two variants.
\begin{itemize}
    \item A \emph{preparation} $\Pi_{\rm HN}(\mathsf{prepare},W)$ for a request $W\in\mathcal W^9$ asks $a=\mathsf{Question}(W)$, and its decoded answer $v\in\set{0,1}^9$ describes the prepared qubits.
    \item A \emph{test} $\Pi_{\rm HN}(\mathsf{test})$ samples $(a,b)\leftarrow\mathsf{Sample}()$ and asks $a$. Verifier then sends $b$ in the clear, receives a classical answer $\gamma$ and outputs the score $\mathsf{Check}(a,b,v,\gamma)\in\set{0,1}$.
\end{itemize}
\end{definition}

\begin{lemma}[Honest behavior of the subprotocol~{\cite[Protocol~11]{HN26}}]
\label{src:HN-honest}
An honest prover passes a test with probability $\omega_*=(22+\sqrt2)/24$. For a preparation request $W$, the verifier obtains a uniform $v\in\set{0,1}^9$, and the nine-qubit register $Q$ of the prover is in the state $\tau_W^v$.
\end{lemma}

A malicious prover can entangle the prepared qubits with its memory, and the \emph{extraction map} of~\cite{HN26} identifies the prepared qubits in its system.

\begin{definition}[Extraction map~{\cite[Definition~4.6 and Corollary~3.3]{HN26}}]
\label{src:HN-extraction}
There exists an isometry $V:\mathcal H_{\rm post}\to Q\otimes F_0\otimes\mathcal H_{\rm mem}$,\label{src:extraction-map} where $\mathcal H_{\rm post}$ is the system of the prover after its first response, $Q$ holds nine qubits, $F_0$ is a flag qubit, and $\mathcal H_{\rm mem}$ is the remaining memory. It has an efficient unitary implementation, and it may depend on the circuits of the prover and on the messages exchanged so far, but not on $W$, $v$ or the secret key.
\end{definition}

The self-test allows the requested state or its complex conjugate, as recorded by the flag $F_0$, so a preparation is compared with the projector
\begin{equation}
    P_{Wv}=\tau_W^v\otimes\dyad0_{F_0}+\overline{\tau_W^v}\otimes\dyad1_{F_0}.
    \label{src:projectors}
\end{equation}
For the state $\xi$ of the prover at the start of a call of $\Pi_{\rm HN}$, let $\rho_{Wv}^\xi$ be the subnormalized state after the first response to the request $W$ with the decoded answer $v$. The \emph{failure probability} $f_W(\xi)$ is the probability that the extracted qubits fail the projector for the request $W$, and $f_{\rm unif}(\xi)$ is its average over a uniform request:
\begin{equation}
    f_W(\xi)=\sum_v\Tr\parens{(I-P_{Wv})V\rho_{Wv}^\xi V^\dagger}
    \qquad\text{and}\qquad
    f_{\rm unif}(\xi)=5^{-9}\sum_{W\in\mathcal W^9}f_W(\xi).
    \label{src:failure-probabilities}
\end{equation}

\begin{lemma}[From the test score to the preparation error~{\cite[Lemmas~4.30 and~4.33]{HN26}}]
\label{src:HN}
\label{src:HN-score}
Let $\xi$ be an efficiently prepared state of the prover at the start of a call of $\Pi_{\rm HN}$, and let $w(\xi)$ be the probability that the prover passes $\Pi_{\rm HN}(\mathsf{test})$. Then
\begin{equation}
    w(\xi)\le\omega_*+\eta
    \qquad\text{and}\qquad
    f_{\rm unif}(\xi)\le C_{\rm HN}\max\set{\omega_*-w(\xi),0}+\eta,
    \label{src:HN-linear}
\end{equation}
where $\omega_*$ is the probability that an honest prover passes a test (\Cref{src:HN-honest}), $C_{\rm HN}$ is an absolute constant and $\eta$ is a negligible cryptographic error.
\end{lemma}

The bound on $f_{\rm unif}$ is the estimate in the proof of~\cite[Lemma~4.33]{HN26}, which applies since $I-P_{Wv}$ is a projector. When it answers the first question, Prover cannot tell a test from a preparation, so its test score also bounds its failures in a preparation from the same state.

Requests are not uniform, since the basis of the computation qubit depends on its type, but fixing one of the nine bases multiplies the probability of a request by at most $5$. We fix a constant $C_0\ge\max\set{1,5C_{\rm HN}}$. The following lemma extends \Cref{src:HN} to such requests and to states that depend on private randomness of the verifier: a prover whose test score is close to $\omega_*$ rarely fails a preparation.

\begin{lemma}[The test score bounds the failures]
\label{src:defect-failure}
\label{src:basis-domination}
\label{src:context-domination}
\label{src:actual-failure}
\label{src:context-failure}
For fixed response circuits of the prover, let $\set{p_a,\xi_a}$ be an ensemble of states of the prover at the start of a call, where $a$ is private randomness of the verifier, and let $\nu_a$ be distributions of requests with $\nu_a(W)\le5\cdot5^{-9}$ for all $a$ and $W$. If the average state $\overline\xi=\sum_ap_a\xi_a$ is efficiently prepared and has the test score $w=w(\overline\xi)$, then for every $\eta_{\rm HN}\ge(C_0+5)\eta$, the average failure probability satisfies
\begin{equation}
    \sum_{a,W}p_a\nu_a(W)f_W(\xi_a)\le C_0(\omega_*-w)+\eta_{\rm HN}.
    \label{src:family-failure-bound}
\end{equation}
\end{lemma}

\begin{proof}

Since $f_W$ is nonnegative and linear, the left-hand side is at most $5\cdot5^{-9}\sum_W\sum_ap_af_W(\xi_a)=5f_{\rm unif}(\overline\xi)$. A test does not use the private randomness $a$, so its score is $w(\overline\xi)$. With $\Delta=\omega_*-w\ge-\eta$ by \Cref{src:HN-linear}, we get $5f_{\rm unif}(\overline\xi)\le5C_{\rm HN}\max\set{\Delta,0}+5\eta\le C_0\Delta+(C_0+5)\eta\le C_0\Delta+\eta_{\rm HN}$.

\end{proof}

\subsection{The Remote State Preparation Protocol}
\label{src:module}

The RSP protocol that we construct prepares the inputs of the $\qpip_1$ protocol by running many instances of $\Pi_{\rm HN}$ one after the other. It hides $K$ preparations, one for each computation qubit that the $\qpip_1$ protocol needs, among many tests, rejects if the prover passes too few tests, and compares the tag qubits of different preparations with Bell measurements. In the end, each preparation gives a single computation qubit, so $j$ preparations that deviate from ideal ones affect at most $j$ MBQC copies.

A run ends with $K$ computation qubits held by the prover and their descriptions $\ell_k=(W^{(k)}_1,v^{(k)}_1)$ held by the verifier, which are the requested basis and the decoded bit of the computation qubit of the $k$-th preparation. In an honest run, the computation qubits are in the state
\begin{equation}
    \bigotimes_{k=1}^K\frac{I+(-1)^{v^{(k)}_1}W^{(k)}_1}{2}.
    \label{src:honest-output-state}
\end{equation}
The $k$-th qubit is $\ket{v^{(k)}_1}$ if its type is a computational-basis state, and otherwise $\ket{+_u}$ for a uniform $u\in\mathbb Z_8$ that $\ell_k$ determines. The tag qubits are measured in the checks.

The checks compare two preparations along each edge of a fixed graph whose vertices are the $K$ preparations, and each of the eight tags of a preparation is used on one of its edges. The self-test of $\Pi_{\rm HN}$ certifies every preparation only up to complex conjugation, and the checks detect preparations whose choice differs from that of the others. Since the graph is an expander, many such preparations fail many checks.

We use the graph $G=G_{r_G}$ of \Cref{def:mgg-graph}, with $K=r_G^2$ vertices, the security parameter $\lambda_{\mathrm{TCF}}$, and a margin $1\le d_0\le K$. With the absolute constant $C_{\rm coef}$ of \Cref{src:decomposition} and $L_0=2^{13}C_{\rm coef}^2d_0^4K$, let
\begin{equation}
    q=\frac{d_0}{4KL_0^2},
    \qquad
    \delta=\frac{d_0}{16KL_0},
    \qquad
    N=\left\lceil\frac{4K}{q}\right\rceil.
    \label{src:parameters}
\end{equation}
The verifier runs $N$ rounds, each a preparation with probability $q$, and rejects if the number of passed tests is more than $\delta N$ below the number expected from an honest prover.

\bigskip
\begin{breakablealgorithm}
\caption{Classical Remote State Preparation}
\label{src:protocol}
\textbf{Inputs}: Verifier holds, for every $k\in[K]$, the type of the $k$-th computation qubit: a computational-basis state or a state $\ket{+_u}$.\\

\textbf{Outputs}: Prover holds the $K$ computation qubits of the first $K$ preparations. Verifier outputs the descriptions $(\ell_k)_{k\in[K]}$ of the computation qubits, or $\rej$.\\

\textbf{Protocol Steps}:
\begin{enumerate}
    \item In each of $N$ rounds, Verifier chooses a preparation with probability $q$ and a test otherwise.
    \begin{itemize}
        \item For a test, the parties run $\Pi_{\rm HN}(\mathsf{test})$, and Verifier records whether it passes.
        \item For the $k$-th preparation, Verifier sets $W_1=Z$ if $k\le K$ and the $k$-th computation qubit is a computational-basis state, and chooses a uniform $W_1\in\mathcal W\setminus\set Z$ otherwise. It chooses the bases $W_2,\ldots,W_9$ of the tags uniformly from $\mathcal W$, the parties run $\Pi_{\rm HN}(\mathsf{prepare},W)$ with $W=(W_1,\ldots,W_9)$, and if $k\le K$, Verifier records $(W^{(k)},v^{(k)})=(W,v)$ and the description $\ell_k=(W_1,v_1)$.
    \end{itemize}
    \item Let $T_{\rm test}$ be the number of tests and $T_{\rm win}$ the number of passed tests. Verifier rejects if there are fewer than $K$ preparations or if
    \begin{equation}
        D:=\omega_*T_{\rm test}-T_{\rm win}>\delta N.
        \label{src:score}
    \end{equation}
    \item Verifier checks the tags along the edges of $G$. Every edge $e$ joins one tag of each of its two endpoints, and every tag lies on exactly one edge.
    \begin{itemize}
        \item For every edge $e$, Prover measures its two tags in the Bell basis and reports the signs $\lambda_{e,X},\lambda_{e,Z}\in\set{\pm1}$ of $X\otimes X$ and $Z\otimes Z$. Verifier sets $\lambda_{e,Y}=-\lambda_{e,X}\lambda_{e,Z}$, the sign of $Y\otimes Y$.
        \item If the two tags of $e$ were prepared in the same basis $P\in\set{X,Y,Z}$, with the bits $v_{e,0}$ and $v_{e,1}$, their honest sign is $(-1)^{v_{e,0}+v_{e,1}}$, and Verifier checks that $\lambda_{e,P}=(-1)^{v_{e,0}+v_{e,1}}$.
        \item Verifier accepts if all these checks pass, and rejects otherwise.
    \end{itemize}
\end{enumerate}
\end{breakablealgorithm}
\bigskip

\begin{lemma}[Honest execution]
\label{src:honest-acceptance}
\label{src:honest-output}
\label{src:attempt-count}
\Cref{src:protocol} runs $N=O(C_{\rm coef}^4d_0^7K^4)$ rounds, where an honest prover is accepted with probability at least $1-e^{-d_0/8}-e^{-9K/8}$, and its computation qubits are then in the state \Cref{src:honest-output-state}.
\end{lemma}

\begin{proof}

By \Cref{src:parameters}, $N=\lceil16K^2L_0^2/d_0\rceil$, which gives the number of rounds. The state follows from \Cref{src:HN-honest}. Two tags prepared in the same basis $P$ with bits $v,v'$ are an eigenstate of $P\otimes P$ with eigenvalue $(-1)^{v+v'}$, so the tag checks pass. Since $\delta^2N\ge d_0/16$, the score check fails with probability at most $e^{-d_0/8}$ by \Cref{src:HN-honest} and \Cref{lem:azuma-hoeffding}, and there are too few preparations with probability at most $e^{-9K/8}$ by a Chernoff bound, since their expected number is at least $4K$.

\end{proof}

\subsection{Ideal Functionality and Soundness}
\label{src:ideal-construction}

\subsubsection{Real and Ideal Preparations}

Let $V$ be the extraction map, $\mathcal H_{\rm out}=Q\otimes F_0\otimes\mathcal H_{\rm mem}$ and $\mathcal H_{\rm ans}=\operatorname{span}\set{\ket v:v\in\set{0,1}^9}$. Then a real preparation is given by the channel
\begin{equation}
    \mathcal R_W(\xi)=\sum_v\dyad v_{\rm ans}\otimes V\rho_{Wv}^\xi V^\dagger,
    \label{src:real-channel}
\end{equation}
and $\Sigma_W=\Tr_{\rm ans}\circ\mathcal R_W$\label{src:outcome-forgotten-channel} is the same channel with the answer discarded. We compare $\mathcal R_W$ with an ideal preparation $\mathcal I_W$.

An ideal preparation runs the first response on a fixed question, which carries no information about $W$, replaces the nine extracted qubits by maximally mixed ones, dephases the flag, and measures with the projectors $P_{Wv}$. This gives a uniform answer $v$ and the requested state or its complex conjugate, as chosen by the flag. For a question $a$, let $\Phi_a$ be the channel of the first response, whose output contains only the memory of the prover and the messages. Let $\mathcal D_Q(X)=2^{-9}I_Q\otimes\Tr_QX$\label{src:depolarization} be the depolarization of the nine qubits, $\mathcal D_F=\frac12(\Id+\operatorname{Ad}_{Z_{F_0}})$\label{src:flag-dephasing} the dephasing of the flag, and
\begin{equation}
    \mathcal J_W(X)=\sum_v\dyad v_{\rm ans}\otimes P_{Wv}XP_{Wv}
    \label{src:label-measurement}
\end{equation}
the measurement that records a new answer, which is trace preserving since the projectors $P_{Wv}$ are orthogonal and sum to the identity.

\begin{definition}[Ideal functionality]
\label{src:ideal-def}
Fix a reference question $a_{\rm ref}\in\mathcal Q_1$, independent of $W$ and of the type of the computation qubit, and let
\begin{equation}
    \Sigma_0(\xi)=V\Phi_{a_{\rm ref}}(\xi)V^\dagger.
    \label{src:reference-channel}
\end{equation}
The \emph{ideal preparation} for the request $W$ is the channel
\begin{equation}
    \mathcal I_W=\mathcal J_W\mathcal D_F\mathcal D_Q\Sigma_0.
    \label{src:ideal-channel}
\end{equation}
\end{definition}

Then for a flag value $b$, the map
\begin{equation}
    \mathcal T_b(\xi)=(\dyad b_{F_0}\otimes I_{\rm mem})\Tr_Q\Sigma_0(\xi)(\dyad b_{F_0}\otimes I_{\rm mem})
    \label{src:memory-maps}
\end{equation}
takes the incoming memory of the prover to the flag with the value $b$, the remaining memory and the messages.

\begin{lemma}[Form of the ideal preparation]
\label{src:ideal}
For every input $\xi$, the ideal functionality channel can be written as:
\begin{equation}
    \mathcal I_W(\xi)=2^{-9}\sum_{v\in\set{0,1}^9}\dyad v\otimes\parens{\tau_W^v\otimes\mathcal T_0(\xi)+\overline{\tau_W^v}\otimes\mathcal T_1(\xi)},
    \label{src:ideal-form}
\end{equation}
where $\mathcal T_0$ and $\mathcal T_1$ are completely positive, $\mathcal T_0+\mathcal T_1$ is trace preserving, and neither depends on $W$, $v$ or the type of the computation qubit. So an ideal preparation gives a uniform answer $v$ and the state $\tau_W^v$ or its complex conjugate, as chosen by the flag, and acts on the memory of the prover independently of $W$ and $v$.
\end{lemma}

\begin{proof}

Each $\mathcal T_b$ is a composition of completely positive maps that only use the reference question. Depolarizing $Q$ and dephasing the flag give $(\mathcal D_F\mathcal D_Q\Sigma_0)(\xi)=2^{-9}I_Q\otimes(\mathcal T_0(\xi)+\mathcal T_1(\xi))$. Since the output of $\mathcal T_b$ has the flag value $b$, $P_{Wv}(I_Q\otimes\mathcal T_0(\xi))P_{Wv}=\tau_W^v\otimes\mathcal T_0(\xi)$ and $P_{Wv}(I_Q\otimes\mathcal T_1(\xi))P_{Wv}=\overline{\tau_W^v}\otimes\mathcal T_1(\xi)$, which gives \Cref{src:ideal-form}. Finally, $\sum_b\Tr\mathcal T_b(\xi)=\Tr\Sigma_0(\xi)=\Tr\xi$.

\end{proof}

In a sequence of calls, we implement $V$ by a unitary $U_V$ with $V\ket\psi=U_V(\ket\psi\otimes\ket0_A)$, analyze each preparation in the output registers of $U_V$, and apply $U_V^\dagger$ before the next circuit of the prover. This returns $A$ to $\ket0$ after a real call and is trace preserving after a modified call. Copies of the flag of an ideal call are made before $U_V^\dagger$.

We define the \emph{deviation} of a preparation as the difference between the real and the ideal preparation, the linear map
\begin{equation}
    \mathcal E_W=\mathcal R_W-\mathcal I_W,
    \label{src:defect-map}
\end{equation}
which is in general not completely positive.

\subsubsection{Main Soundness Theorem}
\label{src:interface}

The main result of the section, \Cref{src:source-summary}, says that against a malicious prover and for every threshold $d$, the accepted output of \Cref{src:protocol} is close to a signed sum of terms in which fewer than $d$ of the $K$ preparations deviate from the ideal preparation of \Cref{src:ideal-def}, and the ideal preparations all give the requested states, or all give their complex conjugates, except for fewer than $t$ of them.

We fix an efficient prover with an efficiently prepared initial state, the parameters of \Cref{src:parameters} with $d_0\ge\max\set{2,C_0}$, a threshold $1\le d\le K$ and $t=256d_0$. The $i$-th preparation has the real channel $\mathcal R_i$, the ideal channel $\mathcal I_i$ and the deviation $\mathcal E_i=\mathcal R_i-\mathcal I_i$.

To state the theorem, we consider executions of \Cref{src:protocol} in which each preparation applies its real channel $\mathcal R_i$, its ideal channel $\mathcal I_i$ or its deviation $\mathcal E_i$, while the rest of the protocol is unchanged. For maps $\mathcal A_1,\ldots,\mathcal A_K$, such as $\mathcal R_i$, $\mathcal I_i$ or $\mathcal E_i$, let $\Pi_{\rm RSP}(\mathcal A_1,\ldots,\mathcal A_K)$ be the execution in which the $i$-th preparation applies $\mathcal A_i$. Every run applies each $\mathcal A_i$ at most once, so the output is linear in each $\mathcal A_i$. This defines the output also when some $\mathcal A_i$ is a deviation, which is not a channel. For any event $E$ with the projector $P_E$, we denote by
\begin{equation}
    \Pi_{\rm RSP}(\mathcal A_1,\ldots,\mathcal A_K)\big|_E=\Tr_{\rm filt}(P_E\rho_{\rm out}P_E)
    \label{src:execution-output}
\end{equation}
its subnormalized output on the registers of both parties, restricted to $E$, where $\Tr_{\rm filt}$ traces out the classical registers that are only used to decide whether $E$ occurs, such as the test results of the verifier and the copies of flags below. The event $\mathsf{score}$ means that, after step~2 of \Cref{src:protocol}, there are $K$ preparations and the score deficit $D=\omega_*T_{\rm test}-T_{\rm win}$ of \Cref{src:score} is at most $\delta N$. Here $\omega_*T_{\rm test}$ is the number of passed tests expected from an honest prover. The event $\mathsf{acc}$ means acceptance, that is, $\mathsf{score}$ and all tag checks pass.

Every ideal call dephases its flag register $F_0$, so the flag holds a classical value $b$, which we call the \emph{orientation} of the call. The call gives the requested state if $b=0$ and its complex conjugate if $b=1$ (\Cref{src:ideal}). For a set $S\subseteq[K]$ of deviating calls, we copy the flag of every ideal call $i\notin S$ to an auxiliary register $s_i$. The \emph{minority count}
\begin{equation}
    m_S(\boldsymbol s)=\min_{b\in\set{0,1}}\#\set{i\notin S:s_i=b}
    \label{src:orientation-minority}
\end{equation}
is the number of ideal calls whose orientation differs from the majority.

\begin{definition}[Low-deviation part]
\label{src:retained-expression}
The accepted RSP output, which we denote by $\rho_{\rm src,acc}$, can be written as
\begin{equation}
    \rho_{\rm src,acc}=\Pi_{\rm RSP}(\mathcal R_1,\ldots,\mathcal R_K)\big|_{\mathsf{acc}}.
    \label{src:accepted-source}
\end{equation}
For $S\subseteq[K]$, let $\mathcal A_i^{(S)}=\mathcal E_i$ for $i\in S$ and $\mathcal A_i^{(S)}=\mathcal I_i$ for $i\notin S$,\label{src:retained-call-maps} with the flag of every ideal call $i\notin S$ copied to a register $s_i$ and the minority count $m_S$ of \Cref{src:orientation-minority}.\label{src:retained-minority} The low-deviation part is
\begin{equation}
    X_{\rm low}=\sum_{S\subseteq[K],\,\abs{S}<d}X_S,
    \qquad
    X_S=\Pi_{\rm RSP}(\mathcal A_1^{(S)},\ldots,\mathcal A_K^{(S)})\big|_{\mathsf{acc},\,m_S<t}.
    \label{src:retained-source-sum}
\end{equation}
\end{definition}

The tag checks also apply to ideal calls, whose measurement $\mathcal J_W$ produces the nine answer bits. The filter $m_S<t$ only reads the copied flags, which it then discards, so every $X_S$ has the same output registers as the accepted RSP output $\rho_{\rm src,acc}$ of \Cref{src:accepted-source}.

\begin{theorem}[RSP Soundness]
\label{src:source-summary}
Every efficient completely positive, trace non-increasing map $\mathcal C$ on the output registers of both parties, such as a later protocol that uses the prepared qubits, and every efficient two-outcome measurement $\set{M,I-M}$ of its output satisfy
\begin{equation}
    \abs{\Tr M\mathcal C(\rho_{\rm src,acc}-X_{\rm low})}\le7d_0^{-d}+e^{-3d_0}+\epsilon_{\rm neg},
    \label{src:interface-error}
\end{equation}
where $\epsilon_{\rm neg}$ is negligible in $\lambda_{\mathrm{TCF}}$, provided that $K$ and $d_0$ are polynomial in $\lambda_{\mathrm{TCF}}$ and $d$ does not depend on $\lambda_{\mathrm{TCF}}$.
\end{theorem}

To prove \Cref{src:source-summary}, \Cref{src:deviation-decomposition} first writes every deviation as a sum of terms with a failure of the self-test. The test score bounds the probability of these failures, so the terms with many deviations are small (\Cref{src:adaptive-tail}). Ideal preparations with different orientations fail tag checks, so the terms with a large minority count are also small (\Cref{src:alignment}), and \Cref{src:main-proof} combines the two bounds.

\subsection{Decomposition of a Deviation}
\label{src:deviation-decomposition}

\subsubsection{Failures of the Self-Test}
\label{src:projector-failure}
\label{src:reconstruction}
\label{src:reconstruction-maps}
\label{src:twirl}

The test score $w$ (\Cref{src:HN}), which is the probability of passing a test, only bounds failures of the self-test (as shown in \Cref{src:defect-failure}). A failure means that the extracted qubits fail the projector $P_{Wv}$ (\Cref{src:projectors}) for the decoded answer $v$, which happens with the probability $f_W$ of \Cref{src:failure-probabilities}. We therefore write the deviation as a sum of terms that each contain such a failure, plus a residual that only changes the question of a call.

We first split the real preparation into passing and failing branches. We fix the request $W$ and leave it out of the indices of the Kraus operators. Let $A_{v\gamma}$ be Kraus operators of $\mathcal R_W$, where $\gamma$ runs over the discarded registers, so that $\mathcal R_W(X)=\sum_{v,\gamma}\dyad v_{\rm ans}\otimes A_{v\gamma}XA_{v\gamma}^\dagger$. The passing and failing branches, written as
\begin{equation}
    G_{v\gamma}=P_{Wv}A_{v\gamma}
    \qquad\text{and}\qquad
    B_{v\gamma}=(I-P_{Wv})A_{v\gamma}
    \label{src:defect-branches}
\end{equation}
form a measurement whose failing outcome has the probability $f_W$:
\begin{equation}
    \sum_{v,\gamma}\parens{G_{v\gamma}^\dagger G_{v\gamma}+B_{v\gamma}^\dagger B_{v\gamma}}=I
    \qquad\text{and}\qquad
    \sum_{v,\gamma}\Tr(B_{v\gamma}\xi B_{v\gamma}^\dagger)=f_W(\xi).
    \label{src:branch-failure}
\end{equation}
The maps $\mathcal G_W$ and $\Gamma_W$ keep only the passing branches, with and without the answer:
\begin{equation}
    \mathcal G_W(X)=\sum_{v,\gamma}\dyad v_{\rm ans}\otimes G_{v\gamma}XG_{v\gamma}^\dagger
    \qquad\text{and}\qquad
    \Gamma_W=\Tr_{\rm ans}\circ\mathcal G_W.
    \label{src:projected-channel}
\end{equation}
Writing $A=G+B$ shows that every term of $\Sigma_W-\Gamma_W$ contains a failing branch on at least one side:
\begin{equation}
    (\Sigma_W-\Gamma_W)(X)=\sum_{v,\gamma}\parens{G_{v\gamma}XB_{v\gamma}^\dagger+B_{v\gamma}XG_{v\gamma}^\dagger+B_{v\gamma}XB_{v\gamma}^\dagger}.
    \label{src:GB}
\end{equation}
The same holds for $\mathcal B_W=\mathcal R_W-\mathcal G_W$, which, like $\mathcal R_W$, keeps the decoded answer $v$ in $\mathcal H_{\rm ans}$.

Inserting $\mathcal J_W\Sigma_W$ and $\mathcal J_W\Sigma_0$ splits the deviation of \Cref{src:defect-map} into three differences:
\begin{equation}
    \mathcal E_W=(\mathcal R_W-\mathcal J_W\Sigma_W)+\mathcal J_W(\Sigma_W-\Sigma_0)+\mathcal J_W(\Sigma_0-\mathcal D_F\mathcal D_Q\Sigma_0).
    \label{src:defect-three-terms}
\end{equation}
The first difference compares keeping the decoded answer with measuring a new one, the second only changes the question, and the third is the averaging that makes the ideal answer uniform. Since the first question is encrypted, the second difference is small, as we show in \Cref{sec:bound-DeltaW}. We now write the other two as sums of terms with a failing branch. Measuring the answer of a passing branch again returns the same answer, since $P_{Wv}P_{Wv'}=\mathbf1_{v=v'}P_{Wv}$, so $\mathcal J_W\Gamma_W=\mathcal G_W$. The first difference is therefore
\begin{equation}
    \mathcal R_W-\mathcal J_W\Sigma_W=\mathcal B_W-\mathcal J_W\Tr_{\rm ans}\mathcal B_W,
    \label{src:reconstruct}
\end{equation}
and every term of $\mathcal B_W$ contains a failing branch.

The ideal preparation averages over the Paulis $X$ and $Z$ of the nine qubits and over the flag. For the third difference, we remove these averages one at a time, and each time we change the question to a request for which the part of the output that passes the self-test does not change under the average. Let $P_1,\ldots,P_{18}$ be $X_1,Z_1,\ldots,X_9,Z_9$, let $P_{19}=Y_1Z_{F_0}$, and let $\mathcal D_i=(\Id+\operatorname{Ad}_{P_i})/2$. The first $18$ averages give $\mathcal D_1\cdots\mathcal D_{18}=\mathcal D_Q$, and $\mathcal D_Q\mathcal D_{19}=\mathcal D_F\mathcal D_Q$, since $\mathcal D_Q$ absorbs $Y_1$. Adding the averages one at a time gives:
\begin{equation}
    \Sigma_0-\mathcal D_F\mathcal D_Q\Sigma_0=\sum_{i=1}^{19}T_i\Sigma_0
    \qquad\text{with}\qquad
    T_i=\mathcal D_1\cdots\mathcal D_{i-1}(\Id-\mathcal D_i).
    \label{src:twirl-defect}
\end{equation}
For $i\le18$ and $P_i\in\set{X_k,Z_k}$, let $\mu_i$ be the uniform distribution over the requests $U$ with $U_k=X$ or $U_k=Z$, respectively, and let $\mu_{19}$ be the uniform distribution over the requests with $U_1=Y$. For a distribution $\mu$ of requests, $\Sigma_\mu$ and $\Gamma_\mu$ are the averages of $\Sigma_U$ and $\Gamma_U$ over $U\sim\mu$. Every output of $\Gamma_{\mu_i}$ is invariant under $\operatorname{Ad}_{P_i}$, for both values of the flag. For $i=19$, this uses that $Y$ has opposite eigenvalues on $\tau_U^v$ and on its complex conjugate, which the factor $Z_{F_0}$ compensates. Hence
\begin{equation}
    T_i\Gamma_{\mu_i}=0\qquad(i\in[19]),
    \label{src:twirl-invariance}
\end{equation}
and $T_i\Sigma_0=T_i(\Sigma_0-\Sigma_{\mu_i})+T_i(\Sigma_{\mu_i}-\Gamma_{\mu_i})$. The first term only changes the question, and the second consists of the terms of \Cref{src:GB}, with $\mu_i$ in place of $W$.

A term with a failing branch on only one side can be of order $\sqrt{f_W}$. For example, if the branch with the answer $0$ for the basis $X$ leaves the computation qubit in the state $\sqrt{1-p}\ket++\sqrt p\ket-$, the self-test fails with probability $p$, but keeping this answer instead of measuring a new one changes the state by the terms $GB$ and $BG$ of size $\sqrt{p(1-p)}$. So we record the branches on the two sides of every term separately, and \Cref{src:high} bounds the failures on each side.

\begin{definition}[Deviation families]
\label{src:defect-families}
A \emph{deviation family} $f$ for a request $W$ is given by
\begin{itemize}
    \item a pair $(S^L,S^R)$ equal to $(G,B)$, $(B,G)$ or $(B,B)$, which says which branches of \Cref{src:defect-branches} act on the left and on the right,
    \item a distribution $\lambda_{f,W}$ of an \emph{inner request} $U$, which is either concentrated on $U=W$ or one of the distributions $\mu_i$, which do not depend on $W$, and
    \item trace-preserving \emph{outer channels} $\mathcal C_{f,Wv}$ from $\mathcal H_{\rm out}$ to $\mathcal H_{\rm ans}\otimes\mathcal H_{\rm out}$, one for each answer $v$.
\end{itemize}
The family is the map that samples $U$, applies the branches of the request $U$ on the two sides and then the outer channel:
\begin{equation}
    \mathcal E_{W,f}(X)=\sum_U\lambda_{f,W}(U)\sum_{v,\gamma}\mathcal C_{f,Wv}\parens{S^L_{v\gamma}X(S^R_{v\gamma})^\dagger}.
    \label{src:defect-paired-operators}
\end{equation}
Its \emph{positive sides} $\mathcal E^L_{W,f}$ and $\mathcal E^R_{W,f}$ are the same maps with $S^L$ on both sides or with $S^R$ on both sides.\label{src:defect-positive-sides} By \Cref{src:branch-failure}, they are completely positive and trace non-increasing.\label{src:defect-contractions}
\end{definition}

\begin{lemma}[Decomposition of the deviation]
\label{src:decomposition}
The deviation decomposes as $\mathcal E_W=\widetilde{\mathcal E}_W+\Delta_W$ with
\begin{equation}
    \Delta_W=\mathcal J_W(\Sigma_W-\Sigma_0)+\sum_{i=1}^{19}\mathcal J_WT_i(\Sigma_0-\Sigma_{\mu_i})
    \label{src:defect-residual}
\end{equation}
and
\begin{equation}
    \widetilde{\mathcal E}_W=\mathcal R_W-\mathcal J_W\Sigma_W+\sum_{i=1}^{19}\mathcal J_WT_i\Sigma_{\mu_i}.
    \label{src:grouped-defect}
\end{equation}
The map $\widetilde{\mathcal E}_W$ is a sum
\begin{equation}
    \widetilde{\mathcal E}_W=\sum_fc_f\mathcal E_{W,f}
    \label{src:defect-expansion}
\end{equation}
of deviation families with real coefficients that do not depend on $W$ and satisfy $\sum_f\abs{c_f}=C_{\rm coef}$ for some absolute constant $C_{\rm coef}$.\label{src:defect-coefficients}
\end{lemma}

\begin{proof}

We expand the third difference of \Cref{src:defect-three-terms} by \Cref{src:twirl-defect} and split every $T_i\Sigma_0$ as above. The differences that only change questions give $\Delta_W$, and by \Cref{src:twirl-invariance}, the rest is \Cref{src:grouped-defect}. Every $T_i$ is a difference of two channels with the coefficients $1/2$ and $-1/2$, so the channels of \Cref{src:grouped-defect} have coefficients whose absolute values sum to $21$. For the families, we write the first difference as in \Cref{src:reconstruct} and expand it and every $\Sigma_{\mu_i}-\Gamma_{\mu_i}$ into the pairs $GB$, $BG$ and $BB$ of \Cref{src:GB}. This gives one family for each of these pairs and each of the following outer channels. The first difference gives $X\mapsto\dyad v_{\rm ans}\otimes X$ and $\mathcal J_W$, with the inner request $U=W$ and the coefficients $+1$ and $-1$. Each $T_i$ gives $\mathcal J_W\mathcal D_1\cdots\mathcal D_{i-1}$ and $\mathcal J_W\mathcal D_1\cdots\mathcal D_{i-1}\operatorname{Ad}_{P_i}$, with $U\sim\mu_i$ and the coefficients $\pm1/2$. These are $40$ outer channels, so there are $120$ families, whose coefficients have absolute values summing to $C_{\rm coef}\mathrel{=}3\cdot21=63$.

\end{proof}

\subsubsection{Hiding the Questions}
\label{sec:bound-DeltaW}

Every difference in the residual $\Delta_W$ of \Cref{src:decomposition} compares two channels that run the first response on different questions, $\mathsf{Question}(W)$ or $\mathsf{Question}(U)$ for an inner request $U$ on one side and $a_{\rm ref}$ on the other, and then discard the decoded answer and the secret key. Since the first question is encrypted, $\Delta_W$ is small in every experiment that does not use this key later. We call such an experiment a \emph{final test}. It samples a classical value $a$ with probability $p_a$, for example the keys and messages of earlier calls of $\Pi_{\rm HN}$, prepares an input state $\xi_a$ of the prover, samples a request $W\sim\nu_a$ and runs one preparation $\Pi_{\rm HN}(\mathsf{prepare},W)$. It then applies a completely positive, trace non-increasing map $\mathcal C_{a,W}$ that only acts on $a$, $W$ and the output of this preparation, and a two-outcome measurement $\set{M,I-M}$. In a final test, replacing $\mathcal E_W$ by $\widetilde{\mathcal E}_W$ changes the value of $\Tr M$ by at most $20\eta_{\rm enc}$. More formally, we have:
\begin{lemma}[Hiding the question]
\label{src:hiding}
\label{src:defect-comparison}
Every final test satisfies
\begin{equation}
    \abs{\sum_{a,W}p_a\nu_a(W)\Tr M\mathcal C_{a,W}[\Delta_W(\xi_a)]}\le20\eta_{\rm enc},
    \label{src:defect-comparison-bound}
\end{equation}
where $\eta_{\rm enc}$ is the blindness error of \Cref{sec:computational-model}.
\end{lemma}

\begin{proof}

Each difference in \Cref{src:defect-residual} is followed by $\mathcal J_W\circ\Lambda$, where $\Lambda$ is the identity or one of the two channels of $T_i$. These maps and the extraction map use neither the decoded answer nor the secret key. So for each difference, we sample $a$, $W$ and, for $\mu_i$, a request $U$ as the classical data $z$ before the key generation, prepare $\xi_a$, and run the first response on the input $\mathsf{Question}(W)$ or $\mathsf{Question}(U)$ for $\beta=0$ and on $a_{\rm ref}$ for $\beta=1$. The extraction, $\mathcal J_W\circ\Lambda$, $\mathcal C_{a,W}$ and $M$, with the outcome $I-M$ after an abort, form a two-outcome measurement of $z$, the messages and the register of the prover, so the gap is at most $\eta_{\rm enc}$ by \Cref{bd:delegation}. The $39$ differences, one for $\Sigma_W-\Sigma_0$ and two for each $i\in[19]$, have coefficients whose absolute values sum to $1+19=20$.

\end{proof}

The next lemma extends \Cref{src:hiding} to a whole execution, so that the rest of the proof can work with the sums of families $\widetilde{\mathcal E}_i$, in which every term contains a failure of the self-test.

\begin{lemma}[Replacing deviations by families]
\label{src:physical-switch}
Consider an execution of the RSP \Cref{src:protocol} in which $j$ preparations apply their deviations and all other calls apply efficient channels, and an efficient two-outcome measurement $\set{M,I-M}$ of its accepted output $X$. Then replacing each of the $j$ deviations $\mathcal E_i$ by the sum of families $\widetilde{\mathcal E}_i$ of \Cref{src:grouped-defect} changes $\Tr(MX)$ by at most $\frac{20}{19}(21^j-2^j)\eta_{\rm enc}$.
\end{lemma}

\begin{proof}

Let $F(\mathcal A_1,\ldots,\mathcal A_j)$ be $\Tr(MX)$ when the deviating preparations apply $\mathcal A_1,\ldots,\mathcal A_j$. It is linear in each $\mathcal A_i$, since every run applies each of them at most once. With $\Delta_i=\mathcal E_i-\widetilde{\mathcal E}_i$, we replace the deviations one at a time:
\[
    F(\mathcal E_1,\ldots,\mathcal E_j)-F(\widetilde{\mathcal E}_1,\ldots,\widetilde{\mathcal E}_j)=\sum_{k=1}^jF(\widetilde{\mathcal E}_1,\ldots,\widetilde{\mathcal E}_{k-1},\Delta_k,\mathcal E_{k+1},\ldots,\mathcal E_j).
\]
In the $k$-th term, we write every $\widetilde{\mathcal E}_i$ as the signed sum of channels of \Cref{src:grouped-defect}, whose coefficients have absolute values summing to $21$ by the proof of \Cref{src:decomposition}, and every $\mathcal E_i$ as $\mathcal R_i-\mathcal I_i$. This writes the term as a combination of executions in which only the $k$-th deviating preparation applies $\Delta_k$, with coefficients whose absolute values sum to at most $21^{k-1}2^{j-k}$. Each of these executions is a final test. Its $a$ and $\xi_a$ are the keys, the messages and the state after the part of the execution before this preparation, whose request is chosen before its key, and $\mathcal C_{a,W}$ runs the rest of the execution, whose calls only use their own keys, with the output zero on abort or if the preparation is not reached. So \Cref{src:defect-comparison} bounds each execution by $20\eta_{\rm enc}$, and summing over $k$ gives $20\eta_{\rm enc}\sum_{k=1}^j21^{k-1}2^{j-k}=\frac{20}{19}(21^j-2^j)\eta_{\rm enc}$.

\end{proof}

\subsection{Terms with Many Deviations}
\label{src:adaptive-tail}

We write every real preparation as $\mathcal R_i=\mathcal I_i+\mathcal E_i$ and expand the accepted output into terms, and we now bound the terms with at least $d$ deviations, for the threshold $d$ of \Cref{src:source-summary}. The prover may correlate all calls through its memory, so we expand the calls sequentially and stop every term at its $d$-th deviation, after which all calls stay real. For example, for three preparations and $d=2$, this gives
\begin{equation}
    \mathcal R_3\mathcal R_2\mathcal R_1=\mathcal I_3\mathcal I_2\mathcal I_1+\mathcal E_3\mathcal I_2\mathcal I_1+\mathcal I_3\mathcal E_2\mathcal I_1+\mathcal I_3\mathcal I_2\mathcal E_1+\mathcal E_3\mathcal E_2\mathcal I_1+\mathcal E_3\mathcal I_2\mathcal E_1+\mathcal R_3\mathcal E_2\mathcal E_1,
    \label{src:first-defect}
\end{equation}
with the tests in their places between the calls. We replace every deviation $\mathcal E_i$ by the sum of families $\widetilde{\mathcal E}_i$, as in \Cref{src:physical-switch}. Every family has a failing branch $B$ of the self-test on at least one side (\Cref{src:defect-families}). So a term with $d$ deviations has at least $d$ failures on its two positive sides, and the test score bounds their probability (\Cref{src:defect-failure}). This also holds for the inner request $U$ of a family, which, averaged over $W\sim\nu_a$, is distributed as $\nu_a$ or uniformly with one basis fixed, and so gives every request a probability at most $5\cdot5^{-9}$.

Expanding every $\widetilde{\mathcal E}_i$ into families gives a sum over the sets $S$ of deviating preparations and their families $\boldsymbol f$, weighted by products of the coefficients $c_f$. To bound this sum with the test score, which bounds probabilities in an execution, we write it as an expectation over a random choice of $S$ and $\boldsymbol f$. For every $i\in[K]$, we sample a \emph{mark bit} $Z_i\sim\operatorname{Bernoulli}(r)$ with $r=1/(2K)$, which marks the $i$-th preparation as deviating if $Z_i=1$,\label{src:mark-probability} and a family $F_i$ of \Cref{src:decomposition} with
\begin{equation}
    \Pr[F_i=f]=\frac{\abs{c_f}}{C_{\rm coef}},
    \label{src:mark-family-distribution}
\end{equation}
which sum to one by \Cref{src:decomposition}. A set $S$ of $j$ marked positions with the families $\boldsymbol f=(f_1,\ldots,f_j)$ has the probability
\begin{equation}
    p_{S,\boldsymbol f}=r^j(1-r)^{K-j}\abs{c_{f_1}\cdots c_{f_j}}/C_{\rm coef}^j,
    \label{src:mark-law}
\end{equation}
so dividing by $p_{S,\boldsymbol f}$ turns a sum weighted by the coefficients into an expectation. Each preparation is marked with probability $r$, independently of what happened before it. In particular, the state that a preparation receives does not depend on how many marks there are in total.

\begin{definition}[Marked experiments]
\label{src:marked-experiments}
For $\sigma\in\set{L,R}$, the experiment $\mathsf P_\sigma$ samples the marks and families $(Z_i,F_i)_{i\in[K]}$ and runs \Cref{src:protocol} with the following preparations.
\begin{itemize}
    \item Up to and including the $d$-th mark, an unmarked preparation ($Z_i=0$) is ideal. A marked preparation ($Z_i=1$) applies the positive side $\sigma$ of its family $F_i$, but measures whether the branch is $G$ or $B$ instead of keeping only the branch $S^\sigma$. The other outcome sets a private abort flag.
    \item After the $d$-th mark, the preparations are real.
    \item With fewer than $K$ preparations, the experiment aborts, and each missing preparation uses one fixed channel as both its real and its ideal version.
\end{itemize}
After $n$ rounds, the experiment keeps the \emph{statistics}
\begin{equation}
    \mathbf C_n=(T_{\rm test}(n),T_{\rm win}(n),T_{\rm keep}(n),T_{\rm mark}(n),N_B(n),A(n)),
    \label{src:auxiliary-counters}
\end{equation}
which are the numbers of tests, passed tests, preparations and marks, the number of outcomes $B$ up to the $d$-th mark, including one that sets the abort flag, and the abort bit.
\end{definition}

We will use these marked experiments as follows. The probability $p_{S,\boldsymbol f}$ of \Cref{src:mark-law} is the probability that $\mathsf P_\sigma$ selects the deviating preparations $S$ with the families $\boldsymbol f$. So, after dividing by these probabilities, each side of the sum over the terms with $d$ deviations becomes an expectation over the runs of $\mathsf P_\sigma$. It then suffices to bound the statistics of these runs, in particular the number $N_B$ of failures in the runs that pass the score check.

We write $D(n)=\omega_*T_{\rm test}(n)-T_{\rm win}(n)$, $D=D(N)$ and $N_B=N_B(N)\le d$. For $n\in\set{0,\ldots,N}$ and a value $c$ of the statistics, let $E_{n,c}=\set{\mathbf C_n=c}$ be the event that the statistics after $n$ rounds equal $c$.\label{src:counter-events}\label{src:counter-event} For $\gamma_0\in(0,1)$, we say the event $E_{n,c}$ is \emph{common} if its probability is at least $\gamma_0$, and \emph{rare} otherwise. Given $E_{n,c}$ with $n<N$, let $w$ be the probability that the next round is a passed test if it is a test, and $p_B$ the probability that $N_B$ increases if it is a preparation.\label{src:conditional-rates} A preparation changes only $N_B$, by zero or one, and a test changes only $D$, by $\omega_*-Y$ for its win bit $Y$. With $\eta_{\rm HN}\ge(C_0+5)\eta$ as in \Cref{src:defect-failure} and $\zeta\in(0,1)$, let:
\begin{equation}
    R_c=2(N+1)^7,
    \qquad
    \varepsilon=\eta_{\rm HN}+(1+C_0)\zeta,
    \qquad
    \chi=R_c\gamma_0+2N\varepsilon,
    \label{src:chi}
\end{equation}
where $R_c$ bounds the number of events $E_{n,c}$.

\begin{lemma}[Reduction to Markov chain]
\label{src:conditional-inputs}
\label{src:counter-comparison}
For any experiment $\mathsf P_\sigma$, there is a classical Markov chain $\widehat{\mathsf P}_\sigma$ on the statistics $\mathbf C_n$, with the same initial value, increments and preparation probability, and with $N_B\le d$, whose rates $w'$ and $p'_B$ satisfy after every round $n<N$ and for every value of the statistics
\begin{equation}
    0\le w'\le\omega_*
    \qquad\text{and}\qquad
    0\le p'_B\le rC_0(\omega_*-w'),
    \label{src:exact-counter-drift}
\end{equation}
and whose final statistics are close to those of $\mathsf P_\sigma$:
\begin{equation}
    \norm{\mathcal L_{\mathsf P_\sigma}(\mathbf C_N)-\mathcal L_{\widehat{\mathsf P}_\sigma}(\mathbf C_N)}_{\rm TV}\le\chi.
    \label{src:counter-comparison-bound}
\end{equation}
\end{lemma}

\begin{proof}

We first bound the rates at a common event $E_{n,c}$ with $n<N$, which has some probability $p\ge\gamma_0$. Given $E_{n,c}$, the verifier makes the next round a preparation with probability $q$ and samples the mark bit, the family and the secret key of the next preparation afresh. So $w$ and $p_B$ are the rates of a test and of a preparation on the conditional input $\xi$ of the prover, which we prepare by repetition. We simulate the first $n$ rounds, including the extraction, with a circuit of size $T_{\rm pre}$, at most $R=\lceil\gamma_0^{-1}\ln(1/\zeta)\rceil$ times, and keep the first run in which $E_{n,c}$ occurs. This fails with probability $(1-p)^R\le e^{-\gamma_0R}\le\zeta$, so we obtain a circuit of size
\begin{equation}
    T_{\rm cond}=O\parens{T_{\rm pre}[1+\gamma_0^{-1}\ln(1/\zeta)]},
    \label{src:conditioning-size}
\end{equation}
which is polynomial if $\gamma_0^{-1}$ and $\ln(1/\zeta)$ are. It generates all keys of the first $n$ rounds itself, without quantum advice, and prepares $\widetilde\xi=(1-u)\xi+u\xi_{\rm fail}$ with $0\le u\le\zeta$. Since the mark bit is sampled afresh with probability $r$, the rates on $\widetilde\xi$ satisfy $\abs{w-\widetilde w}\le\zeta$ and $\abs{p_B-\widetilde p_B}\le r\zeta$, and \Cref{src:HN} and \Cref{src:defect-failure} on $\widetilde\xi$ give $w\le\widetilde w+\zeta\le\omega_*+\eta_{\rm HN}+\zeta$ and $p_B\le rC_0(\omega_*-\widetilde w)+r\eta_{\rm HN}+r\zeta$. With $\varepsilon$ of \Cref{src:chi}, this gives
\begin{equation}
    w\le\omega_*+\varepsilon
    \qquad\text{and}\qquad
    p_B\le rC_0(\omega_*-w)+r\varepsilon.
    \label{src:approximate-counter-drift}
\end{equation}
Once the failures are no longer counted, $p_B=0$, and the right-hand side is nonnegative, since $w\le\omega_*+\eta+\zeta$ and $\eta_{\rm HN}\ge(C_0+5)\eta$.

The kernels $\Pr[\mathbf C_{n+1}\mid\mathbf C_n]$ of $\mathsf P_\sigma$ define a Markov chain with the same marginals after every round. At every common event, we lower the rates to $w'=\min\set{w,\omega_*}$ and $p'_B=\max\set{p_B-r\varepsilon,0}$ by moving the removed mass to losing tests and to preparations without $B$. By \Cref{src:approximate-counter-drift}, these rates satisfy \Cref{src:exact-counter-drift}, and the kernel changes by at most $(1-q)(w-w')+q(p_B-p'_B)\le2\varepsilon$ in total variation. At a rare event, we use any kernel with preparation probability $q$, winning probability at most $\omega_*$ and no increment of $N_B$. Coupled until their first different transition, the two chains separate with probability at most $R_c\gamma_0+2N\varepsilon=\chi$.

\end{proof}

Let $\mathsf{pass}$ be the event that a run of $\mathsf P_\sigma$ passes the score check, that is, that it has $K$ preparations and $D\le\delta N$, and that it does not abort. On such a run, $e^{sN_B}\le e^{v\delta N}e^{sN_B-vD}$ for every $v\ge0$, and we choose $v$ such that, on average, the tests compensate the failures:
\begin{equation}
    v=\frac{2qL_0}{d_0(1-q)}
    \qquad\text{and}\qquad
    H=v\delta N+\frac{Nv^2}{8}.
    \label{src:moment-exponent}
\end{equation}

\begin{lemma}[Weighted moment of the failures]
\label{src:moment}
\label{src:exact-moment}
Let $s\ge0$ satisfy $rC_0(e^s-1)\le L_0/d_0$.\label{src:moment-weight-condition} Then $H<1$, and each experiment $\mathsf P_\sigma$ of \Cref{src:marked-experiments} satisfies
\begin{equation}
    \E_{\mathsf P_\sigma}\sqparen{e^{sN_B}\mathbf1_{\mathsf{pass}}}\le e^H+e^{sd}\chi.
    \label{src:moment-bound}
\end{equation}
\end{lemma}

\begin{proof}

The parameters give $q,v\le2^{-12}$. We first show that the Markov chain $\widehat{\mathsf P}_\sigma$ of \Cref{src:counter-comparison} satisfies
\begin{equation}
    \E_{\widehat{\mathsf P}_\sigma}\sqparen{e^{sN_B}\mathbf1_{D\le\delta N}}\le e^H.
    \label{src:exact-moment-bound}
\end{equation}
In every round, $e^{sN_B(n)-vD(n)}$ grows on average by a factor of at most $e^{v^2/8}$. A preparation multiplies it by $e^s$ with probability $p'_B$, so by the condition on $s$ and \Cref{src:exact-counter-drift}, its expected factor is $1+p'_B(e^s-1)\le1+(L_0/d_0)(\omega_*-w')$. A test multiplies it by $e^{-v(\omega_*-Y)}$, whose expectation is $m_v-\Delta_v(\omega_*-w')$ with
\[
    m_v=(1-\omega_*)e^{-v\omega_*}+\omega_*e^{v(1-\omega_*)}
    \qquad\text{and}\qquad
    \Delta_v=e^{v(1-\omega_*)}-e^{-v\omega_*}=e^{-v\omega_*}(e^v-1)\ge v/2,
\]
where the last inequality uses $v<\ln2$. Since $qL_0/d_0=(1-q)v/2$, the tests compensate the preparations:
\[
    \E\sqparen{e^{s\Delta N_B-v\Delta D}\mid\mathbf C_n}\le q+(1-q)m_v+\sqparen{\frac{qL_0}{d_0}-(1-q)\Delta_v}(\omega_*-w')\le q+(1-q)m_v.
\]
The right-hand side is the moment generating function at $v$ of a mean-zero variable with values in $\set{-\omega_*,0,1-\omega_*}$, so it is at most $e^{v^2/8}$ by \Cref{lem:conditional-hoeffding}. \Cref{lem:exponential-supermartingale}, with $B_n=N_B(n)$, $D_n=D(n)$, $c_n=q+(1-q)m_v$ and $h=\delta N$, gives \Cref{src:exact-moment-bound}.

The function $F=e^{sN_B}\mathbf1_{\mathsf{pass}}$ of the final statistics satisfies $0\le F\le e^{sd}$ and $F\le e^{sN_B}\mathbf1_{D\le\delta N}$. So \Cref{src:counter-comparison-bound} and \Cref{src:exact-moment-bound} give $\E_{\mathsf P_\sigma}F\le\E_{\widehat{\mathsf P}_\sigma}F+e^{sd}\chi\le e^H+e^{sd}\chi$, which is \Cref{src:moment-bound}. Finally, $qN\le4K+q$ and $d_0\ge2$ give
\[
    H=\frac{qN}{8K}\parens{\frac1{1-q}+\frac1{d_0(1-q)^2}}\le\parens{\frac12+\frac q{8K}}\parens{\frac1{1-q}+\frac1{2(1-q)^2}}<1.
\]

\end{proof}

We now bound the terms stopped at the $d$-th deviation. Each of them has at least $d$ failures of the self-test on its two positive sides. We stop the execution of \Cref{src:execution-output} at the end of step~2 of \Cref{src:protocol}, before the tag checks, and replace every deviation $\mathcal E_i$ by $\widetilde{\mathcal E}_i$. The sum of these terms is then
\begin{equation}
    X_{\rm high}=\sum_{S\subseteq[K],\,\abs{S}=d}\Pi_{\rm RSP}(\mathcal A_1^{(S)},\ldots,\mathcal A_K^{(S)})\big|_{\mathsf{score}},
    \label{src:high-remainder}
\end{equation}
where $\mathcal A_i^{(S)}$ is $\widetilde{\mathcal E}_i$ for $i\in S$, $\mathcal I_i$ for $i<\max S$ with $i\notin S$, and $\mathcal R_i$ for $i>\max S$.

\begin{lemma}[High-deviation remainder]
\label{src:high}
With the weight $s=2\ln(C_{\rm coef}d_0/r)$,\label{src:remainder-weight} the sum $X_{\rm high}$ of \Cref{src:high-remainder} satisfies
\begin{equation}
    \norm{X_{\rm high}}_1\le2d_0^{-d}\parens{e^H+e^{sd}\chi}\le6d_0^{-d}+2e^{sd}\chi.
    \label{src:high-bound}
\end{equation}
\end{lemma}

\begin{proof}
The weight $s$ satisfies $C_{\rm coef}e^{-s/2}/r=1/d_0$, and since $r=1/(2K)$ and $d_0\ge C_0$, also $rC_0(e^s-1)<2C_{\rm coef}^2d_0^3K\le L_0/d_0$, so \Cref{src:moment} applies. Expanding every $\widetilde{\mathcal E}_i$ by \Cref{src:decomposition} gives $X_{\rm high}=\sum_pc_pX_p$, where $p=(S,\boldsymbol f)$ fixes the deviating preparations and their families, and $c_p$ is the product of their coefficients. We bound every $X_p$ by its two positive sides. Writing all operations with Kraus operators gives $X_p=\sum_\alpha L_{p\alpha}\rho_0R_{p\alpha}^\dagger$ for the initial state $\rho_0$, where the last operator projects onto $\mathsf{score}$. Let $P_{Lp}=\sum_\alpha\Tr(L_{p\alpha}\rho_0L_{p\alpha}^\dagger)$ and $P_{Rp}=\sum_\alpha\Tr(R_{p\alpha}\rho_0R_{p\alpha}^\dagger)$ be the masses of the two positive sides, and $b_{Lp}$ and $b_{Rp}$ their numbers of failures $B$. By the Cauchy--Schwarz inequality, $\norm{X_p}_1\le\sqrt{P_{Lp}P_{Rp}}$, and $b_{Lp}+b_{Rp}\ge d$, since every family has a failure on one side. So
\[
    \norm{X_{\rm high}}_1\le e^{-sd/2}\sum_p\abs{c_p}\sqrt{e^{sb_{Lp}}P_{Lp}\,e^{sb_{Rp}}P_{Rp}}\le e^{-sd/2}\sqrt{\Bigl(\sum_p\abs{c_p}e^{sb_{Lp}}P_{Lp}\Bigr)\Bigl(\sum_p\abs{c_p}e^{sb_{Rp}}P_{Rp}\Bigr)}.
\]
The marked experiments turn the two sums into expectations. If the marks select $S$ with the families $\boldsymbol f$, which happens with the probability $p_{S,\boldsymbol f}$ of \Cref{src:mark-law}, the side $\sigma$ of $\mathsf P_\sigma$ has the accepted mass $P_{\sigma p}$ and $N_B=b_{\sigma p}$. Hence
\[
    \sum_p\abs{c_p}e^{sb_{\sigma p}}P_{\sigma p}=Z_d\,\E_\sigma\sqparen{e^{sN_B}\mathbf1_{\mathsf{pass},\,T_{\rm mark}=d}},
    \qquad
    Z_d=\frac{C_{\rm coef}^d}{r^d(1-r)^{K-d}},
\]
and \Cref{src:moment} bounds the expectation by $e^H+e^{sd}\chi$. Finally, $(1-r)^K\ge1-Kr=1/2$ by Bernoulli's inequality, so $e^{-sd/2}Z_d\le2(C_{\rm coef}e^{-s/2}/r)^d=2d_0^{-d}$, and $2e^H<2e<6$ since $H<1$.

\end{proof}

The parameters of \Cref{src:parameters} come from the last two lemmas. The weight $s$ lowers the cost of every deviation from $C_{\rm coef}/r=2C_{\rm coef}K$ to $C_{\rm coef}e^{-s/2}/r=1/d_0$, so $e^s=(2C_{\rm coef}d_0K)^2$, and the condition $rC_0(e^s-1)\le L_0/d_0$ of \Cref{src:moment} then needs $L_0$ linear in $K$. The tests compensate the failures with the weight $v$ of \Cref{src:moment-exponent}, and $\delta$ and $q$ make the two parts of $H$, the accepted deficit $v\delta N\approx1/2$ and the fluctuations $Nv^2/8\approx1/(2d_0)$ of the tests, add up to less than one. Since $N\approx4K/q=16K^2L_0^2/d_0$, this gives the $O(C_{\rm coef}^4d_0^7K^4)$ rounds of \Cref{src:honest-acceptance}.

\subsection{Terms with Many Inconsistent Orientations}
\label{src:alignment}

It now remains to bound the terms with fewer than $d$ deviations in which many ideal calls disagree with the majority orientation. For a support $S$ with $\abs{S}<d$, these terms use the maps
\begin{equation}
    \mathcal A_i^{(S)}=\widetilde{\mathcal E}_i\ \ (i\in S)
    \qquad\text{and}\qquad
    \mathcal A_i^{(S)}=\mathcal I_i\ \ (i\notin S)
    \label{src:low-defect-expansion}
\end{equation}
and the minority count $m_S$ of \Cref{src:orientation-minority}. We next show that two tags of ideal calls with different orientations pass the check of their edge less often than two tags with the same orientation, and the expansion of the graph turns this into a bound on the terms with a large minority count.

\begin{lemma}[Edge checks detect opposite orientations]
\label{src:tag-edge}
Let two tags have the orientations $b,c\in\set{0,1}$ and independent uniform labels $(a,v),(a',v')\in\mathcal W\times\set{0,1}$, and write $a^{(0)}=a$ and $a^{(1)}=\overline a$.\label{src:tag-constants} Let $\lambda_X,\lambda_Z\in\set{\pm1}$ be the signs that the prover reports for their edge in step~3 of \Cref{src:protocol}, let $\lambda_Y=-\lambda_X\lambda_Z$, and let $\mathsf{pass}_\lambda$ be the event that the check of the edge passes, that is, $(-1)^{v+v'}=\lambda_P$ if $a=a'=P\in\set{X,Y,Z}$. Then the average of the two tags over the labels that pass satisfies
\begin{equation}
    W_\lambda^{b,c}=\E\sqparen{\mathbf1_{\mathsf{pass}_\lambda}\frac{I+(-1)^va^{(b)}}{2}\otimes\frac{I+(-1)^{v'}(a')^{(c)}}{2}}\preceq
    \begin{cases}
        I/4 & \text{if }b=c,\\
        \frac{24}{25}\cdot I/4 & \text{if }b\ne c.
    \end{cases}
    \label{src:edge-average}
\end{equation}\label{src:edge-bound}
\end{lemma}

\begin{proof}

A common basis has probability $1/25$, and each pair of signs has probability $1/4$. For a Pauli $a$, let $\chi_b(X)=\chi_b(Z)=1$ and $\chi_b(Y)=(-1)^b$. The two pairs of signs $\alpha,\beta$ that fail the check of $a$ contribute
\[
    \frac1{25}\cdot\frac14\sum_{\alpha\beta=-\lambda_a}\frac{I+\alpha\chi_b(a)a}{2}\otimes\frac{I+\beta\chi_c(a)a}{2}=\frac{I-\lambda_a\chi_b(a)\chi_c(a)\,a\otimes a}{200},
\]
and subtracting these three operators from $I/4$ gives
\begin{equation}
    W_\lambda^{b,c}=\frac{47}{200}I+\frac1{200}\sum_{a=X,Y,Z}\lambda_a\chi_b(a)\chi_c(a)\,a\otimes a.
    \label{src:payoff}
\end{equation}
The joint eigenvalues $x_X,x_Y,x_Z\in\set{\pm1}$ of $X\otimes X$, $Y\otimes Y$ and $Z\otimes Z$ satisfy $x_Xx_Yx_Z=-1$, and $\lambda_X\lambda_Y\lambda_Z=-1$, so $\prod_a\lambda_a\chi_b(a)\chi_c(a)x_a=(-1)^{b+c}$. Hence $\sum_a\lambda_a\chi_b(a)\chi_c(a)x_a$ lies in $\set{3,-1}$ if $b=c$ and in $\set{1,-3}$ if $b\ne c$, and the eigenvalues $(47+\sum_a\lambda_a\chi_b(a)\chi_c(a)x_a)/200$ of \Cref{src:payoff} are at most $1/4$ and $6/25$, respectively.

\end{proof}

We apply \Cref{src:tag-edge} in the marked experiments of \Cref{src:marked-experiments}. In a run with $j<d$ marks, the marked calls form the set $S$ of \Cref{src:orientation-minority}, every other call $i\in[K]$ is ideal, and we copy its flag to a register $s_i$. Let $\mathrm{tagpass}$ be the event that all tag checks of \Cref{src:protocol} pass. The \emph{history} of a run consists of its messages, marks and families, scores, $G/B$ outcomes, copied flags and Bell reports. The labels of the tags are uniform when the tags are delivered, but not given the whole history, since the prover may choose later orientations and its reports after acting on earlier tags. So instead of conditioning on the history, we compare its probability with the tags restricted to the passing labels and with maximally mixed tags. This relative form keeps any weight of the history, such as the weight $e^{sN_B}$ of the failures. Let $a_G$ be the expansion constant of the graph in \Cref{lem:mgg-edge-expansion}.

\begin{lemma}[Relative tag bound]
\label{src:orientation}
\label{src:tag-experiment}
\label{src:tag-strategy}
\label{src:tag-processing}
\label{src:ideal-tag-preparation}
\label{src:tag-history-event}
Let $\sigma\in\set{L,R}$, $0\le j<d$ and $t\ge0$, let $\mathsf F$ be a set of histories of runs of $\mathsf P_\sigma$ with $j$ marks, and let $h\ge0$ be a function of the history. Then
\begin{equation}
    \E_\sigma\sqparen{h\,\mathbf1_{\mathsf F,\,\mathrm{tagpass},\,m_S(\boldsymbol s)\ge t}}\le\parens{\tfrac{24}{25}}^{a_Gt-8j}\,\E_\sigma\sqparen{h\,\mathbf1_{\mathsf F}}.
    \label{src:tag-relative}
\end{equation}
\end{lemma}

\begin{proof}

By \Cref{src:ideal-form}, the tags of an ideal call are fresh eigenstates of $a_\ell^{(b)}$ for uniform labels $(a_\ell,v_\ell)$, independent of the other registers given the history and the orientation $b$, which $\mathcal T_b$ produces before the labels are drawn. Complex conjugation maps the labels by $(Y,v)\mapsto(Y,v\oplus1)$, $(F,v)\mapsto(G,v\oplus1)$ and $(G,v)\mapsto(F,v\oplus1)$ and fixes $X$ and $Z$, which preserves their uniform distribution. So we may sample all tags of ideal calls in the orientation zero in advance and change their private labels according to the orientation of each call.

Fix a history $x$, with the marked set $S$ and the orientations $\boldsymbol s=\boldsymbol s(x)$. Composing the operations of the run along $x$, projecting onto the outcomes in $x$ and tracing out the other registers gives a completely positive, trace non-increasing map $\mathcal M_x$ of the tags of the ideal calls and the initial state $\xi_{\rm in}$, which does not use the private labels. Let
\begin{equation}
    c(\boldsymbol s)=\#\set{uv\in E(G):u,v\notin S,\ s_u\ne s_v}
    \label{src:discordant-edges}
\end{equation}
count, with multiplicities, the edges between ideal calls of different orientations. We drop the checks of the edges at $S$, which only increases the accepted mass. Let $W_{\rm tags}$ be the average input of the tags outside $S$, restricted to the labels that pass the remaining checks for $x$, and $\Omega_{\rm tags}$ their maximally mixed state, which is their average over all labels, so that $\Tr\mathcal M_x(\Omega_{\rm tags}\otimes\xi_{\rm in})$ is the probability of $x$. The edges use distinct tags, so the tensor product of the bounds of \Cref{src:tag-edge} gives $W_{\rm tags}\preceq(24/25)^{c(\boldsymbol s)}\Omega_{\rm tags}$, and by complete positivity, $\mathcal M_x(W_{\rm tags}\otimes\xi_{\rm in})\preceq(24/25)^{c(\boldsymbol s)}\mathcal M_x(\Omega_{\rm tags}\otimes\xi_{\rm in})$.

The graph has maximum degree eight and edge expansion at least $a_G$, so \Cref{lem:expander-disagreements} gives $c(\boldsymbol s(x))\ge a_Gm_S(\boldsymbol s(x))-8j\ge a_Gt-8j$ whenever $m_S(\boldsymbol s(x))\ge t$. Taking traces, weighting each history by $h(x)$ and summing over $x\in\mathsf F$ gives
\begin{align*}
    \E_\sigma\sqparen{h\,\mathbf1_{\mathsf F,\,\mathrm{tagpass},\,m_S\ge t}}
    &\le\sum_{x\in\mathsf F,\,m_S(\boldsymbol s(x))\ge t}h(x)\parens{\tfrac{24}{25}}^{c(\boldsymbol s(x))}\Tr\mathcal M_x(\Omega_{\rm tags}\otimes\xi_{\rm in})\\
    &\le\parens{\tfrac{24}{25}}^{a_Gt-8j}\sum_{x\in\mathsf F}h(x)\Tr\mathcal M_x(\Omega_{\rm tags}\otimes\xi_{\rm in})
    =\parens{\tfrac{24}{25}}^{a_Gt-8j}\,\E_\sigma\sqparen{h\,\mathbf1_{\mathsf F}}.
\end{align*}

\end{proof}

We apply this bound to the terms with the maps of \Cref{src:low-defect-expansion} and the same copied flags. The sum of their parts with at least $t=256d_0$ minority orientations is the \emph{minority part}
\begin{equation}
    X_{\rm minority}=\sum_{S\subseteq[K],\,\abs{S}<d}\Pi_{\rm RSP}(\mathcal A_1^{(S)},\ldots,\mathcal A_K^{(S)})\big|_{\mathsf{acc},\,m_S\ge t}.
    \label{src:minority-remainder}
\end{equation}

\begin{lemma}[Many inconsistent orientations]
\label{src:minority}
The minority part of \Cref{src:minority-remainder} satisfies
\begin{equation}
    \norm{X_{\rm minority}}_1\le2\parens{\tfrac{24}{25}}^{a_Gt}(e^H+e^{sd}\chi)\le e^{-3d_0}+2e^{sd}\chi.
    \label{src:minority-bound}
\end{equation}
\end{lemma}

\begin{proof}

For $\sigma\in\set{L,R}$ and $0\le j<d$, let $M_{\sigma,j}=\E_\sigma[e^{sN_B}\mathbf1_{\mathsf{pass},\,T_{\rm mark}=j}]$ with the event $\mathsf{pass}$ of \Cref{src:moment}, and let $M^{\rm tag}_{\sigma,j}$ be the same expectation with the additional events $\mathrm{tagpass}$ and $m_S(\boldsymbol s)\ge t$. Since $\mathsf{pass}$, $T_{\rm mark}$ and $N_B$ are part of the history, \Cref{src:orientation} with $h=e^{sN_B}$ gives $M^{\rm tag}_{\sigma,j}\le(24/25)^{a_Gt-8j}M_{\sigma,j}$. A term with $j$ deviations has at least $j$ failures on its two sides, so the calculation in the proof of \Cref{src:high}, with $j$ marks and $(1-r)^{-K}\le2$, gives
\[
    \norm{X_{\rm minority}}_1\le\sum_{j=0}^{d-1}\frac{C_{\rm coef}^je^{-sj/2}}{r^j(1-r)^{K-j}}\sqrt{M^{\rm tag}_{L,j}M^{\rm tag}_{R,j}}
    \le2\parens{\tfrac{24}{25}}^{a_Gt}\sum_{j=0}^{d-1}\parens{\frac{(1-r)(25/24)^8}{d_0}}^j\sqrt{M_{L,j}M_{R,j}},
\]
since $C_{\rm coef}e^{-s/2}/r=1/d_0$, and the base of the power is less than one, since $d_0\ge2$. The events with different numbers of marks are disjoint, so $\sum_{j<d}M_{\sigma,j}\le e^H+e^{sd}\chi$ by \Cref{src:moment}, and by the Cauchy--Schwarz inequality, $\sum_{j<d}\sqrt{M_{L,j}M_{R,j}}\le e^H+e^{sd}\chi$. Finally, since $H<1$, $t=256d_0$, $d_0\ge1$, $1+\ln2<1.8$ and $256a_G\ln(25/24)>4.8$,
\[
    2\parens{\tfrac{24}{25}}^{a_Gt}e^H\le\exp\parens{1+\ln2-256a_G\ln(25/24)d_0}<e^{-3d_0}.
\]

\end{proof}

\subsection{\texorpdfstring{Proof of the Soundness \Cref{src:source-summary}}{Proof of the Soundness Theorem}}
\label{src:main-proof}

With the bounds of \Cref{src:adaptive-tail} and \Cref{src:alignment}, we can now prove the soundness theorem.

\begin{proof}[Proof of \Cref{src:source-summary}]

We expand the real calls sequentially with $\mathcal R_i=\mathcal I_i+\mathcal E_i$ and stop at the $d$-th deviation as in \Cref{src:first-defect}. Let $X_{\rm high}^{\rm ex}$ be the sum of the stopped terms, in which the deviations are not yet replaced by families. In every other term, with support $S$, copying the classical flags of the calls $i\notin S$ does not change the output once the copies are discarded, so we may split the term into the parts with $m_S<t$, which give $X_{\rm low}$, and with $m_S\ge t$, which give $X_{\rm minority}^{\rm ex}$. So
\[
    \rho_{\rm src,acc}-X_{\rm low}=X_{\rm high}^{\rm ex}+X_{\rm minority}^{\rm ex}.
\]
Replacing every deviation $\mathcal E_i$ by $\widetilde{\mathcal E}_i$ turns $X_{\rm high}^{\rm ex}$ into $\mathcal T_{\rm tag}(X_{\rm high})$, where $\mathcal T_{\rm tag}$ is the rest of the protocol after the score check, and $X_{\rm minority}^{\rm ex}$ into $X_{\rm minority}$. We apply \Cref{src:physical-switch} once to every nonempty support. Its proof also allows acceptance to include the condition $m_S\ge t$, which only reads copies of flags of ideal calls. With $\ell(Z)=\Tr[M\mathcal C(Z)]$ and $\binom Kj\le K^j$, this gives
\begin{equation}
    \abs{\ell(X_{\rm high}^{\rm ex}+X_{\rm minority}^{\rm ex}-\mathcal T_{\rm tag}(X_{\rm high})-X_{\rm minority})}\le\epsilon_{\rm sw},
    \label{src:source-switch-budget}
\end{equation}
with
\begin{equation}
    \epsilon_{\rm sw}=\frac{20}{19}\sum_{j=1}^d\binom Kj(21^j-2^j)\eta_{\rm enc}\le\frac{20}{19}d(21K)^d\eta_{\rm enc},
    \label{src:switch-weight}
\end{equation}
which is negligible, since the coefficient and the sizes of the comparisons are polynomial in $\lambda_{\mathrm{TCF}}$.

For the norms, let $\gamma_0$ and $\zeta$ be the largest powers of two with
\begin{equation}
    \gamma_0\le\frac{\chi_0}{3R_c},
    \qquad
    \zeta\le\frac{\chi_0}{6N(1+C_0)},
    \qquad
    \chi_0=\frac{d_0^{-d}e^{-sd}}{4}.
    \label{src:conditioning-budget}
\end{equation}
Since $e^{sd}=(2C_{\rm coef}d_0K)^{2d}$, $N$ and $R_c$ are polynomial in $\lambda_{\mathrm{TCF}}$, the conditional inputs of \Cref{src:conditioning-size} are efficient. So $\eta_{\rm HN}=(C_0+5)\eta$ is negligible, and $\eta_{\rm HN}\le\chi_0/(6N)$ for all large enough $\lambda_{\mathrm{TCF}}$. Then \Cref{src:chi} gives $\chi\le\chi_0$, and \Cref{src:high} and \Cref{src:minority} give
\begin{equation}
    \norm{X_{\rm high}}_1+\norm{X_{\rm minority}}_1\le6d_0^{-d}+e^{-3d_0}+4e^{sd}\chi_0=7d_0^{-d}+e^{-3d_0}.
    \label{src:source-error-budget}
\end{equation}
Since $0\preceq\mathcal C^*(M)\preceq I$ and $0\preceq\mathcal T_{\rm tag}^*\mathcal C^*(M)\preceq I$, this bounds $\abs{\ell(\mathcal T_{\rm tag}(X_{\rm high})+X_{\rm minority})}$, which proves \Cref{src:interface-error} with $\epsilon_{\rm neg}=\epsilon_{\rm sw}$ for all large enough $\lambda_{\mathrm{TCF}}$.

\end{proof}

\subsection{Blind Delegation from Trapdoor Claw-Free Functions}
\label{sec:blind-delegation}

In $\Pi_{\rm HN}$, we replace the encryption of the first question by the following blind delegation protocol. As in~\cite{BKM+25}, the protocol runs the blind MBQC of \Cref{sec:prelim-mbqc} on qubits whose hidden states $\ket{+_\theta}$ are prepared using a trapdoor claw-free function (\Cref{def:tcf}). Here $\omega=e^{i\pi/4}$, and for $s,w\in\set{0,1}^n$ and $u\in\mathbb Z_8^n$, $\langle s,w\rangle\in\set{0,1}$ is the inner product modulo two and $s\cdot u=\sum_js_ju_j\in\mathbb Z_8$.

Let $\mathcal Q$ be a finite set, and for every $a\in\mathcal Q$ let $C_a$ be a circuit of $H$, $T$ and $\controlZ$ gates on $k$ qubits. We add to the brickwork graph of \Cref{fig:brickwork-graph} with $k$ rows and $m$ columns an \emph{input column} of $k$ qubits, whose $i$-th qubit is joined to the first qubit of row $i$, so that measuring it in the Hadamard basis applies $H$ to every row (\Cref{sec:prelim-mbqc}). We choose $m$ such that every circuit $C_aH^{\otimes k}$, padded to a common depth, compiles to angles $c^a_v\in\mathbb Z_8$ for the qubits $v$ of the first $m-1$ columns~\cite{ubqc}, and we let $v_1,\ldots,v_L$ be these qubits in the order of measurement.

\bigskip
\begin{breakablealgorithm}
\caption{Blind Delegation Protocol}
\label{bd:protocol}
\textbf{Inputs}: Verifier holds $a\in\mathcal Q$, and Prover holds a register $A$ of $k$ qubits.\\

\textbf{Outputs}: Verifier outputs an answer $o\in\set{0,1}^k$, or aborts.\\

\textbf{Protocol Steps}:
\begin{enumerate}
    \item For every qubit $v$ of the brickwork graph, in a fixed order, the parties run the following steps.
    \begin{enumerate}
        \item Verifier samples $(f_0,f_1,\mathsf{td})\leftarrow\mathsf{Gen}(1^{\lambda_{\mathrm{TCF}}})$ and sends $f_0$ and $f_1$.
        \item Prover prepares $(2\abs{X})^{-1/2}\sum_{b\in\set{0,1},\,x\in X}\ket b\ket x\ket{f_b(x)}$, measures the last register and sends the outcome $y$.
        \item Verifier computes $(x_0,x_1)=\mathsf{Invert}(\mathsf{td},y)$, aborts unless $f_0(x_0)=f_1(x_1)=y$, and sends uniform $r_0,r_1\in\mathbb Z_8^{n_{\mathrm{TCF}}}$.
        \item Prover applies the phase $\omega^{-x\cdot r_0}$ to $\ket0\ket x$ and $\omega^{x\cdot r_1}$ to $\ket1\ket x$, measures the second register in the Hadamard basis, sends the outcome $d$, and keeps the first qubit as the qubit $v$.
        \item Verifier records $\theta_v=x_0\cdot r_0+x_1\cdot r_1$ and $\Theta_v=\theta_v+4\langle d,x_0\oplus x_1\rangle$.
    \end{enumerate}
    \item Prover applies $\controlZ$ along every edge of the graph, measures the input column in the Hadamard basis and sends the outcomes.
    \item For $i=1,\ldots,L$, Verifier updates the angle $c^a_{v_i}$ according to the corrected outcomes of the earlier qubits as in \Cref{sec:prelim-mbqc}, which gives $c'_{v_i}$, and sends $\delta_{v_i}=c'_{v_i}-\Theta_{v_i}+4r_{v_i}$ for a uniform bit $r_{v_i}$. Prover measures $v_i$ with angle $\delta_{v_i}$ and sends the outcome $b_{v_i}$, whose corrected value is $b_{v_i}\oplus r_{v_i}$.
    \item Prover measures the last column in the computational basis and sends the outcomes. Verifier removes their $X$ corrections and outputs the result as its answer.
\end{enumerate}
\end{breakablealgorithm}
\bigskip

\begin{lemma}[Quantum Goldreich--Levin~\cite{AC02,BKM+25}]
\label{bd:gl}
Let $s\in\set{0,1}^n$, and let $P$ be a quantum circuit of size $T$ that gets $w\in\set{0,1}^n$ and a register $R$ in a state $\sigma$, and outputs $\langle s,w\rangle$ with probability $\frac12+\epsilon$ for a uniform $w$. Then a circuit $E_P$ on $R$, of size $O(T+n)$ and independent of $s$ and $\sigma$, outputs $s$ with probability at least $4\epsilon^2$. If instead $s$ and $\sigma$ are random, and $P$ outputs $\langle s,w\rangle$ with probability $\frac12+\epsilon_{s,\sigma}$ for given $s$ and $\sigma$, then $E_P$ outputs $s$ with probability at least $4\E[\epsilon_{s,\sigma}^2]$.
\end{lemma}

\cite{AC02} proves the bound $4\epsilon^2$ for a circuit $E_P$ that runs $P$ and its inverse once each, and~\cite{BKM+25} states it with the register $R$. So $E_P$ has size $O(T+n)$ and does not depend on $s$ and $\sigma$, and the bound for random $s$ and $\sigma$ follows by averaging.

\begin{lemma}[Hidden angles]
\label{bd:hidden-angle}
Step~1 of \Cref{bd:protocol} hides the angle $\theta_v$: no \qpt{} prover can tell it apart from a uniform angle. More precisely, fix a strategy of the prover and a circuit that prepares classical data $z$, the register of the prover and a side register $S$, and run step~1 for a qubit $v$. Let $\sigma_\beta$ be the final state of $z$, $S$, the messages and the register of the prover, together with an angle $\theta^*$ that is $\theta_v$ for $\beta=0$, uniform for $\beta=1$, and $0$ after an abort. Then every two-outcome measurement $\set{M,I-M}$ satisfies
\begin{equation}
    \abs{\Tr M(\sigma_0-\sigma_1)}\le\parens{18\,\nu(c(T+p(\lambda_{\mathrm{TCF}})))}^{1/2},
    \label{bd:hidden-angle-bound}
\end{equation}
where $T$ is the total size of these circuits and of $M$, $c$ is an absolute constant and $p$ is a polynomial.
\end{lemma}

\begin{proof}

Call $y$ \emph{valid} if it has a claw $s=(x_0,x_1)$, and let $u=(r_0,r_1)=u_0+2u_1+4u_2$ with uniform $u_0,u_1,u_2\in\set{0,1}^{2n_{\mathrm{TCF}}}$. Then the bit $i$ of $\theta_v=s\cdot u$ is $\kappa_i\oplus\langle s,u_i\rangle$, where the bit $\kappa_i$ only depends on $s$ and the strings $u_{i'}$ with $i'<i$. Let $\mathsf E_j$ be the experiment in which the $j$ highest bits of $\theta^*$ are replaced by uniform bits, and $q_j$ the probability of the outcome $M$ in it. Since $\mathsf E_0$ and $\mathsf E_3$ give $\sigma_0$ and $\sigma_1$, for $\epsilon=\abs{\Tr M(\sigma_0-\sigma_1)}$ we may assume $q_{j-1}-q_j\ge\epsilon/3$ for some $j$, after exchanging $M$ and $I-M$ if needed. The two experiments only differ in the bit $i=3-j$.

Let $g$ consist of the bits of $\theta_v$ below $i$ and of $\kappa_i$, and let $\sigma$ consist of the registers after the message $y$, the strings $u_{i'}$ with $i'<i$, and $g$. On the input $w$, the predictor $P$ sets $u_i=w$, samples the strings $u_{i'}$ with $i'>i$ and a bit $\gamma$, and runs the rest of the experiment with the angle whose bits below $i$ come from $g$, whose bit $i$ is $\kappa_i\oplus\gamma$ and whose higher bits are uniform. It outputs $\gamma$ after the outcome $M$, and $1-\gamma$ otherwise. For a valid $y$, this angle is distributed as in $\mathsf E_{j-1}$ if $\gamma=\langle s,w\rangle$ and as in $\mathsf E_j$ if $\gamma$ is uniform, so $P$ outputs $\langle s,w\rangle$ with probability $\frac12+\epsilon_{s,\sigma}$, where $\E[\epsilon_{s,\sigma}\mathbf1_{\rm valid}]=q_{j-1}-q_j$, since the two experiments agree after an abort.

A claw finder runs the experiment up to $y$, samples the strings $u_{i'}$ with $i'<i$, guesses $g$, which has at most three bits, and applies $E_P$ of \Cref{bd:gl}. By \Cref{bd:gl} and the Cauchy--Schwarz inequality, it finds a claw with probability at least $\frac18\E[4\epsilon_{s,\sigma}^2\mathbf1_{\rm valid}]\ge\frac12(q_{j-1}-q_j)^2\ge\epsilon^2/18$, with size $O(T+p(\lambda_{\mathrm{TCF}}))$.

\end{proof}

\begin{lemma}[Correctness and blindness]
\label{bd:delegation}
\Cref{bd:protocol} applies $C_a$ to the register of an honest prover, and it hides the input $a$ from every \qpt{} prover.
\begin{itemize}
    \item \emph{Correctness:} For an honest prover and every state $\rho_{AB}$, Verifier does not abort, and its answer and the register $B$ end in the state
    \begin{equation}
        \sum_{o\in\set{0,1}^k}\dyad o\otimes\Tr_A\sqparen{(C_a^\dagger\dyad oC_a\otimes I_B)\rho_{AB}}.
        \label{bd:correctness}
    \end{equation}
    \item \emph{Blindness:} Fix a strategy of the prover, and let a circuit prepare classical data $z$, the register of the prover and a side register $S$. For two inputs $a_0(z),a_1(z)\in\mathcal Q$ and $\beta\in\set{0,1}$, let $\sigma_\beta$ be the final state of $z$, $S$, the messages and the register of the prover after \Cref{bd:protocol} on the input $a_\beta(z)$.\label{bd:delegation-def} Then every two-outcome measurement $\set{M,I-M}$ satisfies
    \begin{equation}
        \abs{\Tr M(\sigma_0-\sigma_1)}\le2L\parens{18\,\nu(c(T+p(\lambda_{\mathrm{TCF}})))}^{1/2},
        \label{bd:delegation-bound}
    \end{equation}
    where $T$ is the total size of the circuits for the preparation, the strategy and $M$, $c$ is an absolute constant and $p$ is a polynomial that only depends on the TCF and the circuits $C_a$.
\end{itemize}
\end{lemma}

\begin{proof}

For an honest prover, $y=f_b(x)$ has a claw $(x_0,x_1)$, which $\mathsf{Invert}$ returns, so Verifier does not abort. The phases and the outcome $d$ leave the qubit $v$ in a state proportional to $\omega^{-x_0\cdot r_0}(-1)^{\langle d,x_0\rangle}\ket0+\omega^{x_1\cdot r_1}(-1)^{\langle d,x_1\rangle}\ket1$, which is $\ket{+_{\Theta_v}}=T^{\Theta_v}\ket+$ up to a global phase. The gate $T^{\Theta_v}$ commutes with $\controlZ$, with the measurements of the other qubits and with the measurement of the last column, and $HT^{\delta_v}T^{\Theta_v}=HZ^{r_v}T^{c'_v}=X^{r_v}HT^{c'_v}$. So the protocol measures the graph state with the input $A$, with Hadamard-basis measurements at the input column and the angles of $C_aH^{\otimes k}$ elsewhere, and with outcomes flipped by $r_v$. This applies $C_a$ to $A$ up to $X$ corrections at the last column (\Cref{sec:prelim-mbqc}), for every $\rho_{AB}$.

For blindness, fix $\beta\in\set{0,1}$, and let $\mathsf H^\beta_j$ be the experiment with the input $a_\beta(z)$ in which Verifier sends a fresh uniform $\delta_{v_i}$ for every $i>L-j$, so that $\mathsf H^\beta_0$ gives $\sigma_\beta$. Steps~1, 2 and~4 do not use the input, so $\mathsf H^0_L$ and $\mathsf H^1_L$ give the same final state, and $\abs{\Tr M(\sigma_0-\sigma_1)}$ is at most the sum of the $2L$ gaps in the probability of the outcome $M$ between $\mathsf H^\beta_j$ and $\mathsf H^\beta_{j+1}$. These experiments differ at $v=v_{L-j}$, whose corrected outcome in $\mathsf H^\beta_j$ only enters the angles of later qubits, which are fresh, and the answer, which is not part of the final state. So we may replace $r_v\oplus\langle d,x_0\oplus x_1\rangle$ in $\delta_v=c'_v-\theta_v+4(r_v\oplus\langle d,x_0\oplus x_1\rangle)$ by a fresh uniform bit. Then $\mathsf H^\beta_j$ and $\mathsf H^\beta_{j+1}$ give the states $\sigma_0$ and $\sigma_1$ of \Cref{bd:hidden-angle} for the step at $v$, whose preparation runs the earlier steps, followed by a measurement that runs the later steps with $\delta_v=c'_v-\theta^*+4r$ for a uniform bit $r$ and then measures $M$. These circuits have size $T$ plus a polynomial in $\lambda_{\mathrm{TCF}}$, so \Cref{bd:hidden-angle} bounds every gap.

\end{proof}

In $\Pi_{\rm HN}$, the parties run \Cref{bd:protocol} for the circuits $C_a$ on the input $a$. Its messages form the first response, Verifier computes the decoded answer $v$ from its output as the honest prover of~\cite{HN26} does from its outcomes, and the random choices of Verifier in it form the secret key. If \Cref{bd:protocol} aborts, Verifier rejects.

\begin{lemma}[$\Pi_{\rm HN}$ with blind delegation]
\label{src:HN-transfer}
With this replacement, the honest behavior of \Cref{src:HN-honest} is unchanged, the extraction map of \Cref{src:HN-extraction} still exists, and the bound of \Cref{src:HN} from the test score to the preparation error holds with a cryptographic error $\eta$ that is negligible in $\lambda_{\mathrm{TCF}}$.
\end{lemma}

\begin{proof}

By \Cref{bd:delegation}, the first response applies the measurement of the honest prover exactly and gives its outcomes to Verifier, which gives \Cref{src:HN-honest}. The efficiency of the extraction map, Corollary~3.3 of~\cite{HN26}, does not use the encryption. The soundness analysis of~\cite{HN26} uses the decoded answers only as classical labels. It uses the encryption only through Lemma~3.3 of~\cite{HN26}, directly or through the results derived from it there (Lemmas~3.4 and~3.8 and Corollaries~3.1 and~3.2), and through Theorem~6.7 of~\cite{CMM+26}, on which Lemma~A.2 of~\cite{HN26} relies. The proof of this theorem uses the encryption only through Lemma~9 of~\cite{NZ23}, whose statement is a case of Lemma~3.4 of~\cite{HN26}. For \Cref{bd:protocol}, the experiment of Lemma~3.3 of~\cite{HN26}, which distinguishes two first questions sampled with classical data, is a case of \Cref{bd:delegation}, so its advantage is at most $\eta_{\rm enc}$ at the size of its circuits. These proofs combine boundedly many such advantages, for circuits of polynomially larger size, with approximation errors that can be taken below any inverse polynomial in $\lambda_{\mathrm{TCF}}$. Since $\eta_{\rm enc}$ is negligible for efficient circuits, so is $\eta$.

\end{proof}

\section{Combining Remote State Preparation with the \texorpdfstring{$\qpip_1$}{QPIP1} Protocol}
\label{sec:coherent}

This section shows that the remote state preparation of \Cref{sec:source} can replace the single-qubit preparations of the verifier in the $\qpip_1$ protocol. By the RSP soundness (\Cref{src:source-summary}), it suffices to analyze the low-deviation part $X_{\rm low}$ of the RSP output (\Cref{src:retained-expression}). We show that applying the rest of the $\qpip_1$ protocol, that is, the MBQC preparation, the distillation and the evaluation of \Cref{sec:evaluation}, to $X_{\rm low}$ gives an accepted output that is close to the ideal output distribution, scaled by the probability of acceptance (\Cref{coh:composition}).

Compared with ideal preparations, a term of $X_{\rm low}$ has fewer than $d$ deviations, which may depend on the verifier's description of the prepared state and hence on the one-time-pad keys, and fewer than $t$ preparations with the minority orientation, which give the complex conjugates of the intended inputs. We first write every term as a sum of factorizable terms, in which the deviations only add plaintext-level attacks on the MBQC copies that receive their outputs, as the $\qpip_1$ analysis requires (\Crefrange{coh:fourier-example}{coh:collecting}). We then apply this analysis to one positive factorizable term (\Cref{coh:positive-section}), and combine the terms with the polarization identity (\Cref{coh:polarization-section}).\label{coh:target-form}

\subsection{Fourier Expansion of a Term}
\label{coh:fourier-example}
\label{coh:defective-calls}

Recall that $X_{\rm low}$ is a sum of terms, one for each set $S\subseteq[K]$ of $j=\abs{S}<d$ positions, in which the $i$-th preparation applies its deviation $\mathcal E_i=\mathcal R_i-\mathcal I_i$ of \Cref{src:defect-map} for $i\in S$ and its ideal preparation $\mathcal I_i$ otherwise. Expanding every deviation gives $2^j$ signed terms, each with the real or the ideal preparation at every position of $S$, so their operations are completely positive. As in \Cref{src:retained-expression}, the minority count only uses the positions outside $S$, also in a term that applies $\mathcal I_i$ at some $i\in S$.

Each preparation gives the verifier the decoded answer $v\in\set{0,1}^9$, which describes the nine prepared qubits (\Cref{src:test-api}). For a request $W$, let $\mathcal C_W$ be either the real preparation of \Cref{src:protocol}, before the acceptance checks, or the ideal preparation (\Cref{src:ideal-form}). On the state $\xi$ of the prover at the start of the preparation, it outputs $\mathcal C_W(\xi)=\sum_v\dyad{v}\otimes\mathcal C_{W,v}(\xi)$, where $\Tr\mathcal C_{W,v}(\xi)$ is the probability of the answer $v$, and we write this sum as the average
\begin{equation}
    \mathcal C_W(\xi)=2^9\,\E_{v\in\set{0,1}^9}\sqparen{\dyad{v}\otimes\mathcal C_{W,v}(\xi)}.
    \label{coh:answer-reconstruction}
\end{equation}
\label{coh:answer-branches}%
This puts the probabilities of the answers into the unnormalized outputs, as the Fourier expansion needs, at the cost of a factor $2^{9j}$.

To add the terms, we write them on the same registers.
The ideal encrypted inputs of the $\qpip_1$ protocol are prepared one at a time. For every position in $S$, we discard the ideal input, run the chosen real or ideal preparation with fresh keys, and keep, for each answer $v$, its unnormalized output $\mathcal C_{W,v}(\xi)$ of \Cref{coh:answer-reconstruction}.
Outside $S$, we use the ideal input and apply the ideal preparation (\Cref{src:ideal}) to the memory of the prover, with the majority orientation.

Fix the type of each preparation in $S$, with $j_+$ preparations of states $\ket{+_u}$ and $j_0$ of computational-basis states, and collect their descriptions in $\mathbf u\in\mathbb Z_8^{j_+}$ and $\mathbf x\in\set{0,1}^{j_0}$, where an entry of $\mathbf u$ gives both the requested basis and the answer. Let $K_s(\mathbf u,\mathbf x)$ be Kraus operators of the joint operation above, including its random choices and the RSP checks. This operation is trace non-increasing, so
\begin{equation}
    \sum_sK_s(\mathbf u,\mathbf x)^\dagger K_s(\mathbf u,\mathbf x)\preceq I.
    \label{coh:branch-tni}
\end{equation}
These operators may depend on the descriptions arbitrarily. With $\omega=e^{i\pi/4}$, their Fourier coefficients
\begin{equation}
    A_{s,\boldsymbol\nu,\boldsymbol\eta}=\frac{1}{8^{j_+}2^{j_0}}\sum_{\mathbf u,\mathbf x}\omega^{-\boldsymbol\nu\cdot\mathbf u}(-1)^{\boldsymbol\eta\cdot\mathbf x}K_s(\mathbf u,\mathbf x),
    \qquad
    \boldsymbol\nu\in\mathbb Z_8^{j_+},\ \boldsymbol\eta\in\set{0,1}^{j_0},
    \label{coh:fourier-general}
\end{equation}
do not depend on the descriptions, and the inverse transform writes $K_s(\mathbf u,\mathbf x)$ as their combination with the phases $\omega^{\boldsymbol\nu\cdot\mathbf u}(-1)^{\boldsymbol\eta\cdot\mathbf x}$, which carry all the dependence on the descriptions.\label{coh:fourier-E}\label{coh:fourier-Z} The operators $A_{s,\boldsymbol\nu,\boldsymbol\eta}$ may act jointly on all qubits and the memory of the prover, and in a density matrix, terms with different Fourier indices on the two sides can interfere, so we keep these cross terms throughout.\label{coh:fourier-channel}

\begin{lemma}[Fourier expansion and normalization]
\label{coh:fourier-instrument}
The coefficients of \Cref{coh:fourier-general} satisfy
\[
    K_s(\mathbf u,\mathbf x)=\sum_{\boldsymbol\nu,\boldsymbol\eta}\omega^{\boldsymbol\nu\cdot\mathbf u}(-1)^{\boldsymbol\eta\cdot\mathbf x}A_{s,\boldsymbol\nu,\boldsymbol\eta},
\]
and, for every density operator $\Omega_{\rm in}$, with $\mu_{\rm in}(A)=\Tr(A\Omega_{\rm in}A^\dagger)$ and the uniform expectation,
\begin{equation}
    \sum_{s,\boldsymbol\nu,\boldsymbol\eta}\mu_{\rm in}(A_{s,\boldsymbol\nu,\boldsymbol\eta})=\E_{\mathbf u,\mathbf x}\sum_s\mu_{\rm in}(K_s(\mathbf u,\mathbf x)).
    \label{coh:fourier-parseval}
\end{equation}
\end{lemma}

\begin{proof}

Substituting \Cref{coh:fourier-general} and applying the orthogonality relations $\sum_{\nu=0}^7\omega^{\nu(u'-u)}=8\cdot\mathbf1_{u=u'}$ and $\sum_{\eta=0}^1(-1)^{\eta(x+x')}=2\cdot\mathbf1_{x=x'}$ coordinatewise gives the expansion of $K_s(\mathbf u,\mathbf x)$. Applied to both sides of each outer product, they give
\[
    \sum_{s,\boldsymbol\nu,\boldsymbol\eta}A_{s,\boldsymbol\nu,\boldsymbol\eta}\Omega_{\rm in}A_{s,\boldsymbol\nu,\boldsymbol\eta}^\dagger=\frac{1}{8^{j_+}2^{j_0}}\sum_{s,\mathbf u,\mathbf x}K_s(\mathbf u,\mathbf x)\Omega_{\rm in}K_s(\mathbf u,\mathbf x)^\dagger,
\]
and taking traces gives \Cref{coh:fourier-parseval}.

\end{proof}

When we apply \Cref{coh:fourier-instrument}, we instantiate it with the reference state $\Omega_{\rm in}=I_R/\dim R\otimes\dyad{\rm aux}$, where $R$ holds the ideal encrypted inputs and $\ket{\rm aux}$ is normalized. Then, for all $\mathbf u,\mathbf x$, \Cref{coh:branch-tni} gives $\sum_s\mu_{\rm in}(K_s(\mathbf u,\mathbf x))=\Tr[\Omega_{\rm in}\sum_sK_s^\dagger K_s]\le1$, so both sides of \Cref{coh:fourier-parseval} are at most one.

\subsection{Removing the Key Dependence during MBQC}
\label{coh:phase-transport}

In this subsection, we follow the expansion through the MBQC preparations, absorb every phase into the factorizable attacks of the $\qpip_1$ analysis before its keys are discarded, and keep the cross terms through the measurements.

\subsubsection{Absorbing the Phases}

The phases of the expansion depend on the keys, but the factorizable form requires operators that do not. We remove this dependence by writing each phase in terms of a public factor, which goes into the ciphertext-level operator, and signs that depend on the keys, which we absorb by inserting Paulis on both sides of the pad.

Let $A$ and $L$ be the ciphertext-level and plaintext-level operators of an attack (\Cref{def:attack-levels}), which act outside and under a pad $P_k$ with key $k$, respectively. If a Hermitian Pauli $Q$ commutes with $P_k$ up to a sign $\chi_Q(k)\in\set{\pm1}$, that is, $QP_k=\chi_Q(k)P_kQ$, then
\begin{equation}
    \chi_Q(k)AP_kL=(AQ)P_k(QL),
    \label{coh:gauge}
\end{equation}
so inserting $Q$ on both sides of the pad absorbs the sign, and $Q$ depends on the Fourier index but not on the key. For the input pad $P(x,a)=X^xT^a$ of MBQC, with $u=(-1)^xa\bmod8$, we have $\chi_Z(x,a)=(-1)^x$, so $Q=Z$ absorbs the sign $(-1)^x$.

At a controlled-$Z$ gate, the key update of \Cref{lemma:commute_CZ_otp} gives
\begin{equation}
    u_1'=u_1+4x_2\bmod8
    \qquad\text{and}\qquad
    u_2'=u_2+4x_1\bmod8,
    \label{coh:cz-characters}
\end{equation}
so $\omega^{\nu u_1}=\omega^{\nu u_1'}(-1)^{\nu x_2}$, and $Q=Z^{\nu\bmod2}$ on the second wire absorbs the extra sign. These gates act within an MBQC copy, and so do the inserted plaintext-level operators.

At a measurement, let $\gamma\in\mathbb Z_8$ be the intended angle, $r\in\set{0,1}$ the fresh mask and $\delta$ the public instruction, with angles in units of $\pi/4$, and let $\phi=\nu\gamma\pi/4$. Since $\delta=(-1)^x\gamma-u'+4r\bmod8$,
\begin{equation}
    \omega^{\nu u'}=\omega^{-\nu\delta}\sqparen{\cos\phi\,(-1)^{\nu r}+i\sin\phi\,(-1)^{x+\nu r}}.
    \label{coh:angle-character}
\end{equation}
After the public change of basis, the pad of the measured qubit is $P=X^rZ^x$. With $(Q_0,Q_1)=(I,X)$ for even $\nu$ and $(Q_0,Q_1)=(Z,Y)$ for odd $\nu$, \Cref{coh:gauge} absorbs the two signs:
\begin{equation}
    \omega^{\nu u'}APL=\bigl(\omega^{-\nu\delta}AQ_0\bigr)P\bigl(\cos\phi\,Q_0L\bigr)+\bigl(\omega^{-\nu\delta}AQ_1\bigr)P\bigl(i\sin\phi\,Q_1L\bigr).
    \label{coh:phase-absorption}
\end{equation}

The corrections after the measurements keep the description $u=(-1)^xa$, where $a$ is the exponent of the $T$ pad, since $(-1)^{x\oplus\beta}(-1)^\beta a=(-1)^xa$, so they add no phases. The phases on the unmeasured outputs, including the trap and workspace qubits, are absorbed when the outputs are converted to Pauli pads, before the verifier discards their phase keys or reveals the real copies.\label{coh:common-cut} There, the public instruction $\tau$ of the conversion and the new Pauli key $z$ satisfy $u=-\tau+4z$, so
\begin{equation}
    \omega^{\nu u}=\omega^{-\nu\tau}(-1)^{\nu z}.
    \label{coh:downgrade-character}
\end{equation}
The public factor goes into the ciphertext-level operator, and \Cref{coh:gauge} absorbs the sign with $Q=X^{\nu\bmod2}$. So only the measurements split a term, into at most two terms for each deviation at an input $\ket{+_u}$.

\subsubsection{Measurements with Reported Outcomes}

At a measurement, the prover may first apply any operation, and then reports an outcome, on which its later actions may depend. We show that each term keeps its factorizable form. Since the pad of the measured qubit is uniformly random, the operation acts on this qubit only through Paulis, applied under the pad before the honest measurement. The rest of the operation acts outside the pad and does not depend on the keys. To keep the cross terms, we record the decoded outcome in a private register, which is traced out at the end.

Let $A$ be the measured qubit, $B$ the next qubit in the same row of the brickwork graph (\Cref{fig:brickwork-graph}), which receives the state of $A$ and whose keys the outcome updates, and $R=B\otimes R_0$ the remaining registers. Fix the public instruction $\delta$, states $\ket{\psi_i},\ket{\psi_j}\in A\otimes R$, and, for $a\in\set{i,j}$, linear maps $M_a^\delta:A\otimes R\to A\otimes R_{\rm out}$ that do not depend on the secret keys. As in \Cref{sec:ct-teleport-analysis}, the prover keeps $A$ until the measurement, and the reported outcome is copied once into $R_{\rm out}$. Let
\begin{equation}
    M_a^\delta=\sum_{Q\in\set{I,X,Y,Z}}Q_A\otimes B_{aQ}^\delta.
    \label{coh:pauli-expansion}
\end{equation}
Let $r,x$ be the bits of the pad $X_A^rZ_A^x$ of $A$ after the public change of basis, $b$ the reported outcome, and $\beta=b\oplus r$ the decoded outcome used for the key update and the trap check. With the updated keys $k=(s,a',k_0)$, where $s\in\set{0,1}$ and $a'\in\mathbb Z_8$, the new and old pads satisfy $P_{\rm old}(k,\beta)=\omega^{-\beta a'}P_kX_B^\beta$ with $P_k=(X_B^sT_B^{a'})\otimes P_{k_0}$, where $P_{k_0}$ pads the remaining registers. Let
\[
    L_{a,b}^{r,x,k}=(\bra{b}_A\otimes I)M_a^\delta\bigl(X_A^rZ_A^x\otimes P_{\rm old}(k,b\oplus r)\bigr).
\]
Averaging over the uniform bits $r,x$ and summing over $b$ gives the unnormalized cross term
\[
    \rho_{ij}^{\delta,k}=\frac14\sum_{r,x,b}L_{i,b}^{r,x,k}\ket{\psi_i}\bra{\psi_j}(L_{j,b}^{r,x,k})^\dagger.
\]

\begin{lemma}[Measurement identity]
\label{coh:measurement}
With $\ket{\psi_{aQ\beta}}=(X_B^\beta\otimes I)\bra{\beta}_AQ_A\ket{\psi_a}$,
\begin{equation}
    \rho_{ij}^{\delta,k}=\sum_{Q,\beta}B_{iQ}^\delta P_k\ket{\psi_{iQ\beta}}\bra{\psi_{jQ\beta}}P_k^\dagger(B_{jQ}^\delta)^\dagger,
    \label{coh:measurement-equality}
\end{equation}
including the reported outcome and the output memory of the prover. Moreover, every linear map $M=\sum_{Q\in\set{I,X,Y,Z}}Q_A\otimes B_Q$ from $A\otimes R$ to $A\otimes R_{\rm out}$ satisfies
\begin{equation}
    \sum_QB_Q^\dagger B_Q=\frac12\Tr_A(M^\dagger M),
    \label{coh:partial-reference}
\end{equation}
and hence, for every state $\rho$ of $R$,
\begin{equation}
    \sum_Q\Tr(B_Q\rho B_Q^\dagger)=\Tr\parens{M(I_A/2\otimes\rho)M^\dagger}.
    \label{coh:pauli-reference}
\end{equation}
\end{lemma}

\begin{proof}

After the change of variables of the MBQC keys, the measured pad is $X^rZ^x$, and with the sign $\chi_Q$ of \Cref{coh:gauge},
\begin{equation}
    \bra{b}QX^rZ^x=\chi_Q(r,x)\bra{b}X^rZ^xQ=\chi_Q(r,x)(-1)^{x\beta}\bra{\beta}Q.
    \label{coh:raw-identity}
\end{equation}
For each fixed $\beta$, we invert the update $(x_2,t_2')\mapsto(x_2\oplus\beta,(-1)^\beta t_2')$ of the remaining key. If its output is $k=(s,a',k_0)$, the old pad is
\begin{equation}
    P_{\rm old}=\bigl(X^{s\oplus\beta}T^{(-1)^\beta a'}\bigr)\otimes P_{k_0}=\omega^{-\beta a'}P_kX_B^\beta.
    \label{coh:surviving-key}
\end{equation}
Substituting \Cref{coh:pauli-expansion}, \Cref{coh:raw-identity} and \Cref{coh:surviving-key} gives the amplitude
\[
    \omega^{-\beta a'}(-1)^{x\beta}\sum_Q\chi_Q(r,x)B_{iQ}^\delta P_k\ket{\psi_{iQ\beta}}.
\]
The measurement pairs the same $b$, hence the same $\beta$, on both sides, so the two scalar phases cancel. The key update is a bijection, so $r,x$ stay uniform summation variables, and $\frac14\sum_{r,x}\chi_Q(r,x)\overline{\chi_{Q'}(r,x)}=\mathbf1_{Q=Q'}$ removes the terms with $Q\ne Q'$ for each $\beta$. Summing over $\beta$ gives \Cref{coh:measurement-equality}. The reported outcome is averaged together with the keys, since its copy is in $M_i^\delta$ and hence in $B_{iQ}^\delta$, and later dephasing, reading or controlled use of it is a common channel on both sides. Finally, $\Tr(Q^\dagger Q')=2\cdot\mathbf1_{Q=Q'}$ gives \Cref{coh:partial-reference}, and taking the trace against $I_A/2\otimes\rho$ gives \Cref{coh:pauli-reference}.

\end{proof}

For each MBQC copy, we use one private register $E_c$, with the same basis for all terms, and let
\begin{equation}
    a_{iQ}=\sum_\beta\psi_{iQ\beta}\otimes\ket{\beta}_{E_c}.
    \label{coh:private-record}
\end{equation}
This writes the sum over $\beta$ in \Cref{coh:measurement-equality} as a single local state $a_{iQ}$ of the copy, since tracing out $E_c$ gives back this sum, with the cross terms between $i$ and $j$ for equal $\beta$.

Later operations of the prover may depend on the reported outcome, but they do not act on $E_c$. The decoded outcome $\beta$ is only used for the key update and the trap check. So we can apply \Cref{coh:measurement} at every measurement, one after the other.

These steps do not increase the norm of a local state. The measurement and the correction keep it, since $\norm{a_{iQ}}=\norm{\psi_i}$. The intended isometries and the inserted Paulis also keep it. Coefficients of absolute value at most one, such as $\cos\phi$ and $i\sin\phi$ in \Cref{coh:phase-absorption}, and the trap checks can only decrease it.

All MBQC preparations, trap checks and conversions end before any list of real copies is revealed, as \Cref{proto:cut-and-choose-pauli-downgrade} requires. After them, we apply \Cref{lem:unused-output-refinements} to both sides of each cross term. It moves the outputs that are not part of the required magic state into the memory of the prover, keeps the normalization and adds no plaintext-bad copies. The resulting expansion describes the prepared states right before the verifier reveals the real copies, while the trap sets are still hidden.

\subsection{Complex Conjugation}
\label{coh:orientations}
\label{coh:fourier-section}

In every term of $X_{\rm low}$, fewer than $t$ preparations outside $S$ have the minority orientation (\Cref{src:retained-expression}), and these give the complex conjugates of the intended inputs. We write them with the majority orientation, so that the analysis above applies. Complex conjugation in the computational basis maps a state $\rho$ to $\overline\rho=\rho^{\mathsf T}$, since $\rho$ is Hermitian, so it is the transposition map $\mathsf T(\rho)=\rho^{\mathsf T}$. For a single qubit,
\begin{equation}
    \overline\rho=\mathsf T(\rho)=\frac12\bigl(\rho+X\rho X-Y\rho Y+Z\rho Z\bigr),
    \label{coh:transpose}
\end{equation}
and $\mathsf T(\overline\rho)=\rho$ for the other direction. So a conjugated preparation is the intended one followed by Paulis on the encrypted input, which go into the ciphertext-level attack and do not enlarge $S$. The four coefficients have absolute values summing to $2$, which gives a factor of at most $2^t$ for fewer than $t$ minority preparations. The following lemma makes this precise.

\begin{lemma}[Conjugation as a Pauli average]
\label{coh:minority-reference}
Let $n<t$, and for $q\in\set{I,X,Y,Z}^t$, let $Q(q)$ be the Pauli on $n$ qubits given by the first $n$ entries of $q$ and $\varepsilon(q)\in\set{\pm1}$ the sign of its $Y$ factors. Then, for a uniform $q$ and every operator $\rho$ on $n$ qubits,
\begin{equation}
    \mathsf T^{\otimes n}(\rho)=2^t\,\E_q\sqparen{2^{n-t}\varepsilon(q)\,Q(q)\rho\,Q(q)^\dagger}.
    \label{coh:transpose-padding}
\end{equation}
Moreover, let operators $K_s$ on $R\otimes\mathsf{aux}$ satisfy $\sum_s\mu_{\rm in}(K_s)\le1$, as in \Cref{coh:fourier-instrument}. Then, for all $n_s<t$ and all Paulis $Q_s$ on $R$, we have $\sum_s2^{n_s-t}\mu_{\rm in}(K_sQ_s)\le1$.
\end{lemma}

\begin{proof}

Tensoring \Cref{coh:transpose} over the $n$ qubits gives $\mathsf T^{\otimes n}(\rho)=2^n\E_q\sqparen{\varepsilon(q)Q(q)\rho Q(q)^\dagger}$, since the other $t-n$ entries of $q$ do not matter, and this is \Cref{coh:transpose-padding}. A Pauli on $R$ leaves $\Omega_{\rm in}$ unchanged, so $\mu_{\rm in}(K_sQ_s)=\mu_{\rm in}(K_s)$, and $2^{n_s-t}\le1$ gives the second claim.

\end{proof}

In every branch $s$ of the operation, we apply this lemma to the $n_s<t$ minority preparations, with the same list $q$ for all branches and the Pauli $Q_s(q)$ on their encrypted inputs. So complex conjugation is $2^t$ times an average over $q$ of signed terms, whose operators $2^{(n_s-t)/2}K_sQ_s(q)$ keep the normalization of \Cref{coh:fourier-instrument}.
If the majority orientation gives the complex conjugates, we conjugate the inputs, the memory of the prover and its strategy after the preparation. For every positive $\sigma$, channel $\mathcal F$ and branch operator $L$ of the final outcome,
\begin{equation}
    \Tr\parens{L\mathcal F(\overline\sigma)L^\dagger}=\Tr\parens{\overline L\,\overline{\mathcal F}(\sigma)\overline L^\dagger},
    \label{coh:conjugate-transcript}
\end{equation}
where $\overline{\mathcal F}$ has the conjugated Kraus operators. So the original strategy on the conjugated inputs and the conjugated strategy on the intended inputs give the same output distribution. Analyzing the two majority orientations separately costs a factor two, so complex conjugation costs at most $2^{t+1}$ in the bound on the coefficients.

\subsection{The Factorizable Expansion}
\label{coh:collecting}

We now combine these steps to write the state after the MBQC preparations of \Cref{protocol:real_copy} and \Cref{proto:cut-and-choose-pauli-downgrade} in the factorizable form of the $\qpip_1$ analysis. We also bound the coefficients of this expansion, since the errors of its terms add up with these coefficients.

MBQC copies without a deviation at their RSP inputs may still be attacked during the MBQC stage. For them, we use the output states of the analysis of the real and trap copies (\Cref{thm:cut-and-choose-joint-output}), with their trap checks. This analysis writes the state as a sum of terms, one for each sequence of Paulis that the twirling leaves on the measured qubits, and we also split the operations of the prover into Kraus operators. We denote such a term by $\kappa$, given by a sequence of Paulis and a Kraus operator. For a term $\kappa$ and a copy $c$, let $\ket{\psi_{c,\beta}}$ be the unnormalized output of copy $c$ when its measurements have the decoded outcomes $\beta$, after the corrections and the conversion of the pad. It depends on $\kappa$ and on the secrets $\theta$ of the verifier. Without a deviation at its RSP input, copy $c$ has the local state
\begin{equation}
    a^{\rm nat}_{\kappa,c}(\theta)=\sum_{\beta\in\mathcal B_c}\ket{\psi_{c,\beta}}\otimes\ket{\beta}_{E_c},
    \label{coh:native-factor}
\end{equation}
that is, its accepted output under the pad, together with its decoded outcomes in a private register $E_c$. Here $\mathcal B_c$ is the set of decoded outcomes that pass the trap checks of copy $c$, which are all outcomes for a real copy, and tracing out $E_c$ gives the accepted output of the copy in \Cref{thm:cut-and-choose-joint-output}.

Let $R'=\bigotimes_cR_c$ hold the encrypted outputs, $E=\bigotimes_cE_c$ the private records, and $P_k=X^xZ^z$ the remaining Pauli pad. Besides $\kappa$, the expansion uses the index $\sigma$ of the signed terms of $X_{\rm low}$ and, within a signed term, the index $i$ of the contributions of the Fourier expansion. These contributions are added as vectors, so their cross terms appear in the state, while the terms $\kappa$ are added as states.

\begin{definition}[Preparation expansion]
\label{coh:preparation-expansion}
A \emph{preparation expansion with threshold $d\ge1$} consists of a finite family of states
\begin{equation}
    \ket{v_{\sigma i\kappa}}=(A_{\sigma i\kappa}\otimes I_E)(P_k\otimes I)\Bigl(\bigotimes_ca_{\sigma i\kappa,c}(\theta)\otimes\ket{\rm aux}\Bigr),
    \label{coh:vector-form}
\end{equation}
real coefficients $w_\sigma$ and sets $S_{\sigma i}$ of MBQC copies, such that
\begin{enumerate}
    \item the ciphertext-level operators $A_{\sigma i\kappa}$ depend neither on $\theta$ nor on $k$, have common input and output registers, and act only on the encrypted outputs and the memory of the prover,
    \item each local state $a_{\sigma i\kappa,c}(\theta)\in R_c\otimes E_c$ has norm at most one and depends neither on $k$ nor, for a copy of $\ket{\ccz}$, on the unused order bits of auxiliary gadget pairs, and
    \item each $S_{\sigma i}$ is fixed before $\theta$ is chosen, has fewer than $d$ elements, and satisfies $a_{\sigma i\kappa,c}(\theta)=a^{\rm nat}_{\kappa,c}(\theta)$ for $c\notin S_{\sigma i}$.
\end{enumerate}
\end{definition}

We group the signed terms into $\mathcal N_0$ and $\mathcal N_1$ by their majority orientation, let $V$ hold the secrets of the verifier, and let, for $b\in\set{0,1}$,
\begin{equation}
    X_b=\sum_{\sigma\in\mathcal N_b}w_\sigma\,\E_{\theta,k}\Bigl[\dyad{\theta,k}_V\otimes\sum_{\kappa,i,j}\Tr_E\parens{\ket{v_{\sigma i\kappa}}\bra{v_{\sigma j\kappa}}}\Bigr],
    \label{coh:state-form}
\end{equation}
with the original distribution of $\theta$ and a uniform independent $k$. With the reference state $\Omega=I_{R'}/\dim R'\otimes\dyad{\rm aux}$, let
\begin{equation}
    M_{\sigma i}=\sum_\kappa\mu_{\sigma i\kappa},
    \qquad
    \mu_{\sigma i\kappa}=\Tr\parens{A_{\sigma i\kappa}\Omega A_{\sigma i\kappa}^\dagger}.
    \label{coh:reference-weights}
\end{equation}
In the following lemma, the square $(\sum_i\sqrt{M_{\sigma i}})^2$ accounts for all pairs $i,j$. Let $\rho_{\rm acc}^{\rm low}$ be the signed accepted output of $X_{\rm low}$, and let $\Lambda_{\rm acc}^{(b)}$ run the rest of the protocol after the preparation, with the secrets in $V$ and the conjugated strategy of the prover for $b=1$, and keep the accepted output.

\begin{lemma}[Factorizable expansion and coefficient bound]
\label{coh:representation}
After the MBQC preparations and their checks, $X_{\rm low}$ is a preparation expansion as defined in \Cref{coh:preparation-expansion}: in each term, the deviations only change the local states of the fewer than $d$ MBQC copies in $S_{\sigma i}$ that receive their outputs. The accepted output of $X_{\rm low}$ is
\begin{equation}
    \rho_{\rm acc}^{\rm low}=\Lambda_{\rm acc}^{(0)}(X_0)+\Lambda_{\rm acc}^{(1)}(X_1),
    \label{coh:sector-marginal}
\end{equation}
and the coefficients of the expansion, weighted by the reference weights, satisfy
\begin{equation}
    \sum_{\sigma\in\mathcal N_0\sqcup\mathcal N_1}\abs{w_\sigma}\Bigl(\sum_i\sqrt{M_{\sigma i}}\Bigr)^2\le W:=2^{t+1}\sum_{j=0}^{d-1}\binom Kj2^{60j}.
    \label{coh:W}
\end{equation}
\end{lemma}

\begin{proof}

Fix a signed term $\sigma$. \Cref{coh:answer-reconstruction} and \Cref{coh:fourier-instrument} give its Fourier expansion, \Cref{coh:minority-reference} and \Cref{coh:conjugate-transcript} handle complex conjugation, and \Cref{coh:gauge} absorbs the binary Fourier signs. We follow the remaining phases through MBQC as in \Cref{coh:phase-transport}. At step $r$, let $U_r$ hold the inputs $\ket{+_u}$ from deviations whose phases are not absorbed yet, and let $\Phi_i^{(r)}(k_r)=\prod_{v\in U_r}\omega^{\nu_vu_v^{(r)}}$ with $u_v^{(r)}=(-1)^{x_v^{(r)}}a_v^{(r)}\bmod8$. We keep the form
\[
    \ket{v_{\sigma i\kappa}^{(r)}}=\Phi_i^{(r)}(k_r)(A_{\sigma i\kappa}^{(r)}\otimes I_E)(P_{k_r}\otimes I)\Bigl(\bigotimes_ca_{\sigma i\kappa,c}^{(r)}(\theta)\otimes\ket{\rm aux}\Bigr),
\]
where $A_{\sigma i\kappa}^{(r)}$ depends neither on $\theta$ nor on $k_r$, each local state has norm at most one, and the copies outside $S_{\sigma i}$ have the local states of \Cref{coh:native-factor}. A controlled-$Z$ gate updates the phases by \Cref{coh:cz-characters}, an input leaves $U_r$ when its phase is absorbed at its measurement by \Cref{coh:phase-absorption} or at the conversion of its pad by \Cref{coh:downgrade-character}, and \Cref{coh:measurement} updates only the local state of the measured copy, keeping its norm bound. These identities also hold for cross terms and entangled auxiliary registers, so every step keeps this form. If the types of the preparations are private, we sum over their possible assignments and multiply the affected local states by indicators of the actual types, which keeps the ciphertext-level operators independent of the types and keeps the norm bounds. The local operations do not depend on the unused order bits of auxiliary gadget pairs. After all measurements and conversions, $U_r$ is empty and $\Phi_i^{(r)}=1$, which gives \Cref{coh:vector-form} and \Cref{coh:state-form}. For the conjugated majority orientation, we use the conjugated strategy, and \Cref{coh:conjugate-transcript} gives \Cref{coh:sector-marginal}.

The normalization is kept at every step: the sum over the Pauli terms keeps it when the measured qubit is removed (\Cref{coh:pauli-reference}), copying a reported outcome is an isometry, the inserted Paulis, the public unitaries and \Cref{lem:unused-output-refinements} keep the maximally mixed reference state, and the checks can only decrease it. So no factor arises from the number of outcomes or the size of the private records.

For the coefficients, let the term have $j<d$ deviations, $j_+$ at states $\ket{+_u}$ and $j_0=j-j_+$ at computational-basis states. By \Cref{coh:fourier-instrument}, the bound by one and the Cauchy--Schwarz inequality,
\begin{equation}
    \sum_{\boldsymbol\nu,\boldsymbol\eta}\sqrt{\sum_s\mu_{\rm in}(A_{s,\boldsymbol\nu,\boldsymbol\eta})}\le\sqrt{8^{j_+}2^{j_0}}\sqrt{\sum_{s,\boldsymbol\nu,\boldsymbol\eta}\mu_{\rm in}(A_{s,\boldsymbol\nu,\boldsymbol\eta})}\le\sqrt{8^{j_+}2^{j_0}}.
    \label{coh:fourier-norm}
\end{equation}
Each input $\ket{+_u}$ splits a term into at most two, a computational-basis input splits none, and the coefficients, of absolute value at most one, stay in the local states. With the normalization above and summing over the types, $\sum_i\sqrt{M_{\sigma i}}\le\sum_{j_+=0}^j\binom j{j_+}2^{j_+}\sqrt{8^{j_+}2^{j-j_+}}=(2\sqrt8+\sqrt2)^j$, whose square is $50^j$. Counting unused preparations among the $j$ deviations only increases this bound, and splitting Kraus operators further only adds terms to the sum over $\kappa$.

The signs of \Cref{coh:transpose-padding} split a term into two groups, with reference weights $M_{+,i}$ and $M_{-,i}$ for a fixed $q$. By the Cauchy--Schwarz inequality, $\sum_{\varepsilon\in\set{+,-}}(\sum_i\sqrt{M_{\varepsilon,i}})^2\le(\sum_i\sqrt{M_{+,i}+M_{-,i}})^2$, to which the Fourier bound applies, so the signs cost nothing and averaging over $q$ costs at most $2^t$. Finally, there are $\binom Kj$ sets of positions of deviations, expanding $\mathcal R-\mathcal I$ gives $2^j$ signed choices, and the answers of \Cref{coh:answer-reconstruction} contribute $2^{9j}$. With $50^j$, the factor $2^t$ and the two majority orientations,
\[
    \sum_\sigma\abs{w_\sigma}\Bigl(\sum_i\sqrt{M_{\sigma i}}\Bigr)^2\le2^{t+1}\sum_{j=0}^{d-1}\binom Kj(2^9\cdot2\cdot50)^j\le2^{t+1}\sum_{j=0}^{d-1}\binom Kj2^{60j}.
\]

\end{proof}

\subsection{Soundness for a Single Factorizable Term}
\label{coh:positive-section}

We apply the $\qpip_1$ analysis to one positive term of the expansion of \Cref{coh:representation}, in which some MBQC copies may have additional plaintext-level attacks from RSP. As in \Cref{coh:vector-form}, such a term is given by a ciphertext-level operator $A$ and, for each MBQC copy $c$, a state $a_c(\theta)$ of its encrypted output and private record. Let
\[
    X=\E_{\theta,k}\sqparen{\dyad{\theta,k}_V\otimes\Tr_E\parens{\dyad{v(\theta,k)}}},
    \qquad
    \ket{v(\theta,k)}=(A\otimes I_E)(P_k\otimes I)\Bigl(\bigotimes_ca_c(\theta)\otimes\ket{\rm aux}\Bigr)
\]
be the resulting unnormalized joint state of the prover and the secrets of the verifier right before the verifier tells the prover which copies are real, in the last step of \Cref{proto:cut-and-choose-pauli-downgrade}. Let $\Lambda_{\rm acc}$ be the rest of the $\qpip_1$ protocol, with the distillation, the evaluation and their checks, keeping only accepted outputs, and let $\rho_C$ be the ideal output distribution of $C$ (\Cref{eq:ideal-target-output-state}). The accepted output $\Lambda_{\rm acc}(X)$ should be close to the ideal distribution and we measure the difference with the linear map
\begin{equation}
    \mathcal D_C(Y)=Y-\Tr(Y)\rho_C.
    \label{coh:centering-map}
\end{equation}
As $\mathcal D_C$ is linear, the bounds for the single terms add up to a bound for the whole accepted output.

For a ciphertext-level operator $A$, let $\mu(A)=\Tr(A\Omega A^\dagger)$, with the reference state $\Omega$ of \Cref{coh:reference-weights}. If at most $q_0$ MBQC copies have additional plaintext-level attacks, distillation removes these attacks together with the other plaintext-bad real copies, of which cut-and-choose lets at most $h$ through in each run, provided that $h+q_0<2^\ell$ for the trees of depth $\ell$. Two errors remain: a cut-and-choose run may let more than $h$ plaintext-bad copies through, or an attack may pass the authentication checks. With $J$ the number of cut-and-choose runs, $M$ the number of checked trap-code measurements in the distillation and the evaluation, and $d_{\qecc}$ the distance of the code, the accepted weight of these errors is at most $\eta_{\rm nat}\mu(A)$, with
\begin{equation}
    \eta_{\rm nat}=2Je^{-h/16}+M(2/3)^{d_{\qecc}},
    \label{coh:native-error}
\end{equation}
where the first term is for the preparation tests and the second for the authentication checks.

\begin{lemma}[Soundness for a factorizable input]
\label{coh:positive}
\label{coh:preparation-tail}
Suppose that, for one fixed term $\kappa$, $A$, the states $a_c(\theta)$ and a set $S$ of copies satisfy the conditions of a preparation expansion (\Cref{coh:preparation-expansion}), but with $\abs{S}\le q_0$, so that at most $q_0$ MBQC copies have additional plaintext-level attacks, and that the auxiliary state $\ket{\rm aux}$ of the prover depends neither on the secrets nor on the plaintext states. If $h+q_0<2^\ell$ in every distillation tree, then the accepted output of $X$ is close to the ideal distribution, scaled by its trace:
\begin{equation}
    \norm{\Lambda_{\rm acc}(X)-\Tr\parens{\Lambda_{\rm acc}(X)}\rho_C}_1\le2\eta_{\rm nat}\mu(A).
    \label{coh:positive-bound}
\end{equation}
\end{lemma}

\begin{proof}

First let $\norm{A}\le1$. Averaging over the Pauli pad gives, for every $\theta$,
\begin{equation}
    m(\theta):=\E_k\norm{v(\theta,k)}^2=\mu(A)\prod_c\norm{a_c(\theta)}^2\le\mu(A).
    \label{coh:exact-live-mass}
\end{equation}
Let $\Delta_{\rm prep}$ be the part of the final accepted output in which some cut-and-choose run has more than $h$ copies outside $S$ whose Pauli errors the trap tests detect. For a set $U$ of more than $h$ such copies in one run and the random trap set $T$, dropping the other norm factors in \Cref{coh:exact-live-mass} and averaging over the colors of the traps gives
\begin{equation}
    \E_\theta m(\theta)\le\mu(A)\,\E_\theta\Bigl[\prod_{c\in U\cap T}\norm{a^{\rm nat}_{\kappa,c}(\theta)}^2\Bigr]\le\mu(A)\,\E_T\sqparen{2^{-\abs{U\cap T}}}\le2e^{-h/16}\mu(A),
    \label{coh:weighted-trap-tail}
\end{equation}
by the detection of the traps in \Cref{thm:cut-and-choose-joint-output} and the concentration bound of \Cref{lem:high-weight-rejected}. The factors on $S$ are at most one, so their dependence on the secrets does not matter. Grouping the terms by the first run with more than $h$ such copies gives $\Delta_{\rm prep}\succeq0$ with $\Tr(\Delta_{\rm prep})\le2Je^{-h/16}\mu(A)$,\label{coh:preparation-tail-output} and later operations cannot increase this trace.

For $c\in S$, write $a_c(\theta)=\sum_\alpha\ket{e_{c,\alpha}(\theta)}\otimes\ket{\alpha}_{E_c}$, and let $L_{c,\alpha}=\ket{e_{c,\alpha}(\theta)}\bra{M_c(\theta)}$, where $\ket{M_c(\theta)}$ is the normalized ideal state of the copy. Then
\begin{equation}
    \begin{aligned}
        \sum_\alpha L_{c,\alpha}\dyad{M_c(\theta)}L_{c,\alpha}^\dagger&=\Tr_{E_c}\parens{\dyad{a_c(\theta)}},\\
        \sum_\alpha L_{c,\alpha}^\dagger L_{c,\alpha}&=\norm{a_c(\theta)}^2\dyad{M_c(\theta)}\preceq I,
    \end{aligned}
    \label{coh:local-reconstruction}
\end{equation}
\label{coh:local-instrument-bound}%
so their tensor products over $S$ form a trace non-increasing plaintext-level attack, as in the distillation analysis. Outside $\Delta_{\rm prep}$, every tree has at most $h+q_0<2^\ell$ plaintext-bad leaves. So, setting aside the branches in which a high-weight attack passes the check of a measurement counted in \Cref{lem:ccz-one-block-high-weight}, in a $\ccz$ block with at most one plaintext-bad input, distillation removes all plaintext-level attacks (\Cref{lem:iterative-distill}, \Cref{lem:gadget-pair-distill-soundness} and \Cref{lem:iterative-ccz-distill-counting}).

By the assumption on the unused order bits, \Cref{lem:joint-preparation-unused-masks} and \Cref{lem:fresh-gadget-mask-budgets} apply to the auxiliary gadget pairs: for fixed masked bits, the accepted auxiliary preparations give maps $F_\alpha$ with weights $0\le p_\alpha\le1$, and
\begin{equation}
    \sum_\alpha p_\alpha F_\alpha^\dagger F_\alpha\preceq\sum_\alpha F_\alpha^\dagger F_\alpha\preceq I,
    \label{coh:mask-weighted-instrument}
\end{equation}
also after averaging the masked bits.

Consider the branches whose first high-weight attack at one of these measurements, or at a measurement of the evaluation, is at $r$, with an earlier record $\gamma\in\mathcal H_r$ of reference weight $\mu_{r,\gamma}$, including the probabilities of the masked bits, and let $\Delta_{r,\gamma}$ be their accepted output. By \Cref{coh:partial-reference}, \Cref{coh:mask-weighted-instrument} and \Cref{lem:ciphertext-budget-propagation}, $\sum_{\gamma\in\mathcal H_r}\mu_{r,\gamma}\le\mu(A)$.\label{coh:prefix-reference-sum} The checked input of this measurement has the ideal plaintext, also at a decoder of a $\ccz$ block, by the syndrome argument of \Cref{lem:ccz-one-block-high-weight}, and in the evaluation since the distilled states are plaintext-good and the earlier measurements have low weight (\Cref{lem:low-weight-evaluation-correctness}). That lemma and \Cref{lem:high-weight-evaluation-rejection} give $\Tr(\Delta_{r,\gamma})\le(2/3)^{d_{\qecc}}\mu_{r,\gamma}$, and summing over $r$ and $\gamma$ gives $\Delta_{\rm check}\succeq0$ with $\Tr(\Delta_{\rm check})\le M(2/3)^{d_{\qecc}}\mu(A)$.\label{coh:encoded-check-sum} For the other branches, the sampling argument of \Cref{sec:sampling-soundness} shows that acceptance does not favor particular output values. So
\begin{equation}
    \Lambda_{\rm acc}(X)=q\rho_C+\Delta,
    \qquad
    q\ge0,
    \qquad
    \Delta=\Delta_{\rm prep}+\Delta_{\rm check}\succeq0,
    \label{coh:positive-output-decomposition}
\end{equation}
with $\Tr(\Delta)\le\eta_{\rm nat}\mu(A)$, and since $\Tr(\rho_C)=1$, $\norm{\mathcal D_C(\Lambda_{\rm acc}(X))}_1=\norm{\Delta-\Tr(\Delta)\rho_C}_1\le2\Tr(\Delta)\le2\eta_{\rm nat}\mu(A)$. For a general bounded $A$, we apply this to $A/s$ with $s\ge\max\set{1,\norm{A}}$. Both $X$ and $\mu(A)$ scale by $s^2$, so the bound holds for $A$ by linearity.

\end{proof}

\subsection{Soundness of the Combined Protocol}
\label{coh:polarization-section}

The states $X_b$ of \Cref{coh:state-form} contain cross terms $\ket{v_i}\bra{v_j}$, while \Cref{coh:positive} applies only to positive inputs $\dyad{v}$. We write each cross term as a linear combination of positive operators with the standard polarization identity, separately for every MBQC copy and for the ciphertext-level operators. The following lemma states the identity in the two forms that we need. For the states of the copies, the positive terms keep the norm bound of \Cref{coh:preparation-expansion}. For the ciphertext-level operators, we first rescale $A_i$ and $A_j$, so that the reference weights of the positive terms add up to $2\sqrt{\mu(A_i)\mu(A_j)}$. This matches the coefficient bound of \Cref{coh:W}, in which the pair $i,j$ has the weight $\sqrt{M_{\sigma i}M_{\sigma j}}$. Let $\mathcal Z=\set{1,i,-1,-i}$.

\begin{lemma}[Cross terms as sums of positive terms]
\label{coh:vector-polarization}
\label{coh:operator-polarization}
A cross term is a combination of four positive terms, with the coefficients $z\in\mathcal Z$, both for states and for operators:
\begin{enumerate}
    \item For states $a,b$ with $\norm{a},\norm{b}\le1$, the states $u_z=(a+zb)/2$ have norm at most one, and
    \begin{equation}
        \ket{a}\bra{b}=\sum_{z\in\mathcal Z}z\dyad{u_z}.
        \label{coh:local-polarization}
    \end{equation}
    \item For operators $A_i,A_j$ with common input and output spaces, $\mu_i=\mu(A_i)>0$ and $\mu_j=\mu(A_j)>0$, let $\alpha=(\mu_j/\mu_i)^{1/4}$ and $B_z=(\alpha A_i+z\alpha^{-1}A_j)/2$. Then $A_iXA_j^\dagger=\sum_{z\in\mathcal Z}zB_zXB_z^\dagger$ for every operator $X$ on their input space, and
    \begin{equation}
        \sum_{z\in\mathcal Z}\mu(B_z)=2\sqrt{\mu_i\mu_j}.
        \label{coh:balanced-mass}
    \end{equation}
\end{enumerate}
\end{lemma}

\begin{proof}

For operators $x,y$ and $X$, the relations $\sum_{z\in\mathcal Z}z=\sum_{z\in\mathcal Z}z^2=0$ and $z\overline z=1$ give $\frac14\sum_zz(x+zy)X(x+zy)^\dagger=xXy^\dagger$. With $x=\ket a$, $y=\ket b$ and $X=1$, this is \Cref{coh:local-polarization}, and $\norm{u_z}\le(\norm{a}+\norm{b})/2\le1$. With $x=\alpha A_i$ and $y=\alpha^{-1}A_j$, it is the identity for $B_z$. In $\sum_zB_z\Omega B_z^\dagger=\alpha^2A_i\Omega A_i^\dagger+\alpha^{-2}A_j\Omega A_j^\dagger$, the mixed terms cancel, and taking the trace with the value of $\alpha$ gives \Cref{coh:balanced-mass}.

\end{proof}

\begin{lemma}[Soundness for one cross term]
\label{coh:cross-term}
The accepted output $Y_{\sigma ij\kappa}$ of every cross term $\ket{v_{\sigma i\kappa}}\bra{v_{\sigma j\kappa}}$ of $X_b$ in \Cref{coh:state-form}, with $\sigma\in\mathcal N_b$, satisfies
\begin{equation}
    \norm{\mathcal D_C(Y_{\sigma ij\kappa})}_1\le4\cdot16^d\eta_{\rm nat}\sqrt{\mu_{\sigma i\kappa}\mu_{\sigma j\kappa}},
    \label{coh:cross-bound}
\end{equation}
assuming that $h+2d<2^\ell$ for every distillation tree. Here $\mu_{\sigma i\kappa}$ and $\mu_{\sigma j\kappa}$ are the reference weights of \Cref{coh:reference-weights}, and $Y_{\sigma ij\kappa}$ is obtained by applying $\Lambda_{\rm acc}^{(b)}$ to the cross term, with the secret registers, the average over the secrets and the trace over the private records, as in \Cref{coh:state-form}.
\end{lemma}

\begin{proof}

We leave out $\sigma$ and $\kappa$. Let $U=S_{\sigma i}\cup S_{\sigma j}$, so that $\abs{U}\le2d$ by \Cref{coh:preparation-expansion} and $a_{i,c}=a_{j,c}$ outside $U$. For $\mathbf z\in\mathcal Z^U$, let $b_{\mathbf z,c}=(a_{i,c}+z_ca_{j,c})/2$ for $c\in U$ and $b_{\mathbf z,c}=a_{i,c}$ for $c\notin U$. \Cref{coh:local-polarization} for every copy in $U$ gives
\begin{equation}
    \bigotimes_c\ket{a_{i,c}}\bra{a_{j,c}}=\sum_{\mathbf z\in\mathcal Z^U}\Bigl(\prod_{c\in U}z_c\Bigr)\bigotimes_c\dyad{b_{\mathbf z,c}},
    \label{coh:product-polarization}
\end{equation}
where every state has norm at most one, only copies in $U$ change, and the factors of copies of $\ket{\ccz}$ stay independent of the unused order bits. So every positive product satisfies the assumptions of \Cref{coh:positive} on the copies, and the absolute values of the coefficients sum to $4^{\abs{U}}\le16^d$.

First let $\mu_i=\mu_{\sigma i\kappa}>0$ and $\mu_j=\mu_{\sigma j\kappa}>0$. For each positive product, \Cref{coh:operator-polarization} for $A_i$ and $A_j$ gives operators $B_z$ that do not depend on the secrets. At most $2d$ copies are affected and $h+2d<2^\ell$, so \Cref{coh:positive} applies to each resulting positive input, and by \Cref{coh:balanced-mass}, their errors sum to at most $2\eta_{\rm nat}\sum_z\mu(B_z)=4\eta_{\rm nat}\sqrt{\mu_i\mu_j}$. Summing with the coefficients of \Cref{coh:product-polarization} gives \Cref{coh:cross-bound}. If $\mu_i=0$ or $\mu_j=0$, the cross term vanishes, since $\mu(A)=0$ implies $A\Omega^{1/2}=0$ and all padded inputs lie in the support of $\Omega$.

\end{proof}

\noindent Summing the bounds of \Cref{coh:cross-term} with the coefficients of \Cref{coh:representation} gives the main result of the section.

\begin{theorem}[Combining RSP with the $\qpip_1$ protocol]
\label{coh:composition}
Let $\rho_{\rm acc}^{\rm low}$ be the final accepted output of the low-deviation part $X_{\rm low}$ of the RSP output (\Cref{src:retained-expression}) after the MBQC preparation, the distillation and the evaluation of the $\qpip_1$ protocol (\Cref{sec:evaluation}). If $h+2d<2^\ell$ for every distillation tree of depth $\ell$, then this accepted output is close to the ideal output distribution $\rho_C$ of \Cref{eq:ideal-target-output-state}, scaled by the probability of acceptance:
\begin{equation}
    \norm{\rho_{\rm acc}^{\rm low}-\Tr(\rho_{\rm acc}^{\rm low})\rho_C}_1\le4\cdot16^dW\eta_{\rm nat},
    \label{coh:backend}
\end{equation}
where $W$ is the coefficient bound of \Cref{coh:W} and $\eta_{\rm nat}$ the error of \Cref{coh:native-error}.
\end{theorem}

\begin{proof}

By \Cref{coh:representation} and \Cref{coh:sector-marginal}, $\rho_{\rm acc}^{\rm low}=\sum_\sigma w_\sigma\sum_{i,j,\kappa}Y_{\sigma ij\kappa}$, with the accepted cross terms $Y_{\sigma ij\kappa}$ of \Cref{coh:cross-term}. The Cauchy--Schwarz inequality and \Cref{coh:reference-weights} give $\sum_\kappa\sqrt{\mu_{\sigma i\kappa}\mu_{\sigma j\kappa}}\le\sqrt{M_{\sigma i}M_{\sigma j}}$, so the linearity of $\mathcal D_C$, the triangle inequality, \Cref{coh:cross-bound} and \Cref{coh:W} give
\begin{align*}
    \norm{\mathcal D_C(\rho_{\rm acc}^{\rm low})}_1
    &\le4\cdot16^d\eta_{\rm nat}\sum_\sigma\abs{w_\sigma}\sum_{i,j}\sqrt{M_{\sigma i}M_{\sigma j}}\\
    &=4\cdot16^d\eta_{\rm nat}\sum_\sigma\abs{w_\sigma}\Bigl(\sum_i\sqrt{M_{\sigma i}}\Bigr)^2\le4\cdot16^dW\eta_{\rm nat}.
\end{align*}

\end{proof}

\Cref{sec:qpip0} combines these bounds for the complete protocol with a classical verifier.

\section{Classical Verification of Quantum Sampling Protocol}
\label{sec:qpip0}

We replace the single-qubit states that the verifier sends in the $\qpip_1$ protocol (\Cref{alg:eval_protocol}) by the computation qubits of the RSP protocol of \Cref{sec:source}, which makes the verifier classical. Throughout, $C$ is a circuit of size $g$ of $H$ and Toffoli gates followed by computational-basis measurements, $\rho_C$ is its output distribution (\Cref{eq:ideal-target-output-state}), $\secp$ is the security parameter, and $\mathcal D_{\mathsf{ideal}}=p\rho_C+(1-p)\dyad{\rej}$, where $p$ is the actual probability of acceptance and $\rej$ is the output on rejection. Assuming the existence of trapdoor claw-free functions, the output of the verifier is computationally indistinguishable from $\mathcal D_{\mathsf{ideal}}$ (\Cref{thm:main-qpip0}).

\subsection{The Protocol}
\label{qpip0:compiler}

\bigskip
\begin{breakablealgorithm}
\caption{Classical Verification of Quantum Sampling}
\label{proto:full-qpip0}
\textbf{Inputs}: Both parties know the circuit $C$ and the parameters of \Cref{qpip0:parameters}.\\

\textbf{Outputs}: Verifier outputs a sample, or $\rej$.\\

\textbf{Protocol Steps}:
\begin{enumerate}
    \item The parties run step~1 of \Cref{alg:eval_protocol}, where every tree $T$ has depth $\ell$, $n_T=2L_T$ copies and the threshold $h_T=h$. Verifier also samples the trap set of every run and the color of every trap copy. Let $m$ be the number of single-qubit states that Verifier sends in all runs, in a fixed public order. Each of them is $X^xT^a\ket+$ or $X^xT^a\ket0$, and Verifier knows which.
    \item The parties run \Cref{src:protocol} with $K=\lceil\sqrt{\max\set{m,d_0}}\rceil^2$. For $i\le m$, the $i$-th computation qubit is a state $\ket{+_u}$ if the $i$-th state is $X^xT^a\ket+$, and a computational-basis state otherwise. For $i>m$, it is a computational-basis state. Prover keeps the computation qubits $Q_1,\ldots,Q_K$, and Verifier gets their descriptions, $u_i\in\mathbb Z_8$ for $\ket{+_{u_i}}$ and $v_i\in\set{0,1}$ for $\ket{v_i}$.
    \item For every $i\le m$, Verifier chooses the keys $(x_i,a_i)$ as follows. For $\ket{+_{u_i}}$, it samples a uniform $x_i$ and sets $a_i=(-1)^{x_i}u_i$. For $\ket{v_i}$, it sets $x_i=v_i$ and samples a uniform $a_i\in\mathbb Z_8$. Then $Q_i$ is $X^{x_i}T^{a_i}\ket+$ or $X^{x_i}T^{a_i}\ket0$, up to a global phase.
    \item The parties run steps~2 to~5 of \Cref{alg:eval_protocol} with the trap sets and colors of step~1, where $Q_i$ with the keys $(x_i,a_i)$ replaces the $i$-th state that Verifier sends.
    \item Verifier outputs $\rej$ if \Cref{src:protocol} or \Cref{alg:eval_protocol} rejects, and the sample of \Cref{alg:eval_protocol} otherwise.
\end{enumerate}
\end{breakablealgorithm}
\bigskip

\subsection{Soundness}
\label{qpip0:quantitative}

For an operator $Y$ that is diagonal in the basis $\set{\ket{\rej}}\cup\set{\ket y}$ of outputs, we write $Y_{\rm acc}=\sum_y\bra yY\ket y\dyad y$ for its accepted part. Let $\mathcal T_C$ be the channel that keeps $\rej$ and replaces every accepted output by a fresh sample of $\rho_C$, obtained by running $C$ in time polynomial in $g$. Since $\mathcal T_C(\dyad{\rej})=\dyad{\rej}$ and $\mathcal T_C(\dyad y)=\rho_C$, linearity gives, for every output distribution $\rho$ with $p=\Tr(\rho_{\rm acc})$ and every diagonal Hermitian $Y$, also a signed one,\label{qpip0:resampling}
\begin{equation}
    \mathcal T_C(\rho)=p\rho_C+(1-p)\dyad{\rej}
    \qquad\text{and}\qquad
    \mathcal T_C(Y_{\rm acc})=\Tr(Y_{\rm acc})\rho_C.
    \label{qpip0:resampling-state}
\end{equation}

\begin{theorem}[Soundness of the full protocol]
\label{thm:quantitative-qpip0}
Suppose that $d_0\ge\max\set{2,C_0}$, that $K$ and $d_0$ are polynomial in $\lambda_{\mathrm{TCF}}$, and that a threshold $d$, which does not depend on $\lambda_{\mathrm{TCF}}$, satisfies $h+2d<2^\ell$ for every tree of depth $\ell$.\label{qpip0:capacity} For an efficient prover, let $\rho$ be the output distribution of \Cref{proto:full-qpip0} and $p=\Tr(\rho_{\rm acc})$. Then every efficient distinguisher, which outputs $1$ with probability $\Tr(D\,\cdot)$ for an operator $0\preceq D\preceq I$, satisfies
\begin{equation}
    \abs{\Tr\sqparen{D\parens{\rho-p\rho_C-(1-p)\dyad{\rej}}}}\le\epsilon_{\rm tot}:=2\parens{7d_0^{-d}+e^{-3d_0}+\epsilon_{\rm neg}}+4\cdot16^dW\eta_{\rm nat},
    \label{qpip0:final-error}
\end{equation}
where $W$ is the bound of \Cref{coh:W}, $\eta_{\rm nat}$ the error of \Cref{coh:native-error}, and $\epsilon_{\rm neg}$ is negligible in $\lambda_{\mathrm{TCF}}$.\label{qpip0:native-budget}
\end{theorem}

\begin{proof}

Let $X_{\rm low}$ be the low-deviation part of \Cref{src:retained-expression}, and let $Y=\rho^{\rm low}_{\rm acc}$ be its accepted output after the rest of the protocol, as in \Cref{coh:composition}. By \Cref{qpip0:resampling-state},
\begin{equation}
    \rho-\mathcal T_C(\rho)=\rho_{\rm acc}-p\rho_C=(\rho_{\rm acc}-Y)+\sqparen{Y-\Tr(Y)\rho_C}+\parens{\Tr(Y)-p}\rho_C.
    \label{qpip0:accepted-telescope}
\end{equation}
The rest of the protocol is an efficient completely positive map applied to the RSP output, and $D$, as well as $\mathcal T_C$ followed by $D$, give efficient operators between $0$ and $I$ that vanish on $\rej$. Since $\Tr\sqparen{D(p-\Tr Y)\rho_C}=\Tr\sqparen{D\mathcal T_C(\rho_{\rm acc}-Y)}$, \Cref{src:source-summary} bounds the first and the last term of \Cref{qpip0:accepted-telescope} by $7d_0^{-d}+e^{-3d_0}+\epsilon_{\rm neg}$ each, where $\epsilon_{\rm neg}$ is the larger of its two negligible errors. \Cref{coh:composition} bounds the middle term by $\norm{Y-\Tr(Y)\rho_C}_1\le4\cdot16^dW\eta_{\rm nat}$. Since $\mathcal T_C(\rho)=p\rho_C+(1-p)\dyad{\rej}$, this proves \Cref{qpip0:final-error}.\label{qpip0:exact-coin-bound}

\end{proof}

\subsection{Choice of the Parameters}
\label{qpip0:parameters}

With $\mu=\secp+\lceil\log_2(g+2)\rceil+1$, it suffices to get a negligible $\epsilon_{\rm tot}$ with resources polynomial in $g$ and $\mu$. For every threshold $d\le d_0$, the factor $16^dW$ will be $e^{O(\mu^2)}$, so we make $\eta_{\rm nat}$ of order $e^{-\Omega(\mu^3)}$. We choose
\begin{equation}
    d_0=\lceil8\mu\rceil,
    \qquad
    t=256d_0,
    \qquad
    h=\lceil\mu^3\rceil,
    \qquad
    \ell=\lceil\log_2(h+2d_0+1)\rceil,
    \label{qpip0:native-parameters}
\end{equation}
so that every tree of depth $\ell$ satisfies $h+2d<2^\ell$ for every $d\le d_0$. A tree of arity $b\in\set{4,14}$ has $L_T=b^\ell$ leaves, and its run has $2b^\ell$ copies. The trap code uses level $v=\lceil\log_3(\mu^3)\rceil$ of the concatenated code of \Cref{lem:explicit-css-family}, with $d_{\qecc}=3^v\ge\mu^3$ and $\lambda=7^v<7\mu^6$.\label{qpip0:code-parameters} The RSP protocol uses the margin $d_0$,\label{qpip0:source-parameters} and $d_0\ge\max\set{2,C_0}$ for all large enough $\mu$, with the constant $C_0$ of \Cref{src:defect-failure}. Finally, $\lambda_{\mathrm{TCF}}=g+\mu$,\label{qpip0:kappa} so that circuits of size polynomial in $g$ and $\mu$ are efficient.

\begin{lemma}[Resources and native error]
\label{qpip0:size-bound}
With these choices and every threshold $d\le d_0$, the numbers of preparations, rounds, runs and checked trap-code measurements satisfy
\begin{equation}
    K,N,J,M\le\operatorname{poly}(g,\mu)
    \qquad\text{and}\qquad
    16^dW\eta_{\rm nat}\le\exp\parens{O(\mu^2)-\Omega(\mu^3)}.
    \label{qpip0:count-bound}
\end{equation}
\label{qpip0:weighted-native-error}
\label{qpip0:attempt-count}
\end{lemma}

\begin{proof}

A tree of arity $b$ has $b^\ell\le b(h+2d_0+1)^{\log_2b}=\mu^{O(1)}$ leaves, and every $\ccz$ node needs constantly many auxiliary trees. The compilation, the encoding, the controlled-SWAP gates and the MBQC add a polynomial overhead, so $m,J,M\le\operatorname{poly}(g,\mu)$, and $K<4\max\set{m,d_0}$. By \Cref{src:attempt-count}, $N=O(d_0^7K^4)$. In particular, $\log K$, $\log J$ and $\log M$ are $O(\mu)$. Since $\binom Kj\le K^j$, we get $W\le2^{t+1}d(2^{60}K)^d=e^{O(\mu^2)}$, and $h,d_{\qecc}\ge\mu^3$ give $\eta_{\rm nat}\le(2J+M)e^{-\mu^3/16}$.

\end{proof}

\subsection{The Main Result}
\label{qpip0:implementation}

\begin{theorem}[Classical verification with negligible error]
\label{thm:main-qpip0}
\label{qpip0:completeness}
Assuming the existence of trapdoor claw-free functions, \Cref{proto:full-qpip0} with the parameters above runs between a classical \ppt{} verifier and a \qpt{} prover in time polynomial in $g$ and $\secp$, and satisfies the following.
\begin{itemize}
    \item \textbf{Completeness.} An honest prover is rejected with probability negligible in $\secp$, and the output distribution of the verifier is negligibly close to $\rho_C$ in total variation distance.
    \item \textbf{Soundness.} For every efficient prover, every efficient distinguisher has negligible advantage between the output of the verifier and $\mathcal D_{\mathsf{ideal}}=p\rho_C+(1-p)\dyad{\rej}$, where $p$ is the actual probability of acceptance.
\end{itemize}
\end{theorem}

\begin{proof}

\Cref{qpip0:size-bound} and $\lambda_{\mathrm{TCF}}=g+\mu$ bound all resources by $\operatorname{poly}(g,\mu)=\operatorname{poly}(g,\secp)$, since the blind delegation of \Cref{sec:blind-delegation} has a polynomial honest overhead.

For completeness, \Cref{src:honest-acceptance} bounds the probability that \Cref{src:protocol} rejects by $e^{-d_0/8}+e^{-9K/8}\le2e^{-\secp}$, since $K\ge d_0\ge8\mu$ and $\mu\ge\secp$. By \Cref{src:HN-honest} and \Cref{src:honest-acceptance}, the descriptions are uniform and independent of the tests, and $Q_i$ is the described state. So the keys of step~3 are uniform and independent, and $Q_i$ is the state that Verifier sends with these keys in \Cref{alg:eval_protocol}, whose honest execution accepts and outputs a sample of $\rho_C$.

For soundness, fix an efficient prover, an efficient distinguisher and a threshold $d$ that does not depend on $\mu$, so that $d\le d_0$ for all large enough $\mu$. By \Cref{qpip0:size-bound}, $K$ and $d_0$ are polynomial in $\lambda_{\mathrm{TCF}}$, so \Cref{thm:quantitative-qpip0} applies. Its $\epsilon_{\rm neg}$ is negligible in $\lambda_{\mathrm{TCF}}\ge\secp$, and with \Cref{qpip0:size-bound}, $\epsilon_{\rm tot}\le15d_0^{-d}\le15(8\secp)^{-d}$ for all large enough $\secp$. Since $d$ is arbitrary, the advantage is negligible in $\secp$.

\end{proof}

\newpage

\section*{Acknowledgments}
\sloppy

\phantomsection\addcontentsline{toc}{section}{Acknowledgments}

We would like to thank Ching-Yi Lai and Xiaodi Wu for many useful discussions.

We used OpenAI's ChatGPT (GPT-5.6 and GPT-6) and Anthropic's Claude (Opus 5.5) for manuscript editing and assistance with some proof development.
The main ideas behind our $\qpip_1$ protocol were developed roughly two years before we completed its proof, and GPT assisted with editing some of these proofs.
We then used GPT to explore several approaches to the $\qpip_0$ construction, including composing our $\qpip_1$ with different RSP solutions, until we reached the proposal of Holler and Natarajan~\cite{HN26} as a starting point, and GPT helped us write the resulting security proof.

KMC is partially supported by NSTC under project number 115-2119-M-001-002.
AC acknowledges support from the QATCH Programme.
YL is partially supported by the National Science Foundation grants CCF-1942837 (CAREER) and CCF-2330974, and a Sloan Research Fellowship.
GM is supported by the European Research Council through an ERC Starting Grant (Grant agreement No.~101077455, ObfusQation)
and funded by the Deutsche Forschungsgemeinschaft (DFG, German Research Foundation) under Germany's Excellence Strategy -- EXC 2092 CASA -- 390781972.
HHL is supported by NSTC under project numbers 115-2112-M-007-006- and 114-2221-E-007-083-MY3, and funding of Taiwan Centers of Excellence (TCE).

This material is based upon work supported by the Air Force Office of Scientific Research under award number FA2386-23-1-4107.
Any opinions, findings, and conclusions or recommendations expressed in this material are those of the authors and do not necessarily reflect the views of the United States Air Force.

\begingroup
\small
\bibliographystyle{alpha}
\apptocmd{\thebibliography}{\phantomsection\addcontentsline{toc}{section}{\refname}}{}{}
\bibliography{ref}

@InProceedings{CLLW22,
author="Chung, Kai-Min
and Lee, Yi
and Lin, Han-Hsuan
and Wu, Xiaodi",
editor="Dunkelman, Orr
and Dziembowski, Stefan",
title="Constant-Round Blind Classical Verification of Quantum Sampling",
booktitle="Advances in Cryptology -- EUROCRYPT 2022",
year="2022",
publisher="Springer International Publishing",
address="Cham",
pages="707--736",
isbn="978-3-031-07082-2"
}

@inproceedings{GV19,
  author    = {Alexandru Gheorghiu and
               Thomas Vidick},
  editor    = {David Zuckerman},
  title     = {Computationally-Secure and Composable Remote State Preparation},
  booktitle = {60th {IEEE} Annual Symposium on Foundations of Computer Science, {FOCS}
               2019, Baltimore, Maryland, USA, November 9-12, 2019},
  pages     = {1024--1033},
  publisher = {{IEEE} Computer Society},
  year      = {2019},
  url       = {https://doi.org/10.1109/FOCS.2019.00066},
  doi       = {10.1109/FOCS.2019.00066},
  bibsource = {dblp computer science bibliography, https://dblp.org}
}

@INPROCEEDINGS {Zhang22,
author = {Jiayu Zhang},
booktitle = {2022 IEEE 63rd Annual Symposium on Foundations of Computer Science (FOCS)},
title = {Classical Verification of Quantum Computations in Linear Time},
year = {2022},
volume = {},
issn = {},
pages = {46-57},
doi = {10.1109/FOCS54457.2022.00012},
url = {https://doi.ieeecomputersociety.org/10.1109/FOCS54457.2022.00012},
publisher = {IEEE Computer Society},
address = {Los Alamitos, CA, USA},
month = nov
}

@misc{Aharonov03,
    title={A Simple Proof that {T}offoli and {H}adamard are Quantum Universal},
    author={Dorit Aharonov},
    year={2003},
    howpublished={arXiv:quant-ph/0301040},
    eprint={quant-ph/0301040},
    archivePrefix={arXiv},
    primaryClass={quant-ph}
}

@article{PR13,
	doi = {10.1103/physrevlett.111.090505},
  
	url = {https://doi.org/10.1103%2Fphysrevlett.111.090505},
  
	year = 2013,
	month = aug,
  
	publisher = {American Physical Society ({APS})},
  
	volume = {111},
  
	number = {9},
  
	author = {Adam Paetznick and Ben W. Reichardt},
  
	title = {Universal Fault-Tolerant Quantum Computation with Only Transversal Gates and Error Correction},
  
	journal = {Physical Review Letters}
}

@article{BH12,
  author = {Sergey Bravyi and Jeongwan Haah},
  title = {Magic-State Distillation with Low Overhead},
  journal = {Physical Review A},
  volume = {86},
  number = {5},
  pages = {052329},
  year = {2012},
  doi = {10.1103/PhysRevA.86.052329},
  eprint = {1209.2426},
  archivePrefix = {arXiv},
  primaryClass = {quant-ph}
}

@phdthesis{Gottesman97,
  author = {Daniel Gottesman},
  title = {Stabilizer Codes and Quantum Error Correction},
  school = {California Institute of Technology},
  year = {1997},
  eprint = {quant-ph/9705052},
  archivePrefix = {arXiv},
  primaryClass = {quant-ph}
}

@INPROCEEDINGS{ubqc,
  author={Broadbent, Anne and Fitzsimons, Joseph and Kashefi, Elham},
  booktitle={2009 50th Annual IEEE Symposium on Foundations of Computer Science}, 
  title={Universal Blind Quantum Computation}, 
  year={2009},
  volume={},
  number={},
  pages={517-526},
  doi={10.1109/FOCS.2009.36}}

@inproceedings{BW16,
	author = {Anne Broadbent and Evelyn Wainewright},
	title = {Efficient Simulation for Quantum Message Authentication},
	booktitle = {Information Theoretic Security -- 9th International Conference, ICITS 2016},
	series = {Lecture Notes in Computer Science},
	volume = {10015},
	pages = {72--91},
	publisher = {Springer},
	year = 2016,
	doi = {10.1007/978-3-319-49175-2_4}
}

@InProceedings{GMP23,
  author =	{Gheorghiu, Alexandru and Metger, Tony and Poremba, Alexander},
  title =	{Quantum Cryptography with Classical Communication: Parallel Remote State Preparation for Copy-Protection, Verification, and More},
  booktitle =	{50th International Colloquium on Automata, Languages, and Programming (ICALP 2023)},
  pages =	{67:1--67:17},
  series =	{Leibniz International Proceedings in Informatics (LIPIcs)},
  ISBN =	{978-3-95977-278-5},
  ISSN =	{1868-8969},
  year =	{2023},
  volume =	{261},
  editor =	{Etessami, Kousha and Feige, Uriel and Puppis, Gabriele},
  publisher =	{Schloss Dagstuhl -- Leibniz-Zentrum f{\"u}r Informatik},
  address =	{Dagstuhl, Germany},
  URL =		{https://drops.dagstuhl.de/entities/document/10.4230/LIPIcs.ICALP.2023.67},
  URN =		{urn:nbn:de:0030-drops-181197},
  doi =		{10.4230/LIPIcs.ICALP.2023.67}
}

@inproceedings{ADSS17,
   title={Quantum Fully Homomorphic Encryption with Verification},
   author={Alagic, Gorjan and Dulek, Yfke and Schaffner, Christian and Speelman, Florian},
   booktitle={Advances in Cryptology -- ASIACRYPT 2017, Part I},
   series={Lecture Notes in Computer Science},
   volume={10624},
   pages={438--467},
   publisher={Springer},
   year={2017},
   doi={10.1007/978-3-319-70694-8_16}
}

@InProceedings{BGS13,
author="Broadbent, Anne
and Gutoski, Gus
and Stebila, Douglas",
editor="Canetti, Ran
and Garay, Juan A.",
title="Quantum One-Time Programs",
booktitle="Advances in Cryptology -- CRYPTO 2013",
year="2013",
publisher="Springer Berlin Heidelberg",
address="Berlin, Heidelberg",
pages="344--360",
isbn="978-3-642-40084-1"
}

@inproceedings{DGJ+20,
  author = {Dulek, Yfke and Grilo, Alex B. and Jeffery, Stacey and Majenz, Christian and Schaffner, Christian},
  title = {Secure Multi-party Quantum Computation with a Dishonest Majority},
  booktitle = {Advances in Cryptology -- EUROCRYPT 2020},
  series = {Lecture Notes in Computer Science},
  volume = {12107},
  pages = {729--758},
  year = {2020},
  publisher = {Springer},
  doi = {10.1007/978-3-030-45727-3_25},
  eprint = {1909.13770},
  archivePrefix = {arXiv},
  primaryClass = {quant-ph}
}

@article{BK05,
  title = {Universal quantum computation with ideal {C}lifford gates and noisy ancillas},
  author = {Bravyi, Sergey and Kitaev, Alexei},
  journal = {Physical Review A},
  volume = {71},
  issue = {2},
  pages = {022316},
  numpages = {14},
  year = {2005},
  month = feb,
  publisher = {American Physical Society},
  doi = {10.1103/PhysRevA.71.022316},
  url = {https://link.aps.org/doi/10.1103/PhysRevA.71.022316}
}

@misc{HN26,
      title={Classical Verification of Quantum Computation with Quasilinear Resources, from Compiled Nonlocal Games}, 
      author={Finn Holler and Anand Natarajan},
      year={2026},
      howpublished={arXiv:2609.38060},
      eprint={2609.38060},
      archivePrefix={arXiv},
      primaryClass={quant-ph},
      url={https://arxiv.org/abs/2609.38060}, 
}

@article{HLW06,
  author = {Shlomo Hoory and Nathan Linial and Avi Wigderson},
  title = {Expander Graphs and Their Applications},
  journal = {Bulletin of the American Mathematical Society},
  volume = {43},
  number = {4},
  pages = {439--561},
  year = {2006},
  doi = {10.1090/S0273-0979-06-01126-8},
  url = {https://www.math.ias.edu/~avi/PUBLICATIONS/MYPAPERS/HLW06/hlw06.pdf}
}

@Article{FK17,
author="Fitzsimons, Joseph F.
and Kashefi, Elham",
title="Unconditionally Verifiable Blind Quantum Computation",
journal="Physical Review A",
year="2017",
volume="96",
number="1",
pages="012303",
publisher="American Physical Society",
doi="10.1103/PhysRevA.96.012303"
}

@InProceedings{Mah18,
author="Mahadev, Urmila",
title="Classical Verification of Quantum Computations",
booktitle="2018 IEEE 59th Annual Symposium on Foundations of Computer Science",
year="2018",
publisher="IEEE",
pages="259--267"
}

@inproceedings{Aar11,
  author = {Aaronson, Scott},
  title = {The Equivalence of Sampling and Searching},
  booktitle = {Computer Science -- Theory and Applications: CSR 2011},
  year = {2011},
  pages = {1--14},
  publisher = {Springer},
  url = {https://arxiv.org/abs/1009.5104}
}

@article{AA13,
  author = {Aaronson, Scott and Arkhipov, Alex},
  title = {The Computational Complexity of Linear Optics},
  journal = {Theory of Computing},
  volume = {9},
  number = {4},
  pages = {143--252},
  year = {2013},
  doi = {10.4086/toc.2013.v009a004},
  url = {https://theoryofcomputing.org/articles/v009a004/}
}

@inproceedings{AC17,
  author = {Aaronson, Scott and Chen, Lijie},
  title = {Complexity-Theoretic Foundations of Quantum Supremacy Experiments},
  booktitle = {32nd Computational Complexity Conference (CCC 2017)},
  series = {Leibniz International Proceedings in Informatics (LIPIcs)},
  volume = {79},
  year = {2017},
  publisher = {Schloss Dagstuhl -- Leibniz-Zentrum f{\"u}r Informatik},
  doi = {10.4230/LIPIcs.CCC.2017.22},
  url = {https://doi.org/10.4230/LIPIcs.CCC.2017.22}
}

@misc{kalai2026entirequantumcomputerclassical,
      title={The Entire Quantum Computer on a Classical Leash}, 
      author={Yael Tauman Kalai and Dakshita Khurana and Justin Raizes},
      year={2026},
      howpublished={arXiv:2610.31775},
      eprint={2610.31775},
      archivePrefix={arXiv},
      primaryClass={quant-ph},
      url={https://arxiv.org/abs/2610.31775}, 
}

@inproceedings{BK24,
  author    = {James Bartusek and Dakshita Khurana},
  title     = {On the Power of Oblivious State Preparation},
  booktitle = {Advances in Cryptology -- {CRYPTO} 2025, Part II},
  series    = {Lecture Notes in Computer Science},
  volume    = {16001},
  pages     = {575--607},
  publisher = {Springer},
  year      = {2025},
  doi       = {10.1007/978-3-032-01878-6_19},
  url       = {https://arxiv.org/abs/2411.04234}
}

@inproceedings{BKM+25,
  author    = {Kaniuar Bacho and Alexander Kulpe and
               Giulio Malavolta and Simon Schmidt and
               Michael Walter},
  title     = {Compiled Nonlocal Games from any
               Trapdoor Claw-Free Function},
  booktitle = {Advances in Cryptology -- {CRYPTO} 2025, Part II},
  series    = {Lecture Notes in Computer Science},
  volume    = {16001},
  pages     = {642--673},
  publisher = {Springer},
  year      = {2025},
  doi       = {10.1007/978-3-032-01878-6_21},
  url       = {https://eprint.iacr.org/2024/1829}
}

@inproceedings{BLM26,
  author    = {James Bartusek and Jiahui Liu and Giulio Malavolta},
  title     = {A Modular Approach to Succinct Arguments for {QMA}},
  booktitle = {Advances in Cryptology -- {EUROCRYPT} 2026},
  series    = {Lecture Notes in Computer Science},
  volume    = {16547},
  pages     = {446--474},
  publisher = {Springer},
  year      = {2026},
  doi       = {10.1007/978-3-032-25336-1_16},
  url       = {https://arxiv.org/abs/2606.10408}
}

@inproceedings{KLVY23,
  author    = {Yael Kalai and Alex Lombardi and
               Vinod Vaikuntanathan and Lisa Yang},
  title     = {Quantum Advantage from Any Non-Local Game},
  booktitle = {Proceedings of the 55th Annual ACM Symposium
               on Theory of Computing},
  series    = {STOC 2023},
  pages     = {1617--1628},
  publisher = {Association for Computing Machinery},
  year      = {2023},
  doi       = {10.1145/3564246.3585164},
  url       = {https://arxiv.org/abs/2203.15877}
}

@inproceedings{NZ23,
  author    = {Anand Natarajan and Tina Zhang},
  title     = {Bounding the Quantum Value of Compiled Nonlocal Games:
               From {CHSH} to {BQP} Verification},
  booktitle = {2023 IEEE 64th Annual Symposium on Foundations
               of Computer Science ({FOCS})},
  pages     = {1342--1348},
  publisher = {IEEE},
  year      = {2023},
  doi       = {10.1109/FOCS57990.2023.00081},
  url       = {https://arxiv.org/abs/2303.01545}
}

@article{Briegel_2009,
   title={Measurement-based quantum computation},
   volume={5},
   ISSN={1745-2481},
   url={http://dx.doi.org/10.1038/nphys1157},
   DOI={10.1038/nphys1157},
   number={1},
   journal={Nature Physics},
   publisher={Springer Science and Business Media LLC},
   author={Briegel, H. J. and Browne, D. E. and Dür, W. and Raussendorf, R. and Van den Nest, M.},
   year={2009},
   month=Jan, pages={19–26} }

@article{Hoeffding63,
  author  = {Hoeffding, Wassily},
  title   = {Probability Inequalities for Sums of Bounded Random Variables},
  journal = {Journal of the American Statistical Association},
  volume  = {58},
  number  = {301},
  pages   = {13--30},
  year    = {1963},
  doi     = {10.1080/01621459.1963.10500830}
}

@article{Azuma67,
  author  = {Azuma, Kazuoki},
  title   = {Weighted Sums of Certain Dependent Random Variables},
  journal = {Tohoku Mathematical Journal},
  volume  = {19},
  number  = {3},
  pages   = {357--367},
  year    = {1967},
  doi     = {10.2748/tmj/1178243286}
}

@article{Calderbank1996,
  title   = {Good quantum error-correcting codes exist},
  author  = {Calderbank, A. R. and Shor, Peter W.},
  journal = {Physical Review A},
  volume  = {54},
  number  = {2},
  pages   = {1098--1106},
  year    = {1996},
  doi     = {10.1103/PhysRevA.54.1098}
}

@article{Steane1996,
  title   = {Error Correcting Codes in Quantum Theory},
  author  = {Steane, A. M.},
  journal = {Physical Review Letters},
  volume  = {77},
  number  = {5},
  pages   = {793--797},
  year    = {1996},
  doi     = {10.1103/PhysRevLett.77.793}
}

@inproceedings{DNS10,
  author    = {Dupuis, Fr{\'e}d{\'e}ric and Nielsen, Jesper Buus and Salvail, Louis},
  title     = {Secure Two-Party Quantum Evaluation of Unitaries against Specious Adversaries},
  booktitle = {Advances in Cryptology -- CRYPTO 2010},
  editor    = {Rabin, Tal},
  series    = {Lecture Notes in Computer Science},
  volume    = {6223},
  pages     = {685--706},
  publisher = {Springer},
  year      = {2010},
  doi       = {10.1007/978-3-642-14623-7_37},
  eprint    = {1009.2096},
  archivePrefix = {arXiv},
  primaryClass  = {quant-ph}
}

@inproceedings{DNS12,
  author    = {Dupuis, Fr{\'e}d{\'e}ric and Nielsen, Jesper Buus and Salvail, Louis},
  title     = {Actively Secure Two-Party Evaluation of Any Quantum Operation},
  booktitle = {Advances in Cryptology -- CRYPTO 2012},
  editor    = {Safavi-Naini, Reihaneh and Canetti, Ran},
  series    = {Lecture Notes in Computer Science},
  volume    = {7417},
  pages     = {794--811},
  publisher = {Springer},
  year      = {2012},
  doi       = {10.1007/978-3-642-32009-5_46},
  note      = {Full version: Cryptology ePrint Archive, Paper 2012/304}
}

@inproceedings{BCM+18,
  author    = {Zvika Brakerski and Paul Christiano and Urmila Mahadev and Umesh V. Vazirani and Thomas Vidick},
  title     = {A Cryptographic Test of Quantumness and Certifiable Randomness from a Single Quantum Device},
  booktitle = {59th {IEEE} Annual Symposium on Foundations of Computer Science, {FOCS} 2018},
  pages     = {320--331},
  publisher = {{IEEE} Computer Society},
  year      = {2018}
}

@inproceedings{AMR22,
  author    = {Navid Alamati and Giulio Malavolta and Ahmadreza Rahimi},
  title     = {Candidate Trapdoor Claw-Free Functions from Group Actions with Applications to Quantum Protocols},
  booktitle = {Theory of Cryptography - 20th International Conference, {TCC} 2022, Part {I}},
  series    = {Lecture Notes in Computer Science},
  volume    = {13747},
  pages     = {266--293},
  publisher = {Springer},
  year      = {2022}
}

@inproceedings{AC02,
  author    = {Mark Adcock and Richard Cleve},
  title     = {A Quantum {Goldreich--Levin} Theorem with Cryptographic Applications},
  booktitle = {STACS 2002},
  series    = {Lecture Notes in Computer Science},
  volume    = {2285},
  pages     = {323--334},
  publisher = {Springer},
  year      = {2002}
}

@article{CMM+26,
  author    = {David Cui and Giulio Malavolta and Arthur Mehta and Anand Natarajan and Connor Paddock and Simon Schmidt and Michael Walter and Tina Zhang},
  title     = {A Computational {Tsirelson's} Theorem for the Value of Compiled {XOR} Games},
  journal   = {Quantum},
  volume    = {10},
  pages     = {1987},
  year      = {2026},
  doi       = {10.22331/q-2026-01-27-1987},
  url       = {https://arxiv.org/abs/2402.17301}
}

@misc{BCNY26,
  author       = {Kaniuar Bacho and Alexandru Cojocaru and Ryo Nishimaki and Takashi Yamakawa},
  title        = {On the Power of Indistinguishability Obfuscation, One-Way Functions, and Worst-Case Hardness},
  howpublished = {Cryptology {ePrint} Archive, Paper 2026/3599},
  year         = {2026}
}
\endgroup
\end{document}